\documentclass[11pt]{amsart}
\usepackage[T1]{fontenc}
\usepackage{lmodern}
\usepackage{amssymb,mathtools,mathrsfs}
\usepackage[margin=1in]{geometry}
\usepackage{microtype}
\usepackage[dvipsnames]{xcolor}
\usepackage[colorlinks]{hyperref}
\usepackage{cleveref}
\usepackage{graphics}
\usepackage{derivative}
\usepackage{fixdif}
\definecolor{revisionpurple}{RGB}{128,0,160}
\definecolor{revisionorange}{RGB}{195,85,10}

\hypersetup{
linkcolor=BrickRed
,citecolor=Green
,filecolor=Mulberry
,urlcolor=NavyBlue
,menucolor=BrickRed
,runcolor=Mulberry
,linkbordercolor=BrickRed
,citebordercolor=Green
,filebordercolor=Mulberry
,urlbordercolor=NavyBlue
,menubordercolor=BrickRed
,runbordercolor=Mulberry
}

\usepackage{physics2}
\usephysicsmodule{ab,braket,diagmat,xmat,doubleprod}
\NewDocumentCommand{\abs}{s o m}{%
  \IfBooleanTF{#1}
    {\vab*{#3}}
    {\IfNoValueTF{#2}
      {\vab{#3}}
      {\vab[#2]{#3}}}%
}

\NewDocumentCommand{\norm}{s o m}{%
  \IfBooleanTF{#1}
    {\Vab*{#3}}
    {\IfNoValueTF{#2}
      {\Vab{#3}}
      {\Vab[#2]{#3}}}%
}

\allowdisplaybreaks[2]
\numberwithin{equation}{section}

\newtheorem{theorem}{Theorem}[section]
\newtheorem{proposition}[theorem]{Proposition}
\newtheorem{lemma}[theorem]{Lemma}
\newtheorem{corollary}[theorem]{Corollary}
\theoremstyle{definition}
\newtheorem{definition}[theorem]{Definition}
\newtheorem{remark}[theorem]{Remark}

\AddToHook{cmd/appendix/before}{%
  \crefalias{section}{appendix}%
  \crefalias{subsection}{appendix}%
  \crefalias{subsubsection}{appendix}%
}

\crefname{lemma}{Lemma}{Lemmas}
\Crefname{lemma}{Lemma}{Lemmas}
\crefname{definition}{Definition}{Definitions}
\Crefname{definition}{Definition}{Definitions}
\crefname{proposition}{Proposition}{Propositions}
\Crefname{proposition}{Proposition}{Propositions}
\crefname{theorem}{Theorem}{Theorems}
\Crefname{theorem}{Theorem}{Theorems}
\crefname{corollary}{Corollary}{Corollaries}
\Crefname{corollary}{Corollary}{Corollaries}
\crefname{example}{Example}{Examples}
\Crefname{example}{Example}{Examples}
\crefname{remark}{Remark}{Remarks}
\Crefname{remark}{Remark}{Remarks}
\crefname{question}{Question}{Questions}
\Crefname{question}{Question}{Questions}

\newcommand{\dd}{\,\mathrm d}
\newcommand{\ii}{\mathrm i}
\DeclareMathOperator{\TV}{TV}
\DeclareMathOperator{\Var}{Var}
\newcommand{\f}[2]{\frac{#1}{#2}}

\renewcommand{\c}{\cdot}
\newcommand{\pr}{\partial}
\DeclareMathOperator{\Osc}{Osc}

\title[AC extension from a finite terminal Doppler exponent]
{An absolute continuity extension principle for Einstein--Maxwell--charged scalar field system with finite terminal Doppler exponent}
\author{Xinliang An}
\address{Department of Mathematics, National University of Singapore, Singapore}
\email{matax@nus.edu.sg}

\author{Haoyang Chen}
\address{School of Mathematical Sciences, Nankai University, China}
\email{chenhy@nankai.edu.cn}

\author{Taoran He}
\address{Institut des Hautes \'Etudes Scientifiques, Bures-sur-Yvette, France}
\email{taoran@ihes.fr}

\begin{document}

\begin{abstract}

We prove a new extension principle for the spherically symmetric Einstein--Maxwell--charged scalar field system with absolutely continuous (AC) characteristic initial data. Rather than imposing a uniform upper bound for the Doppler exponent (blueshift) throughout the characteristic triangle as in An--Chen--He \cite{C1paper}, which ends at a possible first singular point of the center, we require only that the Doppler exponent be finite along the terminal incoming cone. We first establish a uniform lower bound for $1-2m/r$ near the center without any Doppler hypothesis. Using this bound, we carry out a blow-up analysis at the mass scale, followed by a rigidity argument, to obtain a uniform upper bound on the Doppler exponent along all incoming null cones throughout the triangle. With this bound, we find a sequence of outgoing cones along which the total variation of $\alpha=\pr_v(r\phi)/\pr_vr$ tends to zero. A local existence and uniqueness theory in the AC regularity class then allows us to continue the solution beyond the possible first singular point. This gives the desired AC extension principle under the sole Doppler assumption of finiteness along the terminal incoming cone. This manuscript will be incorporated as an appendix to An--Tan \cite{AnTan}. Together with the other pieces in \cite{AnTan}, it completes the proof of weak cosmic censorship for the charged system in the AC regularity class, with codimension-one genericity.

\vspace{2mm}

As our paper An--Chen--He \cite{C1paper} was about to be released,
Cicortas and his collaborators found a different approach
to the extension principle with finite Doppler component (blueshift) for the uncharged system. With that approach, later they also proved the corresponding AC extension
principle with the terminal finite Doppler exponent (blueshift) assumption.

\end{abstract}

\maketitle

\setcounter{tocdepth}{1}
\tableofcontents

\section{Introduction}
\label{sec:introduction}

In this paper, we prove an extension principle in the absolutely
continuous (AC) class for the spherically symmetric Einstein--Maxwell--charged scalar field
system under finiteness of the Doppler exponent (blueshift) along the
terminal incoming cone. This condition is imposed only along the
single incoming null cone ending at a potential first singular point
along the center. Our argument builds on the blow-up and rigidity
arguments of An--Chen--He \cite{C1paper}, together with a
weighted $L^1$ transport estimate. With several new ingredients, in this paper
we propagate the Doppler bound from the terminal incoming cone to all
the preceding incoming cones and find a sequence of late outgoing
cones along which the total variation tends to zero. The extension beyond the first potential singular point can then be achieved in the AC framework.

\subsection{The main theorem}

We use double null coordinates $(u,v)$ in which the center is $u=v$ and the initial outgoing cone is $u=0$. For $a<b$, write
\begin{equation*}
  \mathcal D(a,b)=\{(u,v):a\le u\le v<b\}.
\end{equation*}
Let $r$ denote the area radius, $m$ the Hawking mass, and $\mu=2m/r$.
Fix $0<v_*<\infty$. Prescribe admissible characteristic AC data on $0\le v\le v_*+\varepsilon_0$ for some $\varepsilon_0>0$, normalized by $\pr_v r(0,v)=1/2$, with
\begin{equation*}
  \alpha(0,\cdot)\in W^{1,1}([0,v_*+\varepsilon_0]),\qquad
  \max_{0\le v\le v_*+\varepsilon_0}\mu(0,v)<1,
\end{equation*}
where $\alpha=\pr_v(r\phi)/\pr_v r$.

We consider a development that is regular characteristic AC on every closed subtriangle $\overline{\mathcal D(0,b)}$
with $0<b<v_*$. Thus
$(v_*,v_*)$ is a first possible singular point at the center. The
regularity class, characteristic datum, and center gauge are specified
in \Cref{sec:framework}. We also assume that the development
extends to the terminal incoming cone $v=v_*$ at positive radius in
the sense of \Cref{def:terminal-prefixes}.

Along this cone, define the terminal Doppler exponent by
\begin{equation}\label{eq:intro-terminal-exponent}
  \gamma_Q(u,v_*)=\int_0^u
     \f{-\pr_u r}{r}\f{\mu-Q^2/r^2}{1-\mu}(s,v_*)\dd s,
  \qquad 0\le u<v_*,
\end{equation}
where $Q$ is the enclosed electric charge. For the real scalar field,
$Q\equiv0$ and $\gamma_Q$ reduces to $\gamma_0$ in \cite{C1paper}.
The Doppler hypothesis below is imposed only along $v=v_*$.

\begin{theorem}[AC extension with finite terminal Doppler exponent]\label{thm:main}
Consider the spherically symmetric Einstein--Maxwell--charged scalar
field system with vanishing scalar mass and the characteristic AC data
specified above. Suppose that the development is regular characteristic
AC on every closed subtriangle of $\mathcal D(0,v_*)$ and extends to
the terminal incoming cone $v=v_*$ at positive radius in the sense of
\Cref{def:terminal-prefixes}. Assume
\begin{equation*}
  \pr_u r<0,\qquad \pr_v r>0,\qquad 0\le\mu<1
  \quad\text{at positive radius},
\end{equation*}
and that the Doppler exponent is uniformly bounded above along the
terminal incoming cone:
\begin{equation*}
  \sup_{0\le u<v_*}\gamma_Q(u,v_*)<\infty.
\end{equation*}
Then there exists $0<\xi\le\varepsilon_0$ such that the solution
extends beyond $(v_*,v_*)$ to $\mathcal D(0,v_*+\xi)$, is regular
characteristic AC on every closed subtriangle of this enlarged domain,
and agrees with the prescribed continuation of the original
characteristic data.
\end{theorem}

\subsection{Previous work}

Christodoulou developed the characteristic existence and uniqueness theory for the spherically symmetric Einstein--scalar field system
\cite{Chr86a,Chr86b,Chr87}, established criteria for trapped-surface formation \cite{Chr91}, and constructed naked singularities \cite{Chr94}. Together with his theory of solutions of bounded
variation \cite{Chr93} and the instability theorem \cite{Chr99}, these results form the foundation and provide the framework for establishing the weak cosmic censorship. In particular, his extension principle gives continuation when the mass ratio $\mu=2m/r$ is uniformly small near a possible first singular center. The Doppler exponent also enters his analysis of the instability of naked singularities, where it is evaluated along the incoming cone ending at the singular point.

\vspace{1mm}

An--Tan \cite{AnTan} generalized all these arguments to the
Einstein--Maxwell--charged scalar field system, with several new
features explored and established. To make the whole picture complete,
they proposed an extension criterion with finite Doppler exponent.

\vspace{1mm}

Toward this desired extension principle with finite Doppler exponent,
An--Chen--Singh \cite{ACS} made progress and proved the extension
principle under the additional assumption $\mu<3/8$. Besides this
extension principle, the arguments of An--Chen--Singh also provide
various pointwise estimates for scale-invariant quantities, and
higher-order spacetime identities with self-similar weights which
control the outgoing variation of the scalar field. The additional
restriction on $\mu$ is used in the bulk positivity of those
identities.

\vspace{1mm}

Instead of the spacetime identities, An--Chen--He \cite{C1paper}
conducted two successive blow-up analyses, followed by a stationary
comparison and a rigidity argument, and established the extension
principle for $C^1$ solutions under a uniform upper bound for the
Doppler exponent throughout the characteristic triangle
ending at a potential singular point. For the blow-up analysis, that paper is inspired by the works of Kenig--Merle \cite{KenigMerle} and Koch--Nadirashvili--Seregin--\v{S}ver\'ak \cite{KNSS}.

\vspace{1mm}

The current paper removes two restrictions of \cite{C1paper}: \textit{the
uniform bound of the Doppler exponent throughout the triangle is
replaced by its finiteness along the terminal incoming cone, and the
$C^1$ class is replaced by the characteristic AC class}. For the first
aspect, the blow-up analysis and rigidity argument of \cite{C1paper}
are no longer applied to an unbounded $\alpha'$. Instead, we use them
to establish a decay mechanism for the mass ratio along each preceding
incoming null cone. For the second aspect, using the late-triangle smallness of $\mu+|\alpha-\phi|^2$ obtained in the first
aspect, we establish a direct weighted $L^1$ transport estimate for
$|\pr_v\alpha|$ to extract outgoing cones of vanishing total
variation, and close the continuation via a local characteristic AC
theory.

\vspace{2mm}
At the end of this subsection, we also mention the works \cite{LiuLi}
by Liu--Li and \cite{LiInterior} by Li on the instability mechanism of
the spherically symmetric Einstein--scalar field system, and
\cite{Cicortas2026} by Cicortas on the weak cosmic censorship for the
circularly symmetric Einstein--scalar field system in $2+1$ dimensions.
As our paper An--Chen--He \cite{C1paper} was about to be released,
Cicortas and his collaborators found a different approach
to the extension principle with finite Doppler exponent (blueshift) for the uncharged system. With that approach, later they also proved the corresponding AC extension
principle with the terminal finite Doppler exponent (blueshift) assumption.

\subsection{New Ingredients in the Proof}

Since Christodoulou's results, the quantities
\begin{equation*}
 \alpha=\f{\pr_v(r\phi)}{\pr_vr},\qquad
 \alpha'=\f{\pr_v\alpha}{\pr_vr}
\end{equation*}
are adapted to the characteristic formulation. The proof in
\cite{C1paper} directly aims to prove the uniform bound of $|\alpha'|$,
and it relies on the uniform bound of the Doppler exponent on the whole
triangle. In the present setting neither is
available: the Doppler exponent is controlled only along $v=v_*$, and
for AC data $\alpha'$ is only integrable along an outgoing cone. Our
proof in this paper aims instead at two statements: the uniform bound
of $\gamma_Q$ on $\mathcal D(0,v_*)$, and the existence of late
outgoing cones along which the total variation of $\alpha$ is
arbitrarily small.

\vspace{2mm}

To establish the uniform Doppler bound, we show that along every incoming cone preceding the terminal one, the mass ratio is integrable with respect to the logarithmic time of the cone. The existence of small-variation outgoing cones and the continuation then follow. Our new arguments can be divided into seven steps:

\begin{enumerate}
\item
\smallskip
\noindent{\textit{A uniform lower bound for $1-\mu$ in late triangles.}}
In \cite{C1paper}, the lower bound for $1-\mu$ follows readily from the
uniform Doppler bound. Here no such bound is available in the interior of
the triangle. We prove instead that $1-\mu\ge g_*$ for a
universal constant $g_*\in(0,1/2]$ on a late
triangle near $(v_*,v_*)$, using only the regularity assumption and the untrapped condition $1-\mu>0$ on $\mathcal{D}(0,v_*)$. Together with the initial lower bound on $1-\mu$ along $u=0$, an exact
dissipative identity along incoming cones bounds $\pr_v r/(1-\mu)$
uniformly and controls $\pr_v r\,|\phi|^p/(1-\mu)$ for $p=2,4$. Combining with the outgoing mass and charge equations, we obtain that on late triangles near $(v_*,v_*)$, $Q^2/r^2$ is small relative to $\mu$ and $|\mathfrak e Q\phi|$ is small. To
bound $1-\mu$ from below at a point of radius $R>0$, we compare the incoming cone through this point with the inner incoming cone starting at radius $(1-\delta)R$ on the same outgoing cone (for a small universal constant $\delta\in(0,1/3)$). Comparing the mass losses along the two cones gives a differential
inequality for $1-\mu$ along the outer cone, which integrates to the desired universal
lower bound (see \Cref{gt:prop-product-gap,gt:cor-late-gap}).

\item
\smallskip
\noindent{\textit{Integrability and decay along the terminal incoming cone.}}
Write $r_T(u)=r(u,v_*)$ and $\mu_T(u)=\mu(u,v_*)$, and let $\tau$ be
the logarithmic time with $\dd\tau=-\dd r_T/r_T$, which tends to
infinity as $u\uparrow v_*$. With the lower bound on $1-\mu$ and the
smallness of $Q^2/r^2$ from the the first step, we have that the integrand of
\eqref{eq:intro-terminal-exponent} is nonnegative at late times and
comparable to $\mu_T\dd\tau$. Finiteness of the terminal Doppler
exponent is hence equivalent to $\int^\infty\mu_T\dd\tau<\infty$. The
monotonicity of the mass along incoming cones gives
$\mathrm d\mu_T/\mathrm d\tau\le\mu_T$, which improves this
integrability to $\mu_T\to0$. Then by the incoming mass equation we infer that
$|\phi_T|\le C(1+\sqrt\tau)$ and $\vartheta_T=|\mathfrak e|r_T(1+|\phi_T|)$ tends to zero
(see \Cref{gt:prop-terminal}).

\item
\smallskip
\noindent\textit{Blow-up at the mass scale and rigidity.}
Notice that the decay estimates of the second step hold only along $v=v_*$. To propagate them into the interior of $\mathcal D(0,v_*)$, we consider a
single incoming cone $v=v_B<v_*$ ending at a regular point of the center, without assuming any a priori Doppler bound along it. When the mass ratio along this cone is small, the cone is long in units of its mass, and after rescaling at the mass scale, we obtain solutions on time intervals expanding in
both past and future directions, with a uniform lower bound for $1-\mu$
and a uniform mass bound. In contrast with
\cite{C1paper}, $|\alpha'|$ has no pointwise bound in the AC class and
cannot be normalized; compactness comes instead from the $L^2$ scalar
fluxes controlled by the mass bound and the lower bound for $1-\mu$. Specifically, we use  an averaging
argument to select translation times around which both the
initial outgoing flux and the boundary incoming flux are small in $L^2$
(see \Cref{disp:quiet-window}), and prove strong local $L^2$ convergence
of both scalar fluxes (see \Cref{disp:limit}). This results in a limiting eternal neutral solution with
bounded mass, whose asymptotic scalar coefficient and mass at future null infinity are
independent of time. Therefore, the oscillations of the limiting solutions in $u$
vanish as $r\to\infty$. Applying a radial Gr\"onwall inequality from
$r=\infty$, we deduce that the limit must be stationary for all $r>0$, which together with
 the uniform lower bound $1-\mu\ge g>0$  forces the mass to vanish (see \Cref{disp:rigidity}). Thus, on some outgoing cone of any sufficiently long interval, the mass within a fixed multiple of the mass
scale must be arbitrarily small (see \Cref{disp:charged,disp:neutral}).

\item
\smallskip
\noindent{\textit{Quantitative boundary mass decay.}}
By the third step, the mass inside the interior region $r\le LM$ (where $M$
is the initial boundary mass and $L\gg1$) becomes negligible
on some outgoing cone. In the exterior region $r\ge LM$, the equation
for $\alpha$ is close to a free transport equation as the mass ratio $\mu\le 2/L\ll1$, so the $L^2$ norm of
$\alpha-c$ ($c\in\mathbb C$) is transported from the initial outer annulus with a small loss (see \Cref{var:exterior-transport}).
Controlling the boundary mass by the inner mass and this exterior norm
(see \Cref{var:mass-recovery}), we
establish a quantitative decay estimate for the boundary mass along
$v=v_B$, modulo the initial variance of $\alpha$ on the outer annulus
(see \Cref{var:clearing}).

\item
\smallskip
\noindent{\textit{Uniform bound for the Doppler exponent.}}
Let $\eta=m_B/r_B=\mu_B/2$ be the boundary mass ratio along $v=v_B$ and
$\tau=\log(r_B(0)/r_B(u))$ its logarithmic time. Applying the fourth
step for each $\tau$ gives the recurrence inequality
\begin{equation*}
  \eta(\tau+d)\le\tfrac16\eta(\tau)+CV(\tau),
  \qquad d=\log\tfrac43,
  \qquad V(\tau):=\f{\Var_{[r_B/8,r_B]}\alpha(u(\tau),\cdot)}{r_B},
\end{equation*}
where $\Var_I f:=\inf_{c\in\mathbb C}\int_I|f-c|^2\dd r$. It remains to bound $\int_0^\infty V(\tau)\dd\tau$. For this purpose, we integrate the transport estimate for $|\pr_v\alpha|$ against the weight $1-x_v(\tau)$ (with $x_v=r/r_B$)
to control the bulk integral of this integral
(see \Cref{cone:cap-variation}). A bootstrap argument then gives
\begin{equation}\label{eq:intro:Doppler-single-cone}
  \eta(0)+\int_0^\infty\eta(\tau)\dd\tau\le C_*E_0,
  \qquad
E_0:=\eta(0)+\bigl(\TV_{[r_B(0)/16,r_B(0)]}\alpha(0,\cdot)\bigr)^2,
\end{equation}
provided $E_0$ and the initial coupling parameter are sufficiently small, where $C_*$ and the smallness thresholds depend only on the lower bound for $1-\mu$. This bounds the Doppler exponent along $v=v_B$ without assuming any a priori Doppler bound on that cone
(see \Cref{cone:summability}).

To apply \eqref{eq:intro:Doppler-single-cone} uniformly to preceding
incoming cones $v=v_B<v_*$, we choose a late outgoing cone $u=a$ and
consider all $v_B<v_*$ satisfying $r(a,v_B)\ge r(a,v_*)/2$
(see \Cref{fig:intro-uniform-covering}). By the second step, both the
initial mass ratio and the coupling parameter along $v=v_B$ are
uniformly small when $a$ is close to $v_*$. Since
$[r(a,v_B)/16,r(a,v_B)]\subset[r_T(a)/32,r_T(a)]$, it remains to ensure
that $\TV_{[r_T(a)/32,r_T(a)]}\alpha(a,\cdot)$ is small. Combining the
terminal bounds from the second step with the same exterior bulk
estimate shows that the source in the transport equation
for $\pr_v\alpha$ is spacetime integrable on the exterior region
$r\in[r_T/32,r_T]$. As the corresponding $v$-intervals shrink to
$\{v_*\}$, dominated convergence theorem yields
$\TV_{[r_T(a)/32,r_T(a)]}\alpha(a,\cdot)\to0$ as $a\uparrow v_*$
(see \Cref{cone:terminal-quiet}). Fixing $a$ sufficiently close to $v_*$
and applying \eqref{eq:intro:Doppler-single-cone} uniformly to all such $v_B$, we
obtain the uniform bound for $\gamma_Q$ on $\mathcal D(0,v_*)$ and the
smallness of $\mu+|\alpha-\phi|^2$ on late triangles
(see \Cref{main:uniform}), together with the resulting global geometric
and field estimates (see \Cref{prop:optical,prop:geometry}).

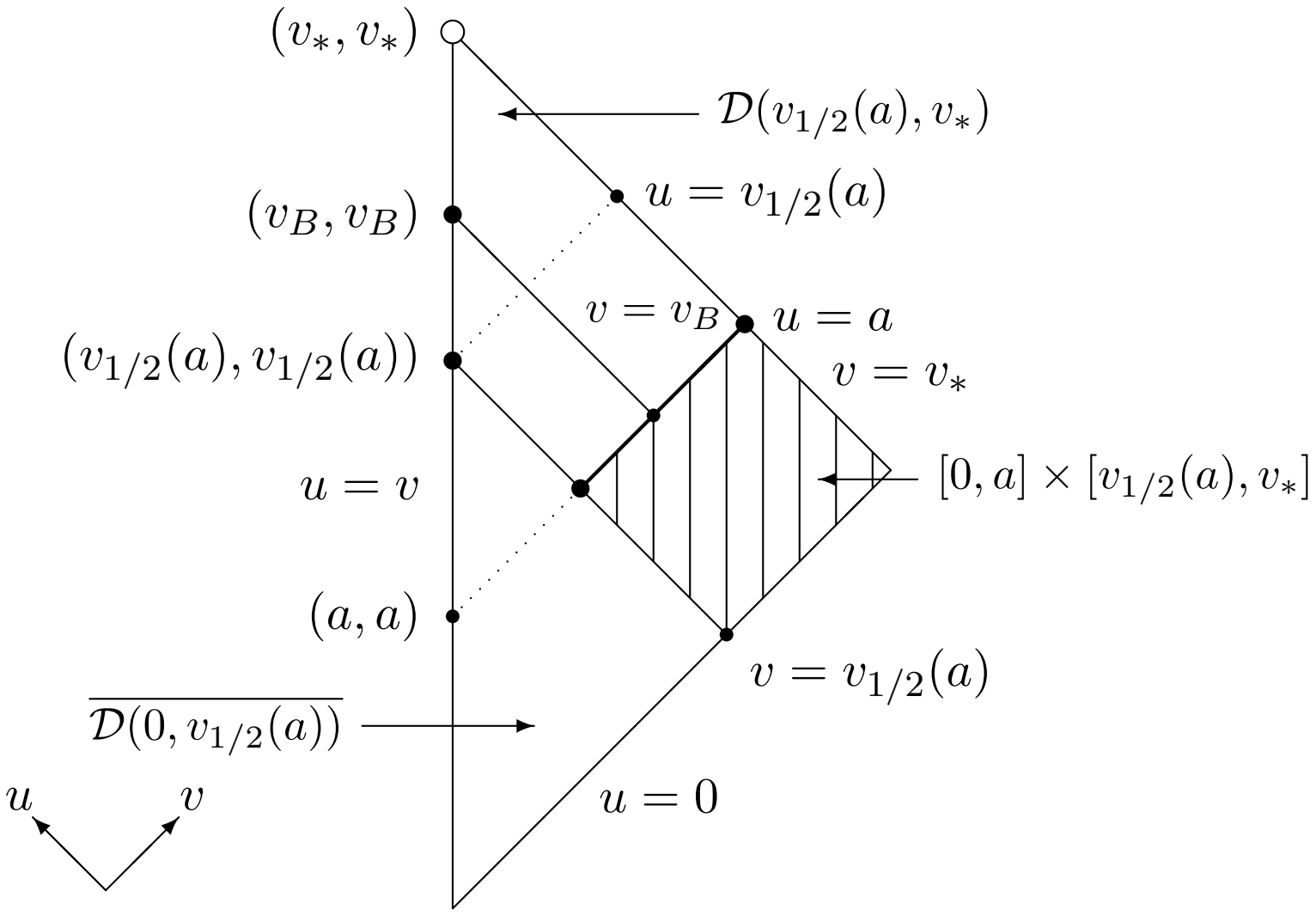
\begin{figure}[htb]
\centering
\begin{picture}(320,224)
 % Vertical regular center axis u = v (stops cleanly at the open circle at (112,206))
 \put(112,14){\line(0,1){189.5}}
 % Initial outgoing cone u = 0 and terminal incoming characteristic v = v_*
 \put(112,14){\line(1,1){96}}
 \put(208,110){\line(-1,1){94.2}}
 % Dividing incoming characteristic v = v_{1/2}(a)
 \put(172,74){\line(-1,1){60}}
 % Outgoing cone u = a: dotted inside \overline{\mathcal D(0,v_{1/2}(a))},
 % bold on the initialization segment {a} x [v_{1/2}(a), v_*]
 \qbezier[14](112,78)(126,92)(140,106)
 {\thicklines
  \put(140,106){\line(1,1){36}}
 }
 % Vertical hatching inside the compact terminal rectangle [0,a] x [v_{1/2}(a), v_*]
 \put(148,98){\line(0,1){16}}
 \put(156,90){\line(0,1){32}}
 \put(164,82){\line(0,1){48}}
 \put(172,74){\line(0,1){64}}
 \put(180,82){\line(0,1){56}}
 \put(188,90){\line(0,1){40}}
 \put(196,98){\line(0,1){24}}
 \put(204,106){\line(0,1){8}}
 % Representative incoming ray v = v_B initialized on u = a
 \put(156,122){\line(-1,1){44}}
 % Dotted outgoing cone u = v_{1/2}(a) bounding the late triangle \mathcal D(v_{1/2}(a), v_*)
 \qbezier[18](112,134)(130,152)(148,170)
 % Key vertices
 \put(112,206){\circle{5}}
 \put(112,166){\circle*{3.5}}
 \put(112,134){\circle*{3.5}}
 \put(112,78){\circle*{3}}
 \put(172,74){\circle*{3}}
 \put(140,106){\circle*{3.5}}
 \put(156,122){\circle*{3}}
 \put(176,142){\circle*{3.5}}
 \put(148,170){\circle*{3}}
 % Labels along the axis (left)
 \put(105,206){\makebox(0,0)[r]{$(v_*,v_*)$}}
 \put(105,166){\makebox(0,0)[r]{$(v_B,v_B)$}}
 \put(105,134){\makebox(0,0)[r]{$(v_{1/2}(a),v_{1/2}(a))$}}
 \put(105,106){\makebox(0,0)[r]{$u=v$}}
 \put(105,78){\makebox(0,0)[r]{$(a,a)$}}
 % Characteristic labels
 \put(144,42){\makebox(0,0)[tl]{$u=0$}}
 \put(177,71){\makebox(0,0)[tl]{$v=v_{1/2}(a)$}}
 \put(195,127){\makebox(0,0)[bl]{$v=v_*$}}
 \put(182,143){\makebox(0,0)[l]{$u=a$}}
 \put(154,170){\makebox(0,0)[l]{$u=v_{1/2}(a)$}}
 \put(141,141){\makebox(0,0)[bl]{\small $v=v_B$}}
 % Region pointer arrows and labels
 \put(166,188){\vector(-1,0){44}}
 \put(170,188){\makebox(0,0)[l]{\small $\mathcal D(v_{1/2}(a),v_*)$}}
 \put(214,108){\vector(-1,0){22}}
 \put(218,108){\makebox(0,0)[l]{\small $[0,a]\times[v_{1/2}(a),v_*]$}}
 \put(92,54){\vector(1,0){38}}
 \put(88,54){\makebox(0,0)[r]{\small $\overline{\mathcal D(0,v_{1/2}(a))}$}}
 % Null coordinate compass (bottom-left)
 \put(36,18){\vector(-1,1){16}}
 \put(36,18){\vector(1,1){16}}
 \put(17,38){\makebox(0,0){$u$}}
 \put(55,38){\makebox(0,0){$v$}}
\end{picture}
\caption{Decomposition of $\mathcal D(0,v_*)$
with $r(a,v_{1/2}(a))=r(a,v_*)/2$. The incoming cones
$v=v_B\in[v_{1/2}(a),v_*)$ are initialized along the bold segment of
$u=a$ and cover $\mathcal D(v_{1/2}(a),v_*)$. }
\label{fig:intro-uniform-covering}
\end{figure}

\item
\smallskip
\noindent{\textit{A sequence of outgoing cones with small total variation.}} 
Our next aim to extract a sequence of outgoing cones along which the total variation of $\alpha$ tends to zero, so that the local AC theory at the center can apply. To this end, we establish a weighted
$L^1$ transport estimate for $|\pr_v\alpha|$.
Splitting the total variation of $\alpha$ at $r=r_T/32$ into an interior
part $N_i(u)$ and an exterior part $N_e(u)$, we already know from
\Cref{cone:terminal-quiet} that $N_e(u)\to0$ as $u\uparrow v_*$ and that
the exterior spacetime source is integrable. To control $N_i(u)$, we work on a late triangle $\mathcal D(u_0,v_*)$
where $\mu+|\alpha-\phi|^2$ is small by the fifth step and integrate the
transport inequality for $|\pr_v\alpha|$ against $-\pr_\tau x$, where
$x=r/r_T$ and $\tau$ is the logarithmic time along $v=v_*$. The smallness of $\mu$ ensures
$-\pr_\tau x$ strictly coercive in the interior, so integrating along
incoming rays yields a weighted $L^1$ bulk estimate in terms of the
initial variation and the $x$-weighted $L^1$ spacetime norm of the
source (see \Cref{lem:cone-weighted-transport}). Moreover,
a weighted $L^1$ Hardy inequality (see \Cref{lem:AC-weighted-Hardy})
controls this source with a small coefficient, allowing it to be
absorbed into the bulk for $u_0$ sufficiently close to $v_*$. Returning
to the original coordinates,  we derive 
\begin{equation*}
    \int_0^{v_*} N_i(u)\,\f{\dd u}{v_*-u}<\infty.
\end{equation*}
Combining this with $N_e(u)\to0$, we can find a sequence
$u_n\uparrow v_*$ such that (see \Cref{prop:cone})
\begin{equation*}
\TV_{[u_n,v_*]}\alpha(u_n,\cdot)=N_i(u_n)+N_e(u_n)\longrightarrow 0
  \qquad\text{as } n\to\infty.
\end{equation*}

\item
\smallskip
\noindent\textit{Continuation beyond $(v_*,v_*)$ and local AC theory.}
Fix a cone $u=u_n$ from the sixth step with small radius $r(u_n,v_*)$
and small total variation of $\alpha(u_n,\cdot)$. Solving the
positive-radius characteristic problem from the AC traces on
$[0,u_n]\times\{v_*\}$ and the prescribed
data on $\{0\}\times[v_*,v_*+\varepsilon_0]$ yields a strip solution on
$[0,u_n]\times[v_*,v_*+\xi]$ (see \Cref{lem:positive-radius}), along
which $\alpha(u_n,\cdot)$ retains small total variation for $\xi>0$
small. Applying the local characteristic AC theory at the center
(see \Cref{prop:local-AC}) then gives a regular AC development on
$\overline{\mathcal D(u_n,v_*+\xi)}$; by uniqueness it agrees with the
original solution on $\mathcal D(u_n,v_*)$, and gluing with the strip
across $\{u_n\}\times[v_*,v_*+\xi]$ completes the extension
(see \Cref{fig:continuation-strip-center}). 

To support this continuation argument, we establish the local characteristic AC existence and uniqueness theory in \Cref{sec:AC-local}. Away from the center, \Cref{lem:positive-radius} adapts the standard
positive-radius characteristic well-posedness (cf.\ \cite{kommemi} in
the $C^1$ setting) to the AC class via a contraction-mapping argument on
the characteristic integral system. For the local AC existence at the center
(\Cref{prop:local-AC}), we approximate small-variation $W^{1,1}$ data by
smooth data. The $C^1$ theory of \cite{C1paper}, together with the
bounded variation estimates and small-mass-ratio continuation theorem of
\cite{AnTan}, ensures a common lifespan
(see \Cref{prop:local-smooth-uniform}), while zero-order and strong
characteristic derivative stability in fixed double-null coordinates
(see \Cref{lem:stability-zero,prop:stability-derivative}) preserve
characteristic absolute continuity in the limit up to the center.
\end{enumerate}

\noindent These together give \Cref{thm:main}.

\vspace{1mm}

\subsection{Organization of the paper}

\Cref{sec:framework} introduces the geometric setup, the AC regularity
class, and preliminary estimates. In \Cref{sec:gap-terminal}, we
establish the uniform lower bound $1-\mu\ge g_*$ near the center and
deduce the decay of the mass ratio and related quantities along the
terminal incoming cone $v=v_*$. \Cref{sec:dispersion-clearing} proves
the mass-scale dispersion theorem and the resulting boundary mass decay.
Using these results, in \Cref{cone:section} we derive the Doppler and
pointwise bounds along a single incoming cone, which we upgrade in
\Cref{sec:terminal-to-uniform} to global bounds for the Doppler
exponent and other quantities on $\mathcal D(0,v_*)$. \Cref{sec:ACS-AC}
then extracts a sequence of outgoing cones along which the total
variation of $\alpha$ tends to zero. Finally, in \Cref{sec:continuation}, we use the local characteristic AC
existence and uniqueness theory developed in \Cref{sec:AC-local} to
extend the solution from these cones beyond $(v_*,v_*)$, which completes the
proof of \Cref{thm:main}.

%\smallskip
%\subsection{Conventions and notations.}
%In auxiliary gauges we always retain $A_v=0$ and may impose $A_u=0$
%along a chosen outer incoming characteristic $v=v_B$. The double-null
%derivatives $\pr_u$ and $\pr_v$ differentiate with the
%other null coordinate held fixed. In Bondi coordinates $(u,r)$, we
%write $\left.\pr_u\right|_r$ for differentiation with respect to $u$ at fixed area radius $r$, while $\pr_r=(\pr_v r)^{-1}\pr_v$
%denotes radial differentiation at fixed $u$, and $\alpha'=\pr_r\alpha=(\pr_v r)^{-1}\pr_v\alpha$.
%Subscripts $B$ and $T$ denote evaluation along a chosen outer
%incoming characteristic $v=v_B$ and along the terminal incoming
%characteristic $v=v_*$, respectively. When the outgoing label $u$ is
%reparametrized by the decrease of the boundary radius $r_B$, we state
%this normalization explicitly before reusing the symbol $u$.

\smallskip
\subsection{Acknowledgments}
\begingroup
\emergencystretch=1em
Xinliang An is supported by MOE Tier 1 grant A-8002933-00-00. Haoyang Chen is supported by the
Fundamental Research Funds for the Central Universities
(050-63263077). Taoran He is supported by the ERC grant
ERC-2023 AdG 101141855 BlaHSt.
\par\endgroup

\subsection{AI usage statement}
This paper builds on the blow-up framework of our earlier work~\cite{C1paper}, whose two-step blow-up analysis was inspired by AI (ChatGPT 6.0). In the present work, a uniform positive lower bound for $1-\mu$ near the center without an interior Doppler assumption (\Cref{gt:prop-product-gap,gt:cor-late-gap}) was found by AI (ChatGPT 6.0), and the idea of using the variance of $\alpha$ (\Cref{sec:dispersion-clearing,cone:section}) was inspired by AI (ChatGPT 6.0), which helped us complete the proof of \Cref{thm:main}. All mathematical arguments, proofs, and calculations in this manuscript have been  carried out by the authors, who take full responsibility for its contents.

\section{Geometric setup and preliminary estimates}
\label{sec:framework}

In this section, we introduce the geometric framework and gauge
conventions adopted throughout the paper. We mainly work in two
coordinate systems: double-null coordinates $(u,v)$ and Bondi
coordinates $(u,r)$. And we also collect several preliminary
estimates that will be used repeatedly in subsequent sections.

\subsection{Double-null system and AC regularity class}
\label{subsec:double-null-AC}

In this paper, we study the $(3+1)$-dimensional
Einstein--Maxwell--charged scalar field system for a Lorentzian
manifold $(\mathcal M,g)$ coupled to a massless complex scalar field
$\phi$ and an electromagnetic $2$-form $F=\mathrm d A$, where $A$ is a
real $1$-form potential. Following the normalization of
An--Tan~\cite{AnTan}, the field equations read
\begin{equation}\label{eq:SSEMSFsystem}
\begin{aligned}
  R_{\mu\nu}-\f12 R g_{\mu\nu}
    &=8\pi\bigl(T^{\mathrm{SF}}_{\mu\nu}
      +T^{\mathrm{EM}}_{\mu\nu}\bigr),\\
  \nabla^\nu F_{\nu\mu}
    &=2\pi\ii\mathfrak e\bigl(\phi\overline{D_\mu\phi}
      -\overline{\phi}D_\mu\phi\bigr),\\
  g^{\mu\nu}D_\mu D_\nu\phi
    &=0,
\end{aligned}
\end{equation}
where $\mathfrak e\in\mathbb R$ is a fixed real coupling constant,
$D_\mu=\nabla_\mu+\ii\mathfrak e A_\mu$ is the gauge-covariant
derivative, and the energy--momentum tensors are given by
\begin{align*}
  T^{\mathrm{SF}}_{\mu\nu}
    &:=\f12\bigl(D_\mu\phi\,\overline{D_\nu\phi}
      +D_\nu\phi\,\overline{D_\mu\phi}\bigr)
      -\f12 g_{\mu\nu}g^{\rho\sigma}
        D_\rho\phi\,\overline{D_\sigma\phi},\\
  T^{\mathrm{EM}}_{\mu\nu}
    &:=\f{1}{4\pi}\Bigl(g^{\rho\sigma}F_{\rho\mu}F_{\sigma\nu}
      -\f14 g_{\mu\nu}F_{\rho\sigma}F^{\rho\sigma}\Bigr).
\end{align*}
Note that \eqref{eq:SSEMSFsystem} is invariant under local $U(1)$
gauge transformations
\begin{equation}\label{eq:U1-gauge-freedom}
    \phi\longmapsto e^{-\ii\mathfrak e\chi}\phi,\qquad A_\mu\longmapsto A_\mu+\pr_\mu\chi
\end{equation}
 for any real-valued function
$\chi$.
\vspace{2mm}

Under spherical symmetry, we work in double-null coordinates $(u,v)$,
where $u$ and $v$ are future-directed optical functions whose level
sets are outgoing and incoming null cones, respectively. In these
coordinates, the spacetime metric takes the form
\begin{equation*}
  g=-\Omega^2(u,v)\dd u\dd v+r^2(u,v)\mathrm d\omega^2,
\end{equation*}
where $\Omega>0$ is the null lapse, $r$ is the area radius of the
symmetry spheres, and $\mathrm d\omega^2$ is the round metric on the
unit two-sphere. 

Throughout the paper, we impose the null gauge condition using the $U(1)$ gauge freedom \eqref{eq:U1-gauge-freedom}:
\begin{equation*}
  A_v=0.
\end{equation*}
As a consequence, the electromagnetic
$2$-form is given by
\begin{equation*}
  F=F_{uv}\dd u\wedge \mathrm{d} v,
  \qquad F_{uv}=-\pr_v A_u,
\end{equation*}
We then define the Hawking mass $m$, the mass ratio $\mu$, and the
electric charge $Q$ by
\begin{equation}\label{eq:definitions}
 1-\f{2m}{r}:=g(\nabla r,\nabla r)=-4\Omega^{-2}\pr_u r\pr_v r \qquad\mu:=\f{2m}{r},
 \qquad
 Q:=2r^2\Omega^{-2}F_{uv}=-2r^2\Omega^{-2}\pr_v A_u .
\end{equation}
As in Christodoulou~\cite{Chr93} and An--Tan~\cite{AnTan}, we
introduce the normalized outgoing and incoming scalar variables
\begin{equation}\label{eq:alpha}
 \alpha:=\f{\pr_v(r\phi)}{\pr_v r},\qquad
 \beta:=\f{D_u(r\phi)}{\pr_u r}.
\end{equation}
Then the weighted first derivatives of $\phi$ can be expressed as
\begin{equation*}
  \alpha-\phi=\f{r\pr_v\phi}{\pr_v r},\qquad
  \beta-\phi=\f{rD_u\phi}{\pr_u r}.
\end{equation*}

With \eqref{eq:definitions}--\eqref{eq:alpha} and the null gauge condition
$A_v=0$, the spherically symmetric Einstein--Maxwell--charged scalar
field system \eqref{eq:SSEMSFsystem} now reduces to
\begin{align}
 \pr_u\pr_v r
   &=\f{\pr_u r\,\pr_v r}{r}
       \f{\mu-Q^2/r^2}{1-\mu}, \label{eq:mixed}\\
 \pr_u m
   &=2\pi(1-\mu)\pr_u r\,|\beta-\phi|^2
       +\f{Q^2}{2r^2}\pr_u r, \label{eq:mass-u}\\
 \pr_v m
   &=2\pi(1-\mu)\pr_v r\,|\alpha-\phi|^2
       +\f{Q^2}{2r^2}\pr_v r, \label{eq:mass-v}\\
 D_u\pr_v\phi
   &=-\f{\pr_v r}{r}D_u\phi-\f{\pr_u r}{r}\pr_v\phi
       -\ii\mathfrak e\f{Q\phi\,\pr_u r\,\pr_v r}
                            {r^2(1-\mu)}, \label{eq:wave}\\
 \pr_u Q
   &=-4\pi\mathfrak e r^2\operatorname{Im}(\phi\overline{D_u\phi}),
       \label{eq:Q-u}\\
 \pr_v Q
   &=4\pi\mathfrak e r^2\operatorname{Im}(\phi\overline{\pr_v\phi}),
       \label{eq:Q-v}\\
 \pr_v A_u
   &=\f{2Q\pr_u r\pr_v r}{r^2(1-\mu)}, \label{eq:A}
\end{align}
where $D_u:=\pr_u+\ii\mathfrak e A_u$.

For $a<b$, we denote the half-open characteristic triangle, its
closure, and its center axis by
\begin{equation*}
  \mathcal D(a,b):=\{(u,v): a\le u\le v<b\},\qquad
  \overline{\mathcal D(a,b)}:=\{(u,v): a\le u\le v\le b\},\qquad
  \Gamma:=\{(t,t): a\le t\le b\}.
\end{equation*}
Following Christodoulou's AC subclass of bounded variation
solutions~\cite{Chr93} and the radius-weighted convention of
An--Tan~\cite{AnTan}, we formulate regular characteristic AC solutions
on $\overline{\mathcal D(a,b)}$ as follows.

\begin{definition}\label{def:AC}
A solution to \eqref{eq:mixed}--\eqref{eq:A} on $\overline{\mathcal D(a,b)}$ is \emph{regular
characteristic absolutely continuous} (regular characteristic AC) if it
satisfies the following four conditions:
\begin{enumerate}
 \item\label{def:ac1} \emph{Continuity and signs.} The quantities
 \begin{equation*}
  \Omega,\quad \pr_u r,\quad \pr_v r,\quad \phi,\quad
  r\pr_u\phi,\quad r\pr_v\phi,\quad A_u,\quad Q/r
 \end{equation*}
 are jointly continuous on $\overline{\mathcal D(a,b)}$, with
 $\Omega>0$, $\pr_u r<0$, and $\pr_v r>0$ on
 $\overline{\mathcal D(a,b)}$, and $0\le\mu<1$ when $r>0$.
 \item\label{def:ac2} \emph{Uniform characteristic absolute continuity.} For each
 quantity $f$ listed in (1), its restrictions to every outgoing segment
 $\{u\}\times[u,b]$ and incoming segment $[a,v]\times\{v\}$ are
 absolutely continuous and satisfy
 \begin{equation*}
  \sup_{a\le u\le b}\int_u^b |\pr_v f(u,v)|\dd v
 +\sup_{a\le v\le b}\int_a^v |\pr_u f(u,v)|\dd u<\infty.
 \end{equation*}
 \item\label{def:ac3} \emph{Integral field equations.} The reduced system
 \eqref{eq:mixed}--\eqref{eq:A} holds in characteristic integral form
 on every positive-radius null segment in $\overline{\mathcal D(a,b)}$
 (with \eqref{eq:wave} understood in weighted form for
 $r\pr_v\phi$ and $rD_u\phi$), and the resulting integral
 identities extend to axis endpoints by passing to the limit from
 positive radius.
 \item\label{def:ac4} \emph{Regular axis conditions.} Along the center axis $\Gamma$,
 \begin{equation*}
  \begin{gathered}
   r=m=Q=A_u=0,\qquad
   \pr_u r=-\pr_v r,\qquad \Omega=2\pr_v r,\\
   r\pr_u\phi=r\pr_v\phi=0,\qquad Q/r=0.
  \end{gathered}
 \end{equation*}
 Here $A_u=0$ on $\Gamma$ fixes the $u$-dependent residual gauge
 freedom in \eqref{eq:U1-gauge-freedom} and is referred to as the \emph{center gauge}.
\end{enumerate}

We say that a solution on $\mathcal D(0,v_*)$ is \emph{regular
characteristic AC on strict subtriangles} if it satisfies (\ref{def:ac1})--(\ref{def:ac4}) on
$\overline{\mathcal D(0,b)}$ for every $0<b<v_*$, with the variation
bounds in (\ref{def:ac2}) allowed to depend on $b$.
\end{definition}

\begin{remark}
Given any solution on $\overline{\mathcal D(a,b)}$ satisfying
\Cref{def:AC}, the area radius $r$ is $C^1$ with $r>0$ for $v>u$. By
\eqref{eq:definitions} and \eqref{eq:alpha}, the derived quantities
\begin{equation*}
  \begin{gathered}
    \mu=1+4\Omega^{-2}\pr_u r\,\pr_v r,\qquad
    m=\f{r\mu}{2},\qquad
    Q=r\Bigl(\f{Q}{r}\Bigr),\\
    rD_u\phi=r\pr_u\phi+\ii\mathfrak e r A_u\phi,\qquad
    \alpha=\phi+\f{r\pr_v\phi}{\pr_v r},\qquad
    \beta=\phi+\f{rD_u\phi}{\pr_u r}
  \end{gathered}
\end{equation*}
are all jointly continuous and uniformly characteristic AC on
$\overline{\mathcal D(a,b)}$. Together with \Cref{def:AC}(4), this implies
\begin{equation*}
  \mu=0,\qquad rD_u\phi=0,\qquad \alpha=\beta=\phi
  \qquad\text{on }\Gamma.
\end{equation*}
Moreover, since $1-\mu>0$ and $\pr_u r<0<\pr_v r$ at
positive radius, equations \eqref{eq:mass-u} and \eqref{eq:mass-v}
yield the Hawking mass monotonicities
\begin{equation*}
  \pr_v m\ge 0,\qquad \pr_u m\le 0.
\end{equation*}
\end{remark}

Let $v_0>0$. Along the initial outgoing cone $u=0$, $0\le v\le v_0$,
we prescribe
\begin{equation*}
  \partial_v r(0,v)=\frac12\quad\Bigl(r(0,v)=\frac{v}{2}\Bigr),
  \qquad \alpha(0,\cdot)\in W^{1,1}([0,v_0]).
\end{equation*}
Note that the regular axis and center-gauge
conditions then imply
\begin{equation*}
  r=m=Q=A_u=0,\qquad
  -\partial_u r=\partial_v r=\frac12,\qquad
  \Omega=1,\qquad
  \beta=\phi=\alpha
  \qquad\text{at }(u,v)=(0,0).
\end{equation*}
From \eqref{eq:alpha} we have
$\phi(0,v)=v^{-1}\int_0^v\alpha(0,v')\dd v'$. Together with
\eqref{eq:Q-v} and \eqref{eq:mass-v}, this uniquely determines $Q$, $m$, and $\mu$
along $u=0$. Under the condition
\begin{equation*}
  \max_{0\le v\le v_0}\mu(0,v)<1,
\end{equation*}
the remaining initial fields along $u=0$ can then be uniquely recovered from
\eqref{eq:definitions}, \eqref{eq:mixed}, \eqref{eq:wave}, and
\eqref{eq:A}. We refer to such data as \emph{admissible normalized
characteristic data}.
\vspace{2mm}

To evaluate field traces and integrate the characteristic equations
along segments of the terminal incoming cone $v=v_*$  away from $(v_*,v_*)$, we state the
local positive-radius extension condition as required in
\Cref{thm:main}.

\begin{definition}\label{def:terminal-prefixes}
A solution to \eqref{eq:mixed}--\eqref{eq:A} on $\mathcal D(0,v_*)$ that is regular characteristic AC
on strict subtriangles satisfies the \emph{positive-radius
terminal-prefix condition} if for every $0<u_1<v_*$ there exists
$v_0\in(u_1,v_*)$ such that the solution extends to the closed
rectangle $[0,u_1]\times[v_0,v_*]$ and satisfies \Cref{def:AC}(\ref{def:ac1})--(\ref{def:ac3})
on this rectangle. Here the values on $[0,u_1]\times\{v_*\}$ are the continuous traces of the solution, and
both $v_0$ and the variation bounds in \Cref{def:AC}(\ref{def:ac2}) may depend on
$u_1$.
\end{definition}

\subsection{Radial parametrization and transport identities}
\label{subsec:radial-chart}

On any compact outgoing segment of a regular characteristic AC
solution, $\pr_v r$ is continuous and strictly positive, so
$v\mapsto r(u,v)$ is a $C^1$ diffeomorphism onto its image and
preserves absolute continuity along outgoing cones. This allows us to pass from
double-null coordinates $(u,v)$ to \emph{Bondi coordinates} $(u,r)$.

By the chain rule we then have
\begin{equation*}
  \pr_r=(\pr_v r)^{-1}\pr_v,\qquad
  \left.\pr_u\right|_r=\pr_u-(\pr_u r)\pr_r.
\end{equation*}
Here $\pr_u$, $\pr_v$, $\pr_u r$, and $\pr_v r$
denote derivatives in double-null coordinates, whereas
$\left.\pr_u\right|_r$ denotes the Bondi time derivative at fixed
area radius $r$ and $\pr_r$ denotes radial differentiation at
fixed $u$.  For future use, we also denote
\begin{equation}\label{eq:radial-alpha-prime}
 \alpha'=\pr_r\alpha=\f{\pr_v\alpha}{\pr_v r}.
\end{equation}

In Bondi coordinates $(u,r)$,  using the definitions \eqref{eq:alpha} and \eqref{eq:mass-v}--\eqref{eq:A}, we derive
\begin{align}
\pr_r(r\phi)&=\alpha,
 &\pr_r\phi&=\f{\alpha-\phi}{r}, \label{eq:radial-scalar}\\
 \phi(u,r)&=\f1r\int_0^r\alpha(u,s)\dd s,
 &\alpha-\phi&=\f1r\int_0^r s\alpha'(u,s)\dd s,
     \label{eq:averages}\\
 \pr_r m&=2\pi(1-\mu)|\alpha-\phi|^2+\f{Q^2}{2r^2},
 && \label{eq:radial-mass}\\
 \pr_r Q&=4\pi\mathfrak e r\operatorname{Im}
                       (\phi\overline{\alpha-\phi}),
 && \label{eq:radial-Q} \\
 \pr_r A_u
   &=\f{2Q\pr_u r}{r^2(1-\mu)}, && \label{eq:radial-A}
\end{align}
Moreover, combining \eqref{eq:mass-u} and \eqref{eq:radial-mass} via
$\left.\pr_u m\right|_r=\pr_u m-(\pr_u r)\pr_r m$,
we also get
\begin{equation}\label{sys:mass}
 \left.\pr_u m\right|_r
 =2\pi(-\pr_u r)(1-\mu)
       \bigl(|\alpha-\phi|^2-|\beta-\phi|^2\bigr).
\end{equation}

Regarding $-\pr_u r$, employing \eqref{eq:mixed} and \eqref{eq:radial-mass} yields
\begin{align}
 \pr_r\log(-\pr_u r)
   &=\f{\mu-Q^2/r^2}{r(1-\mu)}, \label{eq:radial-speed}\\
 \pr_r\log\f{-\pr_u r}{1-\mu}
   &=\f{4\pi|\alpha-\phi|^2}{r}, \label{eq:ratio}\\
 \pr_r(-r\pr_u r)
   &=\f{-\pr_u r}{1-\mu}\left(1-\f{Q^2}{r^2}\right).
       \label{eq:radial-speed-primitive}
\end{align}
Thus $\f{-\pr_u r}{1-\mu}$ is nondecreasing in $r$ along every
outgoing cone, and $-\pr_u r$ is nondecreasing in $r$ wherever
$\mu-Q^2/r^2\ge0$.

Next, using \eqref{eq:alpha}, \eqref{eq:mixed}, \eqref{eq:wave} and \eqref{eq:A}, together with $[\pr_v,D_u]=\ii\mathfrak e\pr_v A_u$, we obtain
\begin{align}
 D_u(r\pr_v\phi)
   &=-(\pr_v r)D_u\phi
       -\ii\mathfrak e\f{Q\phi\,\pr_u r\,\pr_v r}{r(1-\mu)},
       \label{eq:weighted-wave-out}\\
 \pr_v(rD_u\phi)
   &=-(\pr_u r)\pr_v\phi
       +\ii\mathfrak e\f{Q\phi\,\pr_u r\,\pr_v r}{r(1-\mu)},
       \label{eq:ordered-in}\\
 D_u\alpha
   &=\pr_r(-\pr_u r)(\alpha-\phi)
       +\ii\mathfrak e\f{(-\pr_u r)Q\phi}{r(1-\mu)},
       \label{eq:alpha-transport}\\
 \pr_v\beta
   &=\f{\pr_v r}{r}\f{\mu-Q^2/r^2}{1-\mu}(\phi-\beta)
       +\ii\mathfrak e\f{Q\phi\,\pr_v r}{r(1-\mu)},
       \label{eq:incoming-normalized}
\end{align}
where $\pr_r(-\pr_u r)=\f{-\pr_u r}{r}\f{\mu-Q^2/r^2}{1-\mu}$
according to \eqref{eq:radial-speed}. 

Finally, integrating \eqref{eq:A} outward from $\Gamma$ in the center
gauge $A_u(u,0)=0$ and the original double-null coordinates gives
\begin{equation}\label{eq:AC-potential-formula}
 A_u(u,v)=\int_u^v
       \f{2Q\pr_u r\pr_v r}{r^2(1-\mu)}(u,v')\dd v'
 =\int_0^{r(u,v)}
       \f{2Q\pr_u r}{s^2(1-\mu)}(u,s)\dd s.
\end{equation}
Note that \eqref{eq:radial-Q}, together with $Q(u,0)=0$ and
$\alpha-\phi\to0$ on $\Gamma$, implies $Q/r^2\to0$ as $r\downarrow0$,
so the integrand in \eqref{eq:AC-potential-formula} is continuous up
to $r=0$.

\subsection{Boundary-radius clock and outer gauge}
\label{subsec:radius-clock}

In \Cref{sec:dispersion-clearing,cone:section}, we analyze solutions inside a triangular region bounded on the right by a fixed outer
incoming characteristic $v=v_B$ (and along $v=v_*$ in \Cref{cone:terminal-exterior-section,sec:ACS-AC}). 
For this purpose, it is convenient to introduce a coordinate normalization and residual gauge
anchored along $v=v_B$.

Along a fixed incoming characteristic $v=v_B$, we write
$r_B(u)=r(u,v_B)$ and use the subscript $B$ for evaluation on
$v=v_B$. Starting from a reference outgoing cone $u=u_a$ in the original
double-null coordinates, we reparametrize retarded time by
\begin{equation*}
  t=r(u_a,v_B)-r(u,v_B),\qquad
  \mathrm d t=(-\pr_u r)(u,v_B)\dd u,
\end{equation*}
under which the corresponding quantities transform as
\begin{equation*}
  A_t=A_u\f{\mathrm d u}{\mathrm d t},\qquad
  \pr_t r=\pr_u r\c\f{\mathrm d u}{\mathrm d t},\qquad
  \beta=\f{D_t(r\phi)}{\pr_t r}=\f{D_u(r\phi)}{\pr_u r}.
\end{equation*}
Since $-\pr_u r(\cdot,v_B)>0$ is continuous and AC on any compact segment of $v=v_B$ where $r_B>0$, the $C^1$ change of coordinates $u\mapsto t$ preserves characteristic
AC regularity. We call this
reparametrization the \emph{boundary-radius clock}. Reusing $u$ for $t$ if there is no risk of confusion,\footnote{Note that in
these new coordinates, we no longer have $u=v$ and $\pr_u r=-\pr_v r$ along the center $r=0$.} we obtain
\begin{equation*}
  r_B(u)=r_B(0)-u,\qquad (-\pr_u r)(u,v_B)=1.
\end{equation*}

Beside, for any real-valued function $\chi(u)$ with AC derivative $\pr_u\chi$, consider the residual $U(1)$
gauge transformation
\begin{equation*}
  A_u\longmapsto A_u+\pr_u\chi,\qquad
  (\phi,\alpha,\beta)\longmapsto e^{-\ii\mathfrak e\chi(u)}(\phi,\alpha,\beta).
\end{equation*}
This preserves $A_v=0$ and characteristic AC regularity, while leaving
$r,m,\mu,Q$, $|\phi|,|\alpha|,|\beta|$, and the radial
total variations and variances of $\alpha$ invariant. Choosing
$\pr_u\chi=-A_u(u,v_B)$ with $\chi(0)=0$ sets
\begin{equation*}
  A_u(u,v_B)=0,
\end{equation*}
which we refer to as the \emph{outer gauge}.

\subsection{Preliminary estimates}
\label{subsec:radial-estimates}

We conclude this section by deriving several basic identities and estimates along outgoing and incoming null cones. For a bounded interval
$I\subset\mathbb R_{\ge 0}$ of positive length $|I|$ and a function $f$ on
$I$, we denote its total variation by $\TV_I f$ and its variance by
\begin{equation*}
  \Var_I f=\inf_{c_0\in\mathbb C}\int_I |f-c_0|^2\dd r
          =\int_I |f-c_I|^2\dd r,
  \qquad \text{where } c_I=\f{1}{|I|}\int_I f\dd r.
\end{equation*}

In the below three lemmas, we
work along a fixed outgoing cone and suppress the label $u$ whenever there is no danger of confusion.

\begin{lemma}\label{lem:radial-scalar}
Let $0\le r_1<r_2$ be radii on a regular outgoing cone along which
$1-\mu\ge g>0$ on $[r_1,r_2]$. Then the following estimates hold
\begin{align}
 \int_{r_1}^{r_2} |\alpha-\phi|^2\dd r
   &\le \f{m(r_2)-m(r_1)}{2\pi g}, \label{eq:radial-energy}\\
 |\phi(r_2)-\phi(r_1)|^2
   &\le \left(\int_{r_1}^{r_2}|\pr_r\phi|\dd r\right)^2
    \le \f{m(r_2)-m(r_1)}{2\pi g}
        \left(\f1{r_1}-\f1{r_2}\right) \qquad (r_1>0).\label{eq:radial-oscillation}
\end{align}
In
particular, for $[r_1, r_2]=[\kappa r_B, r_B]$ with $0<\kappa<1$, we have
\begin{equation}\label{eq:annular-fluctuation}
 \sup_{[\kappa r_B,r_B]}|\alpha-\phi|
 \le C_{g,\kappa}\sqrt{\f{m_B}{r_B}}
          +\TV_{[\kappa r_B,r_B]}\alpha.
\end{equation}
\end{lemma}

\begin{proof}
Integrating \eqref{eq:radial-mass} over $[r_1,r_2]$ and using $1-\mu\ge g$ yield
\begin{align*}
   2\pi g \int_{r_1}^{r_2} |\alpha-\phi|^2\dd r\le  \int_{r_1}^{r_2} \ab\Big[2\pi(1-\mu)|\alpha-\phi|^2+\f{Q^2}{2r^2}]\dd r=m(r_2)-m(r_1),
\end{align*}
which is exactly \eqref{eq:radial-energy}. 

For $r_1>0$, combining $\pr_r\phi=\f{\alpha-\phi}{r}$
 with \eqref{eq:radial-energy}, we then
get
\begin{align*}
 |\phi(r_2)-\phi(r_1)|^2
 &\le\left(\int_{r_1}^{r_2}|\pr_r\phi|\dd r\right)^2
   \\
 &\le\left(\int_{r_1}^{r_2}|\alpha-\phi|^2\dd r\right)
     \left(\int_{r_1}^{r_2}\f{\dd r}{r^2}\right)
  \le\f{m(r_2)-m(r_1)}{2\pi g}\left(\f1{r_1}-\f1{r_2}\right).
\end{align*}

We proceed to deduce \eqref{eq:annular-fluctuation}. Applying \eqref{eq:radial-energy}
on $[\kappa r_B,r_B]$, we obtain
\begin{equation*}
  \f{1}{(1-\kappa)r_B}\int_{\kappa r_B}^{r_B}|\alpha-\phi|^2\dd r
  \le\f{m_B}{2\pi g(1-\kappa)r_B}.
\end{equation*}
Hence, there exists $r_0\in[\kappa r_B,r_B]$ such that
\begin{equation*}
  |\alpha(r_0)-\phi(r_0)|
  \le\f{1}{\sqrt{2\pi g(1-\kappa)}}\sqrt{\f{m_B}{r_B}}.
\end{equation*}
This together with \eqref{eq:radial-oscillation} implies that for any $r\in[\kappa r_B,r_B]$,
\begin{align*}
  |\alpha(r)-\phi(r)|
  &\le |\alpha(r_0)-\phi(r_0)|+|\alpha(r)-\alpha(r_0)|+|\phi(r)-\phi(r_0)| \\
  &\le C_{g,\kappa} \sqrt{\f{m_B}{r_B}}+\TV_{[\kappa r_B,r_B]}\alpha+C_{g}\sqrt{\f{m(\max(r,r_0))}{\min(r, r_0)}} \\
  &\le C_{g,\kappa} \sqrt{\f{m_B}{r_B}}+\TV_{[\kappa r_B,r_B]}\alpha.
\end{align*}
Note here we utilize the monotonicity of $m$ in $r$. This completes the proof.
\end{proof}

The next lemma relates the radial variance of $\alpha$ on subintervals
to the $L^2$ norm of $\alpha-\phi$.

\begin{lemma}\label{lem:centered-scalar}
On a regular outgoing cone, for any $c_0\in\mathbb C$ and
$0\le r_1<r_2$, it holds
\begin{equation}\label{eq:centered-energy}
 \int_{r_1}^{r_2}|\alpha-c_0|^2\dd r
 =\int_{r_1}^{r_2}|\alpha-\phi|^2\dd r
    +r_2|\phi(r_2)-c_0|^2-r_1|\phi(r_1)-c_0|^2.
\end{equation}
In particular, on $[0,r_B]$ (where $c_{[0,r_B]}=\phi_B$) and for any
subinterval $I\subset[0,r_B]$, we have
\begin{align}
 \Var_{[0,r_B]}\alpha
   &=\int_0^{r_B}|\alpha-\phi|^2\dd r, \label{eq:full-row-variance}\\
 \Var_I\alpha+|I|\,|c_I-\phi_B|^2
   &=\int_I|\alpha-\phi_B|^2\dd r
    \le\int_0^{r_B}|\alpha-\phi|^2\dd r. \label{eq:variance-projection}
\end{align}
\end{lemma}

\begin{proof}
Using $r\pr_r\phi=\alpha-\phi$ from \eqref{eq:radial-scalar}, we
compute
\begin{equation*}
 \pr_r\bigl(r|\phi-c_0|^2\bigr)
 =|\phi-c_0|^2
  +2\operatorname{Re}\bigl[(\phi-c_0)\overline{(\alpha-\phi)}\bigr]
 =|\alpha-c_0|^2-|\alpha-\phi|^2.
\end{equation*}
Integrating over $[r_1,r_2]$ yields \eqref{eq:centered-energy} for
$0<r_1<r_2$. By continuity of $\phi$ at $r=0$, we have
$r_1|\phi(r_1)-c_0|^2\to0$ as $r_1\downarrow0$, and thus
\eqref{eq:centered-energy} extends to $r_1=0$.

On $[0,r_B]$, from \eqref{eq:averages} we have the radial average of $\alpha$ is given by
\begin{equation*}
 c_{[0,r_B]}=\f{1}{r_B}\int_0^{r_B}\alpha\dd r=\phi_B
\end{equation*}
 Setting
$r_1=0$, $r_2=r_B$, and $c_0=\phi_B$ in \eqref{eq:centered-energy}, we 
then deduce
\begin{equation*}
  \Var_{[0,r_B]}\alpha
  =\int_0^{r_B}|\alpha-\phi_B|^2\dd r
  =\int_0^{r_B}|\alpha-\phi|^2\dd r,
\end{equation*}
Finally, on any subinterval
$I\subset[0,r_B]$, the orthogonal decomposition
$\alpha-\phi_B=(\alpha-c_I)+(c_I-\phi_B)$ gives
\begin{equation*}
  \Var_I\alpha+|I|\,|c_I-\phi_B|^2
  =\int_I|\alpha-\phi_B|^2\dd r
  \le\int_0^{r_B}|\alpha-\phi_B|^2\dd r
  =\int_0^{r_B}|\alpha-\phi|^2\dd r.
\end{equation*}
This finishes the proof of this lemma.
\end{proof}

Pairing \eqref{eq:radial-Q} with \eqref{eq:radial-mass}, we are able to control the
charge $Q$ along an outgoing cone as well.

\begin{lemma}\label{lem:radial-charge}
On a regular outgoing cone, the following estimates hold for the 
 charge $Q$:
\begin{align}
 Q(u,r)^2&\le 8\pi\mathfrak e^2 m(u,r)
         \int_0^r\f{s^2|\phi(u,s)|^2}{1-\mu(u,s)}\dd s,
      \label{eq:charge-energy}\\
 Q(u,v)^2&\le 8\pi\mathfrak e^2 m(u,v)
         \int_u^v r(u,v')^2
             \f{\pr_v r(u,v')}{1-\mu(u,v')}|\phi(u,v')|^2\dd v'
      \label{gt:eq-Q-Cauchy}
\end{align}
in Bondi coordinates $(u,r)$ and double-null coordinates $(u,v)$,
respectively. If in addition $1-\mu\ge g>0$ on $[0,r]$, then we have
\begin{equation}\label{cone:local-charge}
 Q(u,r)^2\le C_g\mathfrak e^2 m(u,r)
       \bigl(r^3|\phi(u,r)|^2+r^2m(u,r)\bigr),
\end{equation}
where $C_g>0$ depends only on $g$.
\end{lemma}

\begin{proof}
Integrating \eqref{eq:radial-Q} from $Q(u,0)=0$ and using \eqref{eq:radial-mass}, we obtain
\begin{align*}
  Q(u,r)^2\le \ab(4\pi\mathfrak e\int_0^r |\alpha-\phi|\c s|\phi|\dd s)^2
  &\le (4\pi\mathfrak e)^2
      \left(\int_0^r(1-\mu)|\alpha-\phi|^2\dd s\right)
      \left(\int_0^r\f{s^2|\phi|^2}{1-\mu}\dd s\right) \\
      &\le 8\pi \mathfrak e^2 m\left (\int_0^r\f{s^2|\phi|^2}{1-\mu}\dd s\right)
\end{align*}
 This proves \eqref{eq:charge-energy}, and the
change of variables $s=r(u,v')$ (with
$\mathrm d s=\pr_v r(u,v')\dd v'$) gives \eqref{gt:eq-Q-Cauchy}.

Now assume $1-\mu\ge g>0$ on $\{u\}\times[0,r]$. For any
$s\in(0,r]$, employing \eqref{eq:radial-oscillation} in \Cref{lem:radial-scalar} on $[s,r]$,  we derive
\begin{equation*}
  |\phi(s)|^2
  \le 2|\phi(r)|^2+2|\phi(r)-\phi(s)|^2
  \le 2|\phi(r)|^2+\f{m(r)}{\pi g}\left(\f1s-\f1r\right).
\end{equation*}
Multiplying by $s^2$ and integrating over $[0,r]$ gives
\begin{equation*}
  \int_0^r s^2|\phi(s)|^2\dd s
  \le \f{2r^3}{3}|\phi(r)|^2+\f{r^2 m(r)}{6\pi g}.
\end{equation*}
Substituting this bound into \eqref{eq:charge-energy} and utilizing
$1-\mu\ge g$ again, we conclude \eqref{cone:local-charge} as desired.
\end{proof}

Finally, we state several basic identities and bounds in the
boundary-radius clock and outer gauge of \Cref{subsec:radius-clock}.

\begin{lemma}\label{lem:outer-gauge-bounds}
Consider the boundary-radius clock and outer gauge $A_u(u,v_B)=0$ associated
with a fixed incoming cone $v=v_B$.  In Bondi coordinates
$(u,r)$ at positive radius, the following equalities hold
\begin{align}
 -\f{\mathrm d m_B}{\mathrm d u}
   &=2\pi(1-\mu_B)|\beta_B-\phi_B|^2+\f{Q_B^2}{2r_B^2},
 \qquad
 \f{\mathrm d\phi_B}{\mathrm d u}=-\f{\beta_B-\phi_B}{r_B},
      \label{eq:outer-flux}\\
 (-\pr_u r)(u,r)
   &=\exp\left[-\int_r^{r_B(u)}
              \f{\mu(u,s)-Q(u,s)^2/s^2}{s(1-\mu(u,s))}\dd s\right],
      \label{eq:outer-speed}\\
 A_u(u,r)
   &=\int_r^{r_B(u)}\f{2Q(-\pr_u r)}{s^2(1-\mu)}(u,s)\dd s.
      \label{eq:outer-potential}
\end{align}
If in addition $1-\mu\ge g>0$, then for any $u_1<u_2$ we have
\begin{equation}\label{eq:outer-scalar-increment}
 |\phi_B(u_2)-\phi_B(u_1)|^2
   \le\f{m_B(u_1)-m_B(u_2)}{2\pi g}
        \int_{u_1}^{u_2}\f{\dd u}{r_B(u)^2}.
\end{equation}
\end{lemma}

\begin{proof}
Observe that in the boundary-radius clock and outer gauge we have
\begin{equation}\label{eq:bdyradiusclock-outer-gauge}
    \pr_u r_B=-1, \qquad A_u(u,v_B)=0.
\end{equation}
Then \eqref{eq:outer-flux} directly follows from \eqref{eq:mass-u} and \eqref{eq:alpha} with $v=v_B$.

Proceeding similarly as in the proof of \Cref{lem:radial-scalar}, by virtue of  \eqref{eq:outer-flux} and $1-\mu\ge0$, we obtain for all $u_1<u_2$,
\begin{align*}
    2\pi g\int_{u_1}^{u_2}|\beta_B-\phi_B|^2 \dd u&\le m_B(u_1)-m_B(u_2),\\
    |\phi_B(u_2)-\phi_B(u_1)|^2&\le \ab(\int_{u_1}^{u_2}|\beta_B-\phi_B|^2 \dd u)\ab(\int_{u_1}^{u_2}\f{\dd u}{r_B^2} ).
\end{align*}
This then implies \eqref{eq:outer-scalar-increment} as stated.

Integrating \eqref{eq:radial-speed} and
\eqref{eq:radial-A} radially inward from $r=r_B(u)$, and noting \eqref{eq:bdyradiusclock-outer-gauge},  we arrive at
\eqref{eq:outer-speed} and \eqref{eq:outer-potential}. This completes the proof of \Cref{lem:outer-gauge-bounds}.
\end{proof}

\section{Late mass-ratio bound and terminal decay}
\label{sec:gap-terminal}

In this section, we establish two main consequences of the assumptions
in \Cref{thm:main}. First, without using the terminal Doppler
condition, we prove a uniform lower bound for $1-\mu\ge g_*>0$ on a late
triangle near $(v_*,v_*)$. This lower bound then allows us to convert
finiteness of the terminal Doppler exponent $\gamma_Q(\cdot,v_*)$ into
logarithmic-time integrability and decay of the terminal mass ratio and
related terminal quantities.

\subsection{Weighted estimates from the initial cone}
\label{gt:sec-gapfree}

Throughout this section, we work in the original double-null coordinates on $\mathcal D(0,v_*)$,
with center axis $u=v$ and initial outgoing radius
$R_0(v):=r(0,v)=v/2$. Assume that the development is regular
characteristic AC on strict subtriangles of $\mathcal D(0,v_*)$ and
that along the initial outgoing cone $u=0$ there hold
\begin{equation}\label{Eqn:Assumption1}
    g_{\rm in}=\min_{0\le v\le v_*}\bigl(1-\mu(0,v)\bigr)>0,\qquad \alpha(0,\cdot)\in W^{1,1}([0,v_*]).
\end{equation}

It then immediately follows from \eqref{eq:averages} that
\begin{equation*}
    \Phi_0:=\sup_{0\le v\le v_*}|\phi(0,v)|\le \sup_{0\le v\le v_*}|\alpha(0,v)|\le |\alpha(0,0)|+\int_0^{v_*}|\pr_v \alpha(0, v)|\dd v<\infty.
\end{equation*}
 %The estimates in this subsection depend only on $g_{\rm in}$ and $\Phi_0$; they require neither a late lower bound for $1-\mu$ nor the terminal Doppler condition.

We begin with estimating $\f{\pr_v r}{1-\mu}$ and $\f{\pr_v r}{1-\mu}|\phi|$ with $p\in\{2, 4\}$.

\begin{lemma}\label{gt:lem-weighted-scalar}
For any $(u, v)\in\mathcal D(0,v_*)$ with $r(u,v)>0$, define %the accumulated incoming scalar flux
\begin{equation*}
  \mathscr E(u,v):=4\pi\int_0^u
            \f{r|D_u\phi|^2}{-\pr_u r}(u',v)\dd u'.
\end{equation*}
Then we have
\begin{equation}\label{gt:eq-kappa}
 \f{\pr_v r}{1-\mu}(u,v)
 =\f{\pr_v r}{1-\mu}(0,v)e^{-\mathscr E(u,v)},\qquad
 0<\pr_v r\le\f{\pr_v r}{1-\mu}\le\f1{2g_{\rm in}}.
\end{equation}
Furthermore, for $p\in\{2,4\}$ and every $0<\chi<1$,
\begin{equation}\label{gt:eq-weighted-scalar}
 \f{\pr_v r}{1-\mu}|\phi|^p
 \le C_p\left[1+\left(\log\f{R_0(v)}{r}\right)^{p/2}\right]
 \le C_{p,\chi}\left(\f{R_0(v)}{r}\right)^\chi,
\end{equation}
where the constants depend only on $g_{\rm in}$, $\Phi_0$, $p$, and
$\chi$. In addition,
\begin{equation}\label{gt:eq-radius-upper}
 r(u,v)\le\f{v-u}{2g_{\rm in}}.
\end{equation}
\end{lemma}

\begin{proof}
The mixed radius equation \eqref{eq:mixed} gives
\begin{equation}\label{Eqn:pru-log-prvr}
    \pr_u\log(\pr_v r)
 =\f{\pr_u r}{r}\f{\mu-Q^2/r^2}{1-\mu}.
\end{equation}
On the other hand, differentiating $1-\mu=1-2m/r$ in $u$ and using the
incoming mass equation \eqref{eq:mass-u} together with
$|\beta-\phi|^2=r^2|D_u\phi|^2/(\pr_u r)^2$, we obtain
\begin{equation*}
  \pr_u\log(1-\mu)
 =\f{\pr_u r}{r}\f{\mu-Q^2/r^2}{1-\mu}
  +\f{4\pi r|D_u\phi|^2}{-\pr_u r}.
\end{equation*}
Subtracting \eqref{Eqn:pru-log-prvr}, we then get
\begin{equation*}%\label{eq:outgoing-speed-ratio}
 \pr_u\log\f{\pr_v r}{1-\mu}
 =-\f{4\pi r|D_u\phi|^2}{-\pr_u r}.
\end{equation*}
Hence, a direct integration in $u$, along with the facts that $\pr_v r(0,v)=1/2$, $1-\mu(0,v)\ge g_{\rm in}$, $0<1-\mu\le1$, and $\mathscr E\ge0$, yields \eqref{gt:eq-kappa}.
\vspace{2mm}

To estimate $\phi(u,v)$, we integrate $D_u\phi$ along the incoming
characteristic. %using the phase factor $\exp(\ii\mathfrak e\int_0^u A_u(u',v)\dd u')$ of modulus one. 
Applying the Cauchy--Schwarz inequality and noting that
\begin{equation*}
  \int_0^u \f{-\pr_u r}{r}(u',v)\dd u'
 =\log\f{R_0(v)}{r(u,v)},
\end{equation*}
we find
\begin{align*}
     |\phi(u,v)|
 \le \Phi_0+\int_0^u |D_u\phi|(u',v)\dd u' 
 \le& \Phi_0+\ab(\int_0^u \f{r|D_u\phi|^2}{-\pr_u r}(u',v)\dd u')^{\f12}\c \ab(\int_0^u \f{-\pr_u r}{r}(u',v)\dd u')^{\f12}\\
 \le& \Phi_0
     +\sqrt{\f{\mathscr E(u,v)}{4\pi}}\,
      \sqrt{\log\f{R_0(v)}{r(u,v)}}.
\end{align*}
Combining with \eqref{gt:eq-kappa}, this implies for $p\in\{2, 4\}$
\begin{align*}
    \f{\pr_v r}{1-\mu}|\phi|^p
 \le C_p e^{-\mathscr E}\ab[1+\mathscr E^{\f{p}{2}}\ab(\log\f{R_0(v)}{r(u,v)})^{\f{p}{2}}]\le C_p\ab[1+\ab(\log\f{R_0(v)}{r(u,v)})^{\f{p}{2}}]\le C_{p,\chi}\left(\f{R_0(v)}{r}\right)^\chi.
\end{align*}
Here we employ the inequalities
\begin{equation*}
    \sup_{x\ge0} x^{\f{p}{2}}e^{-x}<\infty, \qquad 1+t^{\f{p}{2}}\le C_{p,\chi}e^{\chi t}.
\end{equation*}
Finally, integrating
$\pr_v r\le (2g_{\rm in})^{-1}$ from $(u, u)$ where
$r(u,u)=0$, yields \eqref{gt:eq-radius-upper}.
\end{proof}

Notice that the weight $\f{\pr_v r}{1-\mu}$ controlled by
\Cref{gt:lem-weighted-scalar} is the exact metric weight appearing
in \eqref{gt:eq-Q-Cauchy} of \Cref{lem:radial-charge}. As a consequence, we derive uniform smallness bounds for 
$Q^2/r^2$ and $Q\phi$ on late subtriangles.

\begin{lemma}\label{gt:lem-gapfree-charge}
For every $0<\chi<1$ and all $(u,v)\in\mathcal D(0,v_*)$ with
$r(u,v)>0$,
\begin{align}
 \f{Q^2}{r^2}
   &\le C_\chi\mathfrak e^2\mu
       r^{1-\chi}R_0(v)^\chi\c(v-u),
        \label{gt:eq-relative-charge}\\
 |Q\phi|
   &\le C_\chi|\mathfrak e|\mu^{\f12}
       r^{1-\f{\chi}{2}}\c(v-u),
        \label{gt:eq-product-charge}
\end{align}
where the constants depend only on $\chi$, $v_*$, $g_{\rm in}$, and
$\Phi_0$. In particular, on the late triangle
$v_*-h\le u\le v<v_*$,
\begin{equation}\label{gt:eq-late-charge-smallness}
 \f{Q^2}{r^2}\le C_\chi\mathfrak e^2 h^{2-\chi}\mu,\qquad
 \sqrt{4\pi}\,|\mathfrak e Q\phi|
       \le C_\chi\mathfrak e^2 h^{2-\f{\chi}{2}}.
\end{equation}
\end{lemma}

\begin{proof}
For any fixed $u$, substituting \eqref{gt:eq-weighted-scalar} in \Cref{gt:lem-weighted-scalar} with $p=2$
into \eqref{gt:eq-Q-Cauchy}, we have
\begin{equation*}
  Q^2
 \le C_\chi\mathfrak e^2 m
     \int_u^v r(u,v')^{2-\chi}R_0(v')^\chi\dd v'
 \le C_\chi\mathfrak e^2 m r^{2-\chi}R_0(v)^\chi(v-u), 
\end{equation*}
as $r(u,v')$ and $R_0(v')=\f{v'}{2}$ are nondecreasing in
$v'$. In view of $\mu=\f{2m}{r}$, the inequality \eqref{gt:eq-relative-charge} immediately follows.

To establish \eqref{gt:eq-product-charge}, observe that $(Q\phi)(u,u)=0$
along the regular center axis. Integrating
$\pr_v(Q\phi)$ over $v'\in[u, v]$, we derive
\begin{equation}\label{Eqn:est-Qphi}
  |Q\phi|(u,v)\le
     \int_u^v|\pr_v Q|\c|\phi|\dd v'+
     \int_u^v|Q|\c|\pr_v\phi|\dd v'.
\end{equation}
For the first integral, substituting \eqref{eq:Q-v} and applying the Cauchy--Schwarz
inequality, together with \eqref{gt:eq-weighted-scalar} in \Cref{gt:lem-weighted-scalar} ($p=4$), 
$R_0(v')\le \f{v_*}{2}$ and $r\le \f{v-u}{2g_{\rm in}}$ from
\eqref{gt:eq-radius-upper} yield
\begin{equation}\label{Eqn:est-intprvQphi}
\begin{aligned}
 \int_u^v|\pr_v Q|\c|\phi|\dd v'
 &\le C \ab(\int_u^v r^2\,\f{1-\mu}{\pr_v r}|\pr_v\phi|^2\dd v')^{\f12} \left(\int_u^v r^2\,\f{\pr_v r}{1-\mu}|\phi|^4\dd v'\right)^{\f12} \\
 &\le C|\mathfrak e|m^{\f12}
 \left(\int_u^v R_0(v')^{\chi} r(u,v')^{2-\chi}\dd v'\right)^{\f12} \\
 &\le C_\chi|\mathfrak e|\mu^{\f12}\,r^{\f{3-\chi}{2}}(v-u)^{\f12}
 \le C_\chi|\mathfrak e|\mu^{\f12}\,r^{1-\f{\chi}{2}}(v-u). 
\end{aligned}
\end{equation}
Here we employ \eqref{eq:mass-v}, $\pr_v r>0$ and $m(u,u)=0$ to obtain
\begin{equation}\label{Eqn:estL2-rprvphi}
   2\pi\int_u^v (1-\mu)\f{|r\pr_v\phi|^2}{\pr_v r}\dd v'\le m(u,v).
\end{equation}
Next, utilizing the Cauchy--Schwarz inequality and \eqref{Eqn:estL2-rprvphi} in the same manner gives
\begin{equation}\label{Eqn:est-intQprv}
  \int_u^v |Q|\c|\pr_v\phi|\dd v'
 \le C m^{\f12}\left(\int_u^v\f{Q^2}{r^2}\f{\pr_v r}{1-\mu} \dd v'\right)^{\f12}.
\end{equation}
By \eqref{gt:eq-kappa} from \Cref{gt:lem-weighted-scalar}, \eqref{gt:eq-relative-charge}, $\mu<1$, and
$R_0(s)\le\f{v_*}{2}$, we have
\begin{equation*}
  \int_u^v\f{Q^2}{r^2}\f{\pr_v r}{1-\mu}\dd v'
 \le C_\chi\mathfrak e^2\int_u^v r(u,v')^{1-\chi}(v'-u)\dd v'
 \le C_\chi\mathfrak e^2 r^{1-\chi}(v-u)^2.
\end{equation*}
Inserting it into \eqref{Eqn:est-intQprv} and using $\mu=\f{2m}{r}$ implies
\begin{equation}\label{Eqn:est-intQprv-final}
 \int_u^v |Q|\c|\pr_v\phi|\dd v'
 \le C_\chi|\mathfrak e|\mu^{\f12}\,r^{1-\f{\chi}{2}}(v-u).
\end{equation}
Combining \eqref{Eqn:est-intprvQphi} and \eqref{Eqn:est-intQprv-final} with \eqref{Eqn:est-Qphi}, we establish \eqref{gt:eq-product-charge}.

Finally, when $v_*-h\le u\le v<v_*$,
applying \eqref{gt:eq-relative-charge} and \eqref{gt:eq-product-charge}
with $v-u\le h$, $r(u,v)\le \f{h}{2g_{\rm in}}$, and $\mu<1$, we deduce \eqref{gt:eq-late-charge-smallness} as desired.
\end{proof}

\subsection{Lower bound for $1-\mu$ from the regular center}
\label{gt:sec-gap}

We next establish a uniform positive lower bound for $1-\mu$ on any
closed regular characteristic triangle where $Q^2/r^2$ is small relative
to $\mu$ and $|\mathfrak e Q\phi|$ is small.

\begin{proposition}\label{gt:prop-product-gap}
There exist universal constants $\varepsilon_*, g_*\in(0,\f12]$
with the following property. Let a regular characteristic AC solution be
given on a closed characteristic triangle, and assume that
\begin{equation}\label{gt:eq-gap-hypotheses}
 \f{Q^2}{r^2}\le \varepsilon_*\mu,\qquad
 \sqrt{4\pi}\,|\mathfrak e Q\phi|\le \varepsilon_*.
\end{equation}
Then throughout the triangle, there holds
\begin{equation}\label{gt:eq-product-gap}
 1-\mu \ge g_*. 
\end{equation}
\end{proposition}
\begin{proof}
Since $1-\mu=1$ along the center axis, fix a point $P=(u_0,v_2)$ with
$R:=r(P)>0$. We divide the proof into three steps (see \Cref{fig:gap-comparison}).

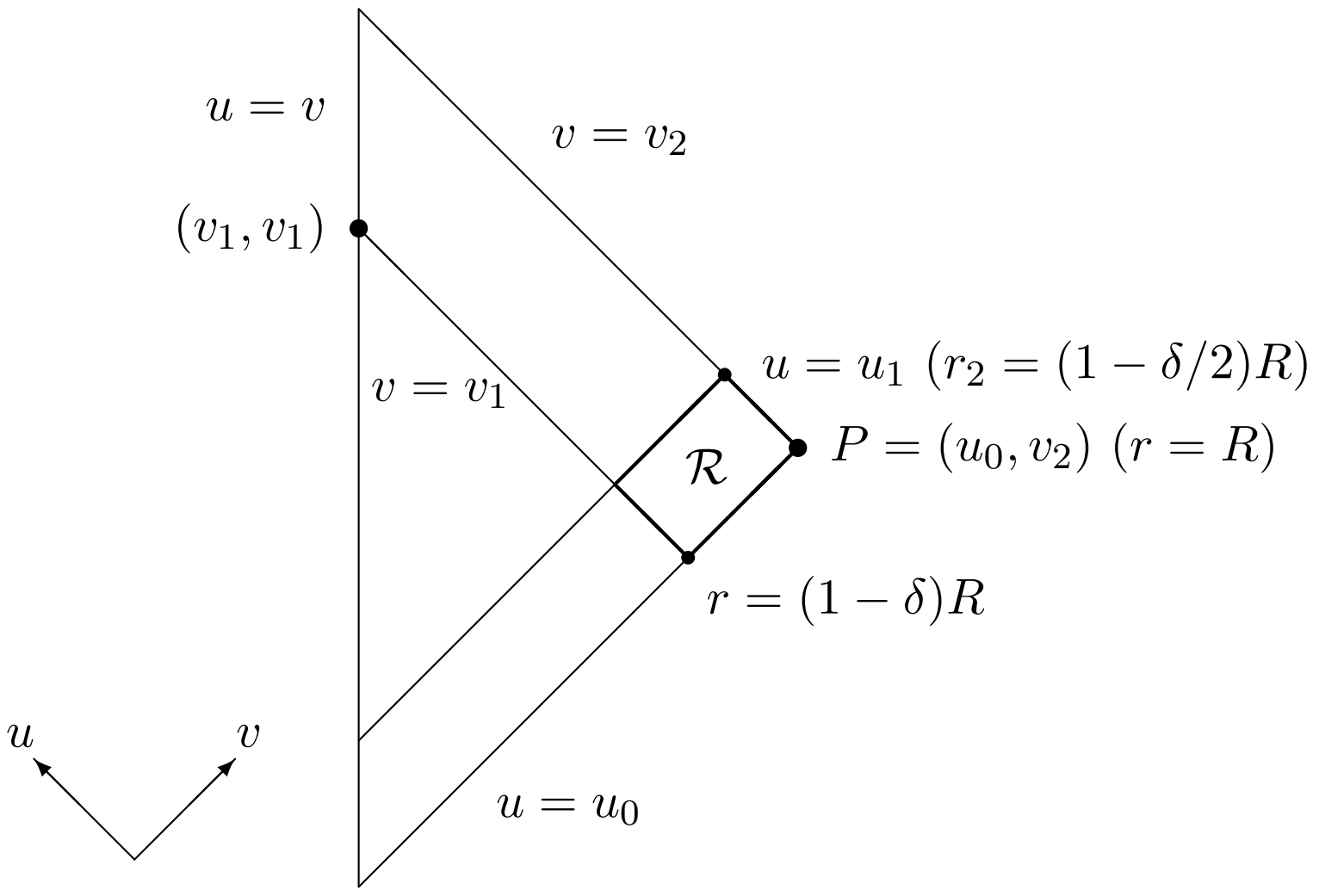
\begin{figure}[htb]
\centering
\begin{picture}(300,218)
 % Axis u = v (vertical) and outer triangle boundary
 \put(85,14){\line(0,1){192}}
 \put(85,14){\line(1,1){96}}
 \put(181,110){\line(-1,1){96}}
 % Interior characteristic segments (v = v_1 close to v_2, and u = u_1 close to u_0)
 \put(157,86){\line(-1,1){72}}
 \put(85,46){\line(1,1){80}}
 % Bold comparison rectangle R = [u_0,u_1] x [v_1,v_2] (narrow in v, short in u, near P)
 {\thicklines
  \put(157,86){\line(1,1){24}}
  \put(141,102){\line(1,1){24}}
  \put(157,86){\line(-1,1){16}}
  \put(181,110){\line(-1,1){16}}}
 % Key vertices
 \put(85,158){\circle*{3.5}}
 \put(157,86){\circle*{3}}
 \put(181,110){\circle*{3.5}}
 \put(165,126){\circle*{3}}
 % Labels
 \put(78,184){\makebox(0,0)[r]{$u=v$}}
 \put(78,158){\makebox(0,0)[r]{$(v_1,v_1)$}}
 \put(115,34){\makebox(0,0)[tl]{$u=u_0$}}
 \put(161,82){\makebox(0,0)[tl]{$r=(1-\delta)R$}}
 \put(188,110){\makebox(0,0)[l]{$P=(u_0,v_2)\ (r=R)$}}
 \put(173,128){\makebox(0,0)[l]{$u=u_1\ (r_2=(1-\delta/2)R)$}}
 \put(127,174){\makebox(0,0)[bl]{$v=v_2$}}
 \put(118,125){\makebox(0,0)[tr]{$v=v_1$}}
 \put(161,106){\makebox(0,0){$\mathcal R$}}
 % Null coordinate compass (135 deg for u, 45 deg for v)
 \put(36,20){\vector(-1,1){22}}
 \put(36,20){\vector(1,1){22}}
 \put(11,47){\makebox(0,0){$u$}}
 \put(61,47){\makebox(0,0){$v$}}
\end{picture}
\caption{Penrose diagram of the comparison rectangle $\mathcal R=[u_0,u_1]\times[v_1,v_2]$ used in
\Cref{gt:prop-product-gap}.}
%Because the inner ray $v=v_1$ reaches the regular axis at $(v_1,v_1)$ and $-\pr_u r$ is nondecreasing in radius, the outer ray $v=v_2$ contracts from $R$ to $(1-\delta/2)R$ at some $u_1<v_1$.}
\label{fig:gap-comparison}
\end{figure}

\smallskip\noindent
\textit{Step 1. The comparison rectangle.}
Since $\pr_v r(u_0,\cdot)>0$, there is a unique $v_1\in(u_0,v_2)$ at which $r(u_0,v_1)=(1-\delta)R$ with $\delta\in(0, \f13)$ being determined later. Write $r_i(u)=r(u,v_i)$ and use subscripts
$i=1,2$ for quantities evaluated along $v=v_i$. 

Incorporating \eqref{gt:eq-gap-hypotheses} into \eqref{eq:radial-speed}, we have
\begin{equation*}
    \pr_r \log (-\pr_u r)=\f{\mu-Q^2/r^2}{r(1-\mu)}\ge \f{\mu(1-\varepsilon_*)}{r(1-\mu)}\ge 0,
\end{equation*}
which implies that $-\pr_u r$ is nondecreasing in $r$. Integrating
$-\pr_u r_2\ge -\pr_u r_1$ over $[u_0,u]$ for any
$u\in[u_0,v_1]$ gives
\begin{equation}\label{eq:compare-r1ur2u}
  R-r_2(u)\ge (1-\delta)R-r_1(u) \quad\implies \quad r_1(u)\ge r_2(u)-\delta R.
\end{equation}
At the regular center point $(v_1,v_1)$ we have $r_1(v_1)=0$, and therefore $r_2(v_1)\le \delta R$. By the strict monotonicity of $r_2(u)$ in $u$, there exists a unique $u_1\in(u_0,v_1)$ such that  $r_2(u_1)=(1-\delta/2)R$. In particular, the closed comparison rectangle $\mathcal R=[u_0,u_1]\times[v_1,v_2]$ lies strictly inside the positive-radius regular region.  

For $u\in[u_0,u_1]$, in view of \eqref{eq:compare-r1ur2u}, there hold
\begin{equation*}
 (1-2\delta) R\le r_2(u)- \delta R \le r_1(u) \le (1-\delta)R<(1-\delta/2)R\le r_2(u)\le R 
\end{equation*}
as well as
\begin{equation*}
  \f{r_2(u)}{r_1(u)}
 \le\f{r_1(u)+\delta R}{r_1(u)}
 \le \f{1-\delta}{1-2\delta}.
\end{equation*}
Consequently, for all $u\in[u_0,u_1]$,
\begin{equation}\label{gt:eq-annular-rectangle}
 r_1\ge (1-2\delta) R,\qquad r_2\ge(1-\delta)R,\qquad
 r_2-r_1\ge \f{\delta R}{2},\qquad
 \log\f{r_2}{r_1}\le\log\ab(\f{1-\delta}{1-2\delta})\eqqcolon \Lambda.
\end{equation}
Note that we have $\Lambda=O(\delta)$.

\smallskip\noindent
\textit{Step 2. Comparison of incoming mass-loss rates.}
For each fixed $u\in[u_0,u_1]$, we integrate the equation \eqref{eq:radial-speed-primitive} in $r$ from $r_1$ to
$r_2$. Since $\f{-\pr_u r}{1-\mu}$ is nondecreasing in $r$ by
\eqref{eq:ratio}, together with
\eqref{gt:eq-gap-hypotheses}, we obtain
\begin{equation}\label{eq:est-int-prurover1-mu}
  r_2(-\pr_u r_2)-r_1(-\pr_u r_1) \ge \left(1-\varepsilon_*\right)\int_{r_1}^{r_2}\f{-\pr_u r}{1-\mu}\dd r
 \ge\left(1-\varepsilon_*\right)\f{-\pr_u r_1}{1-\mu_1}(r_2-r_1).
\end{equation}
Dropping $-r_1(-\pr_u r_1)\le0$ on the left-hand side and using
 \eqref{gt:eq-annular-rectangle} and $\varepsilon_*\in (0, \f12]$
yield the transmission bound
\begin{equation}\label{gt:eq-transmission}
\f{-\pr_u r_1}{1-\mu_1}
\le \f{r_2}{r_2-r_1}\c \f{-\pr_u r_2}{1-\varepsilon_*} \le \f{2}{\delta(1-\varepsilon_*)}\c (-\pr_u r_2)\le \f{4}{\delta}(1-\mu_2)\c \f{-\pr_u r_2}{1-\mu_2}.
\end{equation}

Next, set $Z=rD_u\phi$. Rewriting the incoming scalar transport
equation \eqref{eq:ordered-in} in Bondi coordinates and integrating from
$r_1$ to $r_2$ at fixed $u$
\begin{equation}\label{eq:Z2}
    Z_2=Z_1+I_0+I_Q,
\end{equation}
 where
\begin{equation*}
  I_0=\int_{r_1}^{r_2}\f{(-\pr_u r)(\alpha-\phi)}{r}\dd r,
 \qquad
 I_Q=-\ii\mathfrak e\int_{r_1}^{r_2}
           \f{(-\pr_u r)Q\phi}{r(1-\mu)}\dd r.
\end{equation*}
To estimate $I_0$, applying the Cauchy--Schwarz inequality, we derive
\begin{align*}
  |I_0|^2\le& \ab(\int_{r_1}^{r_2}\f{-\pr_u r}{1-\mu} \f{|\alpha-\phi|^2}{r}\dd r)\c \ab(\int_{r_1}^{r_2}(1-\mu)\f{-\pr_u r}{r} \dd r) \\
  &\le C\left(\f{-\pr_u r_2}{1-\mu_2}
 -\f{-\pr_u r_1}{1-\mu_1}\right)\c (-\pr_u r_2)\log\f{r_2}{r_1}\\
&\le C\Lambda(-\pr_u r_2)\f{-\pr_u r_2}{1-\mu_2}.
\end{align*}
Here we employ \eqref{eq:ratio} and the monotonicity of $-\pr_u r$ in $r$ in light of \eqref{eq:radial-speed} and \eqref{gt:eq-gap-hypotheses}, along with the bound $1-\mu\le1$.

To estimate $I_Q$, using \eqref{eq:est-int-prurover1-mu} and $\sqrt{4\pi}\,|\mathfrak e Q\phi|\le\varepsilon_*$
from \eqref{gt:eq-gap-hypotheses}, together with $r\ge r_1$, $\varepsilon_*\in(0,\f12]$ and \eqref{gt:eq-annular-rectangle},
we obtain
\begin{equation*}
  |I_Q|
 \le\f{C\varepsilon_*}{r_1}
    \int_{r_1}^{r_2}\f{-\pr_u r}{1-\mu}\dd r
 \le\f{C\varepsilon_*r_2(-\pr_u r_2)}
      {(1-\varepsilon_*)r_1}
\le C e^{\Lambda}\varepsilon_* (-\pr_u r_2).
\end{equation*}
Hence, noting that $\Lambda<\log 2$ and $0<1-\mu_2\le 1$, the generated flux $I_0+I_Q$ satisfies
\begin{equation}\label{gt:eq-generated-flux}
|I_0+I_Q|^2
 \le C(-\pr_u r_2)\f{-\pr_u r_2}{1-\mu_2}\left(\sqrt\Lambda+\varepsilon_*\right)^{2}.
\end{equation}

Now consider the incoming mass-loss rates $P_i:=-\pr_u m_i$ along
$v=v_i$. By \eqref{eq:mass-u},
\begin{equation*}
  P_i=\f{2\pi|Z_i|^2}{(-\pr_u r_i)/(1-\mu_i)}
      +\f{(-\pr_u r_i)Q_i^2}{2r_i^2}.
\end{equation*}
Applying Young's inequality to \eqref{eq:Z2} in the form
$|Z_2|^2\le 9|Z_1|^2+\f{9}{8}|I_0+I_Q|^2$, together with \eqref{gt:eq-gap-hypotheses}, 
\eqref{gt:eq-transmission} and \eqref{gt:eq-generated-flux}, we deduce
\begin{align}
 P_2
 &\le C\delta^{-1}(1-\mu_2)P_1+
       C(-\pr_u r_2)
       \left[\left(\sqrt\Lambda+\varepsilon_*\right)^{2}
     +\f{Q_2^2}{r_2^2}\right]\notag\\
 &\le C\delta^{-1}(1-\mu_2)P_1+C(\Lambda+\varepsilon_*)(-\pr_u r_2).
       \label{gt:eq-flux-comparison}
\end{align}

\smallskip\noindent
\textit{Step 3. Integration of the differential inequality for $1-\mu$.}
Differentiating $1-\mu_2=1-2m_2/r_2$ in $u$ gives
\begin{equation*}
  \pr_u(1-\mu_2)
 =\f{-\pr_u r_2}{r_2}(1-\mu_2)
  +\f{2P_2-(-\pr_u r_2)}{r_2}.
\end{equation*}
Substituting \eqref{gt:eq-flux-comparison} into the second term on the
right-hand side, we derive
\begin{equation}\label{eq:pru1-mu2}
\begin{aligned}
     \pr_u(1-\mu_2)
 &\le\f{C\delta^{-1}P_1+(-\pr_u r_2)}{r_2}(1-\mu_2)
         -\ab(1-C(\Lambda+\varepsilon_*))\f{-\pr_u r_2}{r_2} \\
&\le \f{C\delta^{-1}P_1+(-\pr_u r_2)}{r_2}(1-\mu_2)
         -\f{-\pr_u r_2}{2r_2},
\end{aligned}
\end{equation}
provided that $\delta, \varepsilon$ sufficiently small so that
\begin{equation*}
    C(\Lambda+\varepsilon_*)\le 1/2.
\end{equation*}

As $m_1$ is nonnegative and nonincreasing in $u$ with
$\mu(u_0,v_1)<1$, we have
\begin{equation*}
  \int_{u_0}^{u_1}P_1\dd u\le m(u_0,v_1)<\f{r_1(u_0)}{2}\le \f{(1-\delta)R}{2},\qquad
 \int_{u_0}^{u_1}\f{-\pr_u r_2}{r_2}\dd u=\log\f{1}{1-\delta/2}.
\end{equation*}
Using $r_2\ge (1-\delta/2)R$ on $[u_0,u_1]$, we bound the integrating factor
exponent
\begin{equation*}
  K(u):=\int_{u_0}^u \f{C\delta^{-1}P_1+(-\pr_u r_2)}{r_2}\dd u'
\end{equation*}
by
\begin{equation*}
  0\le K(u)\le K(u_1)
 \le C\delta^{-1}+\log\f{1}{1-\delta/2}\le C\delta^{-1}.
\end{equation*}
Consequently, applying \eqref{eq:pru1-mu2} and using
$(1-\mu_2)(u_1)\ge 0$, we conclude that
\begin{equation*}
  (1-\mu)(P)
 \ge e^{-K(u_1)}(1-\mu_2)(u_1)
     +\f{1}{2}\int_{u_0}^{u_1}e^{-K(u)}\f{-\pr_u r_2}{r_2}\dd u
 \ge \f{1}{2}e^{-C\delta^{-1}}\log\f{1}{1-\delta/2}\eqqcolon g_*>0.
\end{equation*}
This completes the proof.
\end{proof}

Combining \Cref{gt:lem-gapfree-charge} with
\Cref{gt:prop-product-gap}, we deduce an unconditional uniform lower bound for $1-\mu$ within later triangles.

\begin{corollary}\label{gt:cor-late-gap}
For sufficiently small $h>0$, the uniform lower bound
\begin{equation}\label{gt:eq-full-late-gap}
 1-\mu\ge g_*
 \qquad\text{for all }v_*-h\le u\le v<v_*
\end{equation}
holds with the universal constant $g_*>0$ in
\Cref{gt:prop-product-gap}. Under the positive-radius
terminal-prefix condition of \Cref{def:terminal-prefixes},
\eqref{gt:eq-full-late-gap} extends to the terminal incoming
characteristic $[v_*-h,v_*)\times\{v_*\}$.
\end{corollary}

\begin{proof}
Choose $h>0$ sufficiently small that \eqref{gt:eq-late-charge-smallness} from \Cref{gt:lem-gapfree-charge}
implies \eqref{gt:eq-gap-hypotheses} throughout
$\{v_*-h\le u\le v<v_*\}$. Applying
\Cref{gt:prop-product-gap} on each closed regular subtriangle
$\overline{\mathcal D(v_*-h,b)}$ with $v_*-h<b<v_*$ and taking the
union over $b\in(v_*-h,v_*)$ establishes \eqref{gt:eq-full-late-gap}.
By continuity, the same
lower bound extends to $[v_*-h,v_*)\times\{v_*\}$.
\end{proof}

\subsection{Mass and scalar decay on the terminal characteristic}
\label{gt:sec-terminal}

Along any incoming characteristic in the original double-null coordinates,
we define the Doppler exponent by
\begin{equation}\label{eq:doppler}
 \gamma_Q(u,v)=\int_0^u
      \f{-\pr_u r}{r}\f{\mu-Q^2/r^2}{1-\mu}(u',v)\dd u'.
\end{equation}
On the terminal incoming boundary $v=v_*$, this coincides with
\eqref{eq:intro-terminal-exponent}, evaluated via the positive-radius
traces of \Cref{def:terminal-prefixes}. Integrating the mixed
radius equation \eqref{eq:mixed} from the normalized initial cone $u=0$
(where $\pr_v r(0,v)=1/2$) yields
\begin{equation}\label{eq:doppler-speed}
 \pr_v r(u,v)=\tfrac12 e^{-\gamma_Q(u,v)}.
\end{equation}

We denote quantities evaluated along the terminal incoming null cone
$v=v_*$ by the subscript $T$. By \Cref{gt:lem-gapfree-charge} and
\Cref{gt:cor-late-gap}, we may fix $h>0$ sufficiently small so
that on $[u_a,v_*)$ with $u_a:=v_*-h$,
\begin{equation}\label{eq:terminal-gap-charge}
    1-\mu_T\ge g_*, \qquad \f{Q_T^2}{r_T^2}\le\f12\mu_T, \qquad\quad\text{for all } u\in [u_a,v_*) \  \text{ with } \ u_a:=v_*-h.
\end{equation}
Consequently, for $u\in[u_a,v_*)$, the Doppler exponent from $u_a$
satisfies
 \begin{equation*}
    \gamma_Q(u,v_*)-\gamma_Q(u_a,v_*)\simeq \int_{u_a}^u
      \f{-\pr_u r_T}{r_T}\mu_T(u')\dd u'.
 \end{equation*}
We parameterize $u\in[u_a,v_*)$ along $v=v_*$ by the logarithmic time $\tau$
and introduce the dimensionless terminal quantities
\begin{equation*}
   \tau(u)=\log\f{r_T(u_a)}{r_T(u)},\qquad
 \eta_T=\f{m_T}{r_T}=\f{\mu_T}{2},\qquad \vartheta_T=|\mathfrak e|r_T(1+|\phi_T|).
\end{equation*}

A finite terminal Doppler limit then yields the decay and integrability
in $\tau$ of $\eta_T$ and $\vartheta_T$, together with a $\tau$-growth bound for $\phi_T$.
\begin{proposition}\label{gt:prop-terminal}
Under the assumptions of \Cref{gt:lem-weighted-scalar}, suppose
that the solution satisfies the terminal-prefix condition of
\Cref{def:terminal-prefixes} and has a finite terminal
Doppler limit
\begin{equation}\label{main:terminal-hypothesis}
 \Gamma_{Q,T}:=\lim_{u\uparrow v_*}\gamma_Q(u,v_*)\in\mathbb R.
\end{equation}
Then on $[u_a,v_*)$ with $u_a=v_*-h$ chosen as above, one has
$\tau\uparrow\infty$ as $u\uparrow v_*$ ($r_T\downarrow0$), and
\begin{align}
 \eta_T(\tau)&\longrightarrow0,&
 \int_0^\infty \eta_T\dd\tau&<\infty, \label{gt:eq-terminal-mass}\\
 |\phi_T(\tau)|&\le C(1+\sqrt{\tau}),&
 \int_0^\infty|\beta_T-\phi_T|^2\dd\tau&<\infty,
       \label{gt:eq-terminal-energy}\\
 \vartheta_T(\tau)&\longrightarrow0,&
 \int_0^\infty\vartheta_T^2\dd\tau&<\infty. \label{gt:eq-terminal-beta}
\end{align}
\end{proposition}

\begin{proof}
By \eqref{gt:eq-radius-upper} in \Cref{gt:lem-weighted-scalar} and continuity on positive-radius terminal
prefixes, $0<r_T(u)\le \f{v_*-u}{2g_{\rm in}}\to0$ as $u\uparrow v_*$.
Since $\pr_u r_T<0$, we have that $\tau(u)$ increases strictly from $0$ to $\infty$
on $[u_a,v_*)$, with $\dd\tau=\f{-\pr_u r_T}{r_T}\dd u$.

Combining \eqref{eq:terminal-gap-charge}
 with $1-\mu_T\le 1$ and
\eqref{main:terminal-hypothesis}, we can bound
\begin{equation}\label{gt:eq-terminal-optical-positive}
 \int_0^\infty\mu_T\dd\tau
 \le 2\int_0^\infty
       \f{\mu_T-Q_T^2/r_T^2}{1-\mu_T}\dd\tau
 =2\bigl(\Gamma_{Q,T}-\gamma_Q(u_a,v_*)\bigr)<\infty.
\end{equation}

Using $\f{\mathrm d}{\mathrm d\tau}=\f{r_T}{-\pr_u r_T}\f{\mathrm d}{\mathrm d u}$ and the incoming mass equation \eqref{eq:mass-u}, we differentiate
$\mu_T=\f{2m_T}{r_T}$ with respect to $\tau$ to obtain
\begin{equation}\label{gt:eq-terminal-mu-evolution}
 \f{\mathrm d\mu_T}{\mathrm d\tau}
 =\mu_T-4\pi(1-\mu_T)|\beta_T-\phi_T|^2-\f{Q_T^2}{r_T^2}
 \le\mu_T.
\end{equation}
Hence $e^{-\tau}\mu_T(\tau)$ is nonincreasing in $\tau$. For any
$\tau\ge1$ and $s\in[\tau-1,\tau]$, this monotonicity gives
$e^{\tau'-\tau}\mu_T(\tau)\le\mu_T(\tau')$, and
integrating over $\tau'\in[\tau-1,\tau]$ yields
\begin{equation*}
  (1-e^{-1})\mu_T(\tau)\le\int_{\tau-1}^{\tau}\mu_T(\tau')\dd \tau'\longrightarrow0
 \qquad\text{as }\tau\to\infty
\end{equation*}
by \eqref{gt:eq-terminal-optical-positive}. Since $\eta_T=\mu_T/2$,
this proves both claims in \eqref{gt:eq-terminal-mass}.

Next, integrating \eqref{gt:eq-terminal-mu-evolution} over $[0,T]$,
using $1-\mu_T\ge g_*$, we get
\begin{equation*}
  4\pi g_*\int_0^{\tau}|\beta_T-\phi_T|^2\dd\tau'\le\mu_T(\tau)+4\pi g_*\int_0^{\tau}|\beta_T-\phi_T|^2\dd\tau'
       \le\mu_T(0)+\int_0^{\tau}\mu_T\dd\tau'.
\end{equation*}
Sending $\tau\to\infty$ and using \eqref{gt:eq-terminal-optical-positive}
gives the integral bound in \eqref{gt:eq-terminal-energy}. 

Furthermore, since
$\beta_T-\phi_T=\f{r_T D_u\phi_T}{\pr_u r_T}$, we have
$|D_\tau\phi_T|=\f{r_T|D_u\phi_T|}{-\pr_u r_T}=|\beta_T-\phi_T|$.
Integrating covariantly along $v=v_*$ and applying the Cauchy--Schwarz
inequality yield
\begin{equation*}
  |\phi_T(\tau)|
 \le|\phi_T(0)|+\int_0^\tau|\beta_T(s)-\phi_T(s)|\dd \tau'
 \le|\phi_T(0)|
    +\sqrt{\tau}\left(\int_0^\infty|\beta_T-\phi_T|^2\dd \tau'\right)^{1/2},
\end{equation*}
which implies \eqref{gt:eq-terminal-energy}. Finally,
due to the fact that $r_T(\tau)=r_T(0)e^{-\tau}$, using the growth bound in
\eqref{gt:eq-terminal-energy}, we arrive at
\begin{equation*}
  \vartheta_T(\tau)^2
 \le C\mathfrak e^2r_T(0)^2(1+\tau)e^{-2\tau},
\end{equation*}
from which \eqref{gt:eq-terminal-beta} follows.
\end{proof}

\section{Mass-scale dispersion and boundary mass decay}
\label{sec:dispersion-clearing}

In this section, we establish a mass-scale dispersion theorem by a mass-scale blow-up and rigidity argument. Combining
this dispersion theorem with an exterior $L^2$ transport estimate for
$\alpha$, we then prove a uniform boundary mass decay estimate along the
outer incoming characteristic.

\subsection{Mass-scale dispersion}
\label{disp:section}

Throughout \Cref{disp:section,disp:subsec-chargeest,disp:subsec-selection,disp:subsec-limitscalarflux,disp:subsec-rigidity},
we work in Bondi coordinates $(u,r)$ using the boundary-radius clock and
outer gauge introduced in \Cref{subsec:radius-clock} along $v=v_B$:
\begin{equation*}
  r_B(u)=r_B(0)-u,\qquad (-\pr_u r)(u,v_B)=1,\qquad A_u(u,v_B)=0.
\end{equation*}
Note that each constant-$u$ slice is a complete regular outgoing cone from $r=0$
to $r=r_B(u)$.

\begin{theorem}\label{disp:charged}
Let $T_n\to\infty$. Suppose that a sequence of regular characteristic AC
solutions with couplings $\mathfrak e_n\in\mathbb R$ is defined on the truncated triangular regions
\begin{equation}\label{disp:windows}
 W_n:=\bigl\{(u,r): -4T_n\le u\le4T_n,\ 0\le r\le r_{B,n}(u)=r_{B,n}(0)-u\bigr\},
 \qquad r_{B,n}(0)>4T_n,
\end{equation}
and satisfies, for constants $g>0$ and $M_*<\infty$ independent of $n$,
\begin{equation}\label{disp:bounds}
 -\pr_u r_n(u,r_{B,n}(u))=1,\qquad
 1-\mu_n\ge g,\qquad 0\le m_n\le M_*.
\end{equation}
Denote
\begin{equation}\label{disp:charged-smallness}
 r_{B,n}^{\max}=r_{B,n}(-4T_n),\qquad
 K_n=1+\sup_{|u|\le4T_n}|\phi_{B,n}(u)|,\qquad
 \vartheta_n=|\mathfrak e_n|r_{B,n}^{\max}K_n.
\end{equation}
If $\vartheta_n\to0$ as $n\to\infty$, then for every fixed radius scale
$L>0$,
\begin{equation}\label{disp:conclusion}
 \inf_{|u|\le T_n}m_n(u,L)\longrightarrow0
 \qquad\text{as }n\to\infty.
\end{equation}
\end{theorem}

Setting $\mathfrak e_n=0$ (so that $Q_n\equiv0$ and $\vartheta_n=0$)
immediately implies the neutral dispersion theorem without requiring any bound on $\phi_{B,n}$.
\begin{corollary}\label{disp:neutral}
Suppose that a sequence of regular characteristic AC solutions with
$\mathfrak e_n=Q_n=0$ is defined on the regions \eqref{disp:windows} and satisfies  \eqref{disp:bounds} as in \Cref{disp:charged}.
Then \eqref{disp:conclusion} holds for every fixed $L>0$.
\end{corollary}

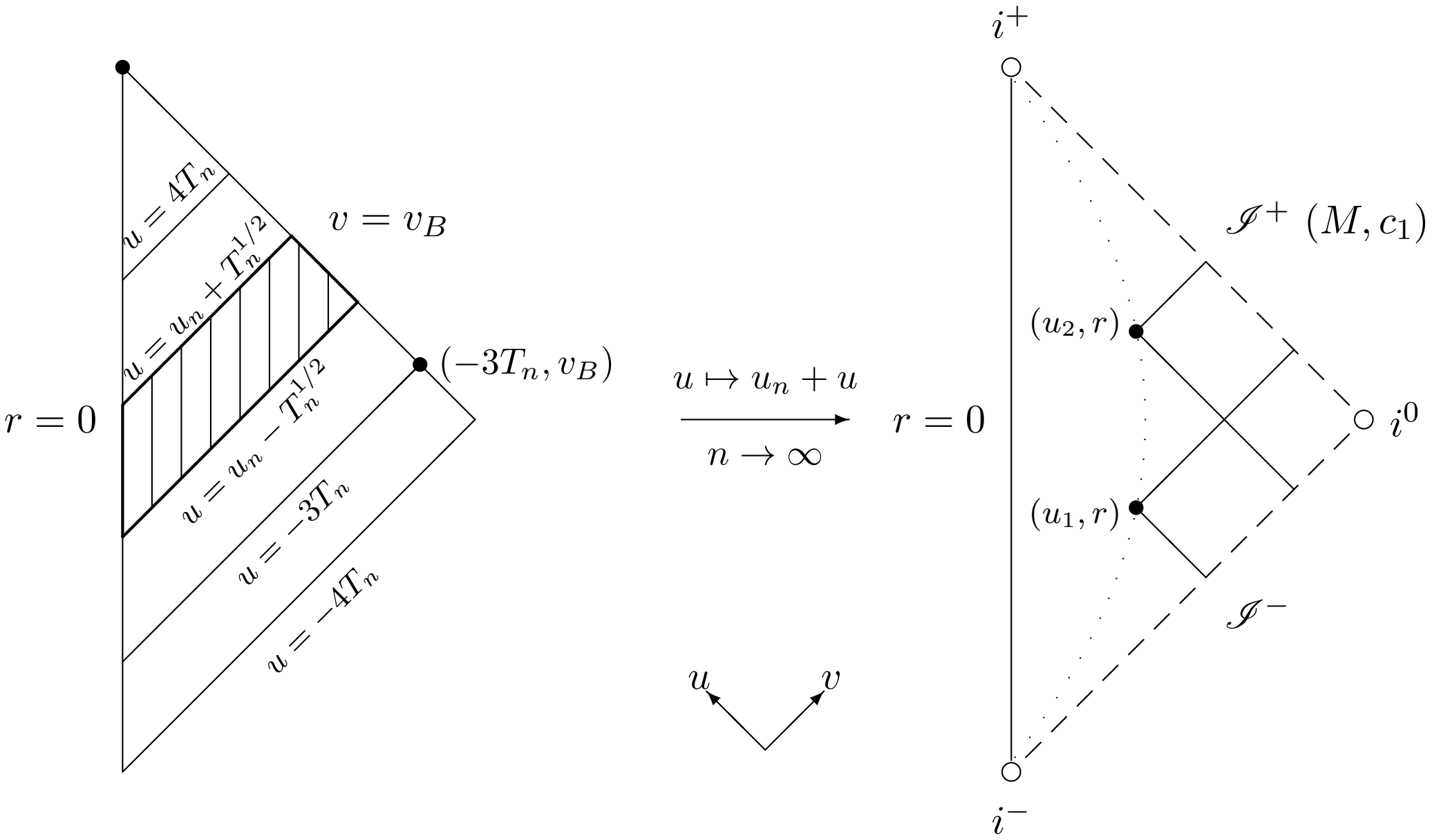
\begin{figure}[htb]
\centering
\begin{picture}(430,226)
 % ==================== LEFT PANEL: Finite Bondi window ====================
 % Vertical regular center axis r = 0 (from (44,14) to top vertex (44,206))
 \put(44,14){\line(0,1){192}}
 % Bottom cone u = -4T_n (from (44,14) to (140,110))
 \put(44,14){\line(1,1){96}}
 % Outer incoming boundary v = v_B (from (140,110) up-left to (44,206))
 \put(140,110){\line(-1,1){96}}
 % Window cones: u = -3T_n and u = 4T_n
 \put(44,44){\line(1,1){81}}
 \put(44,148){\line(1,1){29}}
 % Shaded quiet subwindow [u_n - T_n^{1/2}, u_n + T_n^{1/2}] from r = 0 to v = v_B:
 % Bottom edge: (44,78) to (108,142); Top edge: (44,114) to (90,160)
 {\thicklines
  \put(44,78){\line(0,1){36}}
  \put(44,78){\line(1,1){64}}
  \put(44,114){\line(1,1){46}}
  \put(108,142){\line(-1,1){18}}
 }
 % Vertical hatching across the full strip from r = 0 to v = v_B
 \put(52,86){\line(0,1){36}}
 \put(60,94){\line(0,1){36}}
 \put(68,102){\line(0,1){36}}
 \put(76,110){\line(0,1){36}}
 \put(84,118){\line(0,1){36}}
 \put(92,126){\line(0,1){32}}
 \put(100,134){\line(0,1){16}}
 % Key vertices
 \put(44,206){\circle*{3.5}}
 \put(125,125){\circle*{3.5}}
 % Centered r = 0 label on the vertical axis
 \put(37,110){\makebox(0,0)[r]{$r=0$}}
 % Labels parallel to the 45-degree outgoing lines (requires graphicx)
 \put(56,169){\makebox(0,0){\rotatebox{45}{\footnotesize $u=4T_n$}}}
 \put(64,143){\makebox(0,0){\rotatebox{45}{\footnotesize $u=u_n+T_n^{1/2}$}}}
 \put(80,104){\makebox(0,0){\rotatebox{45}{\footnotesize $u=u_n-T_n^{1/2}$}}}
 \put(90,80){\makebox(0,0){\rotatebox{45}{\footnotesize $u=-3T_n$}}}
 \put(98,56){\makebox(0,0){\rotatebox{45}{\footnotesize $u=-4T_n$}}}
 % Outer incoming boundary labels
 \put(100,160){\makebox(0,0)[bl]{$v=v_B$}}
 \put(130,125){\makebox(0,0)[l]{\small $(-3T_n,v_B)$}}

 % ==================== CENTER ARROW & COMPASS ====================
 \put(196,110){\vector(1,0){46}}
 \put(219,117){\makebox(0,0)[b]{\small $u\mapsto u_n+u$}}
 \put(219,102){\makebox(0,0)[t]{\small $n\to\infty$}}
 % Shared null coordinate compass centered at bottom between panels
 \put(219,20){\vector(-1,1){16}}
 \put(219,20){\vector(1,1){16}}
 \put(201,39){\makebox(0,0){$u$}}
 \put(237,39){\makebox(0,0){$v$}}

 % ==================== RIGHT PANEL: Eternal limit ====================
 % Vertical axis r = 0 between i^- (286,14) and i^+ (286,206)
 \put(286,17){\line(0,1){186}}
 \put(286,14){\circle{5}}
 \put(286,206){\circle{5}}
 \put(382,110){\circle{5}}
 % Labels for i^+, i^0, i^-
 \put(286,214){\makebox(0,0)[b]{$i^+$}}
 \put(286,6){\makebox(0,0)[t]{$i^-$}}
 \put(389,110){\makebox(0,0)[l]{$i^0$}}
 % Dashed past null infinity I^-
 \qbezier[20](290,18)(292,20)(294,22)
 \qbezier[20](297,25)(299,27)(301,29)
 \qbezier[20](304,32)(306,34)(308,36)
 \qbezier[20](311,39)(313,41)(315,43)
 \qbezier[20](318,46)(320,48)(322,50)
 \qbezier[20](325,53)(327,55)(329,57)
 \qbezier[20](332,60)(334,62)(336,64)
 \qbezier[20](339,67)(341,69)(343,71)
 \qbezier[20](346,74)(348,76)(350,78)
 \qbezier[20](353,81)(355,83)(357,85)
 \qbezier[20](360,88)(362,90)(364,92)
 \qbezier[20](367,95)(369,97)(371,99)
 \qbezier[20](374,102)(376,104)(378,106)
 % Dashed future null infinity I^+
 \qbezier[20](378,114)(376,116)(374,118)
 \qbezier[20](371,121)(369,123)(367,125)
 \qbezier[20](364,128)(362,130)(360,132)
 \qbezier[20](357,135)(355,137)(353,139)
 \qbezier[20](350,142)(348,144)(346,146)
 \qbezier[20](343,149)(341,151)(339,153)
 \qbezier[20](336,156)(334,158)(332,160)
 \qbezier[20](329,163)(327,165)(325,167)
 \qbezier[20](322,170)(320,172)(318,174)
 \qbezier[20](315,177)(313,179)(311,181)
 \qbezier[20](308,184)(306,186)(304,188)
 \qbezier[20](301,191)(299,193)(297,195)
 \qbezier[20](294,198)(292,200)(290,202)
 % Dotted constant-radius curve through (320,86) and (320,134)
 \qbezier[34](287,18)(358,110)(287,202)
 % Clean characteristic segments from I^+ and I^- to (320,86) and (320,134)
 \put(363,129){\line(-1,-1){43}}
 \put(339,153){\line(-1,-1){19}}
 \put(339,67){\line(-1,1){19}}
 \put(363,91){\line(-1,1){43}}
 \put(320,86){\circle*{3.5}}
 \put(320,134){\circle*{3.5}}
 % Labels for the eternal limit panel
 \put(279,110){\makebox(0,0)[r]{$r=0$}}
 \put(344,158){\makebox(0,0)[bl]{$\mathscr I^+\ (M,c_1)$}}
 \put(344,62){\makebox(0,0)[tl]{$\mathscr I^-$}}
 \put(316,136){\makebox(0,0)[r]{\footnotesize $(u_2,r)$}}
 \put(316,84){\makebox(0,0)[r]{\footnotesize $(u_1,r)$}}
\end{picture}
\caption{Left: the truncated triangular region $-4T_n\le u\le 4T_n$ and the selected shaded sub-region $u\in[u_n-T_n^{1/2},u_n+T_n^{1/2}]$. \
Right: under
$u\mapsto u_n+u$ and $n\to\infty$, the shaded subwindow expands to the
eternal neutral limit on $\mathbb R\times(0,\infty)$, where comparing
points $(u_1,r),(u_2,r)$ at fixed radius $r$ (dotted) from
$\mathscr I^+$ forces stationarity.}
\label{fig:dispersion-window}
\end{figure}

We prove \Cref{disp:charged,disp:neutral} by contradiction. Assuming that
for some $L>0$ and $\epsilon_0>0$ a subsequence satisfies
$m_n(u,L)\ge\epsilon_0$ for all $|u|\le T_n$, we reach a contradiction in
four steps (see \Cref{fig:dispersion-window}):

\begin{enumerate}
 \item \emph{Charge estimates (\Cref{disp:subsec-chargeest}).}
 Using the uniform lower bound $1-\mu_n\ge g$, we bound the relative
 charge $Q_n^2/r^2$, the outer-gauge potential $|\mathfrak e_n A_{u,n}|$,
 and the integrated electromagnetic sources on $W_n$ in terms of
 $\vartheta_n^2$, so that all charge contributions vanish as
 $\vartheta_n\to 0$.

 \item \emph{Selection of translation times (\Cref{disp:subsec-selection}).}
 Setting $c_n=\phi_{B,n}(-3T_n)$, we use
 an averaging argument to select times $u_n\in[-T_n/2,T_n/2]$ around which
 both the outgoing flux $\alpha_n(-3T_n,\cdot)-c_n$ and the boundary
 incoming flux $\beta_{B,n}-\phi_{B,n}$ vanish in $L^2_{\mathrm{loc}}$.

 \item \emph{Strong convergence to an eternal neutral limit
 (\Cref{disp:subsec-limitscalarflux}).}
 We translate time by $u_n$ and
 extract a limiting neutral solution on $\mathbb R\times(0,\infty)$ with
 locally uniform convergence of $\Phi_n=\phi_n-c_n$ and strong
 $L^2_{\mathrm{loc}}$ convergence of both scalar fluxes
 $\alpha_n-\phi_n$ and $\beta_n-\phi_n$, while preserving $m(0,L)\ge \epsilon_0>0$.

 \item \emph{Rigidity (\Cref{disp:subsec-rigidity}).}
 Using the limiting integral representations of field equations, we show that $m(u,r)\to M$ and $r\Phi(u,r)\to c_1$ as $r\to\infty$ for
time-independent constants $M,c_1$. A radial
Gr\"onwall inequality comparing different time slices then  forces the
limit solutions to be stationary on $\mathbb R\times(0,\infty)$; together with
$\mu=\f{2m}{r}\le 1$, this yields $m\equiv0$, a contradiction.
\end{enumerate}

\subsection{Charge estimates}\label{disp:subsec-chargeest}

We first bound the electromagnetic error terms across the full truncated
triangular region \eqref{disp:windows} in terms of the dimensionless
coupling parameter $\vartheta_n$.

\begin{lemma}\label{disp:full-window-errors}
Under the same assumptions of \Cref{disp:charged}, in the outer gauge
$A_{u,n}(u,v_B)=0$, we have all $(u,r)\in W_n$ with $r>0$,
\begin{align}
 |\phi_n(u,r)|&\le C_g K_n\sqrt{r_{B,n}^{\max}/r},
   \label{disp:charged-scalar-power}\\
 Q_n^2&\le C_g\mathfrak e_n^2K_n^2 r_{B,n}^{\max}\mu_n r^3,\qquad
 \f{Q_n^2}{r^2}\le C_g\vartheta_n^2\mu_n,
   \label{disp:charged-relative}\\
 |\mathfrak e_n A_{u,n}|&\le \f{C_g\vartheta_n^2}{K_n r_{B,n}^{\max}}, \qquad\quad \text{if }  \vartheta_n\ll_g 1.
   \label{disp:charged-phase}
\end{align}
Moreover, along any
outgoing cone or incoming cone in \eqref{disp:windows} 
parametrized by area radius $r\in[r_1,r_2]\subset(0,r_{B,n}^{\max}]$, it holds
\begin{equation}\label{disp:charged-full-sources}
 \int_{r_1}^{r_2}\left(
   \f{Q_n^2}{r^3(1-\mu_n)}
   +\f{|\mathfrak e_n Q_n\phi_n|}{r(1-\mu_n)}
 \right)\dd r
 \le C_g\vartheta_n^2.
\end{equation}
\end{lemma}

\begin{proof}
For notational simplicity, we suppress the index $n$ and write $R=r_B^{\max}$. Noting that
$m_B(u)\le r_B(u)/2\le R/2$ and $|\phi_B(u)|\le K$ with $K\ge1$,
applying \eqref{eq:radial-oscillation} in \Cref{lem:radial-scalar} 
on $[r, r_B(u)]$ gives
\begin{equation}\label{eq:est-phi}
 |\phi(u,r)|\le |\phi(u, r_B(u))|+|\phi(u, r_B(u))-\phi(u,r)| \le K+\ab(\f{R}{4\pi gr})^{\f12}
                 \le C_gK\ab(\f{R}{r})^{\f12},
\end{equation}
which is \eqref{disp:charged-scalar-power}. Substituting
it into
\eqref{eq:charge-energy} from \Cref{lem:radial-charge} and using $\mu=\f{2m}{r}$ and $1-\mu\ge g$, we obtain
\begin{equation}\label{eq:est-Q}
 Q^2\le Cm\int_0^r \f{s^2|\phi|^2}{1-\mu}\dd s  \le C_g\mathfrak e^2m K^2R\int_0^r s\dd s
      = C_g\mathfrak e^2K^2 R\mu r^3,
\end{equation}
Since $r\le R$ and $\vartheta=|\mathfrak e|RK$, this further yields
\begin{equation*}
    \f{Q^2}{r^2}\le C_g\mathfrak e^2K^2 R^2\mu   \le C_g \vartheta_n^2\mu_n.
\end{equation*}

We turn to establish \eqref{disp:charged-phase}. If  $\vartheta\ll_g 1$ such that 
$Q^2/r^2\le\mu$ in view of \eqref{disp:charged-relative}, by \eqref{eq:outer-speed} in \Cref{lem:outer-gauge-bounds} it holds $0<-\pr_u r\le1$.
Integrating \eqref{eq:A} radially inward from $r_B(u)$ (where $A_u=0$), together with \eqref{eq:est-Q} and the fact that $0\le\mu\le 1$, we deduce
\begin{align*}
 |\mathfrak e A_u(u,r)|
 \le 2|\mathfrak e|\int_r^{r_B(u)}
       \f{|Q|(-\pr_u r)}{s^2(1-\mu)}\dd s
 \le C_g\mathfrak e^2K\sqrt R\int_0^R s^{-\f12}\dd s
 \le \f{C_g\vartheta^2}{KR}.
\end{align*}
Finally, combining \eqref{eq:est-phi} and \eqref{eq:est-Q} with $1-\mu\ge g$, we find
\begin{equation*}
 \f{Q^2}{r^3(1-\mu)}+
       \f{|\mathfrak e Q\phi|}{r(1-\mu)}
 \le C_g\mathfrak e^2K^2R.
\end{equation*}
Since any outgoing or incoming segment in $W_n$ has radial length at most $R$, integrating this bound with respect to
$\mathrm d r$ yields the desired estimate \eqref{disp:charged-full-sources}.
\end{proof}

\subsection{Centered initial data and selection of time interval}\label{disp:subsec-selection}

Applying \eqref{disp:charged-relative} as in \Cref{disp:full-window-errors} and the assumption that $\vartheta_n\to 0$, for all sufficiently large $n$ we have
\begin{equation*}
    0\le\mu_n-\f{Q_n^2}{r^2}\le\mu_n.
\end{equation*}
Incorporating into \eqref{eq:outer-speed} of \Cref{lem:outer-gauge-bounds} and  \eqref{eq:radial-speed}, along with $0\le m_n\le M_*$ and $1-\mu_n\ge g$ gives
\begin{equation}\label{disp:lapse}
 e^{-\f{2M_*}{gr}}\le-\pr_u r_n\le1,\qquad
 0\le\pr_r(-\pr_u r_n)\le \pr_r \log(-\pr_u r_n) \le\f{2M_*}{gr^2}.
\end{equation}
Recall the outer gauge condition $A_{u,n}(u,v_B)=0$ along the outer incoming cone. We set
\begin{equation}\label{disp:centering}
 c_n=\phi_{B,n}(-3T_n),\qquad \Phi_n=\phi_n-c_n,\qquad
 I_n=[-3T_n,3T_n]
\end{equation}
and denote the corresponding sub-region of $W_n$ by
\begin{equation}\label{disp:subwindow}
 \Omega_n:=\bigl\{(u,r)\in W_n: u\in I_n,\ 0<r\le r_{B,n}(u)\bigr\}.
\end{equation}
By the variance identity \eqref{eq:full-row-variance} in \Cref{lem:centered-scalar} and  \eqref{eq:radial-energy} in \Cref{lem:radial-scalar}, the outgoing scalar flux along $u=-3T_n$ obeys
\begin{equation}\label{disp:initial-full-row}
 \int_0^{r_{B,n}(-3T_n)}
    |\alpha_n(-3T_n,r)-c_n|^2\dd r
 =\int_0^{r_{B,n}(-3T_n)}|\alpha_n-\phi_n|^2(-3T_n,r)\dd r
 \le \f{M_*}{2\pi g}.
\end{equation}
Similarly, integrating 
\eqref{eq:outer-flux} from \Cref{lem:outer-gauge-bounds} over $[-4T_n,4T_n]$ yields
\begin{equation}\label{disp:radiation}
 \int_{-4T_n}^{4T_n}|\beta_{B,n}-\phi_{B,n}|^2\dd u
 \le \f{M_*}{2\pi g}.
\end{equation}
Since $r_{B,n}(0)>4T_n$, we have
\begin{equation*}
    r_{B,n}(u)=r_{B,n}(0)-u>T_n \qquad\quad\text{for all } u\in I_n=[-3T_n,3T_n].
\end{equation*}
Applying 
\eqref{eq:outer-scalar-increment} in \Cref{lem:outer-gauge-bounds} between $-3T_n$ and $u\in I_n$, and employing
\eqref{eq:radial-oscillation} from \Cref{lem:radial-scalar}
on $[r,r_{B,n}(u)]$, we derive
\begin{equation}\label{disp:scalar-tail}
 b_n:=\sup_{I_n}|\Phi_{B,n}|\le C_{g,M_*}T_n^{-1/2},\qquad
 |\Phi_n(u,r)|\le b_n+\ab(\f{M_*}{2\pi gr})^{\f12}\quad \text{for all }  (u,r)\in\Omega_n.
\end{equation}

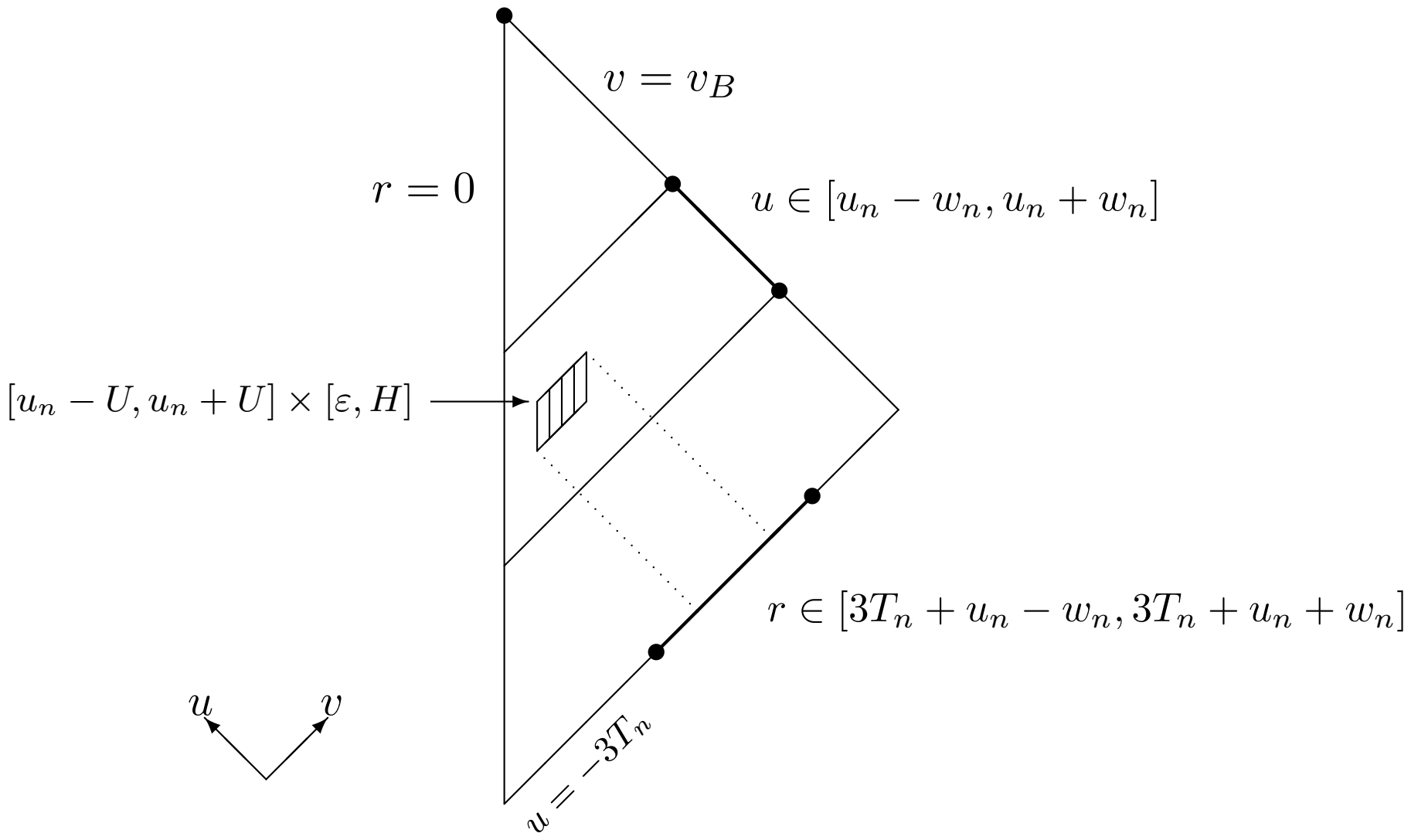
\begin{figure}[htb]
\centering
\begin{picture}(350,224)
 % Vertical regular center axis r = 0 (from (110,16) to top vertex (110,208))
 \put(110,16){\line(0,1){192}}
 % Initial cone u = -3T_n (from (110,16) to (206,112))
 \put(110,16){\line(1,1){96}}
 % Outer incoming boundary v = v_B (from (206,112) up-left to (110,208))
 \put(206,112){\line(-1,1){96}}
 % Outgoing cones u = u_n - w_n and u = u_n + w_n
 \put(110,74){\line(1,1){67}}
 \put(110,126){\line(1,1){41}}
 % Shaded compact region [u_n-U, u_n+U] x [\varepsilon, H] near r = 0
 \put(118,102){\line(0,1){12}}
 \put(130,114){\line(0,1){12}}
 \put(118,102){\line(1,1){12}}
 \put(118,114){\line(1,1){12}}
 \put(121,105){\line(0,1){12}}
 \put(124,108){\line(0,1){12}}
 \put(127,111){\line(0,1){12}}
 % Dotted backward incoming rays from the compact region to u = -3T_n
 \qbezier[22](118,102)(137.5,82.5)(157,63)
 \qbezier[26](130,126)(152.5,103.5)(175,81)
 % Bold quiet intervals on v = v_B and u = -3T_n
 {\thicklines
  \put(177,141){\line(-1,1){26}}
  \put(147,53){\line(1,1){38}}
 }
 % Endpoints of the two bold intervals and top vertex
 \put(110,208){\circle*{3.5}}
 \put(177,141){\circle*{3.5}}
 \put(151,167){\circle*{3.5}}
 \put(147,53){\circle*{3.5}}
 \put(185,91){\circle*{3.5}}
 % Pointer arrow and label for [u_n-U, u_n+U] x [\varepsilon, H]
 \put(92,114){\vector(1,0){24}}
 \put(88,114){\makebox(0,0)[r]{\footnotesize $[u_n-U,u_n+U]\times[\varepsilon,H]$}}
 % Labels
 \put(103,166){\makebox(0,0)[r]{$r=0$}}
 \put(134,188){\makebox(0,0)[bl]{$v=v_B$}}
 \put(170,158){\makebox(0,0)[bl]{\small $u\in[u_n-w_n,u_n+w_n]$}}
 \put(174,68){\makebox(0,0)[tl]{\small $r\in[3T_n+u_n-w_n,3T_n+u_n+w_n]$}}
 \put(130,24){\makebox(0,0){\rotatebox{45}{\footnotesize $u=-3T_n$}}}
 % Null coordinate compass (bottom-left)
 \put(52,22){\vector(-1,1){15}}
 \put(52,22){\vector(1,1){15}}
 \put(36,40){\makebox(0,0){$u$}}
 \put(68,40){\makebox(0,0){$v$}}
\end{picture}
\caption{Selection of translation times $u_n$.
%Both the boundary flux $\beta_{B,n}-\phi_{B,n}$ on the bold segment of $v=v_B$ and the initial datum $p_n$ on the bold segment of $u=-3T_n$ have $L^2$ norm $O(T_n^{-1/4})$, and all incoming rays through a compact region $[u_n-U,u_n+U]\times[\varepsilon,H]$ (shaded) trace back into the bold initial interval for large $n$.
}
\label{fig:quiet-selection}
\end{figure}

According to \eqref{disp:lapse}, $-\pr_u r$ is close to $1$ at large radius. Consequently, we can select the desired translation times $u_n$ with the assistance of \eqref{disp:initial-full-row} and \eqref{disp:scalar-tail}.
\begin{lemma}\label{disp:quiet-window}
Set $w_n=\sqrt{T_n}$ and define
\begin{equation}\label{disp:p-L2}
p_n(s)=
 \begin{cases}
  \alpha_n(-3T_n,s)-c_n, & s\in[0,r_{B,n}(-3T_n)],\\
  0, & s\notin[0,r_{B,n}(-3T_n)].
 \end{cases}
\end{equation}
Then there exist translation times $u_n\in[-T_n/2,T_n/2]$ such that
\begin{equation}\label{disp:joint-selection}
 \int_{-w_n}^{w_n}|p_n(3T_n+u_n+s)|^2\dd s
 +\int_{-w_n}^{w_n}
     |(\beta_{B,n}-\phi_{B,n})(u_n+s)|^2\dd s
 \le C_{g,M_*}T_n^{-1/2}.
\end{equation}
Moreover, for every fixed $U>0$ and $0<\varepsilon<H<\infty$, all
incoming rays passing through $[u_n-U,u_n+U]\times[\varepsilon,H]$
intersect the initial cone $u=-3T_n$ at radii in
$[3T_n+u_n-w_n,3T_n+u_n+w_n]\subset(0,r_{B,n}(-3T_n))$ for all
sufficiently large $n$. See \Cref{fig:quiet-selection} as below.
\end{lemma}

\begin{proof}
For all $\tau\in[-T_n/2,T_n/2],\ s\in[-w_n,w_n]$ with $w_n=\sqrt{T_n}\le T_n/2$,
we have $\tau+s\in[-4T_n,4T_n]$. Integrating the LHS of
\eqref{disp:joint-selection} over $\tau\in[-T_n/2,T_n/2]$ and applying
Fubini's theorem, together with \eqref{disp:initial-full-row} and
\eqref{disp:radiation} we derive
\begin{align*}
 &\f1{T_n}\int_{-T_n/2}^{T_n/2}\int_{-w_n}^{w_n}
   \Bigl(|p_n(3T_n+\tau+s)|^2
         +|(\beta_{B,n}-\phi_{B,n})(\tau+s)|^2\Bigr)\dd s\dd\tau\\
 &\quad\le\f{2w_n}{T_n}\left(
   \int_0^{r_{B,n}(-3T_n)}|p_n(r)|^2\dd r
   +\int_{-4T_n}^{4T_n}|(\beta_{B,n}-\phi_{B,n})(u)|^2\dd u
 \right)
 \le\f{2M_*}{\pi g}T_n^{-1/2}.
\end{align*}
Hence, in view of mean value theorem, there exists $u_n\in[-T_n/2,T_n/2]$ satisfying
\eqref{disp:joint-selection}.

Next, fix $(u,r)\in[u_n-U,u_n+U]\times[\varepsilon,H]$ and let
$(t, r_n(t))$ denote the incoming characteristic passing through $(u,r)$,
which satisfies
\begin{equation*}
 \f{\mathrm d r_n}{\mathrm d t}(t)=(\pr_u r_n)(t,r_n(t))<0,
 \qquad r_n(u)=r,\qquad r_0:=r_n(-3T_n).
\end{equation*}
Parametrizing this incoming segment by its area radius $s=r_n(t)\in[r,r_0]$ with
 $t=t_n(s)$, we have
\begin{equation*}
 \f{\mathrm d t_n}{\mathrm d s}(s)
 =-\f1{(-\pr_u r_n)(t_n(s),s)},
 \qquad t_n(r)=u,\qquad t_n(r_0)=-3T_n.
\end{equation*}
Integrating on $s\in[r,r_0]$ and using $0<-\pr_u r_n\le1$ from
\eqref{disp:lapse} gives
\begin{equation*}
 u+3T_n=\int_r^{r_0}\f{\dd s}{(-\pr_u r_n)(t_n(s),s)}\ge r_0-r
 \quad\implies\quad
 \varepsilon\le r\le r_0\le r+u+3T_n\le 4T_n+U+H.
\end{equation*}
Furthermore, employing $(-\pr_u r_n)^{-1}\le e^{2M_*/(gs)}$ from \eqref{disp:lapse}, we
estimate
\begin{align*}
 0\le (u+3T_n)-(r_0-r)
 &=\int_r^{r_0}\left(\f1{(-\pr_u r_n)(t_n(s),s)}-1\right)\dd s\\
 &\le\int_\varepsilon^{4T_n+U+H}\bigl(e^{2M_*/(gs)}-1\bigr)\dd s\\
 &\le C_{\varepsilon,g,M_*}\int_\varepsilon^{4T_n+U+H}\f{\dd s}{s}
 \le C_{\varepsilon,H,U,g,M_*}\log(1+T_n).
\end{align*}
Here we utilize $e^x-1\le C_\varepsilon x$ when $0\le x\le \f{2M_*}{g\varepsilon}$.

This along with $|u-u_n|\le U$ and $r\in[\varepsilon,H]$ yields
\begin{equation*}%\label{disp:initial-radius}
 |r_0-(3T_n+u_n)|
 \le |(r_0-r)-(u+3T_n)|+|u-u_n|+r
 \le C_{\varepsilon,H,U,g,M_*}\log(1+T_n).
\end{equation*}
Notice that from $T_n\to\infty$ we have for
$n$ large enough,
\begin{equation*}
    \log(1+T_n)\ll w_n=\sqrt{T_n}, \qquad 3T_n+u_n+w_n\le \tfrac72 T_n+\sqrt{T_n}<7T_n<r_{B,n}(-3T_n).
\end{equation*}
Therefore, we conclude
\begin{equation*}
 r_0\in[3T_n+u_n-w_n,3T_n+u_n+w_n]\subset\bigl(0,r_{B,n}(-3T_n)\bigr)
\end{equation*}
for all sufficiently large $n$. This completes the proof.
\end{proof}

\subsection{Strong limits of the scalar fluxes}\label{disp:subsec-limitscalarflux}

Let $u_n\in[-T_n/2,T_n/2]$ be the translation times selected in
\Cref{disp:quiet-window}. We shift the time coordinate by
$u\mapsto u_n+u$ and henceforth denote the translated time again by $u$
(retaining the previous notation for the translated fields and domains).
In these translated coordinates, the initial outgoing cone is located at
\begin{equation*}
 t_{\mathrm{in},n}:=-3T_n-u_n\le-\tfrac52 T_n\longrightarrow-\infty,
\end{equation*}
and the translated interval $I_n-u_n=[-3T_n-u_n,3T_n-u_n]$ contains
$[-5T_n/2,5T_n/2]$. Since $r_{B,n}(u)>T_n$ for all $u\in I_n-u_n$, the
sub-domain $\Omega_n$ in \eqref{disp:subwindow} takes the translated form
\begin{equation}\label{disp:translated-domain}
 \Omega_n=\bigl\{(u,r): u\in I_n-u_n,\ 0<r\le r_{B,n}(u)\bigr\}
 \supset[-5T_n/2,5T_n/2]\times(0,T_n].
\end{equation}
In particular, $\Omega_n$ contains every compact subset of
$\mathbb R\times(0,\infty)$ for all sufficiently large $n$, while the
 bound \eqref{disp:scalar-tail} holds throughout $\Omega_n$.

Moreover, by \eqref{disp:joint-selection}, the translated scalar fluxes along $u=t_{\mathrm{in},n}$ and $v=v_B$
 satisfy
\begin{equation}\label{disp:translated-boundary-flux}
 \int_{-w_n}^{w_n}|p_n(-t_{\mathrm{in},n}+s)|^2\dd s
 +\int_{-w_n}^{w_n}|(\beta_{B,n}-\phi_{B,n})(u)|^2\dd u
 \le C_{g,M_*}T_n^{-1/2}\longrightarrow0.
\end{equation}

We first extract a subsequence along which $\Phi_n=\phi_n-c_n$, $m_n$, and
$-\pr_u r_n$ converge on $\mathbb R\times(0,\infty)$.

\begin{lemma}\label{disp:precompact}
Along a subsequence of the translated quantities, for every
$0<\varepsilon<H<\infty$ one has
\begin{align}
 \Phi_n&\longrightarrow\Phi
   &&\text{locally uniformly on }\mathbb R\times(0,\infty),
   \label{disp:phi-convergence}\\
 m_n&\longrightarrow m
   &&\text{in }L^1_{\mathrm{loc}}\bigl(\mathbb R\times(0,\infty)\bigr).
   \label{disp:mass-L1-convergence}
\end{align}
Setting $\mu=2m/r$, the limiting quantities satisfy the bounds
\begin{equation}\label{disp:limit-pointwise-bounds}
 0\le m\le M_*,\qquad
 1-\mu\ge g,\qquad
 |\Phi(u,r)|\le\ab(\f{M_*}{2\pi gr})^{\f12}.
\end{equation}
Furthermore, defining the limiting incoming radius speed by
\begin{equation}\label{disp:limit-speed-def}
 (-\pr_u r)(u,r)
 :=\exp\left[-\int_r^\infty\f{\mu(u,s)}{s(1-\mu(u,s))}\dd s\right],
\end{equation}
we have
\begin{align}
 -\pr_u r_n&\longrightarrow-\pr_u r
   &&\text{in }L^1_{\mathrm{loc}}\bigl(\mathbb R;C([\varepsilon,H])\bigr),
   \label{disp:h-L1C-convergence}\\
 \pr_r(-\pr_u r_n)&\longrightarrow
   \pr_r(-\pr_u r)=\f{(-\pr_u r)\mu}{r(1-\mu)}
   &&\text{in }L^1_{\mathrm{loc}}\bigl(\mathbb R\times(0,\infty)\bigr).
   \label{disp:drh-L1-convergence}
\end{align}
And they obey the estimates
\begin{equation}\label{eq:bound-prur}
    e^{-\f{2M_*}{gr}}\le-\pr_u r\le1,\qquad
 0\le\pr_r(-\pr_u r)\le \pr_r \log(-\pr_u r) \le\f{2M_*}{gr^2}.
\end{equation}
\end{lemma}
\begin{proof}
Fix a compact rectangle
$\mathcal K=[-U,U]\times[\varepsilon,H]\subset\mathbb R\times(0,\infty)$,
and choose $n$ large enough so that $\mathcal K\subset\Omega_n$.
First, we establish uniform equicontinuity of $\Phi_n$ on $\mathcal K$. Fix any two points $(u_1, r_1), (u_2, r_2)\in \mathcal K$ with $u_1\le u_2$.
From
\eqref{eq:radial-oscillation} in \Cref{lem:radial-scalar} we deduce
\begin{equation}\label{disp:Phi-radial-Holder}
 |\Phi_n(u,r_2)-\Phi_n(u,r_1)|
 \le\sqrt{\f{M_*}{2\pi g}}\left|\f1{r_1}-\f1{r_2}\right|^{1/2}
 \le C_{\varepsilon,g,M_*}|r_2-r_1|^{\f12}, \qquad u\in I_n-u_n.
\end{equation}
Parametrize the incoming characteristic passing through $(u_i, r_i)$ by $(u, r_{n,i}(u))$. Then we have
\begin{equation*}
    \f{\mathrm d r_{n,i}}{\mathrm d u}(u)=(\pr_u r_n)(u,r_{n,i}(u))<0,
 \qquad r_{n,i}(u_i)=r_i,\qquad i=1,2.
\end{equation*}
Integrating
 \eqref{eq:mass-u} along incoming direction and using $0\le m_n\le M_*$,
 $1-\mu_n\ge g$ yield
\begin{equation*}
 \int_{u_1}^{u_2}(-\pr_u r_n)|\beta_n-\phi_n|^2(u, r_{n,2}(u))\dd u
 \le\f{M_*}{2\pi g}.
\end{equation*}
Since $D_u\phi_n=\f{\pr_u r_n}{r}(\beta_n-\phi_n)$ by \eqref{eq:alpha}
and $0<-\pr_u r_n\le1$, the Cauchy--Schwarz inequality gives\footnote{Here and below, for simplicity, we omit $(u, r_{n,2}(u))$ in the integral.}
\begin{align}
 \int_{u_1}^{u_2}|D_u\phi_n|\dd u
 &\le\f1\varepsilon
    \left(\int_{u_1}^{u_2}(-\pr_u r_n)\dd u\right)^{1/2}
    \left(\int_{u_1}^{u_2}(-\pr_u r_n)|\beta_n-\phi_n|^2\dd u\right)^{1/2}\notag\\
 &\le C_{\varepsilon,g,M_*}|u_2-u_1|^{\f12}. \label{eq:est-int-Duphi}
\end{align}
Observe from \eqref{disp:scalar-tail} that
\begin{equation*}
    |\phi_n|\le|c_n|+|\Phi_n|\le K_n+C_{\varepsilon,g,M_*} \qquad \text{on } \mathcal K.
\end{equation*}
Combining with
 \eqref{disp:charged-phase} in \Cref{disp:full-window-errors}, we obtain
\begin{equation}\label{eq:est-int-eAuphi}
 \int_{u_1}^{u_2}|\mathfrak e_n A_{u,n}\phi_n|\dd u
 \le C_{\varepsilon,g,M_*}\f{\vartheta_n^2}{r_{B,n}^{\max}}|u_2-u_1|\le C_{\varepsilon,g,M_*} |u_2-u_1|.
\end{equation}
 Plugging \eqref{eq:est-int-Duphi} and \eqref{eq:est-int-eAuphi} into  $\pr_u\Phi_n=\pr_u\phi_n=D_u\phi_n-\ii\mathfrak e_n A_{u,n}\phi_n$ and integrating along $(u,r_1(u))$, we hence derive
\begin{equation}\label{disp:Phi-u-Holder}
 |\Phi_n(u_1,r_{n,2}(u_1))-\Phi_n(u_2,r_2)|
 \le C_{\varepsilon,g,M_*} \ab(|u_2-u_1|+|u_2-u_1|^{\f12})
\end{equation}
Together with \eqref{disp:Phi-radial-Holder}, this implies
\begin{equation}\label{eq:Phi-equicont}
    \begin{aligned}
      |\Phi_n(u_1,r_1)-\Phi_n(u_2,r_2)|&\le   |\Phi_n(u_1,r_1)-\Phi_n(u_1,r_{n,2}(u_1))|+|\Phi_n(u_1,r_{n,2}(u_1))-\Phi_n(u_2,r_2)|\\
      &\le C_{\varepsilon,g,M_*}\ab(|u_2-u_1|+|u_2-u_1|^{\f12}+|r_{n,2}(u_1)-r_2|^{\f12}+|r_2-r_1|^{\f12})\\
      &\le C_{\varepsilon,g,M_*}\ab(|u_2-u_1|+|u_2-u_1|^{\f12}+|r_2-r_1|^{\f12}),
    \end{aligned}
\end{equation}
where we employ $0<-\pr_u r_n\le 1$ to estimate
\begin{equation*}
  |r_{n,2}(u_1)-r_1|=|r_{n,2}(u_1)-r_{n,2}(u_2)|\le \int_{u_1}^{u_2}(-\pr_u r_n)(u, r_{n,2}(u)) \dd u \le C|u_2-u_1|.  
\end{equation*}

Therefore, \eqref{disp:scalar-tail} and \eqref{eq:Phi-equicont} shows that $\{\Phi_n\}$ is uniformly
bounded and equicontinuous on $\mathcal K$. By the Arzel\`a--Ascoli
theorem and a diagonal extraction, we obtain \eqref{disp:phi-convergence},
and passing to the limit in \eqref{disp:scalar-tail} with $b_n=O_{g,M_*}(T_n^{-1/2})\to0$ gives
the scalar bound in \eqref{disp:limit-pointwise-bounds} as stated.
\vspace{2mm}
 
Next, we establish $BV$ precompactness of $m_n$ on $\mathcal K$. In $(u,r)$ coordinates, outgoing and incoming
mass monotonicity read
\begin{equation*}
 \pr_r m_n\ge0,\qquad
 \pr_u m_n=\left.\pr_u m_n\right|_r-(-\pr_u r_n)\pr_r m_n\le0.
\end{equation*}
Since $0<-\pr_u r_n\le1$, these imply
\begin{equation*}
 \left|\left.\pr_u m_n\right|_r\right|
 \le (-\pr_u r_n)\pr_r m_n-\left.\pr_u m_n\right|_r
   +(-\pr_u r_n)\pr_r m_n
 \le -\left.\pr_u m_n\right|_r+2\pr_r m_n.
\end{equation*}
Integrating over $\mathcal K=[-U,U]\times[\varepsilon,H]$ and using
$0\le m_n\le M_*$, we infer
\begin{align*}
 \int_{-U}^U\int_\varepsilon^H\pr_r m_n\dd r\dd u
 &\le 2UM_*,\\
 \int_{-U}^U\int_\varepsilon^H
   \left|\left.\pr_u m_n\right|_r\right|\dd r\dd u
 &\le\int_\varepsilon^H\bigl(m_n(-U,r)-m_n(U,r)\bigr)\dd r
    +2\int_{-U}^U\int_\varepsilon^H\pr_r m_n\dd r\dd u
 \le M_*(H-\varepsilon)+4UM_*.
\end{align*}
By the compact embedding of $BV(\mathcal K)$ into $L^1(\mathcal K)$ and a
diagonal extraction, we obtain a further subsequence satisfying
\eqref{disp:mass-L1-convergence} and the bounds for $m$ and $1-\mu$ in
\eqref{disp:limit-pointwise-bounds}.
\vspace{2mm}

Finally, to prove \eqref{disp:h-L1C-convergence}--\eqref{disp:drh-L1-convergence},
we write \eqref{eq:outer-speed}, \eqref{disp:limit-speed-def}  from \Cref{lem:outer-gauge-bounds,disp:precompact} as
$-\pr_u r_n=e^{-I_n}$ and $-\pr_u r=e^{-I}$, where
\begin{equation*}
 I_n(u,r):=\int_r^{r_{B,n}(u)}
   \f{\mu_n(u,s)-Q_n(u,s)^2/s^2}{s(1-\mu_n(u,s))}\dd s,
 \qquad
 I(u,r):=\int_r^\infty\f{\mu(u,s)}{s(1-\mu(u,s))}\dd s.
\end{equation*}
For any cutoff radius $H_1>H$ and $r\in[\varepsilon,H]$, splitting the
integrals at $s=H_1$ and using \eqref{disp:charged-full-sources} in \Cref{disp:full-window-errors} together
with $\f{\mu_n}{1-\mu_n}\le \f{2M_*}{gs}$, we obtain
\begin{equation}\label{disp:In-I-split}
 \sup_{r\in[\varepsilon,H]}|I_n(u,r)-I(u,r)|
 \le\int_\varepsilon^{H_1}
      \left|\f{\mu_n(u,s)}{1-\mu_n(u,s)}
            -\f{\mu(u,s)}{1-\mu(u,s)}\right|\f{\dd s}{s}
    +C_g\vartheta_n^2+\f{4M_*}{gH_1}.
\end{equation}
Since $1-\mu_n\ge g$ and $1-\mu\ge g$, we have for all $s\ge\varepsilon$,
\begin{equation*}
 \f1s\left|\f{\mu_n(u,s)}{1-\mu_n(u,s)}
              -\f{\mu(u,s)}{1-\mu(u,s)}\right|
 =\f{|\mu_n(u,s)-\mu(u,s)|}{s(1-\mu_n(u,s))(1-\mu(u,s))}
 \le\f{2}{g^2\varepsilon^2}|m_n(u,s)-m(u,s)|.
\end{equation*}
Substituting this into \eqref{disp:In-I-split} and integrating over
$u\in[-U,U]$ gives
\begin{align}
 &\int_{-U}^U\sup_{r\in[\varepsilon,H]}
   \bigl|(-\pr_u r_n)(u,r)-(-\pr_u r)(u,r)\bigr|\dd u \notag \\
 \le{}&\int_{-U}^U\sup_{r\in[\varepsilon,H]}|I_n(u,r)-I(u,r)|\dd u \notag\\
 \le{}& C_{g,\varepsilon}
      \|m_n-m\|_{L^1([-U,U]\times[\varepsilon,H_1])}
    +2U\left(C_g\vartheta_n^2+\f{4M_*}{gH_1}\right), \label{eq:est-prurn1}
\end{align}
where in the first inequality we utilize $|e^{-x}-e^{-y}|\le|x-y|$ for $x,y\ge0$.
Letting $n\to\infty$ at fixed $H_1$ via \eqref{disp:mass-L1-convergence}
and then sending $H_1\to\infty$, we establish \eqref{disp:h-L1C-convergence}.

Moreover, by \eqref{eq:radial-speed} and \eqref{disp:charged-relative} of \Cref{disp:full-window-errors},
\begin{equation*}
 \pr_r(-\pr_u r_n)
 =\f{(-\pr_u r_n)\mu_n}{r(1-\mu_n)}
  -\f{(-\pr_u r_n)Q_n^2}{r^3(1-\mu_n)},
 \qquad
 \sup_{\mathcal K}\f{(-\pr_u r_n)Q_n^2}{r^3(1-\mu_n)}
 \le\f{C_g\vartheta_n^2}{\varepsilon}\longrightarrow0.
\end{equation*}
Combining this with \eqref{disp:mass-L1-convergence} and
\eqref{disp:h-L1C-convergence} then yields \eqref{disp:drh-L1-convergence}. The bounds in \eqref{eq:bound-prur} directly follow from \eqref{disp:limit-pointwise-bounds} and \eqref{disp:limit-speed-def}.
\end{proof}

We next establish strong $L^2_{\mathrm{loc}}$ convergence of the scalar
fluxes for the subsequence obtained in \Cref{disp:precompact}.

\begin{lemma}\label{disp:flux-convergence}
Along the subsequence obtained in \Cref{disp:precompact}, there exist
$\alpha,\beta\in L^2_{\mathrm{loc}}(\mathbb R\times(0,\infty))$ such that
for every $0<\varepsilon<H<\infty$,
\begin{align}
 \alpha_n-c_n&\longrightarrow\alpha &&\text{in }
        L^2_{\mathrm{loc}}\bigl(\mathbb R\times(0,\infty)\bigr),
        \label{disp:strong-outgoing}\\
 \beta_n-\phi_n&\longrightarrow\beta-\Phi &&\text{in }L^2_{\mathrm{loc}}
               \bigl(\mathbb R;C([\varepsilon,H])\bigr).
       \label{disp:incoming-convergence}
\end{align}
Moreover, the limiting fluxes satisfy the integral representations
\begin{align}
 (\beta-\Phi)(u,r)
   &=-\Phi(u,r)-\f{1}{(-\pr_u r)(u,r)}
          \int_r^\infty \pr_s(-\pr_u r)(u,s)\,\Phi(u,s)\dd s,
      \label{disp:strong-incoming}\\
 \alpha(u,r)
   &=-\int_r^\infty
       \exp\left[\int_r^s
         \f{\mu(u(\rho),\rho)}{\rho(1-\mu(u(\rho),\rho))}\dd\rho\right]
       \f{\mu(u(s),s)}{s(1-\mu(u(s),s))}\Phi(u(s),s)\dd s
      \label{disp:zero-seed}
\end{align}
almost everywhere on $\mathbb R\times(0,\infty)$, where $u(s)$ in
\eqref{disp:zero-seed} denotes the time at which the limiting incoming
characteristic through $(u,r)$ (solving
$\mathrm d r/\mathrm d u=\pr_u r(u,r)$) reaches radius $s$.
\end{lemma}
\begin{proof}
Fix a compact rectangle
$\mathcal K=[-U,U]\times[\varepsilon,H]\subset\mathbb R\times(0,\infty)$.

\smallskip
\textit{Strong convergence of the incoming scalar flux.}
In $(u,r)$ coordinates, using \eqref{eq:alpha} and
\eqref{eq:radial-scalar}, the incoming scalar transport equation
\eqref{eq:ordered-in} takes the form
\begin{equation*}
 \pr_r\bigl[(-\pr_u r_n)(\beta_n-\phi_n)\bigr]
 =-(-\pr_u r_n)\pr_r\Phi_n
  +\ii\mathfrak e_n\f{(-\pr_u r_n)Q_n\phi_n}{r(1-\mu_n)}.
\end{equation*}
Integrating it from $r$ to $r_{B,n}(u)$ (where
$-\pr_u r_n=1$),  along with integration
by parts yields, for each fixed $u\in[-U,U]$,
\begin{align}
 (-\pr_u r_n)(\beta_n-\phi_n)(u,r)
   &=(\beta_{B,n}-\phi_{B,n})(u)+\Phi_{B,n}(u)
      -(-\pr_u r_n)(u,r)\Phi_n(u,r)\notag\\
   &\quad-\int_r^{r_{B,n}(u)}\pr_s(-\pr_u r_n)(u,s)\Phi_n(u,s)\dd s
      -\ii\mathfrak e_n\int_r^{r_{B,n}(u)}
            \f{(-\pr_u r_n)Q_n\phi_n}{s(1-\mu_n)}(u,s)\dd s.
      \label{disp:incoming-ibp}
\end{align}
On the right-hand side of \eqref{disp:incoming-ibp}, by virtue of \eqref{disp:charged-full-sources} n \Cref{disp:full-window-errors}, \eqref{disp:scalar-tail} and \eqref{disp:translated-boundary-flux}, together with $0<-\pr_u r_n\le 1$, we first have
\begin{align*}
    &\|(\beta_{B,n}-\phi_{B,n})(\c)\|_{L^2([-U,U])}\longrightarrow 0, \qquad \sup_{[-U,U]}|\Phi_{B,n}|\le b_n\longrightarrow0, \\
    &|\mathfrak e_n|\int_r^{r_{B,n}(u)} 
            \f{(-\pr_u r_n)|Q_n\phi_n|}{s(1-\mu_n)}(u,s)\dd s \le C_g\vartheta_n^2 \longrightarrow 0.
\end{align*}
For the remaining radial integral in \eqref{disp:incoming-ibp}, combining
\eqref{disp:lapse} and \eqref{disp:scalar-tail}, we bound its tail over
$[H_1,r_{B,n}(u)]$ for any $H_1\ge \varepsilon$ via
\begin{equation}\label{disp:ibp-tail}
 \int_{H_1}^{r_{B,n}(u)}\bigl|\pr_s(-\pr_u r_n)(u,s)\Phi_n(u,s)\bigr|\dd s
 \le\f{2M_*}{g}\int_{H_1}^\infty
      \ab(b_n+\ab(\f{M_*}{2\pi gs})^{\f12})\f{\dd s}{s^2}
 \le C_g\bigl(M_* b_n H_1^{-1}+M_*^{\f32}H_1^{-\f32}\bigr).
\end{equation}
Taking $n\to\infty$ and applying \Cref{disp:precompact}  give
\begin{equation}\label{disp:ibp-tail-limit}
 \int_{H_1}^{\infty}\bigl|\pr_s(-\pr_u r)(u,s)\Phi(u,s)\bigr|\dd s
 \le C_gM_*^{\f32}H_1^{-\f32}.
\end{equation}
Hence, splitting the integral at $s=H_1$ with $H_1\ge H$, using \eqref{disp:ibp-tail} and \eqref{disp:ibp-tail-limit}, for all $u\in[-U,U]$ we obtain
\begin{align*}
 &\sup_{r\in[\varepsilon,H]}
   \left|\int_r^{r_{B,n}(u)}\pr_s(-\pr_u r_n)(u,s)\Phi_n(u,s)\dd s
         -\int_r^\infty\pr_s(-\pr_u r)(u,s)\Phi(u,s)\dd s\right|\\
 &\quad\le\int_\varepsilon^{H_1}
   \bigl|\pr_s(-\pr_u r_n)\Phi_n-\pr_s(-\pr_u r)\Phi\bigr|(u,s)\dd s
   +C_g\bigl(M_* b_n H_1^{-1}+M_*^{3/2}H_1^{-3/2}\bigr).
\end{align*}
By \eqref{disp:phi-convergence} and \eqref{disp:drh-L1-convergence} from \Cref{disp:precompact},
$\pr_s(-\pr_u r_n)\Phi_n\to\pr_s(-\pr_u r)\Phi$ in
$L^1([-U,U]\times[\varepsilon,H_1])$. Integrating the above inequality
over $u\in[-U,U]$, letting $n\to\infty$ at fixed $H_1$, and then sending
$H_1\to\infty$ shows that
\begin{equation*}
 \int_r^{r_{B,n}(u)}\pr_s(-\pr_u r_n)(u,s)\Phi_n(u,s)\dd s
 \longrightarrow\int_r^\infty\pr_s(-\pr_u r)(u,s)\Phi(u,s)\dd s
 \qquad\text{in }L^1\bigl([-U,U];C([\varepsilon,H])\bigr).
\end{equation*}
As these integrals are uniformly bounded on $\mathcal K$ by
\eqref{disp:ibp-tail} with $H_1=\varepsilon$, the above convergence also holds
in $L^2([-U,U];C([\varepsilon,H]))$. 

Finally, dividing
\eqref{disp:incoming-ibp} by $-\pr_u r_n\ge e^{-\f{2M_*}{g\varepsilon}}$
and using \Cref{disp:precompact}
(also upgraded to $L^2_u C_r$ due to the uniform bound $0<-\pr_u r_n\le1$),
we obtain \eqref{disp:incoming-convergence} and
\eqref{disp:strong-incoming}.
\vspace{2mm}

\smallskip
\textit{Strong convergence of the outgoing scalar flux.}
With $\phi_n=\Phi_n+c_n$, we rewrite \eqref{eq:alpha-transport} as
\begin{align}
 \pr_u(\alpha_n-c_n)
   &=\bigl[\pr_r(-\pr_u r_n)-\ii\mathfrak e_n A_{u,n}\bigr]
          (\alpha_n-c_n)-\pr_r(-\pr_u r_n)\,\Phi_n
          \notag\\
   &\quad-\ii\mathfrak e_n A_{u,n}c_n
       +\ii\mathfrak e_n
          \f{(-\pr_u r_n)Q_n\phi_n}{r(1-\mu_n)}.
 \label{disp:charged-transport-centered}
\end{align}
For any $(u,r)\in\mathcal K$, we let $t\mapsto r_n(t;u,r)$ be the incoming
characteristic through $(u,r)$, which solves
\begin{equation*}
    \pr_t r_n(t;u,r)=(\pr_u r_n)(t,r_n(t;u,r)), \qquad r_n(u;u,r)=r.
\end{equation*}
Also denote the associated integrating factor by
\begin{equation*}
 U_n(u,t;u,r)
 :=\exp\left(\int_t^u
     \bigl[\pr_r(-\pr_u r_n)-\ii\mathfrak e_n A_{u,n}\bigr]
     (\tau,r_n(\tau;u,r))\dd\tau\right).
\end{equation*}
 Integrating \eqref{disp:charged-transport-centered}
from the outgoing cone $t=t_{\mathrm{in},n}$ to $t=u$ gives
\begin{equation}\label{disp:alpha-duhamel}
 (\alpha_n-c_n)(u,r)
 =U_n(u,t_{\mathrm{in},n};u,r)
     p_n\bigl(r_n(t_{\mathrm{in},n};u,r)\bigr)
     +\mathcal S_n(u,r)+\mathcal E_n(u,r),
\end{equation}
where
\begin{align}
 \mathcal S_n(u,r)
 &:=-\int_{t_{\mathrm{in},n}}^u
    U_n(u,t;u,r)
    \bigl[\pr_r(-\pr_u r_n)\,\Phi_n\bigr]\bigl(t,r_n(t;u,r)\bigr)\dd t, \label{disp:transport-source-integral}\\ 
  \mathcal E_n(u,r)&:= \int_{t_{\mathrm{in},n}}^u
    U_n(u,t;u,r)
    \ab[-\ii\mathfrak e_n A_{u,n}c_n
       +\ii\mathfrak e_n
          \f{(-\pr_u r_n)Q_n\phi_n}{r(1-\mu_n)}]\bigl(t,r_n(t;u,r)\bigr)\dd t. \notag
\end{align}

Differentiating 
$\pr_t r_n=\pr_u r_n$ with respect to  $r$
at fixed $u$ gives the radial Jacobian
\begin{equation}\label{disp:flow-jacobian}
 J_n(t;u,r):=\pr_r r_n(t;u,r)
 =\exp\left(\int_t^u
       \pr_r(-\pr_u r_n)\bigl(\tau,r_n(\tau;u,r)\bigr)\dd\tau\right).
\end{equation}
Changing variables via
 $s=r_n(\tau;u,r)\ge\varepsilon$ and
\eqref{disp:lapse} then yield
\begin{equation}\label{disp:Un-bound}
 1\le |U_n(u,t;u,r)|=J_n(t;u,r)
 \le \exp\left(\int_\varepsilon^\infty
                  \f{2M_*}{gs^2}\dd s\right)
 =e^{\f{2M_*}{g\varepsilon}}.
\end{equation}
Combining \eqref{disp:Un-bound} with \eqref{disp:charged-phase},
\eqref{disp:charged-full-sources} of \Cref{disp:full-window-errors}, $|c_n|\le K_n$, and
$u-t_{\mathrm{in},n}\le r_{B,n}^{\max}$, we obtain
\begin{equation}\label{disp:phase-vanish}
 \sup_{\mathcal K}|\mathcal E_n|
\le C_{\varepsilon,g,M_*}\vartheta_n^2\longrightarrow0,
 \qquad
 \sup_{(u,r)\in\mathcal K,\,t\in[t_{\mathrm{in},n},u]}
  \left|\int_t^u\mathfrak e_n A_{u,n}\bigl(\tau,r_n(\tau;u,r)\bigr)\dd\tau\right|
 \le C_g\vartheta_n^2\longrightarrow0.
 \end{equation}
According to \Cref{disp:quiet-window}, the initial radii
$r_n(t_{\mathrm{in},n};u,r)$ lie in
$[-t_{\mathrm{in},n}-w_n,-t_{\mathrm{in},n}+w_n]$ for all
$(u,r)\in\mathcal K$ and sufficiently large $n$. As a result, by the change of variables $r\mapsto s=r_n(t_{\mathrm{in},n};u,r)$, employing \eqref{disp:translated-boundary-flux} and \eqref{disp:Un-bound}, we deduce
\begin{align*}
 \sup_{|u|\le U}\int_\varepsilon^H
 \bigl|U_n(u,t_{\mathrm{in},n};u,r)
       p_n\bigl(r_n(t_{\mathrm{in},n};u,r)\bigr)\bigr|^2\dd r
 &\le e^{\f{4M_*}{g\varepsilon}}
    \int_{-w_n}^{w_n}
        |p_n(-t_{\mathrm{in},n}+s)|^2\dd s
 \longrightarrow0.
\end{align*}

It remains to pass to the limit in $\mathcal S_n$. Fix $t_0<-U$. By \eqref{disp:lapse}, all incoming segments through
$(u,r)\in\mathcal K$ with $t_0\le t\le u$ remain in the compact annulus
\begin{equation*}
 \mathcal A_{t_0}:=[\varepsilon,H+U-t_0].
\end{equation*}
In light of \eqref{disp:h-L1C-convergence} in \Cref{disp:precompact} as well as
\eqref{disp:lapse} and Gr\"onwall inequality, the flows $r_n(t;u,r)$
converge uniformly on $\{(t,u,r):t_0\le t\le u,\,(u,r)\in\mathcal K\}$ to
the limiting incoming characteristic flow $r(t;u,r)$ solving
\begin{equation*}
    \pr_t r(t;u,r)=(\pr_u r)(t,r(t;u,r)), \qquad r(u;u,r)=r.
\end{equation*}

We claim that
\begin{equation}\label{disp:drh-flow-convergence}
 \sup_{|u|\le U}\int_\varepsilon^H\int_{t_0}^u
 \bigl|\pr_r(-\pr_u r_n)\bigl(t,r_n(t;u,r)\bigr)
      -\pr_r(-\pr_u r)\bigl(t,r(t;u,r)\bigr)\bigr|
 \dd t\dd r\longrightarrow0.
\end{equation}
Indeed, since
\begin{equation*}
 \pr_r(-\pr_u r)=\f{2m(-\pr_u r)}{r^2(1-\mu)},
\end{equation*}
using the radial monotonicity of $m\in[0,M_*]$ together with $1-\mu\ge g$, and  \eqref{disp:lapse}
yield a uniform total variation bound
\begin{equation}\label{eq:TV-bound}
 \TV_{\mathcal A_{t_0}}\bigl(\pr_r(-\pr_u r)(t,\cdot)\bigr)
 \le C_{\varepsilon,t_0,g,M_*}
\end{equation}
for almost every $t\in[t_0,U]$. Set
\begin{equation*}
 \eta_n:=\sup_{t_0\le t\le u,\,(u,r)\in\mathcal K}
         \bigl|r_n(t;u,r)-r(t;u,r)\bigr|\longrightarrow0.
\end{equation*}
Applying \eqref{disp:flow-jacobian}, by
changing variables to $s=r_n(t;u,r)$, we derive
\begin{align*}
 &\int_\varepsilon^H
   \bigl|\pr_r(-\pr_u r_n)\bigl(t,r_n(t;u,r)\bigr)
         -\pr_r(-\pr_u r)\bigl(t,r(t;u,r)\bigr)\bigr|\dd r\\
 \le{}&
   \int_{\mathcal A_{t_0}}
     \bigl|\pr_r(-\pr_u r_n)-\pr_r(-\pr_u r)\bigr|(t,s)\dd s
   +2\eta_n\TV_{\mathcal A_{t_0}}
     \bigl(\pr_r(-\pr_u r)(t,\cdot)\bigr). 
\end{align*}
Here we used the inequality
\begin{equation*}
 \int_a^b |f(s)-f(\widetilde s(s))|\dd s
 \le 2\eta\TV_{[a,b]}(f),
 \qquad |\widetilde s(s)-s|\le\eta.
\end{equation*}
Integrating over $t\in[t_0,u]$ and using $\eta_n\to0$, 
 \Cref{disp:precompact} and \eqref{eq:TV-bound} establish
\eqref{disp:drh-flow-convergence}.
\vspace{1mm}

Define 
\begin{equation*}
 U(u,t;u,r)
 :=\exp\left(\int_t^u
       \pr_r(-\pr_u r)\bigl(\tau,r(\tau;u,r)\bigr)\dd\tau\right).
\end{equation*}
Thanks to $|e^z-e^w|\le e^{\max(\operatorname{Re}z,\operatorname{Re}w)}|z-w|$,
combining \eqref{disp:Un-bound}--\eqref{disp:drh-flow-convergence},
together with the uniform convergence $\Phi_n\to\Phi$ on
$[t_0,U]\times\mathcal A_{t_0}$, we obtain that the truncated source integrals
\begin{align*}
 \mathcal S_{n,t_0}(u,r)
 &:=-\int_{t_0}^u U_n(u,t;u,r)
     \bigl[\pr_r(-\pr_u r_n)\,\Phi_n\bigr]\bigl(t,r_n(t;u,r)\bigr)\dd t,\\
 \mathcal S_{t_0}(u,r)
 &:=-\int_{t_0}^u U(u,t;u,r)
     \bigl[\pr_r(-\pr_u r)\,\Phi\bigr]\bigl(t,r(t;u,r)\bigr)\dd t
\end{align*}
satisfy $\|\mathcal S_{n,t_0}-\mathcal S_{t_0}\|_{L^1(\mathcal K)}\to0$
as $n\to\infty$, and hence
\begin{equation}\label{disp:truncated-S-L2}
 \|\mathcal S_{n,t_0}-\mathcal S_{t_0}\|_{L^2(\mathcal K)}\longrightarrow0
 \qquad\text{as }n\to\infty
\end{equation}
because $\mathcal S_{n,t_0}$ and $\mathcal S_{t_0}$ are uniformly bounded
on $\mathcal K$.

To estimate the past tails of $\mathcal S_n$ and $\mathcal S$ for
$t\le t_0$, noting that
$-\pr_u r_n\ge e^{-\f{2M_*}{g\varepsilon}}$ in \eqref{disp:lapse}, for
any $H_1>H$ we can choose $-t_0$ sufficiently large depending
on $H_1$ such that 
\begin{equation*}
    r_n(t;u,r)\ge H_1 \qquad \text{for all } t\le t_0, \ (u,r)\in\mathcal K.
\end{equation*}
Changing variables via $t\mapsto s=r_n(t;u,r)$ and applying
\eqref{disp:lapse}, \eqref{disp:scalar-tail}, and \eqref{disp:Un-bound},
we deduce
\begin{align*}
 |\mathcal S_n(u,r)-\mathcal S_{n,t_0}(u,r)|
 &=\left|\int_{t_{\mathrm{in},n}}^{t_0}
       U_n(u,t;u,r)
       \bigl[\pr_r(-\pr_u r_n)\,\Phi_n\bigr]\bigl(t,r_n(t;u,r)\bigr)
       \dd t\right|\\
 &\le e^{\f{2M_*}{g\varepsilon}}
      \int_{H_1}^\infty
          \f{2M_*}{gs^2}
          \left(b_n+\ab(\f{M_*}{2\pi gs})^{\f12}\right)\dd s
 \le C_{\varepsilon,g,M_*}
          \bigl(b_nH_1^{-1}+H_1^{-3/2}\bigr),
\end{align*}
and the same bound with $b_n=0$ holds for the tail of the limiting
integral over $(-\infty,t_0]$. 

Combining this uniform tail estimate with
\eqref{disp:truncated-S-L2}, first letting $n\to\infty$ at fixed $t_0$
and then sending $H_1\to\infty$, we obtain
\eqref{disp:strong-outgoing} with limit
\begin{equation*}
 \alpha(u,r)
 =-\int_{-\infty}^u U(u,t;u,r)
     \bigl[\pr_r(-\pr_u r)\,\Phi\bigr]\bigl(t,r(t;u,r)\bigr)\dd t.
\end{equation*}
Making the change of variables $t\mapsto s=r(t;u,r)$ along the limiting
incoming cone yields
\eqref{disp:zero-seed}.
\end{proof}

Applying \Cref{disp:precompact,disp:flux-convergence}, we now pass to
the limit in the field equations and upgrade the regularity and
convergence of the limiting solution.

\begin{proposition}\label{disp:limit}
Along a subsequence of the translated quantities from
\Cref{disp:precompact,disp:flux-convergence}, the limiting quantities
$(\Phi,m,\alpha,\beta)$ on $\mathbb R\times(0,\infty)$ satisfy:
\begin{enumerate}
 \item As $n\to\infty$,
 \begin{equation}\label{disp:mass-convergence}
  \Phi_n\longrightarrow\Phi,\qquad
  m_n\longrightarrow m,\qquad
  -\pr_u r_n\longrightarrow-\pr_u r
  \qquad\text{locally uniformly on }\mathbb R\times(0,\infty),
 \end{equation}
 while $\alpha_n-c_n\to\alpha$ in $L^2_{\mathrm{loc}}(\dd u\dd r)$ and
 $\beta_n-\phi_n\to\beta-\Phi$ in
 $L^2_{\mathrm{loc}}(\mathbb R;C([\varepsilon,H]))$ for every
 $0<\varepsilon<H<\infty$.
 \item The mass $m$ is locally Lipschitz and $\alpha,\beta$ are continuous on
$\mathbb R\times(0,\infty)$. The limiting fields obey
\eqref{disp:limit-pointwise-bounds} in \Cref{disp:precompact} and satisfy the integral
representations \eqref{disp:strong-incoming} and \eqref{disp:zero-seed} in \Cref{disp:flux-convergence}
everywhere; in addition, they solve the neutral mass equations
\eqref{eq:radial-mass} and \eqref{sys:mass} (with $\phi=\Phi$ and
$Q=0$) together with
\begin{equation}\label{disp:limit-scalar-equations}
 \pr_r(r\Phi)=\alpha,\qquad
 \left.\pr_u(r\Phi)\right|_r=(-\pr_u r)(\alpha-\beta)
\end{equation}
in the sense of distributions.
\end{enumerate}
\end{proposition}

\begin{proof}
Fix a compact rectangle
$\mathcal K=[-U,U]\times[\varepsilon,H]\subset\mathbb R\times(0,\infty)$.
Combining  \Cref{disp:precompact,disp:flux-convergence}, we have
\begin{equation*}
 \alpha_n-\phi_n=(\alpha_n-c_n)-\Phi_n\longrightarrow\alpha-\Phi,
 \qquad
 \beta_n-\phi_n\longrightarrow\beta-\Phi
 \qquad\text{in }L^2_{\mathrm{loc}}(\dd u\dd r).
\end{equation*}
This gives that
\begin{equation*}
    |\alpha_n-\phi_n|^2\to|\alpha-\Phi|^2, \qquad |\beta_n-\phi_n|^2\to|\beta-\Phi|^2 \qquad \text{in } L^1_{\mathrm{loc}}(\dd u\dd r).
\end{equation*}
Since $0<-\pr_u r_n\le1$ and $g\le 1-\mu_n\le1$ converge in
$L^1_{\mathrm{loc}}(\dd u\dd r)$ by \Cref{disp:precompact} while
$Q_n^2/r^2\to0$ locally uniformly by \eqref{disp:charged-relative} in \Cref{disp:full-window-errors},
passing to a further subsequence that converges almost everywhere and
applying dominated convergence in \eqref{eq:radial-mass} and
\eqref{sys:mass} yields
\begin{align}
 \pr_r m_n
 &=2\pi(1-\mu_n)|\alpha_n-\phi_n|^2+\f{Q_n^2}{2r^2}
 \longrightarrow 2\pi(1-\mu)|\alpha-\Phi|^2,\notag\\
 \left.\pr_u m_n\right|_r
 &=2\pi(-\pr_u r_n)(1-\mu_n)
   \bigl(|\alpha_n-\phi_n|^2-|\beta_n-\phi_n|^2\bigr)\notag\\
 &\longrightarrow 2\pi(-\pr_u r)(1-\mu)
   \bigl(|\alpha-\Phi|^2-|\beta-\Phi|^2\bigr)
 \label{disp:dumn-L1}
\end{align}
in $L^1_{\mathrm{loc}}(\dd u\dd r)$. Hence $m$ solves the neutral mass
equations \eqref{eq:radial-mass} and \eqref{sys:mass} (with $\phi=\Phi$
and $Q=0$) in distributions. Likewise, $\pr_r(r\Phi_n)=\alpha_n-c_n$
passes directly to $\pr_r(r\Phi)=\alpha$, and
\begin{equation*}
 \left.\pr_u(r\Phi_n)\right|_r
 =(-\pr_u r_n)(\alpha_n-\beta_n)-\ii\mathfrak e_n A_{u,n}r\phi_n
 \longrightarrow(-\pr_u r)(\alpha-\beta)
 \qquad\text{in }L^2_{\mathrm{loc}}(\dd u\dd r)
\end{equation*}
by \eqref{disp:charged-phase} from \Cref{disp:full-window-errors} and $|\phi_n|\le K_n+C_{\varepsilon,g,M_*}$. These
establish \eqref{disp:limit-scalar-equations}.
\vspace{2mm}

Next, for any $n,k$, integrating $\left.\pr_u(m_n-m_k)\right|_r$ in
$u$ and averaging over $[-U,U]$ yields
\begin{equation*}
 \sup_{|u|\le U}\|m_n(u,\cdot)-m_k(u,\cdot)\|_{L^1([\varepsilon,H])}
 \le\f1{2U}\|m_n-m_k\|_{L^1(\mathcal K)}
    +\bigl\|\left.\pr_u(m_n-m_k)\right|_r\bigr\|_{L^1(\mathcal K)}.
\end{equation*}
As RHS tends to $0$ by virtue of \Cref{disp:precompact} and \eqref{disp:dumn-L1}, we infer that
\begin{equation*}
    m_n\longrightarrow m \qquad\text{in } C_{\mathrm{loc}}(\mathbb R;L^1([\varepsilon,H]))
\end{equation*}
Mimicking the proof of \eqref{eq:est-prurn1} in \Cref{disp:precompact}, we derive
\begin{align*}
 &\sup_{|u|\le U}\sup_{r\in[\varepsilon,H]}
   \bigl|(-\pr_u r_n)(u,r)-(-\pr_u r)(u,r)\bigr| \notag \\
 \le{}& C_{g,\varepsilon}
      \sup_{|u|\le U}\int_{\varepsilon}^{H_1}|m_n-m|
    +C_g\vartheta_n^2+\f{4M_*}{gH_1}. 
\end{align*}
Letting first
$n\to\infty$ at fixed $H_1>H$ and then $H_1\to\infty$ proves that
$-\pr_u r_n\to-\pr_u r$ locally uniformly on
$\mathbb R\times(0,\infty)$.

To upgrade the regularity of $(m,\alpha,\beta)$ and the convergence of
$m_n$, note that \eqref{disp:limit-pointwise-bounds} in \Cref{disp:precompact} gives
$0\le\f{\mu}{r(1-\mu)}\le\f{2M_*}{gr^2}$ and
$|\Phi(u,r)|\le \sqrt{\f{M_*}{2\pi gr}}$. Substituting these bounds into
\eqref{disp:strong-incoming}--\eqref{disp:zero-seed} from \Cref{disp:flux-convergence} yields, almost
everywhere on $\mathbb R\times(0,\infty)$,
\begin{align}
 |\alpha(u,r)|
 &\le e^{\f{2M_*}{gr}}\int_r^\infty\f{2M_*}{gs^2}
      \sqrt{\f{M_*}{2\pi gs}}\dd s
 \le C_g M_*^{3/2}e^{\f{2M_*}{gr}}r^{-3/2},
 \label{disp:alpha-initial-decay}\\
 |(\beta-\Phi)(u,r)|
 &\le |\Phi(u,r)|+e^{\f{2M_*}{gr}}\int_r^\infty\f{2M_*}{gs^2}
      \sqrt{\f{M_*}{2\pi gs}}\dd s
 \le C_{g,M_*}e^{\f{2M_*}{gr}}\bigl(r^{-1/2}+r^{-3/2}\bigr).\notag
\end{align}
In particular, $\alpha-\Phi$ and $\beta-\Phi$ are locally bounded. It then follows from
\eqref{eq:radial-mass} and \eqref{sys:mass}  that $m$ is locally
Lipschitz on $\mathbb R\times(0,\infty)$. 

Recall the integral representations of $\alpha,\beta$ from  \Cref{disp:flux-convergence}:
\begin{align*}
 (\beta-\Phi)(u,r)
   &=-\Phi(u,r)-\f{1}{(-\pr_u r)(u,r)}
          \int_r^\infty \pr_s(-\pr_u r)(u,s)\,\Phi(u,s)\dd s,
     \\
 \alpha(u,r)
   &=-\int_r^\infty
       \exp\left[\int_r^s
         \f{\mu(u(\rho),\rho)}{\rho(1-\mu(u(\rho),\rho))}\dd\rho\right]
       \f{\mu(u(s),s)}{s(1-\mu(u(s),s))}\Phi(u(s),s)\dd s.
\end{align*}
Since both integrands above are continuous and uniformly integrable on
$[r,\infty)$, we obtain that $\alpha$ and $\beta$ are continuous on
$\mathbb R\times(0,\infty)$.
%and satisfy \eqref{disp:strong-incoming}--\eqref{disp:zero-seed} everywhere on $\mathbb R\times(0,\infty)$.
\vspace{2mm}

Finally, let $L_{\mathcal K}$ be a Lipschitz constant for $m$ on
$[-U,U]\times[\varepsilon/2,2H]$. For any $\delta\in(0,\min(\varepsilon/2,H))$
and $(u,r)\in\mathcal K$, by the radial monotonicity of $m_n(u,\cdot)$, we estimate
\begin{align*}
 m_n(u,r)-m(u,r)
 &\le\f1\delta\int_r^{r+\delta}\bigl(m_n(u,s)-m(u,s)\bigr)\dd s
    +L_{\mathcal K}\delta,\\
 m(u,r)-m_n(u,r)
 &\le\f1\delta\int_{r-\delta}^r\bigl(m(u,s)-m_n(u,s)\bigr)\dd s
    +L_{\mathcal K}\delta,
\end{align*}
and therefore
\begin{equation*}
 \sup_{(u,r)\in\mathcal K}|m_n(u,r)-m(u,r)|
 \le\f1\delta\sup_{|u|\le U}
    \|m_n(u,\cdot)-m(u,\cdot)\|_{L^1([\varepsilon/2,2H])}
    +L_{\mathcal K}\delta.
\end{equation*}
Letting $n\to\infty$ at fixed $\delta$ and then sending $\delta\downarrow0$, we deduce that $m_n\to m$ locally uniformly on $\mathbb R\times(0,\infty)$. This
completes the proof of \eqref{disp:mass-convergence}.
\end{proof}

\subsection{Rigidity of the limiting solution}\label{disp:subsec-rigidity}

We now show that the eternal neutral solution $(\Phi,m,\alpha,\beta)$
obtained in \Cref{disp:precompact,disp:limit} has identically vanishing
Hawking mass. We start with deriving their asymptotic
behaviors toward future null infinity as $r\to\infty$.

\begin{lemma}\label{disp:asymptotic-lemma}
Let $(\Phi,m,\alpha,\beta)$ be the eternal neutral solution on
$\mathbb R\times(0,\infty)$ given by \Cref{disp:limit}. Then for all
$u\in\mathbb R$ and $r>0$,
\begin{equation}\label{disp:alpha-global-decay}
 |\alpha(u,r)|\le C_{g,M_*}e^{\f{2M_*}{gr}}r^{-2},
 \qquad
 |\Phi(u,r)|\le C_{g,M_*}r^{-1}.
\end{equation}
Moreover, there exist time-independent constants $M\in[0,M_*]$ and
$c_1\in\mathbb C$ with $|c_1|\le C_{g,M_*}$ such that as $r\to\infty$,
uniformly in $u\in\mathbb R$,
\begin{equation}\label{disp:asymptotics}
 \begin{aligned}
  \Phi(u,r)&=\f{c_1}{r}+O(r^{-2}),&
  m(u,r)&=M+O(r^{-1}),\\
  (\alpha-\Phi)(u,r)&=-\f{c_1}{r}+O(r^{-2}),&
  (\beta-\Phi)(u,r)&=-\f{c_1}{r}+O(r^{-2}).
 \end{aligned}
\end{equation}
\end{lemma}

\begin{proof}
Since $\pr_r(r\Phi)=\alpha=O(r^{-\f32})$ is integrable as
$r\to\infty$ by \eqref{disp:alpha-initial-decay} in the proof of \Cref{disp:limit}, the limit
$c_1(u):=\lim_{r\to\infty}r\Phi(u,r)$ exists for every $u\in\mathbb R$
and satisfies
\begin{equation*}
 r\Phi(u,r)=c_1(u)-\int_r^\infty\alpha(u,s)\dd s=c_1(u)+O(r^{-\f12}),
 \qquad
 |c_1(u)|\le |\Phi(u,1)|+\int_1^\infty|\alpha(u,s)|\dd s\le C_{g,M_*}.
\end{equation*}
In particular, there holds
\begin{equation}\label{eq:bound-Phi}
 |\Phi(u,r)|\le C_{g,M_*}r^{-1} \qquad\text{for all }r\ge1.
\end{equation}
 Inserting \eqref{eq:bound-Phi}
into \eqref{disp:zero-seed} improves \eqref{disp:alpha-initial-decay}
for $r\ge1$ to
\begin{equation*}
 |\alpha(u,r)|
 \le e^{\f{2M_*}{g}}\int_r^\infty\f{2M_*}{gs^2}\cdot\f{C_{g,M_*}}{s}\dd s
 \le C_{g,M_*}r^{-2},
\end{equation*}
which together with \eqref{eq:bound-Phi} gives \eqref{disp:alpha-global-decay}.
\vspace{2mm}

We now derive \eqref{disp:asymptotics} with $c_1=c_1(u)$ and $M=M(u)$.
For $r\ge1$, integrating $\pr_r(r\Phi)=\alpha=O(r^{-2})$ over
$[r,\infty)$ implies
\begin{equation*}
 r\Phi(u,r)=c_1(u)-\int_r^\infty\alpha(u,s)\dd s=c_1(u)+O(r^{-1}),
\end{equation*}
from which we deduce
\begin{equation*}
 \Phi(u,r)=\f{c_1(u)}{r}+O(r^{-2}),\qquad
 (\alpha-\Phi)(u,r)=-\f{c_1(u)}{r}+O(r^{-2}).
\end{equation*}
Since $m(u,r)\in[0,M_*]$ is nondecreasing in $r$, the limit
$M(u):=\lim_{r\to\infty}m(u,r)\in[0,M_*]$ exists. Integrating
$\pr_r m=2\pi(1-\mu)|\alpha-\Phi|^2$ over $[r,\infty)$, we obtain
\begin{equation*}
 M(u)-m(u,r)=2\pi\int_r^\infty(1-\mu)|\alpha-\Phi|^2\dd s
 \le C_{g,M_*}\int_r^\infty\f{\dd s}{s^2}=O(r^{-1}).
\end{equation*}
For $\beta-\Phi$, inserting \eqref{eq:bound-prur} of \Cref{disp:precompact} and
\eqref{eq:bound-Phi} into \eqref{disp:strong-incoming} yields
\begin{equation*}
 (\beta-\Phi)(u,r)
 =-\Phi(u,r)+O\left(\int_r^\infty\f{\dd s}{s^3}\right)
 =-\f{c_1(u)}{r}+O(r^{-2}). \\[2mm]
\end{equation*}

Finally, substituting these expansions into 
\eqref{disp:limit-scalar-equations} from \Cref{disp:limit} and into \eqref{sys:mass}, we obtain that uniformly in $u$,
\begin{align*}
 \left|\left.\pr_u(r\Phi)\right|_r\right|
 &=(-\pr_u r)\bigl|(\alpha-\Phi)-(\beta-\Phi)\bigr|
 =O(r^{-2}),\\
 \left|\left.\pr_u m\right|_r\right|
 &\le 2\pi\bigl(|\alpha-\Phi|+|\beta-\Phi|\bigr)
      \bigl|(\alpha-\Phi)-(\beta-\Phi)\bigr|
 =O(r^{-3}).
\end{align*}
 Integrating both estimates between any
$u_1,u_2\in\mathbb R$ at fixed $r\ge1$, we derive
\begin{equation*}
 \bigl|r\Phi(u_2,r)-r\Phi(u_1,r)\bigr|\le C_{g,M_*}|u_2-u_1|r^{-2},
 \qquad
 |m(u_2,r)-m(u_1,r)|\le C_{g,M_*}|u_2-u_1|r^{-3}.
\end{equation*}
Sending $r\to\infty$, we conclude that
\begin{equation*}
 c_1(u_2)=c_1(u_1),\qquad M(u_2)=M(u_1)
 \qquad\text{for all }u_1,u_2\in\mathbb R,
\end{equation*}
which completes the proof.
\end{proof}

We next show that the eternal neutral limit of \Cref{disp:limit} is
stationary, i.e. independent of $u$, by applying a radial Gr\"onwall estimate from $r=\infty$ for
the oscillations of $(\Phi,m,\alpha)$. This together with $\mu=\f{2m}{r}\le 1$ then forces $m\equiv0$.

\begin{proposition}\label{disp:rigidity}
The eternal neutral limit $(\Phi,m,\alpha,\beta)$ of \Cref{disp:limit} is independent of $u$. Moreover, 
its mass $m\equiv0$ on $\mathbb R\times(0,\infty)$.
\end{proposition}

\begin{proof}
We start with establishing stationarity of $(\Phi,m,\alpha)$. For $f\in\{\Phi,m,\alpha\}$ and $r>0$, define the temporal oscillation
\begin{equation*}
 \Osc_f(r):=\sup_{u_1,u_2\in\mathbb R}|f(u_1,r)-f(u_2,r)|,
 \qquad
 \mathcal D(r):=r\Osc_{\Phi}(r)+\Osc_m(r)+r\Osc_\alpha(r).
\end{equation*}
Fix $\varepsilon>0$. By \Cref{disp:asymptotic-lemma}, we have
\begin{equation*}
    \Osc_{\Phi}(r)=O(r^{-2}),\qquad\Osc_m(r)=O(r^{-1}), \qquad \Osc_\alpha(r)=O(r^{-2}) \qquad \text{as } r\to\infty.
\end{equation*}
This implies that $\mathcal D$ is bounded
on $[\varepsilon,\infty)$ and satisfies $\lim_{r\to\infty}\mathcal D(r)=0$.

Moreover, in light of \eqref{disp:limit-pointwise-bounds} in \Cref{disp:precompact} and
\eqref{disp:alpha-global-decay} in \Cref{disp:asymptotic-lemma}, there exists a constant $C_\varepsilon$
(depending only on $\varepsilon,g,M_*$) such that for all
$u,u_1,u_2\in\mathbb R$ and $s\ge\varepsilon$,
\begin{equation}\label{disp:osc-pointwise}
 |\Phi(u,s)|\le\f{C_\varepsilon}{s},\qquad
 |\alpha(u,s)|\le\f{C_\varepsilon}{s^2},\qquad
 \left|\f{\mu(u_1,s)}{s(1-\mu(u_1,s))}
       -\f{\mu(u_2,s)}{s(1-\mu(u_2,s))}\right|
 \le\f{2}{g^2s^2}\Osc_m(s).
\end{equation}

We now bound each component of $\mathcal D(r)$ for $r\ge\varepsilon$. Fix $u_1,u_2\in\mathbb R$
and let $u_1(s),u_2(s)$ denote the incoming characteristics through
$(u_1,r)$ and $(u_2,r)$, parametrized by area radius $s\ge r$.  

Writing
$q_j(s):=\f{\mu(u_j(s),s)}{s(1-\mu(u_j(s),s))}$ and
$E_j(r,s):=\exp(\int_r^s q_j(\rho)\dd\rho)$ for $j=1,2$, we have from
\eqref{disp:limit-pointwise-bounds} from \Cref{disp:precompact} and \eqref{disp:osc-pointwise} that
for all $s\ge r\ge\varepsilon$,
\begin{equation}\label{eq:est-Ei}
 1\le E_j(r,s)\le e^{\f{2M_*}{g\varepsilon}},\qquad
 |E_1(r,s)-E_2(r,s)|\le C_\varepsilon\int_r^s\f{\Osc_m(t)}{t^2}\dd t.
\end{equation}
Subtracting \eqref{disp:zero-seed} at $(u_1,r)$ and $(u_2,r)$, together
with \eqref{disp:osc-pointwise} and \eqref{eq:est-Ei} yields
\begin{align*}
 |\alpha(u_1,r)-\alpha(u_2,r)|
 &\le C_\varepsilon\int_r^\infty\f{\Osc_m(s)+s\Osc_{\Phi}(s)}{s^3}\dd s
      +C_\varepsilon\int_r^\infty\int_r^s \f{\Osc_m(t)}{t^2}\c \f{1}{s^3}\dd t \dd s\\
&=C_\varepsilon\int_r^\infty\f{\Osc_m(s)+s\Osc_{\Phi}(s)}{s^3}\dd s.
\end{align*}
Taking the supremum over $u_1,u_2\in\mathbb R$,
we hence deduce
\begin{equation}\label{disp:oscillation-alpha}
 \Osc_\alpha(r)
 \le C_\varepsilon\int_r^\infty\f{\mathcal D(s)}{s^3}\dd s.
\end{equation}

To estimate the oscillation of $\Phi$, we note from  
\Cref{disp:asymptotic-lemma} that $\lim_{s\to\infty}s\Phi(u,s)=c_1$ is independent of $u$. As a result, integrating $\pr_r(r\Phi)=\alpha$ over
$[r,\infty)$ gives
\begin{equation}\label{disp:oscillation-rPhi}
 r\Osc_{\Phi}(r)
 \le\int_r^\infty\Osc_\alpha(s)\dd s
 =\int_r^\infty\int_s^{\infty}\f{\mathcal D(t)}{t^3}\dd t\dd s
 \le\int_r^\infty\f{\mathcal D(s)}{s^2}\dd s.
\end{equation}

Similarly, since $\lim_{s\to\infty}m(u,s)=M$ is independent of $u$,
integrating $\pr_r m=2\pi(1-\mu)|\alpha-\Phi|^2$ over $[r,\infty)$, along with \eqref{disp:osc-pointwise} we derive
\begin{equation}\label{disp:oscillation-m}
 \Osc_m(r)
 \le C_\varepsilon\int_r^\infty
       (s^{-2}+s^{-3})\mathcal D(s)\dd s
 \le C_\varepsilon\int_r^\infty\f{\mathcal D(s)}{s^2}\dd s.
\end{equation}

Adding \eqref{disp:oscillation-alpha}--\eqref{disp:oscillation-m}, we
arrive at the closed integral inequality
\begin{equation}\label{disp:oscillation-contraction}
 \mathcal D(r)
 \le C_\varepsilon\int_r^\infty\f{\mathcal D(s)}{s^2}\dd s
 \qquad (r\ge\varepsilon).
\end{equation}
Setting $F(y)=\mathcal D(y^{-1})$ with $y=r^{-1}\in(0,\varepsilon^{-1}]$, we can convert
\eqref{disp:oscillation-contraction} into
\begin{equation*}
 F(y)
 \le 2C_\varepsilon\int_0^y F(\sigma)\dd\sigma
 \qquad (0<y\le\varepsilon^{-1}).
\end{equation*}
Since $F(y)$ is bounded on $(0,\varepsilon^{-1}]$
and vanishes as $y\downarrow0$, by Gr\"onwall's inequality we must have
$\mathcal D(r)=F(r^{-1})\equiv0$ on $[\varepsilon,\infty)$. As $\varepsilon>0$ is
arbitrary, $(\Phi,m,\alpha)$ are independent of $u$ on
$\mathbb R\times(0,\infty)$.
\vspace{3mm}

Once we have shown that $(\Phi,m,\alpha)$ depend only on $r$, then \eqref{disp:zero-seed}
reads
\begin{equation*}
 \alpha(r)
 =-\int_r^\infty
     \exp\left(\int_r^s\f{\mu(\rho)}{\rho(1-\mu(\rho))}\dd\rho\right)
     \f{\mu(s)}{s(1-\mu(s))}\Phi(s)\dd s.
\end{equation*}
Differentiating with respect to $r$ yields
\begin{equation*}
    \pr_r\alpha=-\f{\mu}{r(1-\mu)}(\alpha-\Phi).
\end{equation*}
 Combining this
with $\pr_r(r\Phi)=\alpha$
and \eqref{eq:radial-mass}, we obtain
\begin{equation}\label{disp:stationary-system}
 \pr_r(\alpha-\Phi)
 =-\left(\f1r+\f{\mu}{r(1-\mu)}\right)(\alpha-\Phi)
 =-\f{\alpha-\Phi}{r(1-\mu)}.
\end{equation}
Suppose that $(\alpha-\Phi)(r_0)\ne0$ for some
$r_0>0$. Integrating \eqref{disp:stationary-system}
inward to $r\in(0,r_0)$ and using $0<1-\mu\le1$, we find
\begin{equation*}
 |\alpha(r)-\Phi(r)|
 =|\alpha(r_0)-\Phi(r_0)|
   \exp\left[\int_r^{r_0}\f{\dd s}{s(1-\mu(s))}\right]
 \ge|\alpha(r_0)-\Phi(r_0)|\,\f{r_0}{r}.
\end{equation*}
Plugging it into the radial mass equation and using $1-\mu\ge g$ yields, for every
$r\in(0,r_0)$,
\begin{equation*}
 m(r_0)\ge m(r_0)-m(r)
 \ge 2\pi g|\alpha(r_0)-\Phi(r_0)|^2 r_0^2
     \int_{r}^{r_0}\f{\dd s}{s^2}
 \longrightarrow\infty \qquad\text{as }r\downarrow0,
\end{equation*}
contradicting $m(r_0)\le M_*<\infty$. Hence $\alpha-\Phi\equiv0$ on
$(0,\infty)$, so $\pr_r m\equiv0$ and $m$ is constant. Since
$0\le m(r)=\f12\mu(r)r\le\f12 r\to0$ as $r\downarrow0$, we conclude that
$m\equiv0$.
\end{proof}

We are now in a position to conclude the proofs of
\Cref{disp:charged,disp:neutral}.

\begin{proof}[Proof of \Cref{disp:charged,disp:neutral}]
Suppose for contradiction that \eqref{disp:conclusion} fails for some
$L>0$. Passing to a subsequence, we may assume that there exists
$\epsilon_0>0$ such that
\begin{equation*}
 m_n(u,L)\ge\epsilon_0 \qquad\text{for all }u\in[-T_n,T_n].
\end{equation*}
Let $u_n\in[-T_n/2,T_n/2]$ be the translation times selected in
\Cref{disp:quiet-window}. In the translated coordinates $u\mapsto u_n+u$,
we have $m_n(0,L)\ge\epsilon_0$ for every $n$. Passing to the limit along
the subsequence of \Cref{disp:limit} via the locally uniform convergence
\eqref{disp:mass-convergence}, we obtain $m(0,L)\ge\epsilon_0>0$,
which contradicts \Cref{disp:rigidity}. This proves \Cref{disp:charged}, and
setting $\mathfrak e_n=Q_n=\vartheta_n=0$ yields \Cref{disp:neutral}.
\end{proof}

\subsection{Boundary mass decay}
\label{var:section}

This section is devoted to establishing a uniform boundary mass decay estimate on
regular characteristic triangles.

\begin{proposition}\label{var:clearing}
Fix $g\in(0,1]$. Let a regular characteristic AC solution on a closed
triangle $\overline{\mathcal D(a,b)}$ satisfy $1-\mu\ge g$. In the
boundary-radius clock on $v=b$ with $u=0$ on the initial outgoing cone,
write $r_B(u)=8\rho-u$ for $0\le u<8\rho$ ($\rho>0$), and set
\begin{equation*}
 M=m_B(0),\qquad H_0=1+|\phi_B(0)|,\qquad
 \mathcal V_0=\Var_{[\rho,8\rho]}\alpha(0,\cdot),\qquad
 \eta=\f{M}{\rho},\qquad \vartheta=|\mathfrak e|\rho H_0.
\end{equation*}
There exists $\varepsilon_{\mathrm{dec}}>0$ depending only on $g$
such that for all $\eta\le\varepsilon_{\mathrm{dec}}$ and
$\vartheta\le\varepsilon_{\mathrm{dec}}$, there holds
\begin{equation}\label{var:clearing-bound}
 m_B(u)\le 16\pi\mathcal V_0+\tfrac18 M
 \qquad (2\rho\le u<8\rho).
\end{equation}
\end{proposition}

To prove \Cref{var:clearing}, we work in the outer gauge $A_u(u,v_B)=0$
and set
\begin{equation*}
 c:=\f{1}{7\rho}\int_{\rho}^{8\rho}\alpha(0,r)\dd r,
 \qquad
 \mathcal V_0=\int_\rho^{8\rho}|\alpha(0,r)-c|^2\dd r.
\end{equation*}

We first control $m_B$ as follows.

\begin{lemma}\label{var:mass-recovery}
Let $g\in(0,1]$. On a regular outgoing cone at fixed $u$ satisfying
$1-\mu\ge g$, for any $0<2r_0<r_B(u)$ and  $c\in\mathbb C$, we have
\begin{equation}\label{var:short-mass}
 m_B\le 6\pi\int_{r_0}^{r_B}|\alpha-c|^2\dd r
             +\f4g\,m(u,2r_0)+\f12\int_{r_0}^{r_B}\f{Q^2}{r^2}\dd r.
\end{equation}
\end{lemma}

\begin{proof}
At fixed $u$, write $p=\phi-c$. Integrating $\pr_r(rp)=\alpha-c$ and
$\pr_r p=\f{\alpha-\phi}{r}$ over $[r_0,2r_0]$ gives
\begin{equation*}
 2r_0 p(2r_0)-r_0 p(r_0)=\int_{r_0}^{2r_0}(\alpha-c)\dd r,\qquad
 p(2r_0)-p(r_0)=\int_{r_0}^{2r_0}\f{\alpha-\phi}{r}\dd r.
\end{equation*}
Eliminating $p(2r_0)$, we obtain
\begin{equation*}
 p(r_0)=\f1{r_0}\int_{r_0}^{2r_0}(\alpha-c)\dd r
        -2\int_{r_0}^{2r_0}\f{\alpha-\phi}{r}\dd r.
\end{equation*}
Applying Cauchy--Schwarz inequality on $[r_0,2r_0]$, we then deduce
\begin{equation*}
 r_0|p(r_0)|^2
 \le 2\int_{r_0}^{2r_0}|\alpha-c|^2\dd r
     +4\int_{r_0}^{2r_0}|\alpha-\phi|^2\dd r.
\end{equation*}
Substituting this bound into \eqref{eq:centered-energy} from \Cref{lem:centered-scalar} on $[r_0,r_B]$ implies
\begin{equation*}
 \int_{r_0}^{r_B}|\alpha-\phi|^2\dd r
 \le 3\int_{r_0}^{r_B}|\alpha-c|^2\dd r
     +4\int_{r_0}^{2r_0}|\alpha-\phi|^2\dd r.
\end{equation*}
Integrating \eqref{eq:radial-mass} over $[r_0,r_B]$ with $1-\mu\le1$, we
find
\begin{equation*}
 m_B-m(u,r_0)
 \le 6\pi\int_{r_0}^{r_B}|\alpha-c|^2\dd r
     +\f4g\bigl(m(u,2r_0)-m(u,r_0)\bigr)
     +\f12\int_{r_0}^{r_B}\f{Q^2}{r^2}\dd r.
\end{equation*}
Here we employ \eqref{eq:radial-energy} from \Cref{lem:radial-scalar}, that is,
\begin{equation*}
    \int_{r_0}^{2r_0}|\alpha-\phi|^2\dd r\le \f{m(u,2r_0)-m(u,r_0)}{2\pi g}.
\end{equation*}
Since $g\le1$ and $m(u,r_0)\ge0$, the desired estimate \eqref{var:short-mass} thus follows.
\end{proof}

To estimate the radial integral of $Q^2/r^2$ and the exterior $L^2$ norm of
$\alpha-c$ on the right of \eqref{var:short-mass}, we appeal to the below lemma.

\begin{lemma}\label{var:exterior-transport}
In the setting of \Cref{var:clearing}, assume $M>0$ and that $\eta$ and
$\vartheta$ are sufficiently small depending only on $g$. Then for all
$0\le u\le 2\rho$,
\begin{equation}\label{var:short-charge}
 \int_0^{r_B(u)}\f{Q^2}{r^2}\dd r\le C_g\vartheta^2 M.
\end{equation}
Furthermore, for every $u\in[\f54\rho,2\rho]$ and every $L\ge1$ with
$LM<r_B(u)$,
\begin{equation}\label{var:short-transport}
 \int_{LM}^{r_B(u)}|\alpha(u,r)-c|^2\dd r
 \le 2e^{\f2{gL}}\mathcal V_0
    +C_g M\left(L^{-2}+\eta L^{-1}+\vartheta^4\right).
\end{equation}
\end{lemma}

\begin{proof}
On the initial outgoing cone $u=0$, combining
\eqref{eq:variance-projection} in \Cref{lem:centered-scalar} on $[\rho,8\rho]$ with
\eqref{eq:radial-energy} in \Cref{lem:radial-scalar}, we obtain
\begin{equation}\label{var:initial-projection}
 \mathcal V_0+7\rho|c-\phi_B(0)|^2\le\f{M}{2\pi g}.
\end{equation}
For $0\le u\le2\rho$, mass monotonicity gives $0\le m\le M$ and
$r_B(u)=8\rho-u\ge6\rho$. Hence, using \eqref{var:initial-projection}, together with \eqref{eq:outer-scalar-increment} of \Cref{lem:outer-gauge-bounds} on $[0,u]$
and \eqref{eq:radial-oscillation} from \Cref{lem:radial-scalar} yields,
for $\eta\le1$,
\begin{equation}\label{var:short-scalar}
 \begin{aligned}
  |\phi_B(u)-c|\le C_g\sqrt\eta, \qquad
  |\phi(u,v)-c|\le C_g\ab\big(\sqrt\eta+\sqrt{\tfrac{M}{r}}
  ), \qquad
  |\phi(u,v)|\le C_g\ab\big(H_0+\sqrt{\tfrac{M}{r}}).
 \end{aligned}
\end{equation}
In particular, we have 
\begin{equation}\label{eq:bound-c}
    |c|+\sup_{0\le u\le2\rho}|\phi_B(u)|\le C_g H_0.
\end{equation}

Substituting \eqref{var:short-scalar} into
\eqref{cone:local-charge} in \Cref{lem:radial-charge} gives
\begin{equation}\label{eq:charge-bound}
 Q^2\le C_g\mathfrak e^2 m\bigl(H_0^2 r^3+M r^2\bigr) \quad\implies \quad \f{Q^2}{r^2}\le C_g \mathfrak e^2 m(H_0^2 r+M).
\end{equation}
Together with $r\le r_B(u)\le 8\rho$ and $m\le M$, this implies yields
\begin{align}
\f{Q^2}{r^2}&\le C_g \mathfrak e^2 r\mu(H_0^2 r+M)\le C_g \mathfrak e^2 \mu(H_0^2 \rho^2+\eta\rho^2) \le C_g\vartheta^2 \mu, \label{eq:Q2-over-r2}\\
 \int_0^{r_B(u)}\f{Q^2}{r^2}\dd r
 &\le C_g\mathfrak e^2 M\bigl(H_0^2 r_B(u)^2+M r_B(u)\bigr)
 \le C_g\vartheta^2 M,
\end{align}
which proves \eqref{var:short-charge}.

Taking $\vartheta$ sufficiently small as in \eqref{eq:Q2-over-r2} ensures $Q^2/r^2\le\mu$. In light of  
\eqref{eq:outer-speed} in \Cref{lem:outer-gauge-bounds} and \eqref{eq:radial-speed}, we get
\begin{equation}\label{var:short-speed}
 e^{-\f{2M}{gr}}\le-\pr_u r\le1,\qquad
 0\le\pr_r\log(-\pr_u r)
   \le\f{2M}{gr^2}.
\end{equation}
As a result, integrating \eqref{eq:A}
inward from $v_B$ (where $A_u=0$) and employing \eqref{eq:charge-bound}  yield
\begin{align*}
 |\mathfrak e A_u|
 \le C_g\mathfrak e^2 H_0\sqrt M
     \int_r^{r_B(u)}\ab(H_0 s^{-\f12}+\sqrt M s)\dd s 
 \le C_g\mathfrak e^2 H_0\sqrt{M\rho} \qquad\text{for all } M\le r\le r_B(u). 
\end{align*}
Combining this with \eqref{var:short-scalar}, \eqref{eq:bound-c}, \eqref{eq:charge-bound} and
\eqref{var:short-speed}, we obtain
\begin{equation}\label{var:short-electric-source}
 |\mathfrak e A_u c|
 +\left|\f{\mathfrak e(-\pr_u r)Q\phi}{r(1-\mu)}\right|
 \le C_g\f{\vartheta^2\sqrt\eta}{\rho}\qquad(M\le r\le r_B(u)). \\[2mm]
\end{equation}

We now turn to establish \eqref{var:short-transport}. Rewrite \eqref{eq:alpha-transport} as
\begin{equation*}
    D_u(\alpha-c)
 =\pr_r(-\pr_u r)(\alpha-c)-\pr_r(-\pr_u r)(\phi-c)-\ii\mathfrak e A_u c
    +\ii\f{\mathfrak e(-\pr_u r)Q\phi}{r(1-\mu)}.
\end{equation*}
Multiplying \eqref{eq:alpha-transport} by $\pr_v r$  gives
\begin{equation*}
 D_u\bigl((\pr_v r)(\alpha-c)\bigr)
 =(\pr_v r)\left[
    -\pr_r(-\pr_u r)(\phi-c)-\ii\mathfrak e A_u c
    +\ii\f{\mathfrak e(-\pr_u r)Q\phi}{r(1-\mu)}
   \right].
\end{equation*}
Integrating it over $[0, u]$, we thus derive
\begin{equation}\label{var:alpha-duhamel}
 |\alpha(u,v)-c|
 \le\f{\pr_v r(0,v)}{\pr_v r(u,v)}|\alpha(0,v)-c|
    +\mathcal I_{1}(u,v)+\mathcal I_{2}(u,v),
\end{equation}
where
\begin{align*}
 \mathcal I_{1}(u,v)
 &:=\int_0^u\f{\pr_v r(u',v)}{\pr_v r(u,v)}
     \bigl(\pr_r(-\pr_u r)|\phi-c|\bigr)(u',v)\dd u',\\
 \mathcal I_{2}(u,v)
 &:=\int_0^u\f{\pr_v r(u',v)}{\pr_v r(u,v)}
     \left(|\mathfrak e A_u c|
           +\left|\f{\mathfrak e(-\pr_u r)Q\phi}{r(1-\mu)}\right|
     \right)(u',v)\dd u'.
\end{align*}
Taking the $L^2([LM, r_B(u)])$ norm of \eqref{var:alpha-duhamel} with respect to $r$ implies
\begin{equation}\label{eq:L2-alpha-duhamel}
    \begin{aligned}
    \int_{LM}^{r_B(u)}|\alpha(u,r)-c|^2\dd r
    \le{}& 2\int_{v_{LM}(u)}^{v_B}\left(\f{\pr_v r(0,v)}{\pr_v r(u,v)}\right)^2
      |\alpha(0,v)-c|^2\c\pr_v r(u,v)\dd v\\
      &+C\int_{LM}^{r_B(u)} \ab(|I_{1}|^2+|I_{2}|^2)(u,r)\dd r.
\end{aligned}
\end{equation}
Here, owing to $\pr_v r>0$,  we parametrize the curve $r(u,v)=LM$ by $v=v_{LM}(u)$

Fix $u\in[\f54\rho,2\rho]$ and $v$ with $LM\le r(u,v)\le r_B(u)$. By
\eqref{var:short-speed}, for every $0\le u'\le u$ we have
\begin{align}\label{eq:bound-quotient-prvr}
 0\le\log\f{\pr_v r(u',v)}{\pr_v r(u,v)}
 =\int_{u'}^u\pr_r(-\pr_u r)(u',v)\dd u' 
 \le \f{2M}{g}\int_{u'}^u \f{-\pr_u r}{r^2}(u',v)\dd u' \le \f{2M}{gr(u,v)}
 \le \f{2}{gL}.
\end{align}

We first estimate the initial data contribution in
\eqref{eq:L2-alpha-duhamel}. Let $(u(s), s)$ represent the incoming cone $v=v_M(u)$ in Bondi coordinates. Using \eqref{var:short-speed}, we have
\begin{align*}
    u
    = \int_{LM}^{r(0,v_{LM}(u))}
    \f{\dd s}{-\pr_u r(u(s),s)}
    \le{}& \int_{LM}^{r(0,v_{LM}(u))}
    e^{\f{2M}{gs}}\dd s\\
    \le{}& \int_{LM}^{r(0,v_{LM}(u))}
    \ab(1+\f{C_gM}{gs})\dd s\\
    ={}& r(0,v_{LM}(u))-LM
    +C_gM\log\ab(\f{r(0,v_{LM}(u))}{LM}).
\end{align*}
If $r(0,v_{LM}(u))\le\rho$ for $u\in[\f54\rho,2\rho]$, then for
$0<\eta\ll_g 1$ we find
\begin{equation*}
 \tfrac54\rho\le u\le\rho+C_g M\log\ab(\f{\rho}{M})
 =\rho(1-C_g\eta\log\eta)<\tfrac54\rho,
\end{equation*}
a contradiction. Hence $r(0,v_{LM}(u))\ge\rho$, and by
\eqref{eq:bound-quotient-prvr} we obtain
\begin{equation}\label{eq:eq:L2-alpha-initial}
\begin{aligned}
 &\int_{v_{LM}(u)}^{v_B}\left(\f{\pr_v r(0,v)}{\pr_v r(u,v)}\right)^2
      |\alpha(0,v)-c|^2\c\pr_v r(u,v)\dd v\\
 ={}&\int_{v_{LM}(u)}^{v_B}\f{\pr_v r(0,v)}{\pr_v r(u,v)}
      |\alpha(0,v)-c|^2\c\pr_v r(0,v)\dd v
 \le e^{\f{2}{gL}}\mathcal V_0. 
\end{aligned}
\end{equation}

To control $\mathcal I_{1}, \mathcal I_{2}$, combining \eqref{eq:bound-quotient-prvr} with \eqref{var:short-scalar}, \eqref{var:short-speed} and \eqref{var:short-electric-source}, we deduce for all $u\in[\f54\rho,2\rho]$ and $LM\le r(u,v)\le r_B(u)$,
\begin{equation*}
    \begin{aligned}
    \mathcal I_{1}(u,v)
 &\le C_g\int_0^u M(-\pr_u r)
     \left(\f{\sqrt\eta}{r^2}+\f{\sqrt M}{r^{\f52}}\right)(u',v)\dd u'
 \le C_g\left(\f{M\sqrt\eta}{r(u,v)}
              +\left(\f{M}{r(u,v)}\right)^{\f32}\right),\\
    \mathcal I_{2}(u,v)&\le C_g\int_0^u \f{\vartheta^2\sqrt\eta}{\rho} \dd u'\le  C_g\vartheta^2\sqrt\eta.
    \end{aligned}
\end{equation*}
Taking the $L^2([LM,r_B(u)])$ norm leads to
\begin{equation}\label{eq:eq:L2-alpha-source}
\begin{aligned}
   \int_{LM}^{r_B(u)} \ab(|I_{1}|^2+|I_{2}|^2)(u,r)\dd r &\le C_g\int_{LM}^{r_B(u)} \ab(\f{M^2\eta}{r^2}+\f{M^3}{r^3}+\vartheta^4\eta)\dd r \\
   &\le C_g M\ab(\eta L^{-1}+L^{-2}+\vartheta^4 ) \qquad\text{for all } u\in[\tfrac54\rho, 2\rho].
\end{aligned}
\end{equation}
Inserting \eqref{eq:eq:L2-alpha-initial} and \eqref{eq:eq:L2-alpha-source} into \eqref{eq:L2-alpha-duhamel}, we conclude
\begin{align*}
     \int_{LM}^{r_B(u)}|\alpha(u,r)-c|^2\dd r
    \le{}& 2e^{\f{2}{gL}}\mathcal V_0+C_gM\ab(\eta L^{-1}+L^{-2}+\vartheta^4 )
\end{align*}
as desired.
\end{proof}

We now combine \Cref{disp:charged,var:exterior-transport,var:mass-recovery}
to prove \Cref{var:clearing}.

\begin{proof}[Proof of \Cref{var:clearing}]
If $M=0$, then $m_B(u)=0$ for all $u\in[0,8\rho)$ by incoming mass
monotonicity. Assume therefore that $M>0$. By monotonicity of $m_B$, it
suffices to prove \eqref{var:clearing-bound} at $u=2\rho$. Suppose that there exists a
sequence of regular characteristic AC solutions with
$\eta_n=M_n/\rho_n\to0$ and $\vartheta_n\to0$ satisfying
\begin{equation}\label{var:failure}
 m_{B,n}(2\rho_n)>16\pi\mathcal V_{0,n}+\f{M_n}{8}.
\end{equation}

We rescale each solution by its mass scale $M_n$ centered at
$u=\f{3\rho_n}{2}$ as below
\begin{equation*}
  \begin{gathered}
   \widehat u=\f{u-3\rho_n/2}{M_n},\qquad
   \widehat v=\f{v-3\rho_n/2}{M_n},\qquad
   \widehat r_n=\f{r_n}{M_n},\qquad
   \widehat m_n=\f{m_n}{M_n},\qquad
   \widehat Q_n=\f{Q_n}{M_n},\\
   \widehat{\mathfrak e}_n=M_n\mathfrak e_n,\qquad
   \widehat\Omega_n=\Omega_n,\qquad
   \widehat\phi_n=\phi_n,\qquad
   \widehat A_{\widehat u,n}=A_{u,n},
  \end{gathered}
\end{equation*}
and set
\begin{equation*}
    T_n=\f{\rho_n}{32M_n}=\f{1}{32\eta_n}\longrightarrow\infty.
\end{equation*}
Note that each rescaled solution solves
\eqref{eq:mixed}--\eqref{eq:A} with coupling $\widehat{\mathfrak e}_n$, while preserving
\begin{equation*}
    \widehat{\mu}_n=\mu_n, \qquad -\pr_{\widehat u}\widehat r_n(\widehat u,\widehat r_{B,n}(\widehat u))=-\pr_u r(u,r_{B,n}(u))=1.
\end{equation*}
Then the rescaled interval $|\widehat u|\le 4T_n$ corresponds to
$u\in[\f{11}{8}\rho_n ,\f{13}{8}\rho_n]\subset[\f54\rho_n,2\rho_n]$, on which
\begin{gather*}
 \widehat r_{B,n}(\widehat u)=208T_n-\widehat u>4T_n,\qquad
 0\le\widehat m_n\le1,\qquad 1-\mu_n\ge g,\\
 \widehat\vartheta_n
 :=|\widehat{\mathfrak e}_n|\widehat r_{B,n}^{\max}
   \left(1+\sup_{|\widehat u|\le4T_n}|\phi_{B,n}|\right)
 \le C_g M_n|\mathfrak e_n|\cdot\f{\rho_n}{M_n}\cdot H_{0,n}
 =C_g\vartheta_n\longrightarrow0.
\end{gather*}
Here we use \eqref{var:short-scalar} from the proof of \Cref{var:exterior-transport} and $\widehat{\mathfrak e}_n=M_n\mathfrak e_n$.

For each fixed $L\ge1$, applying \Cref{disp:charged} at rescaled radius
$2L$, we can find $u_{n,L}\in[\f{11}{8}\rho_n ,\f{13}{8}\rho_n]\subset[\f54\rho_n,2\rho_n]$
such that
\begin{equation}\label{var:core-dispersion}
 \f{m_n(u_{n,L},2LM_n)}{M_n}\longrightarrow0\qquad\text{as }n\to\infty.
\end{equation}

Now select $L\ge1$ large enough so that $12e^{\f2{gL}}\le 16$. For all sufficiently
large $n$, we have $2LM_n<r_{B,n}(u_{n,L})$. Applying
\Cref{var:mass-recovery} on $u=u_{n,L}$ with $r_0=LM_n$, together with \eqref{var:short-transport}, 
\eqref{var:short-charge} in \Cref{var:exterior-transport} and $m_{B,n}(2\rho_n)\le m_{B,n}(u_{n,L})$, we
obtain
\begin{equation*}
 \f{m_{B,n}(2\rho_n)-16\pi\mathcal V_{0,n}}{M_n}
 \le\f4g\f{m_n(u_{n,L},2LM_n)}{M_n}
    +C_g\bigl(L^{-2}+\eta_n L^{-1}+\vartheta_n^2\bigr).
\end{equation*}
Letting first $n\to\infty$ at fixed $L$ via \eqref{var:core-dispersion}
and then sending $L\to\infty$, we arrive at
\begin{equation*}
 \limsup_{n\to\infty}\f{m_{B,n}(2\rho_n)-16\pi\mathcal V_{0,n}}{M_n}\le0,
\end{equation*}
which contradicts \eqref{var:failure}. This finish the proof of \Cref{var:clearing}.
\end{proof}

\section{Doppler bound along a single incoming cone}
\label{cone:section}

In this section, we establish a quantitative bound for the Doppler
exponent along a single proper incoming characteristic $v=v_B$
terminating at a regular future center point, controlled in terms of
the initial boundary mass ratio and the exterior total variation of
$\alpha$, with constants depending only on the lower bound for $1-\mu$.

On a closed triangle $\overline{\mathcal D(a,v_B)}$ ($a<v_B$) of a
regular characteristic AC solution, we use the boundary-radius clock of
\Cref{subsec:radius-clock} along $v=v_B$, normalized so that $u=0$ on
the initial outgoing cone. Thus 
\begin{equation*}
    r_B(u)=r_B(0)-u, \qquad (-\pr_u r)(u,v_B)=1 \qquad \text{for any } 0\le u<r_B(0).
\end{equation*}
We define the logarithmic
time $\tau\in[0,\infty)$ and boundary mass ratio $\eta(\tau)$ by
\begin{equation}\label{cone:clock}
 \tau=\log\f{r_B(0)}{r_B(u)},\qquad
 \dd\tau=\f{\dd u}{r_B(u)},\qquad
 \eta(\tau)=\f{m_B(u(\tau))}{r_B(u(\tau))},
\end{equation}
which gives
\begin{equation}\label{eq:utau}
 u(\tau)=r_B(0)(1-e^{-\tau}),\qquad r_B(u(\tau))=r_B(0)e^{-\tau}.
\end{equation}

We now state the main theorem of this section.
\begin{theorem}\label{cone:summability}
Fix $g\in(0,1]$ and $\kappa=1/16$, and let a regular characteristic AC solution on a closed
triangle $\overline{\mathcal D(a,v_B)}$ ($a<v_B$) satisfy $1-\mu\ge g$.
In the boundary-radius clock \eqref{cone:clock} along $v=v_B$, define on
the initial outgoing cone $u=0$ ($\tau=0$)
\begin{equation*}
 \begin{gathered}
 H_0=1+|\phi_B(0)|,\qquad
 N_0=\TV_{[\kappa r_B(0),r_B(0)]}\alpha(0,\cdot),\\
 \eta_0=\eta(0),\qquad E_0=\eta_0+N_0^2,\qquad
 \vartheta_0=|\mathfrak e|r_B(0)H_0.
 \end{gathered}
\end{equation*}
Then there exist constants $\varepsilon_*,\vartheta_*,C_*>0$ depending
only on $g$ such that if $E_0\le\varepsilon_*$ and
$\vartheta_0\le\vartheta_*$, then
\begin{align}
 \eta_0+\int_0^\infty\eta(\tau)\dd\tau&\le C_*E_0,
    \label{cone:mass-sum}\\
 \int_0^{r_B(0)}\f{\mu_B(u)}{r_B(u)\bigl(1-\mu_B(u)\bigr)}\dd u
   &\le C_*E_0. \label{cone:optical-bound}
\end{align}
In particular,
\begin{equation}\label{cone:charged-optical-bound}
 \int_0^U\f{\mu_B(u)-Q_B(u)^2/r_B(u)^2}
              {r_B(u)\bigl(1-\mu_B(u)\bigr)}\dd u
 \le C_*E_0,\qquad 0\le U<r_B(0).
\end{equation}
\end{theorem}

Since all quantities in \Cref{cone:summability} are invariant under
$u$-dependent residual gauge transformations (see \Cref{subsec:radius-clock}),
we work in the outer gauge $A_u(u,v_B)=0$ throughout the rest of
this section.

Define
\begin{equation}\label{cone:previous-sum}
 S(T)=\eta_0+\int_0^T\eta(\tau)\dd\tau\qquad (T\ge0),
\end{equation}
which is continuous and nondecreasing on $[0,\infty)$. Integrating
$\f{\dd \eta}{\dd \tau}=\eta+\f{\dd m_B}{\dd u}\le\eta$ yields
\begin{equation}\label{cone:stage}
 0\le\eta(\tau)\le S(T)\qquad (0\le\tau\le T).
\end{equation}

\subsection{Spacetime bulk estimate}
\label{cone:subsec-bulk}

For each $\tau\ge0$, define
\begin{equation*}
    x_v(\tau):= \f{r(u(\tau),v)}{r_B(u(\tau))}
\end{equation*}
and let 
\begin{equation*}
    \mathcal E(\tau):=\{v\in [u(\tau), v_B]:\ \kappa\le x_v(\tau)\le 1\}, \qquad \kappa\in(0, \tfrac{1}{16}].
\end{equation*}
 On each
outgoing cone $u=u(\tau)$, we then set
\begin{equation*}
 N(\tau)=\TV_{\mathcal E(\tau)}\alpha(u(\tau),\cdot),\qquad
 V(\tau)=\f{\Var_{[r_B/8,r_B]}\alpha(u(\tau),\cdot)}{r_B},\qquad
 F(\tau,v)=\f{\mathrm d}{\mathrm d\tau}\alpha(u(\tau),v).
\end{equation*}
Note that by \eqref{eq:alpha-transport} we have
\begin{equation}\label{eq:F}
 F=r_B\bigl(\pr_r(-\pr_u r) \c (\alpha-\phi)+\ii\mathfrak e \f{-\pr_u r}{1-\mu}\f{Q\phi}{r}-\ii\mathfrak e A_u\alpha\bigr).
\end{equation}

The following lemma establishes a uniform integral bound for the radial
weight $1-x_v$ along incoming characteristics.

\begin{lemma}\label{cone:lem-ray-weight}
Let $\kappa\in(0, \f{1}{16}]$. For
$S(T)$ and $\vartheta_0$ sufficiently small depending only on $g$ and $\kappa$, we have
\begin{equation}\label{cone:ray-weight}
 \int_{\{\tau\in[s,T]:\,v\in\mathcal E(\tau)\}}
       \bigl(1-x_v(\tau)\bigr)\dd\tau
 \le 2(1-\kappa)
 \qquad\text{for all }s\in[0,T]\text{ and }v\in\mathcal E(s).
\end{equation}
Moreover, it holds
\begin{equation*}
 \mathcal E(\tau)\subseteq\mathcal E(s)
 \qquad\text{for all }0\le s\le\tau\le T.
\end{equation*}
\end{lemma}

\begin{proof}
Applying \eqref{eq:outer-scalar-increment} in \Cref{lem:outer-gauge-bounds} together with
\eqref{cone:clock} and \eqref{eq:utau} gives
\begin{equation*}
 |\phi_B(u(\tau))-\phi_B(0)|^2
 \le C_g m_B(0)\int_0^{u(\tau)}\f{\dd u}{r_B(u)^2}
 =C_g\eta_0(e^\tau-1).
\end{equation*}
Combining this with \eqref{eq:radial-oscillation} of \Cref{lem:radial-scalar} and
$\eta\le S(T)\le1$, we obtain on $[\kappa r_B,r_B]$
\begin{equation}\label{cone:exterior-scalar-charge}
 |\phi|\le H(\tau):= C_{g,\kappa} H_0 e^{\tau/2},\qquad
 \vartheta(\tau):=|\mathfrak e|r_B H(\tau)
 \le C_{g,\kappa}\vartheta_0 e^{-\tau/2},
\end{equation}
with $H(\tau)\ge1$. Substituting \eqref{cone:exterior-scalar-charge} into
\eqref{cone:local-charge} in \Cref{lem:radial-charge} and choosing $\vartheta_0$ sufficiently small
depending only on $g$ and $\kappa$, we infer that
\begin{equation}\label{cone:exterior-Q}
 \f{Q^2}{r^2}\le C_g\vartheta^2\mu\le\f12\mu
 \qquad\text{for all }r\in[\kappa r_B,r_B].
\end{equation}
Consequently, using \eqref{eq:outer-speed} in \Cref{lem:outer-gauge-bounds} and \eqref{eq:radial-speed}
together with $\mu\le2\eta/\kappa$ on $[\kappa r_B,r_B]$, we derive
\begin{equation}\label{eq:est-prur1}
 e^{-C_{g,\kappa}\eta}\le-\pr_u r\le1,\qquad
 0\le\pr_r(-\pr_u r)\le\f{C_{g,\kappa}\eta}{r_B}.
\end{equation}
Integrating from $r$ to $r_B$ then yields
\begin{equation*}
 0\le1+\pr_u r\le C_{g,\kappa}\eta(1-x_v).
\end{equation*}
Therefore, for any $v\in\mathcal E(\tau)$, we obtain
\begin{equation}\label{eq:dxvdtau}
 \f{\mathrm d x_v}{\mathrm d\tau}
 =x_v+\pr_u r
 \le-(1-C_{g,\kappa}\eta)(1-x_v)\le-\tfrac12(1-x_v),
\end{equation}
provided that $S(T)$ is sufficiently small depending only on $g$ and $\kappa$ (so that $C_{g,\kappa}\eta\le C_{g,\kappa}S(T)\le\tfrac12$).

Evaluating \eqref{eq:dxvdtau} at $x_v=\kappa$ now gives
\begin{equation*}
 \left.\f{\mathrm d x_v}{\mathrm d\tau}\right|_{x_v=\kappa}
 \le-\f12(1-\kappa)<0 \qquad\implies \qquad  \mathcal E(\tau)\subseteq\mathcal E(s)
 \qquad\text{for all }0\le s\le\tau\le T.
\end{equation*}
In particular, for any $s\in[0,T]$ and
$v\in\mathcal E(s)$, the set $\{\tau\in[s,T]:v\in\mathcal E(\tau)\}$ is
a single closed interval ending where $x_v(\tau)=\kappa$ or at
$\tau=T$. Integrating \eqref{eq:dxvdtau} over this interval implies
\eqref{cone:ray-weight} as stated.
\end{proof}

Equipped with \Cref{cone:lem-ray-weight}, we are able to control $N(\tau)$ and the bulk
integral of $V(\tau)$. 

\begin{lemma}\label{cone:cap-variation}
Under the assumptions of \Cref{cone:lem-ray-weight}, if $S:=S(T)$ and
$\vartheta_0$ are sufficiently small depending only on $g$ and $\kappa$,
then the following bulk estimate holds:
\begin{equation}\label{cone:variance-sum}
\begin{aligned}
     \sup_{\tau\in[0,T]}N(\tau)
 +\left(\int_0^T V(\tau)\dd\tau\right)^{\f12}
 +\int_0^T |F(\tau,v_B)|\dd\tau
 \le C_{g,\kappa}\bigl(N_0+S^{\f32}+\vartheta_0^2\sqrt S\bigr).
\end{aligned}
\end{equation}
\end{lemma}

\begin{proof}
Fix $\tau\in[0,T]$. Since $\mathcal E(\tau)\subseteq\mathcal E(s)$ for
all $s\in[0,\tau]$ by \Cref{cone:lem-ray-weight}, the integral equation
\begin{equation*}
 \alpha(u(\tau),v)=\alpha(0,v)+\int_0^\tau F(s,v)\dd s
\end{equation*}
holds on $\mathcal E(\tau)$. Differentiating in $v$, we obtain that for $X:=\pr_v\alpha$ and $G:=\pr_v F$,
\begin{equation}\label{eq:X1}
    X(\tau,v)=X(0,v)+\int_0^\tau G(s,v)\dd s
\end{equation}
in the sense of weak derivative.

On the other hand, based on \Cref{def:AC}, \eqref{eq:F} and \eqref{eq:est-prur1}, we infer that
\begin{equation*}
    \sup_{\tau\in[0,T]} N(\tau)+\sup_{\tau\in[0,T]} \TV_{\mathcal E(\tau)} F(\tau,\c)<\infty.
\end{equation*}
This indicates that both  $X(\tau,\c)$ and $ \int_0^\tau G(s,\c) \dd s$ belong to $L^1(\mathcal E(\tau))$, and hence \eqref{eq:X1} holds for a.e. $v\in \mathcal E(\tau)$. Taking the absolute value of \eqref{eq:X1} yields
\begin{equation}\label{eq:X2}
 |X(\tau,v)|\le |X(0,v)|+\int_0^\tau |G(s,v)|\dd s
 \qquad\text{for a.e. }v\in\mathcal E(\tau).
\end{equation}
To proceed, we first integrate it over $v\in\mathcal E(\tau)$ and deduce
\begin{equation}\label{cone:weighted-current-integral0}
 \sup_{\tau\in[0,T]}N(\tau)
 \le N_0+\int_0^T\TV_{\mathcal E(s)}F(s,\cdot)\dd s.
\end{equation}
Meanwhile, multiplying \eqref{eq:X2} by $1-x_v(\tau)\ge0$ and applying Tonelli's theorem and \Cref{cone:lem-ray-weight}, we obtain 
\begin{equation}\label{cone:weighted-current-integral1}
 \int_0^T\!\int_{\mathcal E(\tau)}(1-x_v)|X|\dd v\dd\tau
 \le 2(1-\kappa)\left(N_0+\int_0^T\TV_{\mathcal E(s)}F(s,\cdot)\dd s\right).
\end{equation}

Next, choosing $c_0=\alpha(u(\tau),r_B/8)$, we have
\begin{equation*}
    |\alpha(r)-\alpha(r_B/8)|^2\le N(\tau)\int_{r_B/8}^r|\pr_r\alpha(s)|\dd s.
\end{equation*}
 Noting that $0<\kappa<\f18$, it then follows from Fubini's theorem and change of variables $r\mapsto v$ that
\begin{align*}
 V(\tau)
 &\le\f{N(\tau)}{r_B}\int_{r_B/8}^{r_B}\int_{r_B/8}^r
      |\pr_r\alpha(s)|\dd s\dd r\\
 &=N(\tau)\int_{r_B/8}^{r_B}\left(1-\f{s}{r_B}\right)
    |\pr_r\alpha(s)|\dd s
 \le N(\tau)\int_{\mathcal E(\tau)}(1-x_v)|X|\dd v.
\end{align*}
Integrating over $[0,T]$ and applying
\eqref{cone:weighted-current-integral0} and \eqref{cone:weighted-current-integral1}, we arrive at
\begin{equation}\label{cone:NV-reduction}
 \sup_{\tau\in[0,T]}N(\tau)
 +\left(\int_0^T V(\tau)\dd\tau\right)^{\f12}
 \le C\left(N_0+\int_0^T\TV_{\mathcal E(s)}F(s,\cdot)\dd s\right). \\[2mm]
\end{equation}

The remaining task is to estimate
$\int_0^T\bigl(\TV_{\mathcal E(\tau)}F(\tau,\c)+|F(\tau,v_B)|\bigr)\dd\tau$.
To this end, define on $[\kappa r_B,r_B]$ the norm
\begin{equation*}
 \|f\|_*:=\|f\|_\infty+\TV f,
\end{equation*}
which satisfies the algebra inequality
$\|f_1 f_2\|_*\le\|f_1\|_*\|f_2\|_*$.

Recall from \eqref{eq:F} that 
\begin{equation}\label{eq:F1}
 F=r_B\bigl(\pr_r(-\pr_u r) \c (\alpha-\phi)+\ii\mathfrak e \f{-\pr_u r}{1-\mu}\f{Q\phi}{r}-\ii\mathfrak e A_u\alpha\bigr).
\end{equation}
Using $\pr_r\phi=\f{\alpha-\phi}{r}$,  \Cref{lem:radial-scalar},
\eqref{cone:exterior-scalar-charge}, and $\sqrt\eta\le1\le H$, we derive
\begin{equation}\label{eq:starnormbound}
 \|\phi\|_*\le C_{g,\kappa} H,\qquad 
 \|\alpha-\phi\|_*\le C_{g,\kappa}(N+\sqrt\eta),\qquad
 \|\alpha\|_*\le\|\phi\|_*+\|\alpha-\phi\|_*\le C_{g,\kappa}(H+N).
\end{equation}
Next, since $\f{-\pr_u r}{1-\mu}>0$ and $m\ge0$ are nondecreasing in $r$, applying \eqref{eq:ratio}, \Cref{lem:radial-scalar} and using
$\|r^{-1}\|_*\le \f{2}{\kappa r_B}$, we obtain
\begin{equation*}
 \ab\|\f{-\pr_u r}{1-\mu}\|_*\le C_g,\qquad \|\mu\|_*\le 2\|m\|_*\|r^{-1}\|_*\le C_\kappa\eta.
\end{equation*}
Meanwhile, employing \eqref{eq:radial-Q} together with \eqref{cone:exterior-scalar-charge}, \eqref{cone:exterior-Q} and
$\int_{\kappa r_B}^{r_B}|\alpha-\phi|\dd r\le C_g r_B\sqrt\eta$ yields
\begin{equation*}
 |Q|\le C_g r_B\vartheta \sqrt\eta, \qquad \TV Q\le C_g r_B\vartheta\sqrt\eta,
\end{equation*}
and consequently
\begin{equation*}
 \ab\|\f{Q}{r}\|_*\le \|Q\|_*\,\|r^{-1}\|_* \le C_{g,\kappa}\vartheta\sqrt\eta.
\end{equation*}
Combining these estimates with 
\begin{equation*}
    \pr_r(-\pr_u r)=\f{-\pr_u r}{1-\mu}\c\f{\mu-Q^2/r^2}{r}, \qquad \pr_r A_u=\f{(-2)(-\pr_u r)}{1-\mu}\c \f{Q}{r^2} \quad\text{with } A_u(r_B)=0,
\end{equation*}
we infer
\begin{equation*}
 r_B\|\pr_r(-\pr_u r)\|_*\le C_{g,\kappa}\eta,\qquad
 |\mathfrak e|r_B\|A_u\|_*
 \le C_{g,\kappa}\vartheta^2 H^{-1}\sqrt\eta.
\end{equation*}
Incorporating all above bounds into 
\eqref{eq:F1} and noting that $H\ge1$, we 
arrive at
\begin{equation}\label{cone:forcing-TV}
 \|F\|_*\le C_{g,\kappa}\bigl[\eta(N+\sqrt\eta)
                     +\vartheta^2\sqrt\eta(1+N)\bigr].
\end{equation}
Integrating \eqref{cone:forcing-TV} over $[0,T]$, we hence obtain
\begin{equation}\label{cone:F-int}
 \int_0^T\|F\|_*\dd\tau
 \le C_{g,\kappa}\left[(S+\vartheta_0^2\sqrt S)\sup_{\tau\in[0,T]}N(\tau)
              +S^{\f32}+\vartheta_0^2\sqrt S\right].
\end{equation}
Here we use \eqref{cone:exterior-scalar-charge} to estimate 
\begin{equation*}
    \int_0^T\vartheta^2\dd\tau\le C_{g,\kappa}\int_0^T\vartheta^2_0 e^{-\tau}\dd\tau \le C_{g,\kappa}\vartheta_0^2.
\end{equation*}
Substituting \eqref{cone:F-int} into \eqref{cone:NV-reduction} and
choosing $S$ and $\vartheta_0$ sufficiently small depending only on $g$ and $\kappa$, we conclude
\begin{equation*}
 \sup_{\tau\in[0,T]}N(\tau)
 +\left(\int_0^T V(\tau)\dd\tau\right)^{\f12}
 \le C_{g,\kappa}\bigl(N_0+S^{\f32}+\vartheta_0^2\sqrt S\bigr).
\end{equation*}
Inserting this back into \eqref{cone:F-int} also bounds
$\int_0^T|F(\tau,v_B)|\dd\tau\le\int_0^T\|F\|_*\dd\tau$ by the same
right-hand side, which proves \eqref{cone:variance-sum}.
\end{proof}

\subsection{Closure of uniform Doppler bound}
\label{cone:subsec-closure}

We are in a position to complete the proof of \Cref{cone:summability}.

\begin{proof}[Proof of \Cref{cone:summability}]
Suppose $S(T)\le \varepsilon_*^{\f12}$ holds for some $T>0$. For each $\tau\in[0,T]$, 
by \eqref{cone:stage} and
\eqref{cone:exterior-scalar-charge}, we have
\begin{equation*}
    \eta(\tau)\le S(T)\le \varepsilon_*^{\f12}, \qquad |\mathfrak e|r_B(u(\tau))(1+|\phi_B(u(\tau))|)\le C_g\vartheta(\tau)\le C_g\vartheta_*.
\end{equation*}
 Choosing $\varepsilon_*,\vartheta_*$ small
enough depending only on $g$, we can apply \Cref{var:clearing} with $\rho=\f{r_B(u(\tau))}{8}$ on $\overline{\mathcal D(a,v_B)}$, and thus deduce
\begin{equation}\label{var:clearing-bound1}
    m_B(u(\tau)+2\rho)\le 16\pi\Var_{[ r_B/8,r_B]} \alpha(u(\tau), \c)+\tfrac18 m_B(u(\tau)).
\end{equation}
Observe by \eqref{eq:utau} that
\begin{equation*}
    u(\tau)+2\rho=r_B(0)(1-\tfrac34e^{-\tau})=u(\tau+d) \qquad\text{with } d=\log\f43.
\end{equation*}
Therefore, dividing
\eqref{var:clearing-bound1} by $r_B(u(\tau)+2\rho)=6\rho$ yields
\begin{equation}\label{cone:mass-recurrence}
 \eta(\tau+d)\le\f16\eta(\tau)+\f{64\pi}{3}V(\tau),
 \qquad 0\le\tau\le T.
\end{equation}
If $0\le T\le d$, thanks to $\f{\dd \eta}{\dd \tau}\le\eta$, we obtain
\begin{equation}\label{eq:estSTfinite}
    S(T)\le S(d)\le \eta_0 e^{d}\le \tfrac43\eta_0.
\end{equation}
When $T\ge d$, integrating
\eqref{cone:mass-recurrence} over $[0, T-d]$ and applying \Cref{cone:cap-variation}, together with $\f{\dd \eta}{\dd \tau}\le\eta$, we derive
\begin{align*}
    \int_0^T \eta(\tau) \dd\tau&\le \f13\eta_0+\f16\int_0^{T-d} \eta(\tau)\dd\tau+\f{64\pi}{3}\int_0^{T-d}V(\tau)\dd\tau\\
    &\le \f13\eta_0+\f16\int_0^{T} \eta(\tau)\dd\tau+C_g\ab(N_0^2+S(T)^3+\vartheta_0^2S(T)).
\end{align*}
Absorbing $\f16\int_0^{T} \eta(\tau)\dd\tau$ on the RHS yields
\begin{equation}\label{cone:closed-induction}
 S(T)\le C_g\bigl(E_0+S(T)^3+\vartheta_0^4 S(T)\bigr)\le C_g\ab(E_0+(\varepsilon_*+\vartheta_*^4)S(T)).
\end{equation}
Therefore, combining with \eqref{eq:estSTfinite}, by taking $\varepsilon_*,\vartheta_*$ sufficiently
small depending on $g$, we arrive at
\begin{equation*}
 S(T)\le 2C_g E_0\le 2C_g \varepsilon_*\le \tfrac12 \varepsilon_*^{\f12}.
\end{equation*}
Since $S(0)=\eta_0\le E_0<\varepsilon_*^{\f12}$ and
$S$ is continuous, the bootstrap closes for all $T\ge0$, and letting
$T\to\infty$ proves \eqref{cone:mass-sum}.

Finally, noting that $\mu_B=2\eta$, $1-\mu_B\ge g$, and $\mathrm d u/r_B=\mathrm d\tau$, from \eqref{cone:mass-sum} we derive 
\begin{align*}
   \int_0^{r_B(0)}\f{\mu_B(u)}{r_B(u)\bigl(1-\mu_B(u)\bigr)}\dd u\le C_g\int_0^{\infty} \eta(\tau)\dd\tau \le C_g E_0.
\end{align*}
This further implies
\eqref{cone:charged-optical-bound} as $Q_B^2/r_B^2\ge0$, finishing the proof of \Cref{cone:summability}.
\end{proof}

For future use, we deduce the pointwise bounds for $\mu_B,\alpha_B-\phi_B$ and $\phi_B$ as well.
\begin{corollary}\label{cone:pointwise-consequences}
Under the same assumptions of \Cref{cone:summability}, we have
\begin{align}
 \sup_{0\le u<r_B(0)}
       \bigl(\mu_B(u)+|\alpha_B(u)-\phi_B(u)|^2\bigr)
      &\le C_g E_0,\label{cone:pointwise-bound}\\
 \sup_{0\le u<r_B(0)}|\phi_B(u)|
      &\le C_g(|\phi_B(0)|+1).\label{cone:scalar-uniform-bound}
\end{align}
\end{corollary}

\begin{proof}
By \Cref{cone:summability} and \eqref{cone:stage}, we have
$\mu_B=2\eta\le 2C_*E_0$ and $S(T)\le C_*E_0$ for every $T>0$. Applying
\Cref{cone:cap-variation} on $[0,T]$ gives
\begin{equation*}
 \sup_{0\le\tau\le T}N(\tau)+\int_0^T|F(\tau,v_B)|\dd\tau
 \le C_g\sqrt{E_0}.
\end{equation*}
Combining with \eqref{eq:starnormbound} in the proof of \Cref{cone:cap-variation}, we then obtain
\begin{align*}
    |\alpha_B-\phi_B|&\le C_g(\sqrt\eta+N)\le C_g\sqrt{E_0}, \\
    |\alpha_B(u(\tau))-\alpha_B(0)|&\le \int_0^{\tau}|F(s,v_B)|\dd s\le C_g\sqrt{E_0}.
\end{align*}
It consequently follows that
\begin{equation*}
    |\phi_B(u)|\le |\alpha_B(u)-\phi_B(u)|+|\alpha_B(u)-\alpha_B(0)|+|\alpha_B(0)-\phi_B(0)|+|\phi_B(0)|\le C_g\ab(|\phi_B(0)|+1).
\end{equation*}
This completes the proof.
\end{proof}

\section{Global Doppler and geometric bounds}
\label{sec:terminal-to-uniform}

In this section, we propagate the finite terminal Doppler exponent assumption
along $v=v_*$ to a uniform Doppler exponent bound throughout
$\mathcal D(0,v_*)$ with the aid of \Cref{cone:summability} and
deduce the resulting global geometric and field estimates together
with late-triangle smallness of $\mu+|\alpha-\phi|^2$.

\subsection{Vanishing exterior variation of \texorpdfstring{$\alpha$}{}}
\label{cone:terminal-exterior-section}

Fix a sufficiently late original outgoing cone $u=a<v_*$. For any $a\le u<v_*$, we introduce the boundary-radius clock 
\begin{equation*}
  R_0=r(a,v_*),\qquad
 \widehat u=r(a,v_*)-r(u,v_*),\qquad 0\le\widehat u<R_0.
\end{equation*}
Thus $u=a$ corresponds to $\widehat u=0$, and
\begin{equation*}
  \f{\dd\widehat u}{\dd u}=-\pr_u r(u,v_*)>0,\qquad
 r_T(\widehat u)=R_0-\widehat u,\qquad
 -\pr_{\widehat u}r(\widehat u,v_*)=1.
\end{equation*}
This also gives
\begin{equation*}
    A_{\widehat u}=A_u \f{\dd u}{\dd \widehat u}, \qquad D_{\widehat u}=\pr_{\widehat u}+\ii\mathfrak e A_{\widehat u}.
\end{equation*}

Take $\kappa_e=\f{\kappa}{2}=\f{1}{32}$ and set
\begin{equation*}
  \tau=\log\f{R_0}{r_T},\qquad
 \eta_T=\f{m_T}{r_T},\qquad H_T=1+|\phi_T|,\qquad
 \vartheta_T=|\mathfrak e|r_TH_T.
\end{equation*}
We then define $v_e(\widehat u)$ by
\begin{equation*}
  r(\widehat u,v_e(\widehat u))=\kappa_e r_T(\widehat u),
\end{equation*}
and denote the exterior region by
\begin{equation*}
  \mathcal E_T=\{(\widehat u,v):0\le\widehat u<R_0,\
                         v_e(\widehat u)\le v\le v_*\}.
\end{equation*}

Applying \Cref{cone:lem-ray-weight,cone:cap-variation}, we show that the outging total variation of $\alpha$ in the exterior region vanishes as approaching $v=v_*$.
\begin{lemma}\label{cone:terminal-quiet}
  On the outgoing cones in $\mathcal E_T$, we have
  \begin{equation}\label{cone:quiet-exterior}
    N_e(\widehat u):=
       \TV_{[v_e(\widehat u),v_*]}
                         \alpha(\widehat u,\cdot)
    \longrightarrow0
    \qquad\text{as }\widehat u\uparrow R_0.
  \end{equation}
\end{lemma}

\begin{proof}
    As in the proof of \Cref{cone:cap-variation}, we write 
    \begin{align*}
        N_e(\tau)&=N_e(\widehat u(\tau)), \qquad v_e(\tau)=v_e(\widehat u(\tau)), \qquad X(\tau,v)=\pr_v\alpha(\widehat u(\tau),v), \\
        F(\tau,v)&=\f{\mathrm d}{\mathrm d\tau}\alpha(\widehat u(\tau),v), \qquad G(\tau,v)=\pr_v F(\tau,v).
    \end{align*}
   According to \Cref{gt:prop-terminal}, we may choose $a<v_*$ sufficiently close to $v_*$ so that
\begin{equation*}
S_T(\infty):=\eta_T(0)+\int_0^\infty\eta_T(\tau)\dd\tau
  \qquad\text{and}\qquad
  \vartheta_T(0)
\end{equation*}
are sufficiently small depending only on $g$, such that \Cref{cone:lem-ray-weight,cone:cap-variation} apply with $\kappa_e=\f{1}{32}$. 

Consequently, using \eqref{eq:X2} as in the proof of \Cref{cone:cap-variation}, we have
\begin{equation*}
  |X(\tau,v)|\le |X(0,v)|+\int_0^\tau |G(s,v)|\dd s
  \qquad\text{for a.e.\ }v\in\mathcal E_T(\tau):=[v_e(\tau),v_*].
\end{equation*}
Integrating over $v\in\mathcal E_T(\tau)$ gives
\begin{equation}\label{cone:terminal-variation-split}
  N_e(\tau)=\int_{v_e(\tau)}^{v_*}|X(\tau,v)|\dd v
 \le\int_{v_e(\tau)}^{v_*}|X(0,v)|\dd v
     +\int_0^\tau\int_{v_e(\tau)}^{v_*}|G(s,v)|\dd v\dd s.
\end{equation}
Furthermore, employing \eqref{cone:variance-sum}  and \eqref{cone:F-int} in \Cref{cone:cap-variation} and its proof yields
\begin{equation}\label{cone:terminal-source-integrable}
  \sup_{\tau\in[0,\infty]}N_e(\tau)+\int_0^{\infty}\int_{v_e(s)}^{v_*}|G(s,v)|\dd v\dd s
  \le C_g\ab(N_e(0)+S_T(\infty)^{\f32}+\vartheta_T(0)^2\sqrt{S_T(\infty)}).
  \end{equation}

We turn to show that both integrals on the RHS of \eqref{cone:terminal-variation-split} vanish as $\tau\to\infty$. Notice that in the original double-null coordinates we have $u(\tau)<v_e(\tau)<v_*$ and $u(\tau)\uparrow v_*$ as $\tau\to\infty$, which implies $v_e(\tau)\uparrow v_*$. Since $X(0,\cdot)\in L^1([v_e(0),v_*])$, we immediately obtain
\begin{equation*}
  \int_{v_e(\tau)}^{v_*}|X(0,v)|\dd v\longrightarrow0
  \qquad\text{as }\tau\to\infty.
\end{equation*}
For the second integral, we extend $|G(s,v)|$ by zero outside $\{(s,v):s\ge0,\,v\in\mathcal E_T(s)\}$, and denote this extension by $\widetilde G(s,v)$ on $[0,\infty)\times[v_e(0),v_*]$. By \eqref{cone:terminal-source-integrable}, we have $\widetilde G\in L^1([0,\infty)\times[v_e(0),v_*])$. Meanwhile, since $v_e(\tau)\uparrow v_*$,
\begin{equation*}
  \mathbf 1_{\{v\ge v_e(\tau)\}}\widetilde G(s,v)\longrightarrow0
  \qquad\text{for a.e.\ }(s,v)\in[0,\infty)\times[v_e(0),v_*]
\end{equation*}
as $\tau\to\infty$. In light of $\mathcal E_T(\tau)\subseteq\mathcal E_T(s)$ ($0\le s\le\tau$) from \Cref{cone:lem-ray-weight} and employing the dominated convergence theorem, we deduce
\begin{equation*}
  \int_0^\tau\int_{v_e(\tau)}^{v_*}|G(s,v)|\dd v\dd s
  \le\int_0^\infty\int_{v_e(0)}^{v_*}\mathbf 1_{\{v\ge v_e(\tau)\}}\widetilde G(s,v)\dd v\dd s
  \longrightarrow0
  \qquad\text{as }\tau\to\infty.
\end{equation*}
Substituting these into \eqref{cone:terminal-variation-split}, we conclude that $N_e(\tau)\to0$ as $\tau\to\infty$, which establishes \eqref{cone:quiet-exterior}.
\end{proof}

\subsection{Uniform Doppler exponent bound}
\label{cone:completion-section}

For the remainder of this section, we work in the original double-null coordinates $(u,v)$ and center gauge. Combining \Cref{gt:prop-terminal} and \Cref{cone:terminal-quiet} with \Cref{cone:summability,cone:pointwise-consequences}, we now establish the uniform Doppler exponent bound on $\mathcal D(0,v_*)$.

\begin{proposition}\label{main:uniform}
Under the assumptions of \Cref{thm:main}, the Doppler exponent is uniformly bounded on $\mathcal D(0,v_*)$:
\begin{equation}\label{main:uniform-conclusion}
  \sup_{\mathcal D(0,v_*)}\gamma_Q<\infty.
\end{equation}
Moreover, we have the following uniform pointwise bounds
\begin{align}
  \lim_{a_0\uparrow v_*}\sup_{\mathcal D(a_0,v_*)}
      \bigl(\mu+|\alpha-\phi|^2\bigr)&=0,
      \label{eq:terminal-late-smallness}\\
  \sup_{\mathcal D(0,v_*)}\bigl(|\alpha|+|\phi|\bigr)&<\infty.
      \label{eq:bounded-outgoing-scalars}
\end{align}
\end{proposition}

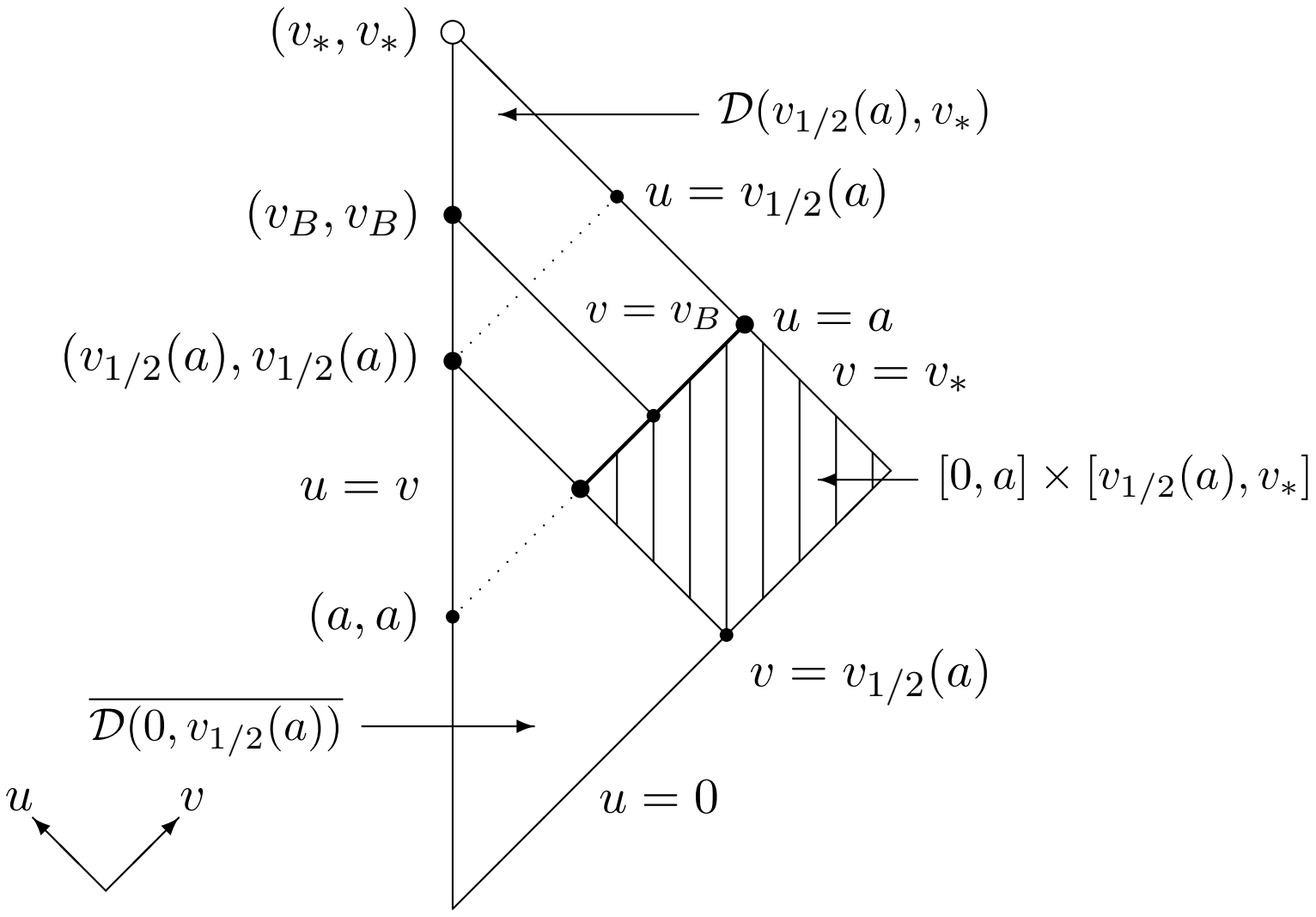
\begin{figure}[htb]
\centering
\begin{picture}(320,224)
 % Vertical regular center axis u = v (stops cleanly at the open circle at (112,206))
 \put(112,14){\line(0,1){189.5}}
 % Initial outgoing cone u = 0 and terminal incoming characteristic v = v_*
 \put(112,14){\line(1,1){96}}
 \put(208,110){\line(-1,1){94.2}}
 % Dividing incoming characteristic v = v_{1/2}(a)
 \put(172,74){\line(-1,1){60}}
 % Outgoing cone u = a: dotted inside \overline{\mathcal D(0,v_{1/2}(a))},
 % bold on the initialization segment {a} x [v_{1/2}(a), v_*]
 \qbezier[14](112,78)(126,92)(140,106)
 {\thicklines
  \put(140,106){\line(1,1){36}}
 }
 % Vertical hatching inside the compact terminal rectangle [0,a] x [v_{1/2}(a), v_*]
 \put(148,98){\line(0,1){16}}
 \put(156,90){\line(0,1){32}}
 \put(164,82){\line(0,1){48}}
 \put(172,74){\line(0,1){64}}
 \put(180,82){\line(0,1){56}}
 \put(188,90){\line(0,1){40}}
 \put(196,98){\line(0,1){24}}
 \put(204,106){\line(0,1){8}}
 % Representative incoming ray v = v_B initialized on u = a
 \put(156,122){\line(-1,1){44}}
 % Dotted outgoing cone u = v_{1/2}(a) bounding the late triangle \mathcal D(v_{1/2}(a), v_*)
 \qbezier[18](112,134)(130,152)(148,170)
 % Key vertices
 \put(112,206){\circle{5}}
 \put(112,166){\circle*{3.5}}
 \put(112,134){\circle*{3.5}}
 \put(112,78){\circle*{3}}
 \put(172,74){\circle*{3}}
 \put(140,106){\circle*{3.5}}
 \put(156,122){\circle*{3}}
 \put(176,142){\circle*{3.5}}
 \put(148,170){\circle*{3}}
 % Labels along the axis (left)
 \put(105,206){\makebox(0,0)[r]{$(v_*,v_*)$}}
 \put(105,166){\makebox(0,0)[r]{$(v_B,v_B)$}}
 \put(105,134){\makebox(0,0)[r]{$(v_{1/2}(a),v_{1/2}(a))$}}
 \put(105,106){\makebox(0,0)[r]{$u=v$}}
 \put(105,78){\makebox(0,0)[r]{$(a,a)$}}
 % Characteristic labels
 \put(144,42){\makebox(0,0)[tl]{$u=0$}}
 \put(177,71){\makebox(0,0)[tl]{$v=v_{1/2}(a)$}}
 \put(195,127){\makebox(0,0)[bl]{$v=v_*$}}
 \put(182,143){\makebox(0,0)[l]{$u=a$}}
 \put(154,170){\makebox(0,0)[l]{$u=v_{1/2}(a)$}}
 \put(141,141){\makebox(0,0)[bl]{\small $v=v_B$}}
 % Region pointer arrows and labels
 \put(166,188){\vector(-1,0){44}}
 \put(170,188){\makebox(0,0)[l]{\small $\mathcal D(v_{1/2}(a),v_*)$}}
 \put(214,108){\vector(-1,0){22}}
 \put(218,108){\makebox(0,0)[l]{\small $[0,a]\times[v_{1/2}(a),v_*]$}}
 \put(92,54){\vector(1,0){38}}
 \put(88,54){\makebox(0,0)[r]{\small $\overline{\mathcal D(0,v_{1/2}(a))}$}}
 % Null coordinate compass (bottom-left)
 \put(36,18){\vector(-1,1){16}}
 \put(36,18){\vector(1,1){16}}
 \put(17,38){\makebox(0,0){$u$}}
 \put(55,38){\makebox(0,0){$v$}}
\end{picture}
\caption{Decomposition of $\mathcal D(0,v_*)$ in the proof of \Cref{main:uniform}.}
%The family of incoming cones $v=v_B\in[v_{1/2}(a),v_*)$, initialized on the bold segment of $u=a$ where $r(a,v_B)\ge r_T(a)/2$, sweeps out $\{a\le u\le v<v_*,\,v\ge v_{1/2}(a)\}$ and contains the late triangle $\mathcal D(v_{1/2}(a),v_*)$ above the dotted line $u=v_{1/2}(a)$. The remaining part of $\mathcal D(0,v_*)$ is covered by the compact proper triangle $\overline{\mathcal D(0,v_{1/2}(a))}$ and the shaded positive-radius terminal rectangle $[0,a]\times[v_{1/2}(a),v_*]$.}
\label{fig:uniform-covering}
\end{figure}

\begin{proof}
For sufficiently late $a<v_*$, by \Cref{gt:cor-late-gap} and \Cref{gt:prop-terminal} we have
\begin{equation*}
    1-\mu\ge g:=g_*>0 \quad\text{on } \mathcal D(a,v_*), \qquad \eta_T(a)\le 1.
\end{equation*}
 Since $\pr_v r(a,\cdot)>0$, there is a unique $v_{1/2}(a)\in(a,v_*)$ so that $r(a,v_{1/2}(a))=\f12 r_T(a)$. For any fixed $v_B\in[v_{1/2}(a),v_*)$, thanks to $\kappa_e=\f{\kappa}{2}$ we infer (see \Cref{fig:uniform-covering} as below)
 \begin{equation*}
     \tfrac12 r_T(a)\le r(a,v_B)<r_T(a) \quad \implies \quad [\kappa r(a,v_B),r(a,v_B)]\subseteq[\kappa_e r_T(a),r_T(a)].
 \end{equation*}
  Together with $\pr_r m\ge 0$, the initial quantities $\eta_0$ and $N_0$ of \Cref{cone:summability} on $u=a$ satisfy
\begin{equation*}
  \eta_0=\f{m(a,v_B)}{r(a,v_B)}\le\f{m_T(a)}{r_T(a)/2}=2\eta_T(a),
  \qquad
  N_0=\TV_{[\kappa r(a,v_B),r(a,v_B)]}\alpha(a,\cdot)\le N_e(a),
\end{equation*}
where $N_e(a):=\TV_{[\kappa_e r_T(a),r_T(a)]}\alpha(a,\cdot)$. Moreover, applying \eqref{eq:radial-oscillation} in \Cref{lem:radial-scalar} over $[r(a,v_B),r_T(a)]$ and using $r(a,v_B)\le r_T(a)$, we deduce
\begin{equation*}
  H_0=1+|\phi(a,v_B)|\le H_T(a)+C_g\sqrt{\eta_T(a)}\le C_g H_T(a),
  \qquad
  \vartheta_0=|\mathfrak e|r(a,v_B)H_0\le C_g\vartheta_T(a).
\end{equation*}
In particular, these give
\begin{equation*}
    E_0=\eta_0+N_0^2\le 2\eta_T(a)+N_e(a)^2=:E_T(a). 
\end{equation*}
 Notice that from \Cref{gt:prop-terminal} and \Cref{cone:terminal-quiet}, we have 
\begin{equation*}
    E_T(a)\longrightarrow0, \qquad \vartheta_T(a)\longrightarrow0 \qquad\text{as } a\uparrow v_*
\end{equation*}
  Thus, selecting $a<v_*$ sufficiently close to $v_*$, we are able to apply \Cref{cone:summability} on $\overline{\mathcal D(a,v_B)}$ uniformly for every $v_B\in[v_{1/2}(a),v_*)$ (in the boundary-radius clock and outer gauge along $v=v_B$). Changing variables back to $(u,v)$ in \eqref{cone:charged-optical-bound}  yields, for all $a\le u\le v_B$,
\begin{align}\label{cone:clock-invariance}
  \gamma_Q(u,v_B)-\gamma_Q(a,v_B)&\le C_* E_T(a), \qquad  a\le u\le v_B.
\end{align}
Similarly, employing \Cref{cone:pointwise-consequences}, we deduce for all $a\le u\le v_B$,
\begin{align}
     \mu(u,v_B)+|\alpha(u,v_B)-\phi(u,v_B)|^2&\le C_g E_T(a),\label{cone:family-pointwise}\\
  |\phi(u,v_B)|&\le C_g\bigl(|\phi(a,v_B)|+1\bigr),\label{cone:family-amplitude}
\end{align}
where the bounds hold in the original center gauge since $|\alpha-\phi|$ and $|\phi|$ are gauge-invariant.
\vspace{2mm}

Now fix one such $a<v_*$. We can cover $\mathcal D(0,v_*)$ by $\mathcal R_1\cup \mathcal R_2 \cup \mathcal R_3$ with (see \Cref{fig:uniform-covering})
\begin{equation*}
 \mathcal R_1:=\overline{\mathcal D(0,v_{1/2}(a))}, \qquad \mathcal R_2:=[0,a]\times[v_{1/2}(a),v_*], \qquad \mathcal R_3:=\{(u,v):a\le u\le v<v_*,\,v\ge v_{1/2}(a)\}.
\end{equation*}
  Since $r\ge r(a,v_{1/2}(a))>0$ on $\mathcal R_2$, \Cref{def:AC,def:terminal-prefixes} ensure that $\pr_v r,\alpha,\phi$ are continuous on $\mathcal R_1\cup\mathcal R_2$ and
\begin{equation*}
  \inf\limits_{\mathcal R_1\cup\mathcal R_2}\pr_v r>0,\qquad \sup\limits_{\mathcal R_1\cup\mathcal R_2}\bigl(|\alpha|+|\phi|\bigr)<\infty.
\end{equation*}
Combining with \eqref{eq:doppler-speed}, i.e., $\gamma_Q=-\log(2\pr_v r)$, this implies
\begin{equation*}
 \sup\limits_{\mathcal R_1\cup\mathcal R_2}\gamma_Q<\infty.
\end{equation*}
Incorporating these bounds into \eqref{cone:clock-invariance}--\eqref{cone:family-amplitude}, we conclude \eqref{main:uniform-conclusion} and \eqref{eq:bounded-outgoing-scalars} as stated.
\vspace{2mm}

Finally, fixed $(u,v)\in\mathcal D(v_{1/2}(a),v_*)$. Owing to  $a<v_{1/2}(a)\le u\le v<v_*$, applying \eqref{cone:family-pointwise} with $v_B=v$, we derive
\begin{equation*}
  \sup_{\mathcal D(v_{1/2}(a),v_*)}\bigl(\mu+|\alpha-\phi|^2\bigr)
  \le C_g E_T(a)\longrightarrow 0
  \qquad\text{as }a\uparrow v_*.
\end{equation*}
Since $\mathcal D(a_0,v_*)\subseteq\mathcal D(v_{1/2}(a),v_*)$ for all $a_0\in[v_{1/2}(a),v_*)$, the desired equality \eqref{eq:terminal-late-smallness} follows.
\end{proof}

\subsection{Global geometric and field bounds}
\label{subsec:terminal-to-geometry}

We first derive the global bounds on $\mathcal D(0,v_*)$ that follow directly from the uniform Doppler bound \eqref{main:uniform-conclusion} as in \Cref{main:uniform}.

\begin{proposition}\label{prop:optical}
Suppose $\gamma_Q\le G$ on $\mathcal D(0,v_*)$.
 Then in the original double-null coordinates, we have on $\mathcal D(0,v_*)$:
\begin{align}
  1-\mu &\ge g_{\rm in}e^{-G}, \label{eq:gap}\\
  \tfrac12 e^{-G}\le \pr_v r &\le (2g_{\rm in})^{-1}, \label{eq:lambda-bounds}\\
  %\int_0^u\f{r|D_u\phi|^2}{-\pr_u r}(u',v)\dd u'&\le \f{G-\log g_{\rm in}}{4\pi}, \label{eq:energy-u}\\
  -\pr_u r &\ge C^{-1}, \qquad
  C^{-1}(v-u)\le r(u,v)\le C(v-u). \label{eq:r-comparison}
\end{align}
Here $g_{\rm in}=\min_{0\le v\le v_*}\bigl(1-\mu(0,v)\bigr)>0$ and $C$ depends only on $G$ and $g_{\rm in}$.
\end{proposition}

\begin{proof}
  Combining \eqref{eq:doppler-speed} with \eqref{gt:eq-kappa} in \Cref{gt:lem-weighted-scalar}, we obtain
  \begin{equation}\label{eq:gammaQ}
  \gamma_Q(u,v)=\mathscr E(u,v)
                  +\log\f{1-\mu(0,v)}{1-\mu(u,v)},
\end{equation}
  where 
  \begin{equation*}
      \mathscr E(u,v)=4\pi\int_0^u
            \f{r|D_u\phi|^2}{-\pr_u r}(u',v)\dd u'.
  \end{equation*}
  Since $\mathscr E\ge 0$ and $\gamma_Q\le G$, along with $1-\mu\le 1$ we have
  \begin{align*}
      G\ge \gamma_Q\ge\log\f{1-\mu(0,v)}{1-\mu(u,v)} \ge \log\f{g_{\rm in}}{1-\mu(u,v)}\ge \log g_{\rm in}.
  \end{align*}
  This together with \eqref{eq:doppler-speed} and \eqref{eq:gammaQ} then implies \eqref{eq:gap},  \eqref{eq:lambda-bounds}. %and \eqref{eq:energy-u}.

  To control $-\pr_u r$, noting that $\f{-\pr_u r}{1-\mu}$ is non-decreasing in $v$ by virtue of \eqref{eq:ratio}, using the axis conditions in \Cref{def:AC} and \eqref{eq:lambda-bounds}, we deduce
  \begin{equation*}
  \f{-\pr_u r}{1-\mu}(u,v)
        \ge \f{-\pr_u r}{1-\mu}(u,u)= \pr_v r(u,u)\ge\tfrac12e^{-G}.
\end{equation*}
  Combining with \eqref{eq:gap}, this gives
  $-\pr_u r\ge\tfrac12g_{\rm in}e^{-2G}$.
  Also, integrating $\pr_v r$ from $u$ to $v$ and employing \eqref{eq:lambda-bounds} yield
\begin{equation*}
  C^{-1}(v-u)\le r(u,v)=\int_u^v\pr_v r(u,v')\dd v'\le C(v-u).
\end{equation*}
This finishes the proof.
\end{proof}

Using \Cref{main:uniform} and \Cref{prop:optical}, we further obtain global bounds for $Q$, $D_u\phi$, and $A_u$.

\begin{proposition}\label{prop:geometry}
Under the assumptions of \Cref{thm:main}, in the original double-null coordinates and center gauge, we have on $\mathcal D(0,v_*)$:
\begin{align}
  \sup_{\mathcal D(0,v_*)}
    \left(|\alpha|+|\phi|+\left|\f{rD_u\phi}{-\pr_u r}\right|\right)
    &<\infty, \label{eq:bounded-scalars}\\
  Q^2\le C\mu r^4,\qquad |A_u| &\le C(-\pr_u r)r. \label{eq:Q-bounded}
\end{align}
\end{proposition}

\begin{proof}
In view of \eqref{eq:bounded-outgoing-scalars} in \Cref{main:uniform}, we have
\begin{equation*}
   \sup_{\mathcal D(0,v_*)}\ab(\gamma_Q+|\alpha|+|\phi|)<\infty.
\end{equation*}
Employing \Cref{prop:optical}
and \Cref{lem:radial-charge} then yields
\begin{equation*}
  Q^2\le Cmr^3=\tfrac12 C\mu r^4,
\end{equation*}
which implies $|Q|\le C r^2$ as $\mu\le 1$.

By \eqref{eq:ratio}, $\f{-\pr_u r}{1-\mu}$ is nondecreasing in $r$ along each outgoing cone. Together with \eqref{eq:gap} in \Cref{prop:optical}, we can compare
\begin{equation}\label{eq:speed-compare}
  (-\pr_u r)(u,s)
  \le \f{1-\mu(u,s)}{1-\mu(u,r)}(-\pr_u r)(u,r)
  \le (g_{\rm in}e^{-G})^{-1}(-\pr_u r)(u,r),
  \qquad 0\le s\le r.
\end{equation}
Substituting \eqref{eq:speed-compare}, \eqref{eq:gap}, and $|Q|\le Cr^2$ into \eqref{eq:AC-potential-formula}, we derive
\begin{equation*}
  |A_u(u,r)|
  \le 2\int_0^r\f{(-\pr_u r)(u,s)|Q(u,s)|}{s^2(1-\mu(u,s))}\dd s
  \le C(-\pr_u r)(u,r)\c r.
\end{equation*}

It remains to estimate $\f{rD_u\phi}{-\pr_u r}$ in \eqref{eq:bounded-scalars}. Since $\f{rD_u\phi}{-\pr_u r}=\phi-\beta$, it suffices to bound $|\beta|$ uniformly on $\mathcal D(0,v_*)$. Writing \eqref{eq:incoming-normalized} in Bondi coordinates, multiplying by $-\pr_u r$, and using \eqref{eq:radial-speed}, we deduce
\begin{equation}\label{eq:prr-pru-b}
  \pr_r\bigl[(-\pr_u r)\beta\bigr]
  =\pr_r(-\pr_u r)\,\phi
   +\ii\mathfrak e\frac{(-\pr_u r)Q\phi}{r(1-\mu)}.
\end{equation}
Observe that \eqref{eq:radial-speed}, \eqref{eq:gap}, and $|Q|\le Cr^2$ imply
\begin{equation*}
    \pr_r \log(-\pr_u r)=\f{1}{r}\f{\mu-Q^2/r^2}{1-\mu}\ge -Cr,
\end{equation*}
and hence
\begin{equation}\label{eq:AC-speed-variation}
    |\pr_r(-\pr_u r)|\le \pr_r(-\pr_u r)+2C(-\pr_u r)r.
\end{equation}

Now, integrating \eqref{eq:prr-pru-b} from the center, where $\beta=\phi$ by \Cref{def:AC}, along with   \Cref{main:uniform,prop:optical}, $|Q|\le Cr^2$, \eqref{eq:speed-compare} and \eqref{eq:AC-speed-variation}, we conclude
\begin{align*}
  |(-\pr_u r)\beta|(u,r)
    &\le C(-\pr_u r)(u,0)
      +C\int_0^r|\pr_s(-\pr_u r)(u,s)|\dd s
      +C\int_0^r(-\pr_u r)(u,s)\c s\dd s\\
    &\le C(-\pr_u r)(u,r).
\end{align*}
Dividing by $-\pr_u r>0$ gives the uniform bound for $|\beta|$.
\end{proof}

\section{Outgoing cones of small variation}
\label{sec:ACS-AC}

This section is dedicated to extracting late outgoing cones $u<v_*$ on which the outgoing total variation of $\alpha$ is arbitrarily small. Note that in \Cref{sec:continuation}, this supplies the small-variation data needed to apply the local AC existence result (\Cref{prop:local-AC}) from \Cref{sec:AC-local} at the regular center.

We adopt the original double-null coordinates $(u,v)$ and the associated Bondi coordinates $(u,r)$, together with the center gauge $A_u=0$ on the axis. Write $r_T(u)=r(u,v_*)$ and fix $\kappa_e=\f{1}{32}$ as in \Cref{cone:terminal-exterior-section}. On each outgoing cone, define the interior and exterior variations by
\begin{equation*}
  N_i(u)=\int_0^{\kappa_e r_T(u)}|\alpha'(u,r)|\dd r,
  \qquad
  N_e(u)=\int_{\kappa_e r_T(u)}^{r_T(u)}|\alpha'(u,r)|\dd r.
\end{equation*}

The main result of this section is the following proposition.
\begin{proposition}\label{prop:cone}
Under the assumptions of \Cref{thm:main},  we have
\begin{equation}\label{eq:L1-selection}
  \int_{0}^{v_*} N_i(u)\,\f{\dd u}{v_*-u}<\infty.
\end{equation}
In particular, the following limit equity holds
\begin{equation}\label{eq:original-small-cones}
  \liminf_{u\uparrow v_*}\TV_{[u,v_*]}\alpha(u,\cdot)=0.
\end{equation}
\end{proposition}

Since $N_e(u)\to 0$ as $u\uparrow v_*$ by \Cref{cone:terminal-quiet}, it suffices to prove \eqref{eq:L1-selection}. To control the interior variation $N_i(u)$ up to $u=v_*$, we establish a weighted $L^1$ transport estimate for $|\pr_v\alpha|$. 

\subsection{Weighted transport estimate for \texorpdfstring{$|\pr_v\alpha|$}{}}
\label{cone:subsec-transport}

Applying \Cref{main:uniform,prop:optical,prop:geometry}, there exists a fixed constant $C_0\ge 1$ such that the following uniform global estimates hold on $\mathcal D(0,v_*)$:
\begin{equation}\label{eq:cone-geometry}
\begin{gathered}
    C_0^{-1}(v_*-u)\le r_T(u)\le C_0(v_*-u),
    \qquad -\pr_u r\ge C_0^{-1},\\
    1-\mu\ge C_0^{-1},\qquad
    |\alpha|+|\phi|\le C_0,\qquad
    Q^2\le C_0\mu r^4.
\end{gathered}
\end{equation}
Owing to $r_T(u_0)\to 0$ as $u_0\uparrow v_*$, for any $0<\delta\le\f13$, using \eqref{eq:terminal-late-smallness} from \Cref{main:uniform} as well as \eqref{eq:cone-geometry}, we can choose $u_0<v_*$ sufficiently close to $v_*$ so that
\begin{equation}\label{eq:cone-smallness}
  \mu+|\alpha-\phi|^2\le\delta,\qquad \f{Q^2}{r^2}\le\f12\mu
  \qquad (u_0\le u<v\le v_*).
\end{equation}
In the sequel, all constants $C>0$ (and implicit constants) may depend on $C_0$, $\kappa_e$, and $\mathfrak e$, but not on $\delta$, $u_0$, or the upper integration limit $T<\infty$.

Proceeding similarly as in \Cref{subsec:radius-clock,cone:terminal-exterior-section}, on $\mathcal D(u_0,v_*)$ we pass to the boundary-radius clock and outer gauge $A_{\widehat u}(\widehat u,v_*)=0$ along $v=v_*$:
\begin{equation*}
  R_0=r_T(u_0),\qquad
  \widehat u=R_0-r_T(u),\qquad
  \tau=\log\f{R_0}{r_T(u)},\qquad
  r_T(\tau)=R_0 e^{-\tau},\qquad
  (-\pr_{\widehat u}r)(\widehat u,v_*)=1.
\end{equation*}
Following \Cref{cone:subsec-bulk,cone:terminal-exterior-section}, we set
\begin{equation*}
  x(\tau,v):=\f{r(\widehat u(\tau),v)}{r_T(\tau)},
  \qquad
  X(\tau,v):=\pr_v\alpha(\widehat u(\tau),v),
  \qquad
  F(\tau,v):=\f{\rm d}{\dd\tau}\alpha(\widehat u(\tau),v),
  \qquad
  G(\tau,v):=\pr_v F(\tau,v),
\end{equation*}
and let $v_e(\tau)\in(u(\tau),v_*)$ satisfy $r(\widehat u(\tau),v_e(\tau))=\kappa_e r_T(\tau)$. Define the interior weighted variation of $\alpha$ on each outgoing cone $ u= u(\tau)$ by
\begin{equation*}
  I(\tau):=\int_0^{\kappa_e r_T(\tau)}(-\pr_{\widehat u}r)|\alpha'|\dd r.
\end{equation*}

By \eqref{eq:radial-speed} and \eqref{eq:cone-smallness}, we have 
\begin{equation*}
    0\le\pr_r\log(-\pr_{\widehat u}r)=\f{\mu-Q^2/r^2}{r(1-\mu)}\le \f{p}{r}, \qquad p:=\f{\delta}{1-\delta}\le\f12.
\end{equation*}
 Integrating along each fixed outgoing cone and using $(-\pr_{\widehat u}r)(\widehat u,v_*)=1$ gives, for all $0<s\le r\le r_T(\tau)$,
\begin{equation}\label{eq:L1-radial-comparison}
  (-\pr_{\widehat u}r)(s)\le(-\pr_{\widehat u}r)(r)\le(-\pr_{\widehat u}r)(s)\left(\f{r}{s}\right)^p,
  \qquad
  x^p\le -\pr_{\widehat u}r\le 1.
\end{equation}
Similar to \eqref{eq:dxvdtau} as in the proof of \Cref{cone:lem-ray-weight}, differentiating $x=r/r_T$ in $\tau$ at fixed $v$, together with \eqref{eq:L1-radial-comparison} and $1-p\ge\f12$, we deduce
\begin{equation}\label{eq:L1-current-coercivity}
  -\pr_\tau x=(-\pr_{\widehat u}r)-x
  \ge(1-x^{1-p})(-\pr_{\widehat u}r)
  \ge(1-\sqrt{x})(-\pr_{\widehat u}r)\ge0 \qquad (0\le x\le 1).
\end{equation}
In particular, it holds
\begin{equation}\label{eq:-prtaux-lowerbound}
  -\pr_\tau x\ge(1-\sqrt{\kappa_e})(-\pr_{\widehat u}r)
  \qquad\text{for all } 0\le x\le\kappa_e\quad\bigl(\text{i.e., } v\in[u(\tau),v_e(\tau)]\bigr).
\end{equation}

We start with establishing a weighted $L^1$ transport estimate that controls the spacetime integral of $I(\tau)$.
\begin{lemma}\label{lem:cone-weighted-transport}
For any fixed $0<T<\infty$, we have
\begin{equation}\label{eq:L1-weighted-current}
  (1-\sqrt{\kappa_e})\int_0^T I(\tau)\dd\tau
  \le\int_{u_0}^{v_*}x(0,v)|X(0,v)|\dd v
+\int_0^T\int_{u(\tau)}^{v_*}x(\tau,v)|G(\tau,v)|\dd v\dd\tau.
\end{equation}
\end{lemma}

\begin{proof}
Let $U:=u(T)<v_*$. By \Cref{def:AC,def:terminal-prefixes}, one has
\begin{equation}\label{eq:compact-cone-variation}
  \alpha(u,\cdot)\in W^{1,1}([u,v_*])\quad (0\le u\le U),
  \qquad
  \sup_{0\le u\le U}\int_u^{v_*}|\pr_v\alpha(u,v)|\dd v<\infty,
\end{equation}
with a bound that may depend on $U$. 

Next, fix $\tau\in[0,T]$ and $v_1\in(u(\tau),v_*)$. Applying the weak-differentiation argument of \eqref{eq:X1}--\eqref{eq:X2} from the proof of \Cref{cone:cap-variation} on $[0,\tau]\times[v_1,v_*]$ and letting $v_1\downarrow u(\tau)$, we derive
\begin{equation}\label{eq:bound-X}
  |X(\tau,v)|\le |X(0,v)|+\int_0^\tau|G(s,v)|\dd s
  \qquad\text{for a.e.\ }v\in(u(\tau),v_*).
\end{equation}

For each $v\in(u_0,v_*)$, set $\tau(v):=\log\f{R_0}{r_T(v)}>0$ so that $u(\tau(v))=v$. For any $0\le s\le\min\{T,\tau(v)\}$, the function $\tau\mapsto x(\tau,v)$ is $C^1$ on $[s,\min\{T,\tau(v)\}]$ (note that $u(\min\{T,\tau(v)\})\le U<v_*$), and hence
\begin{equation*}
  \int_s^{\min\{T,\tau(v)\}}(-\pr_\tau x)(\tau,v)\dd\tau
    =x(s,v)-x\bigl(\min\{T,\tau(v)\},v\bigr)\le x(s,v).
\end{equation*}
As a result, multiplying \eqref{eq:bound-X} by $(-\pr_\tau x)(\tau,v)\ge 0$, integrating over $\{0\le\tau\le T,\,u(\tau)<v<v_*\}$, and applying Tonelli's theorem, we deduce
\begin{align*}
  \int_0^T\int_{u(\tau)}^{v_*}(-\pr_\tau x)|X|\dd v\dd\tau
  &\le\int_{u_0}^{v_*}x(0,v)|X(0,v)|\dd v
  +\int_0^T\int_{u(s)}^{v_*}x(s,v)|G(s,v)|\dd v\dd s.
\end{align*}
On the other hand, employing \eqref{eq:L1-current-coercivity}, we obtain
\begin{equation*}
    \int_0^T\int_{u(\tau)}^{v_*}(-\pr_\tau x)|X|\dd v\dd\tau\ge \int_0^T\int_{u(\tau)}^{v_e(\tau)}(-\pr_\tau x)|X|\dd v\dd\tau\ge  (1-\sqrt{\kappa_e})\int_0^T I(\tau)\dd\tau.
\end{equation*}
Combining these two inequalities yields \eqref{eq:L1-weighted-current} as stated.
\end{proof}

\subsection{Weighted variation of the scalar source}
\label{subsec:ACS-Hardy}

We turn to estimate the source term on the RHS of \eqref{eq:L1-weighted-current} in \Cref{lem:cone-weighted-transport} by splitting the $v$-integral at $v_e(\tau)$:
\begin{equation*}
\int_0^T\int_{u(\tau)}^{v_*}x(\tau,v)|G(\tau,v)|\dd v\dd\tau= \int_0^T\ab(\int_{u(\tau)}^{v_e(\tau)}+\int_{v_e(\tau)}^{v_*})\,x(\tau,v)|G(\tau,v)|\dd v\dd\tau.
\end{equation*}
For $u_0<v_*$ sufficiently close to $v_*$, applying \eqref{cone:terminal-source-integrable} from the proof of \Cref{cone:terminal-quiet} starting at $u=u_0$ yields
\begin{equation}\label{eq:L1-exterior-source}
  \int_0^\infty\int_{v_e(\tau)}^{v_*}|G(\tau,v)|\dd v\dd\tau<\infty.
\end{equation}
Since $0\le x(\tau, v)\le 1$, this bounds the exterior contribution in \eqref{eq:L1-weighted-current} uniformly in $T$. It therefore remains to estimate the interior integral over $v\in[u(\tau),v_e(\tau)]$.

\begin{lemma}\label{lem:AC-weighted-Hardy}
On each outgoing cone $u=u(\tau)$ with $\tau\ge 0$, we have
\begin{equation}\label{eq:L1-source-row}
  \int_{u(\tau)}^{v_e(\tau)}x(\tau,v)|G(\tau,v)|\dd v
    \le C\bigl(\delta+r_T(\tau)^2\bigr)I(\tau)+Cr_T(\tau)^2.
\end{equation}
\end{lemma}

\begin{proof}
We fix $\tau\ge 0$ and suppress $\tau$ for notational simplicity. By \eqref{eq:averages}, we have $r|\alpha-\phi|\le\int_0^r s|\alpha'(s)|\dd s$. Using \eqref{eq:L1-radial-comparison} and $p\le\f12$, for every $0<s\le\kappa_e r_T$ we obtain
\begin{equation*}
  \int_s^{\kappa_e r_T}\f{(-\pr_{\widehat u}r)(r)}{r^2}\dd r
  \le(-\pr_{\widehat u}r)(s)\,s^{-p}\int_s^{\kappa_e r_T}r^{p-2}\dd r
  \le\f{(-\pr_{\widehat u}r)(s)}{(1-p)s}.
\end{equation*}
Consequently, employing \eqref{eq:averages} and Tonelli's theorem, we deduce
\begin{align}
  \int_0^{\kappa_e r_T}(-\pr_{\widehat u}r)\f{|\alpha-\phi|}{r}\dd r  
  &\le \int_0^{\kappa_e r_T}\f{(-\pr_{\widehat u}r)(r)}{r^2}
         \left(\int_0^{r}s|\alpha'(s)|\dd s\right)\dd r\notag  \\
  &\le\int_0^{\kappa_e r_T}s|\alpha'(s)|
         \left(\int_s^{\kappa_e r_T}\f{(-\pr_{\widehat u}r)(r)}{r^2}\dd r\right)\dd s\notag\\
  &\le\f{1}{1-p}\int_0^{\kappa_e r_T}(-\pr_{\widehat u}r)(s)|\alpha'(s)|\dd s
   \le 2I(\tau).
  \label{eq:L1-Hardy}
\end{align}

Define
\begin{equation*}
    B:=\f{-\pr_{\widehat u}r}{1-\mu}, \qquad b:=B\bigl(\mu-\f{Q^2}{r^2}\bigr), \qquad q:=BQ.
\end{equation*}
In light of \eqref{eq:radial-speed} and \eqref{eq:alpha-transport}, we can rewrite \eqref{eq:F} as
\begin{equation*}
  F=r_T\ab(\f{b(\alpha-\phi)}{r}+\ii\mathfrak e\f{q\phi}{r}-\ii\mathfrak e A_{\widehat u}\alpha).
\end{equation*}
Changing variables via $\dd r=\pr_v r\,\dd v$ then implies
\begin{equation}\label{eq:L1-radial-source}
  \int_{u(\tau)}^{v_e(\tau)}x|G|\dd v
     =\f{1}{r_T}\int_0^{\kappa_e r_T}r|\pr_r F|\dd r
     =\int_0^{\kappa_e r_T}r\left|\pr_r\left(\f{b(\alpha-\phi)}{r}+\ii\mathfrak e\f{q\phi}{r}-\ii\mathfrak e A_{\widehat u}\alpha\right)\right|\dd r.
\end{equation}

By \eqref{eq:cone-geometry}, we have $-\pr_{\widehat u}r\le B\le C_0(-\pr_{\widehat u}r)$ and $|Q|\le Cr^2$. The radial identities \eqref{eq:ratio}, \eqref{eq:radial-mass}, and \eqref{eq:radial-Q} together with \eqref{eq:cone-geometry} imply
\begin{equation*}
  r\pr_r B=4\pi B|\alpha-\phi|^2,\qquad
  r\pr_r\mu=4\pi(1-\mu)|\alpha-\phi|^2+\f{Q^2}{r^2}-\mu,\qquad
  |\pr_r Q|\le Cr,
\end{equation*}
from which we get
\begin{equation*}
    \ab\Big|r\pr_r\ab\Big(\f{Q^2}{r^2})|=2\ab\Big|\f{Q\pr_r Q}{r}-\f{Q^2}{r^2}|\le Cr^2
\end{equation*}
Differentiating $b$ and $q$ in $r$ and utilizing \eqref{eq:cone-geometry} and \eqref{eq:cone-smallness}, we infer as well
\begin{equation*}
  |b|+r|\pr_r b|\le C(-\pr_{\widehat u}r)(\delta+r^2),
  \qquad
  |q|+r|\pr_r q|\le C(-\pr_{\widehat u}r)r^2. \\[2mm]
\end{equation*}

We now estimate the three terms in \eqref{eq:L1-radial-source} separately. First, using $\pr_r(\alpha-\phi)=\alpha'-\f{\alpha-\phi}{r}$ from \eqref{eq:radial-scalar}, along with \eqref{eq:L1-Hardy} we have
\begin{align*}
  \int_0^{\kappa_e r_T}r\left|\pr_r\left(\f{b(\alpha-\phi)}{r}\right)\right|\dd r
  &\le C(\delta+r_T^2)\int_0^{\kappa_e r_T}(-\pr_{\widehat u}r)
           \left(|\alpha'|+\f{|\alpha-\phi|}{r}\right)\dd r\\
  &\le C(\delta+r_T^2)I(\tau).
\end{align*}
Second, using $r\pr_r\phi=\alpha-\phi$ from \eqref{eq:radial-scalar}, as well as \eqref{eq:cone-geometry} and \eqref{eq:L1-radial-comparison}, we get
\begin{equation*}
  \int_0^{\kappa_e r_T}r\left|\pr_r\left(\f{q\phi}{r}\right)\right|\dd r
  \le C\int_0^{\kappa_e r_T}r(-\pr_{\widehat u}r)\dd r
  \le Cr_T^2.
\end{equation*}
Finally, \eqref{eq:radial-A} and \eqref{eq:cone-geometry} yield $|\pr_r A_{\widehat u}|\le C(-\pr_{\widehat u}r)$. Integrating from the outer gauge condition $A_{\widehat u}(\widehat u,v_*)=0$ and employing \eqref{eq:L1-radial-comparison}, we obtain
\begin{equation*}
  |A_{\widehat u}|\le C\int_{r}^{ r_T} (-\pr_{\widehat u}r)(s) \dd s\le C(-\pr_{\widehat u}r)(r)\c r^{-p} \int_r^{r_T} s^{p} \dd s \le C (-\pr_{\widehat u}r)(r)\c r_T\c\ab(\f{r_T}{r})^p.
\end{equation*}
As a result, using \eqref{eq:L1-radial-comparison} again and  $0<p<\f12<1$, we deduce
\begin{align*}
  \int_0^{\kappa_e r_T}r|\pr_r(A_{\widehat u}\,\alpha)|\dd r
  &\le C\int_0^{\kappa_e r_T}r(-\pr_{\widehat u}r)\dd r
       +Cr_T^2\int_0^{\kappa_e r_T}(-\pr_{\widehat u}r)|\alpha'|\dd r\\
  &\le Cr_T^2\bigl(1+I(\tau)\bigr).
\end{align*}
Inserting these three bounds into \eqref{eq:L1-radial-source} establishes \eqref{eq:L1-source-row}.
\end{proof}

Equipped with \Cref{lem:cone-weighted-transport} and \Cref{lem:AC-weighted-Hardy}, we are able to prove \Cref{prop:cone}.

\begin{proof}[Proof of \Cref{prop:cone}]
For any $\delta\in(0,\f13]$, select $u_0<v_*$ sufficiently close to $v_*$ so that \eqref{eq:cone-smallness} and \eqref{eq:L1-exterior-source} hold. Fix $0<T<\infty$. By \eqref{eq:compact-cone-variation} in the proof of \Cref{lem:cone-weighted-transport} (with $U=u(T)$) and $-\pr_{\widehat u}r\le 1$, we infer
\begin{equation*}
    \int_0^T I(\tau)\dd\tau<\infty.
\end{equation*}
 Since $x\le 1$ and $r_T(\tau)=R_0 e^{-\tau}\le R_0$, we combine \eqref{eq:L1-weighted-current} in \Cref{lem:cone-weighted-transport} with \eqref{eq:L1-exterior-source} and \eqref{eq:L1-source-row} of \Cref{lem:AC-weighted-Hardy} to deduce
\begin{align*}
  (1-\sqrt{\kappa_e})\int_0^T I(\tau)\dd\tau
  &\le \TV_{[u_0,v_*]}\alpha(u_0,\cdot)
       +\int_0^\infty\int_{v_e(\tau)}^{v_*}|G(\tau,v)|\dd v\dd\tau\\
  &\quad+C(\delta+R_0^2)\int_0^T I(\tau)\dd\tau
        +CR_0^2,
\end{align*}
Choosing $\delta$ sufficiently small and then $u_0$ sufficiently close to $v_*$ (using $R_0=r_T(u_0)\to 0$ as $u_0\uparrow v_*$) so that
\begin{equation*}
    C(\delta+R_0^2)\le\f{1-\sqrt{\kappa_e}}{2},
\end{equation*}
absorbing the $I(\tau)$ term into the LHS, and then letting $T\to\infty$, we arrive at
\begin{equation}\label{eq:L1-bulk}
  \f{1-\sqrt{\kappa_e}}{2}\int_0^\infty I(\tau)\dd\tau
    \le \TV_{[u_0,v_*]}\alpha(u_0,\cdot)
+\int_0^\infty\int_{v_e(\tau)}^{v_*}|G(\tau,v)|\dd v\dd\tau
        +CR_0^2<\infty,
\end{equation}
where we employ \eqref{eq:compact-cone-variation} and \eqref{eq:L1-exterior-source}.

Back to the original coordinate $u$, combining the relations 
\begin{equation*}
    -\pr_{\widehat u}r=\f{-\pr_u r}{-\pr_u r(u,v_*)}, \qquad \dd\tau=\f{-\pr_u r(u,v_*)}{r_T(u)}\dd u
\end{equation*}
with \eqref{eq:cone-geometry}, we have
\begin{equation*}
  (-\pr_{\widehat u}r)\dd\tau
    =\f{-\pr_u r(u,v)}{r_T(u)}\dd u
    \ge \f{C^{-1}\dd u}{v_*-u}.
\end{equation*}
Integrating against $|\alpha'(u,r)|\dd r$ over $r\in[0,\kappa_e r_T(u)]$ and then over $u\in[u_0,v_*)$, \eqref{eq:L1-bulk}, we deduce from \eqref{eq:L1-bulk} that
\begin{equation*}
  \int_{u_0}^{v_*} N_i(u)\,\f{\dd u}{v_*-u}
  \le C\int_0^\infty I(\tau)\dd\tau<\infty.
\end{equation*}
Together with the finiteness of $\int_0^{u_0} N_i(u)\,\f{\dd u}{v_*-u}$ (which follows from \eqref{eq:compact-cone-variation} with $U=u_0$ and $v_*-u\ge v_*-u_0>0$), we conclude the desired estimate \eqref{eq:L1-selection}.

Finally, for every $u\in[0,v_*)$, \eqref{eq:compact-cone-variation} and the change of variables $\dd r=\pr_v r\,\dd v$ give $\alpha(u,\cdot)\in W^{1,1}([u,v_*])$ and
\begin{equation*}
  \TV_{[u,v_*]}\alpha(u,\cdot)
  =\int_u^{v_*}|\pr_v\alpha(u,v)|\dd v
  =N_i(u)+N_e(u).
\end{equation*}
Thanks to $\int_s^{v_*}\f{\dd u}{v_*-u}=\infty$ for every $s\in[0,v_*)$, \eqref{eq:L1-selection} implies $\liminf_{u\uparrow v_*}N_i(u)=0$. Combining with \Cref{cone:terminal-quiet}, we obtain \eqref{eq:original-small-cones}.
\end{proof}

\section{Continuation with the prescribed original data}
\label{sec:continuation}

In this section, we complete the proof of \Cref{thm:main} using \Cref{prop:cone} and the local characteristic AC theory established in \Cref{sec:AC-local}.

\begin{proof}[Proof of \Cref{thm:main}]
We work in the original double-null coordinates $(u,v)$ under center gauge with $A_u(u,u)=0$. Applying \Cref{main:uniform,prop:optical}, we have
\begin{equation*}
  M:=\sup_{\mathcal D(0,v_*)}|\phi|<\infty,
  \qquad
  r(u,v)\le C(v-u)\quad\text{on }\mathcal D(0,v_*).
\end{equation*}
Let $\delta,b_0>0$ be the same constants in \Cref{prop:local-AC}
associated with $|\phi(0,0)|\le M$ and 
$|\mathfrak e|$. Employing \Cref{prop:cone}, we can find  $0<u_0<v_*$ sufficiently close to $v_*$ so that
\begin{equation}\label{eq:bound-TV-r}
  \TV_{[u_0,v_*]}\alpha(u_0,\cdot)<\delta,
  \qquad 2r(u_0,v_*)\le C(v_*-u_0)<b_0. \\[2mm]
\end{equation}

We first extend the solution away from center to the
positive-radius strip past $v_*$. In light of \Cref{def:terminal-prefixes}, there exists $v_0\in(u_0,v_*)$ such
that the original solution extends to $[0,u_0]\times[v_0,v_*]$
satisfying \Cref{def:AC}(\ref{def:ac1})--(\ref{def:ac3}). In particular,
its traces on $[0,u_0]\times\{v_*\}$ are AC, satisfy
\eqref{eq:positive-radius-signs} n \Cref{lem:positive-radius} and $m\ge 0$, and agree at $(0,v_*)$
with the prescribed outgoing data along
$\{0\}\times[v_*,v_*+\varepsilon_0]$. Since the constraints and strict
signs \eqref{eq:positive-radius-signs} hold on both intersecting
segments
\begin{equation*}
  [0,u_0]\times\{v_*\}
  \qquad\text{and}\qquad
  \{0\}\times[v_*,v_*+\varepsilon_0],
\end{equation*}
employing \Cref{lem:positive-radius} yields a characteristic AC solution
on
\begin{equation*}
 \mathcal R:=[0,u_0]\times[v_*,v_*+\xi] \qquad\text{for some } \xi\in(0,\varepsilon_0].
\end{equation*}
with $m\ge 0$ (hence $0\le\mu<1$)
propagated from $v=v_*$ in view of \eqref{eq:mass-v}. 

Along the upper side
$u=u_0$ of $\mathcal R$, absolute continuity of $\alpha(u_0,\cdot)$ and
continuity of $r(u_0,\cdot)$ give
\begin{equation*}
  \int_{v_*}^{v_*+\xi}|\pr_v\alpha(u_0,v)|\dd v\longrightarrow 0,
  \qquad
  r(u_0,v_*+\xi)\longrightarrow r(u_0,v_*)
  \qquad\text{as }\xi\downarrow 0.
\end{equation*}
Shrinking $\xi>0$ and restricting $\mathcal R$ accordingly, from \eqref{eq:bound-TV-r} we obtain
\begin{equation*}
  \TV_{[u_0,v_*+\xi]}\alpha(u_0,\cdot)<\delta,
  \qquad 2r(u_0,v_*+\xi)<b_0. \\[2mm]
\end{equation*}

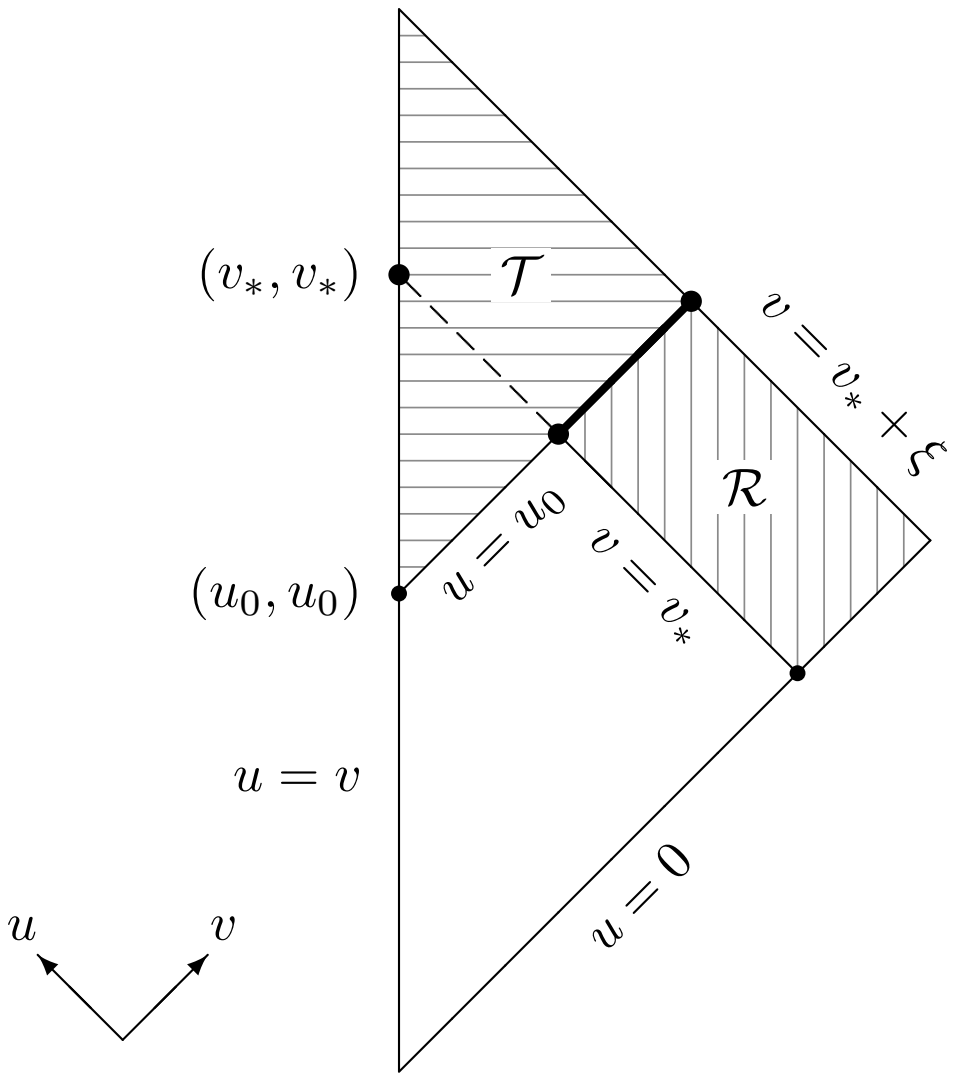
\begin{figure}[htb]
\centering
\begingroup
\setlength{\unitlength}{1pt}
\small
\setlength{\fboxsep}{1.6pt}
% (x,y)=(80+v-u,10+v+u) in schematic units.
% The labels 0, u_0, v_*, v_*+\xi correspond to 0, 45, 75, 100.
\begin{picture}(195,218)
  % Center triangle T (horizontal hatching).
  {\color[gray]{0.54}\linethickness{0.32pt}
   \multiput(80,105)(0,100){2}{\line(1,0){5}}
   \multiput(80,110)(0,90){2}{\line(1,0){10}}
   \multiput(80,115)(0,80){2}{\line(1,0){15}}
   \multiput(80,120)(0,70){2}{\line(1,0){20}}
   \multiput(80,125)(0,60){2}{\line(1,0){25}}
   \multiput(80,130)(0,50){2}{\line(1,0){30}}
   \multiput(80,135)(0,40){2}{\line(1,0){35}}
   \multiput(80,140)(0,30){2}{\line(1,0){40}}
   \multiput(80,145)(0,20){2}{\line(1,0){45}}
   \multiput(80,150)(0,10){2}{\line(1,0){50}}
   \put(80,155){\line(1,0){55}}}%
  % Positive-radius strip R (vertical hatching).
  {\color[gray]{0.54}\linethickness{0.32pt}
   \put(115,125){\line(0,1){10}}
   \put(120,120){\line(0,1){20}}
   \put(125,115){\line(0,1){30}}
   \put(130,110){\line(0,1){40}}
   \multiput(135,105)(5,-5){5}{\line(0,1){50}}
   \put(160,90){\line(0,1){40}}
   \put(165,95){\line(0,1){30}}
   \put(170,100){\line(0,1){20}}
   \put(175,105){\line(0,1){10}}}%
  % Main null boundaries and center axis.
  \put(80,10){\line(0,1){200}}
  \put(80,10){\line(1,1){100}}
  \put(180,110){\line(-1,1){100}}
  \put(155,85){\line(-1,1){45}}
  \multiput(81,159)(5,-5){6}{\qbezier[14](0,0)(1.5,-1.5)(3,-3)}
  \put(80,100){\line(1,1){30}}
  % Bold common segment {u_0} x [v_*, v_*+\xi].
  {\thicklines
   \multiput(109.75,130.25)(0.25,-0.25){3}{\line(1,1){25}}}%
  % Marked points.
  \put(80,100){\circle*{3.4}}
  \put(80,160){\circle*{4.2}}
  \put(110,130){\circle*{3.8}}
  \put(135,155){\circle*{3.8}}
  \put(155,85){\circle*{3.4}}
  % Labels.
  \put(73,160){\makebox(0,0)[r]{$(v_*,v_*)$}}
  \put(73,100){\makebox(0,0)[r]{$(u_0,u_0)$}}
  \put(73,65){\makebox(0,0)[r]{$u=v$}}
  \put(125,43){\makebox(0,0){\rotatebox{45}{$u=0$}}}
  \put(100,109){\makebox(0,0){\rotatebox{45}{$u=u_0$}}}
  \put(126,101){\makebox(0,0){\rotatebox{-45}{$v=v_*$}}}
  \put(165,140){\makebox(0,0){\rotatebox{-45}{$v=v_*+\xi$}}}
  \put(145,120){\makebox(0,0){\colorbox{white}{$\mathcal R$}}}
  \put(103,160){\makebox(0,0){\colorbox{white}{$\mathcal T$}}}
  % Null coordinate compass.
  \put(28,16){\vector(-1,1){16}}
  \put(28,16){\vector(1,1){16}}
  \put(9,37){\makebox(0,0){$u$}}
  \put(47,37){\makebox(0,0){$v$}}
\end{picture}
\endgroup
\caption{Continuation beyond $(v_*,v_*)$ via the strip $\mathcal R$ and center triangle $\mathcal T$.}
\label{fig:continuation-strip-center}
\end{figure}

We now proceed to construct a center solution from the extended cone
$\{u_0\}\times[u_0,v_*+\xi]$. Introduce the reparametrization
\begin{equation*}
  V(v):=2r(u_0,v),\qquad U(u):=V(u),
  \qquad u,v\in[u_0,v_*+\xi],
\end{equation*}
which obeys
\begin{equation*}
    V(u_0)=0, \qquad  b:=V(v_*+\xi)=2r(u_0,v_*+\xi)<b_0.
\end{equation*}
As
$V'=2\pr_v r(u_0,\cdot)$ is strictly positive and AC on $[u_0,v_*+\xi]$, the change of coordinates
$(u,v)\mapsto(U,V)$ maps
\begin{equation*}
  \mathcal T:=\overline{\mathcal D(u_0,v_*+\xi)}
  \quad\text{onto}\quad
  \mathcal T_b=\{(U,V):0\le U\le V\le b\}.
\end{equation*}
and preserves characteristic AC regularity, the regular axis conditions
along $U=V$, and the center gauge $A_U=0$ as in \Cref{def:AC}.  Moreover, on the initial outgoing cone
$U=0$, one has
\begin{equation*}
  \pr_V r(0,V)=\tfrac12,\qquad
  \max_{0\le V\le b}\mu(0,V)<1,\qquad
  \int_0^b|\pr_V\alpha(0,V)|\dd V
    =\TV_{[u_0,v_*+\xi]}\alpha(u_0,\cdot)<\delta.
\end{equation*}
Therefore, utilizing \Cref{prop:local-AC} on $\mathcal T_b$ and pulling the
resulting solution back to $(u,v)$, we obtain a regular
characteristic AC solution on $\mathcal T$ (see
\Cref{fig:continuation-strip-center}).
\vspace{2mm}

By uniqueness in \Cref{prop:local-AC}, the
center solution on $\mathcal T$ agrees with the original development on
$\mathcal D(u_0,v_*)$. Furthermore,  based on the construction and the outgoing constraints, two extended solutions in $\mathcal R$ and $\mathcal T$
agree on $\mathcal R\cap\mathcal T=\{u_0\}\times[v_*,v_*+\xi]$. Gluing the above solutions across
\begin{equation*}
    \overline{\mathcal D(0,v_0)}, \quad [0,u_0]\times[v_0,v_*], \quad \mathcal R, \quad \mathcal T
\end{equation*}
 hence gives a regular
characteristic AC extension on $\overline{\mathcal D(0,v_*+\xi)}$
with the prescribed data on $u=0$. This completes the proof of
\Cref{thm:main}.
\end{proof}

\appendix

\section{Local characteristic AC theory}
\label{sec:AC-local}

In this appendix, we establish the local characteristic AC existence and uniqueness results used in \Cref{sec:continuation} to continue the solution from the small-variation cones of \Cref{sec:ACS-AC}. We first state the result for a triangle containing the center. The construction uses the original double-null coordinates; a temporary change of coordinates for the uniqueness proof is specified in \Cref{subsec:AC-uniqueness}.

For the center problem, set
\begin{equation*}
  \mathcal T_d:=\overline{\mathcal D(0,d)}=\{(u,v):0\le u\le v\le d\},\qquad
  r(0,v)=v/2,\qquad \phi_0=\alpha(0,0).
\end{equation*}
The free datum is $\alpha(0,\cdot)$. The scalar average \eqref{eq:averages} determines $\phi$, and the outgoing constraints \eqref{eq:radial-mass}, \eqref{eq:radial-Q}, \eqref{eq:radial-speed}, \eqref{eq:incoming-normalized}, \eqref{eq:AC-potential-formula} determine the other data from
\begin{equation*}
  m=Q=A_u=0,\qquad
  -\pr_u r=\pr_v r=\tfrac12,\qquad
  \beta=\phi=\phi_0
  \quad\hbox{at }(0,0).
\end{equation*}
These are the admissible normalized data of \Cref{sec:framework} and \Cref{thm:main}. In particular, $\beta=\phi_0$ at the vertex is equivalent to $rD_u\phi=0$ there.

For these data, we aim to prove the following local existence and uniqueness result.

\begin{proposition}\label{prop:local-AC}
  Fix bounds for $|\phi(0,0)|$ and $|\mathfrak e|$. There are $\delta>0$ and $b_0>0$ such that admissible outgoing data with
  \begin{equation*}
    \pr_v r(0,\cdot)=\tfrac12,\qquad
    \alpha(0,\cdot)\in W^{1,1}([0,b]),\qquad
    \int_0^b|\pr_v\alpha(0,v)|\dd v\le\delta,\qquad 0<b\le b_0
  \end{equation*}
  admit a regular characteristic AC development on $\mathcal T_b$. Any two regular characteristic AC solutions with the same outgoing data in the same labels and center gauge agree on every strict compact common triangle, for any finite characteristic variation bounds.
\end{proposition}

\begin{remark}
Notice that we only need the smallness assumption on the initial variation for the existence result. Uniqueness holds for arbitrary regular characteristic AC solutions with finite variation bounds on each compact common triangle.

For smooth admissible data, the local $C^1$ existence result at the regular center of An--Chen--He \cite[Proposition~A.1]{C1paper} gives a regular $C^1$ solution on a triangle whose size may depend on $\|\alpha(0,\cdot)\|_{C^1}$. Its regularity includes $\pr_u r,\pr_v r,\phi,rD_u\phi,r\pr_v\phi,A_u$ up to the axis \cite[Definition~2.1 and Appendix~A.1]{C1paper}. We shall enlarge each such triangle using bounds independent of that derivative norm.
\end{remark}

To prove existence in \Cref{prop:local-AC}, we first construct smooth
approximations on a common triangle in \Cref{subsec:local-common-domain}
(\Cref{prop:local-smooth-uniform}), compare their values and
characteristic derivatives in
\Crefrange{subsec:local-zero-order-stability}{subsec:local-derivative-stability},
and pass to the AC limit in \Cref{subsec:local-existence-completion}.
Uniqueness among arbitrary regular characteristic AC solutions is
addressed in \Cref{subsec:AC-uniqueness}.

\subsection{The characteristic problem at positive radius}
We first establish the positive-radius characteristic theory needed for
the continuation in \Cref{sec:continuation}.

On a rectangle $[a,a+h]\times[c,c+k]$, with $a+h<c$, group the unknowns as
\begin{equation}\label{eq:positive-radius-tuples}
  \mathcal X=(r,\pr_u r,\phi,rD_u\phi,A_u),\qquad
  \mathcal Y=(\pr_v r,r\pr_v\phi,Q,m).
\end{equation}
The transport equations are
\begin{align}
  \pr_v\mathcal X&=\mathcal F(\mathcal X,\mathcal Y),
                       \label{eq:positive-radius-F}\\
  \pr_u\mathcal Y&=\mathcal G(\mathcal X,\mathcal Y).
                       \label{eq:positive-radius-G}
\end{align}
The entries of $\mathcal F$, in order, are $\pr_v r$, the mixed radius source \eqref{eq:mixed}, $(r\pr_v\phi)/r$, and the sources of \eqref{eq:ordered-in} and \eqref{eq:A}. The entries of $\mathcal G$ are the mixed radius source, the source of \eqref{eq:weighted-wave-out} minus $\ii\mathfrak e A_u(r\pr_v\phi)$, and the sources of \eqref{eq:Q-u} and \eqref{eq:mass-u}. Substituting $\mu=2m/r$ and
\begin{equation*}
  \pr_v\phi=\f{r\pr_v\phi}{r},\qquad
  D_u\phi=\f{rD_u\phi}{r}{\color{black},\qquad
  \beta-\phi=\f{rD_u\phi}{\pr_u r}}
\end{equation*}
expresses these sources as smooth functions of $(\mathcal X,\mathcal Y)$ on
\begin{equation*}
  \{r>0,\ -\pr_u r>0,\ \pr_v r>0,\ 1-2m/r>0\}.
\end{equation*}
The outgoing mass constraint \eqref{eq:mass-v} will propagate $m\ge0$ from the incoming segment $v=c$.

Fix $a<A<c$ and $k_0>0$. We prescribe data on an incoming segment and an outgoing segment meeting at $(a,c)$:
\begin{equation*}
  \mathcal X(u,c),\quad a\le u\le A;
  \qquad
  \mathcal Y(a,v),\quad c\le v\le c+k_0.
\end{equation*}
On $v=c$, equation \eqref{eq:positive-radius-G} determines $\mathcal Y(u,c)$ from its corner value; on $u=a$, equation \eqref{eq:positive-radius-F} similarly determines $\mathcal X(a,v)$. Compatibility means that the fields determined on the two null segments agree at $(a,c)$, the components denoted by $\pr_u r,rD_u\phi$ on $v=c$ are the corresponding derivatives of $r,\phi$, and the outgoing charge and mass constraints \eqref{eq:Q-v}, \eqref{eq:mass-v} hold on $u=a$. On a rectangle, characteristic AC regularity means {\color{black}\Cref{def:AC}(\ref{def:ac1})--(\ref{def:ac3}) on horizontal and vertical segments (without an axis condition)}.

We now establish local existence and uniqueness for this characteristic problem.

\begin{lemma}\label{lem:positive-radius}
  Let $a<A<c$ and $k_0>0$. Suppose the characteristic data on the two intersecting null segments are AC and compatible, and the fields determined on these segments satisfy
  \begin{equation}\label{eq:positive-radius-signs}
    r>0,\qquad -\pr_u r>0,\qquad
    \pr_v r>0,\qquad 1>1-\mu>0.
  \end{equation}
  There exists $k\in(0,k_0]$ and a characteristic AC solution on
  \begin{equation*}
    [a,A]\times[c,c+k]
  \end{equation*}
  attaining the prescribed incoming data on $[a,A]\times\{c\}$ and outgoing data on $\{a\}\times[c,c+k]$.\footnote{The incoming interval $[a,A]$ is fixed; only the outgoing interval is shortened. The width $k$ may depend on the characteristic data, the coupling and $A-a$.} The solution satisfies \eqref{eq:positive-radius-signs} throughout the strip. Any two characteristic AC solutions with the same characteristic data, in the same coordinates and gauge, agree on their common compact rectangles where \eqref{eq:positive-radius-signs} holds.
\end{lemma}

\begin{proof}
  On $[a,a+h]\times[c,c+k]$, the equations to solve are
  \begin{align}
    \mathcal X(u,v)&=\mathcal X(u,c)+
             \int_c^v\mathcal F(\mathcal X,\mathcal Y)(u,v')\dd v',
                    \notag\\
    \mathcal Y(u,v)&=\mathcal Y(a,v)+
             \int_a^u\mathcal G(\mathcal X,\mathcal Y)(u',v)\dd u' .
    \label{eq:positive-radius-integral}
  \end{align}
  \smallskip\noindent\emph{1. Existence and characteristic regularity.}
  The right-hand sides of \eqref{eq:positive-radius-integral} define a map $\mathscr T$ on continuous pairs $Z=(\mathcal X,\mathcal Y)$.\footnote{Complex components are regarded as pairs of real components in the contraction argument.} Set $Z_0(u,v)=(\mathcal X(u,c),\mathcal Y(a,v))$, extending the prescribed characteristic data constantly in the respective transverse directions, and take a closed supremum-norm ball about $Z_0$ whose values stay in a bounded neighborhood with the four required positive lower bounds. On this ball,
  \begin{equation*}
    \|\mathscr T Z-Z_0\|_\infty\le C(h+k),\qquad
    \|\mathscr T Z_1-\mathscr T Z_2\|_\infty
       \le C(h+k)\|Z_1-Z_2\|_\infty .
  \end{equation*}
  For sufficiently small $h,k$, the first bound preserves the ball and $C(h+k)<1$. The contraction mapping theorem therefore gives a unique continuous solution.

  Since $\mathcal F(\mathcal X,\mathcal Y)$ and $\mathcal G(\mathcal X,\mathcal Y)$ are continuous, \eqref{eq:positive-radius-integral} gives continuous derivatives $\pr_v\mathcal X=\mathcal F$ and $\pr_u\mathcal Y=\mathcal G$. Thus $\mathcal X(u,\cdot)$ and $\mathcal Y(\cdot,v)$ are already $C^1$. It remains to prove AC in the other two directions, namely for $\mathcal X(\cdot,v)$ and $\mathcal Y(u,\cdot)$.

  Using the boundedness of $\pr_u\mathcal Y=\mathcal G$, subtracting \eqref{eq:positive-radius-integral} at $u_1$ and $u_2$, and applying Gronwall's inequality in $v$, we obtain
  \begin{equation*}
    |\mathcal X(u_2,v)-\mathcal X(u_1,v)|
    \le C\bigl(|\mathcal X(u_2,c)-\mathcal X(u_1,c)|+|u_2-u_1|\bigr).
  \end{equation*}
  The incoming datum $\mathcal X(\cdot,c)$ is AC, so $\mathcal X(\cdot,v)$ is AC for every $v$. Using $\pr_v\mathcal X=\mathcal F$ in the same way gives AC of $\mathcal Y(u,\cdot)$ for every $u$.

  We next estimate $\pr_u\mathcal X$ and $\pr_v\mathcal Y$ in terms of the derivatives of the prescribed data. With absolute continuity established, the AC chain rule and Fubini's theorem yield
  \begin{align}
    \pr_u\mathcal X(u,v)&=\pr_u\mathcal X(u,c)
          +\int_c^v\bigl(\mathcal F_{\mathcal X}\pr_u\mathcal X+
                           \mathcal F_{\mathcal Y}\mathcal G\bigr)(u,v')\dd v',
    \label{eq:positive-radius-transverse-X}\\
    \pr_v\mathcal Y(u,v)&=\pr_v\mathcal Y(a,v)
          +\int_a^u\bigl(\mathcal G_{\mathcal X}\mathcal F+
                           \mathcal G_{\mathcal Y}\pr_v\mathcal Y\bigr)(u',v)\dd u' .
    \label{eq:positive-radius-transverse-Y}
  \end{align}
  Applying Gronwall's inequality to \eqref{eq:positive-radius-transverse-X}--\eqref{eq:positive-radius-transverse-Y}, we obtain
  \begin{equation}\label{eq:positive-radius-transverse-bound}
    \begin{aligned}
      |\pr_u\mathcal X(u,v)|&\le C(1+|\pr_u\mathcal X(u,c)|),\\
      |\pr_v\mathcal Y(u,v)|&\le C(1+|\pr_v\mathcal Y(a,v)|).
    \end{aligned}
  \end{equation}

  \smallskip\noindent\emph{2. Verification of the original system.}
  The fixed point satisfies \eqref{eq:positive-radius-F}--\eqref{eq:positive-radius-G}. To recover the original system, we must first identify the components introduced as derivative variables, and then verify the outgoing charge and mass equations, which were not imposed in the construction.

  \emph{(a) Identification of the derivative components.}
  Write $\mathcal X_2,\mathcal X_4$ for the second and fourth components of the fixed point $\mathcal X$. At this stage these are independent components, not yet identified with derivatives. Differentiating the first and third components of \eqref{eq:positive-radius-F} and using the equations for $\mathcal X_2,\mathcal X_4{\color{black},A_u}$ {\color{black}and the first two components of \eqref{eq:positive-radius-G}} gives
  \begin{equation*}
    \pr_v(\pr_u r-\mathcal X_2)=0,\qquad
    \pr_v(rD_u\phi-\mathcal X_4)
      =\f{\pr_v r}{r}(rD_u\phi-\mathcal X_4).
  \end{equation*}
  Both differences vanish on $v=c$ by compatibility. Uniqueness for these homogeneous equations therefore gives
  \begin{equation*}
    \mathcal X_2=\pr_u r,\qquad \mathcal X_4=rD_u\phi
  \end{equation*}
  throughout the rectangle. We henceforth use the derivative notation for these components.

  \emph{(b) Verification of the outgoing charge and mass equations.}
  The construction evolves $Q,m$ using the incoming equations \eqref{eq:Q-u} and \eqref{eq:mass-u}. To verify their outgoing equations \eqref{eq:Q-v} and \eqref{eq:mass-v}, define the residuals
  \begin{align*}
    E_Q&=\pr_v Q-
                 4\pi\mathfrak e r^2\operatorname{Im}
                              (\phi\overline{\pr_v\phi}),\\
    E_m&=\pr_v m-
             \f{2\pi r^2(1-\mu)|\pr_v\phi|^2}{\pr_v r}
             -\f{Q^2\pr_v r}{2r^2}.
  \end{align*}
  We keep the derivative notation from \eqref{eq:positive-radius-tuples}. The ordered scalar equations \eqref{eq:weighted-wave-out} and \eqref{eq:ordered-in} give
  \begin{equation*}
    \begin{aligned}
      D_u(r\pr_v\phi)
        &=-(\pr_v r)D_u\phi
          -\f{\ii\mathfrak e Q\phi\,\pr_u r\,\pr_v r}{r(1-\mu)},\\
      \pr_v(rD_u\phi)
        &=-(\pr_u r)\pr_v\phi
          +\f{\ii\mathfrak e Q\phi\,\pr_u r\,\pr_v r}{r(1-\mu)}.
    \end{aligned}
  \end{equation*}
  Adding these identities cancels the electric terms:
  \begin{equation*}
    D_u(r\pr_v\phi)+\pr_v(rD_u\phi)
       =-(\pr_v r)D_u\phi-(\pr_u r)\pr_v\phi.
  \end{equation*}
  Differentiating the definition of $E_Q$ and using \eqref{eq:Q-u}, we obtain the full identity
  \begin{equation*}
    \begin{aligned}
      \pr_u E_Q
      &=-4\pi\mathfrak e\,\operatorname{Im}\Bigl[
          r^2\bigl(\pr_v\phi\,\overline{D_u\phi}
                    +D_u\phi\,\overline{\pr_v\phi}\bigr)\\
      &\qquad\qquad
          +r\phi\,\overline{\pr_v(rD_u\phi)+D_u(r\pr_v\phi)
                   +(\pr_v r)D_u\phi+(\pr_u r)\pr_v\phi}
        \Bigr]=0.
    \end{aligned}
  \end{equation*}
  The first term in brackets is real, and the second vanishes by the preceding sum of the scalar equations.

  For the mass residual, commuting the distributional derivatives of $m$ and substituting \eqref{eq:mass-u} gives
  \begin{equation*}
    \begin{aligned}
      \pr_u E_m
      ={}&2\pi\pr_v\!\left(
          \f{1-\mu}{\pr_u r}|rD_u\phi|^2\right)
        -2\pi\pr_u\!\left(
          \f{1-\mu}{\pr_v r}|r\pr_v\phi|^2\right)\\
       &+\pr_v\!\left(\f{Q^2\pr_u r}{2r^2}\right)
        -\pr_u\!\left(\f{Q^2\pr_v r}{2r^2}\right).
    \end{aligned}
  \end{equation*}
  In the difference of the electric flux derivatives, the terms containing $\pr_u\pr_vr$ and the derivatives of $r^{-2}$ cancel. The product rule therefore gives
  \begin{equation*}
    \begin{aligned}
      &\pr_v\!\left(\f{Q^2\pr_u r}{2r^2}\right)
       -\pr_u\!\left(\f{Q^2\pr_v r}{2r^2}\right)\\
      &\quad=\f{Q}{r^2}
          \bigl((\pr_u r)\pr_v Q-(\pr_v r)\pr_u Q\bigr).
    \end{aligned}
  \end{equation*}
  Expanding the scalar flux derivatives then gives
  \begin{equation*}
    \begin{aligned}
      \pr_u E_m
      ={}&2\pi r^2\left[
        |D_u\phi|^2\pr_v\!\left(\f{1-\mu}{\pr_u r}\right)
        -|\pr_v\phi|^2\pr_u\!\left(\f{1-\mu}{\pr_v r}\right)
        \right]\\
       &+4\pi(1-\mu)\operatorname{Re}\left[
          \f{\overline{rD_u\phi}}{\pr_u r}\,
                   \pr_v(rD_u\phi)
          -\f{\overline{r\pr_v\phi}}{\pr_v r}\,
                   D_u(r\pr_v\phi)\right]\\
       &+\f{Q}{r^2}
          \bigl((\pr_u r)\pr_v Q-(\pr_v r)\pr_u Q\bigr).
    \end{aligned}
  \end{equation*}
  The mixed radius equation \eqref{eq:mixed}, the incoming mass equation \eqref{eq:mass-u}, and the definition of $E_m$ give
  \begin{equation*}
    \begin{aligned}
      \pr_v\!\left(\f{1-\mu}{\pr_u r}\right)
        &=-\f{4\pi r(1-\mu)|\pr_v\phi|^2}
                    {\pr_u r\,\pr_v r}
          -\f{2E_m}{r\pr_u r},\\
      \pr_u\!\left(\f{1-\mu}{\pr_v r}\right)
        &=-\f{4\pi r(1-\mu)|D_u\phi|^2}
                    {\pr_u r\,\pr_v r}.
    \end{aligned}
  \end{equation*}
  Substituting these identities into the first line, and the two scalar equations into the second, gives
  \begin{equation*}
    \begin{aligned}
      \pr_u E_m
      ={}&-\f{4\pi r|D_u\phi|^2}{\pr_u r}E_m\\
       &-4\pi\mathfrak e Q\left[
          (\pr_v r)\operatorname{Im}(\phi\overline{D_u\phi})
          +(\pr_u r)\operatorname{Im}(\phi\overline{\pr_v\phi})
         \right]\\
       &+\f{Q}{r^2}
          \bigl((\pr_u r)\pr_v Q-(\pr_v r)\pr_u Q\bigr).
    \end{aligned}
  \end{equation*}
  Finally, \eqref{eq:Q-u} and the definition of $E_Q$ give
  \begin{equation*}
    \begin{aligned}
      &\f{Q}{r^2}
          \bigl((\pr_u r)\pr_v Q-(\pr_v r)\pr_u Q\bigr)\\
      &\quad=4\pi\mathfrak e Q\left[
          (\pr_u r)\operatorname{Im}(\phi\overline{\pr_v\phi})
          +(\pr_v r)\operatorname{Im}(\phi\overline{D_u\phi})\right]
          +\f{Q\pr_u r}{r^2}E_Q .
    \end{aligned}
  \end{equation*}
  Substitution cancels the two current terms and yields the closed system
  \begin{equation*}
    \pr_u E_Q=0,\qquad
    \pr_u E_m
       =-\f{4\pi r|D_u\phi|^2}{\pr_u r}E_m
          +\f{Q\pr_u r}{r^2}E_Q .
  \end{equation*}
  The $L^1$ transverse derivative bounds {\color{black}\eqref{eq:positive-radius-transverse-bound}} justify this system in distributions.

  The prescribed data satisfy \eqref{eq:Q-v} and \eqref{eq:mass-v} on $u=a$, so
  \begin{equation*}
    E_Q(a,\cdot)=E_m(a,\cdot)=0.
  \end{equation*}
  The first residual equation gives $E_Q=0$; the second is then a homogeneous linear equation with zero initial value. Consequently,
  \begin{equation*}
    E_Q=E_m=0
    \qquad\text{throughout the rectangle}.
  \end{equation*}
  This proves the outgoing charge and mass equations \eqref{eq:Q-v} and \eqref{eq:mass-v}, and hence the original system.

  The remaining fields are recovered from
  \begin{equation*}
    \Omega^2=\f{-4\pr_u r\,\pr_v r}{1-\mu},
    \qquad
    r\pr_u\phi=rD_u\phi-\ii\mathfrak e rA_u\phi,
  \end{equation*}
  and the quotient $Q/r$. These expressions preserve the characteristic AC bounds because $r$ and $1-\mu$ have positive lower bounds on the rectangle.

  Thus Steps 1--2 give, for sufficiently small $h,k>0$, a characteristic AC solution of the original system on
  \begin{equation*}
    [a,a+h]\times[c,c+k],\qquad a+h\le A,\quad k\le k_0.
  \end{equation*}
  It attains the prescribed data on $v=c$ and $u=a$, satisfies \eqref{eq:positive-radius-signs}, and is locally unique by the contraction argument.

  \smallskip\noindent\emph{3. Extension along the fixed incoming segment.}
  The fields determined by the incoming data on $[a,A]\times\{c\}$ have compact range and satisfy \eqref{eq:positive-radius-signs}. Choose $\rho>0$ so that a fixed closed $\rho$-neighborhood of this range remains in the admissible set. On this neighborhood, $\mathcal F,\mathcal G$ and their first derivatives have a common bound $C$.

  We first choose an outgoing width that remains valid throughout the construction. Set
  \begin{equation*}
    \omega(k)=\sup_{c\le v\le c+k}
                  |\mathcal Y(a,v)-\mathcal Y(a,c)|,
    \qquad \omega(k)\longrightarrow0\quad(k\downarrow0).
  \end{equation*}
  As long as the solution remains in this neighborhood, \eqref{eq:positive-radius-integral} and Gronwall's inequality give
  \begin{equation*}
    \begin{aligned}
      |\mathcal X(u,v)-\mathcal X(u,c)|&\le Ck,\\
      |\mathcal Y(u,v)-\mathcal Y(u,c)|
        &\le e^{C(u-a)}\bigl[\omega(k)+C^2(u-a)k\bigr],
        \qquad c\le v\le c+k.
    \end{aligned}
  \end{equation*}
  Choose $k\in(0,k_0]$ so that the sum of these bounds is less than $\rho/4$ for all $a\le u\le A$. This strict bound prevents departure from the chosen neighborhood.

  The common coefficient bounds and uniform continuity of the incoming data now allow the contraction argument in Step 1 to be applied with the same $h_*>0$ at every starting label $a'\in[a,A]$, after decreasing $k$ once more if necessary. Indeed, the newly supplied outgoing data remain within $\rho/4$ of the incoming data at $a'$; choosing $h_*,k$ sufficiently small gives a fixed admissible ball and a contraction constant less than one, independently of $a'$. Choose a finite subdivision
  \begin{equation*}
    a=a_0<a_1<\cdots<a_N=A,\qquad
    a_j-a_{j-1}\le h_*.
  \end{equation*}
  Successive applications of Step 1 on $[a_{j-1},a_j]\times[c,c+k]$ therefore construct the solution on the full strip, with the same positive width $k$. The solutions match by local uniqueness. The same subdivision argument proves uniqueness on any common compact positive-radius rectangle.
\end{proof}

\subsection{Uniform lifespan for smooth approximations}
\label{subsec:local-common-domain}

We begin the existence proof of \Cref{prop:local-AC} by constructing smooth approximations on a common triangle. \Cref{prop:local-smooth-uniform} will give the common domain and estimates independent of the approximating initial derivative norms. We first record the variation and area estimates needed for this construction.

\begin{lemma}\label{lem:smooth-BV}
  For fixed vertex and coupling bounds, there are $d_{\rm BV}>0$ and $\varepsilon_{\rm BV}>0$ such that the following estimates hold on a normalized regular $C^1$ triangle $\mathcal T_d$ with $d\le d_{\rm BV}$. Assume
  \begin{equation}\label{eq:local-bootstrap}
    \pr_v r\ge5/12,\qquad -\pr_u r\le2/3,\qquad\mu\le1/3,
  \end{equation}
  together with
  \begin{equation*}
    \begin{aligned}
      D:=\TV_{v\in[0,d]}\alpha(0,v)&\le\varepsilon_{\rm BV},\\
      \sup_{0\le u\le d}\TV_{v\in[u,d]}\phi(u,v)&\le\varepsilon_{\rm BV},\\
      \sup_{0\le v\le d}\TV_{u\in[0,v]}\phi(u,v)&\le\varepsilon_{\rm BV}.
    \end{aligned}
  \end{equation*}
  With the vertex value $\phi_0$ fixed at the start of this section, the scalar variation bounds are
  \begin{equation*}
    \begin{aligned}
      \TV_{v\in[u,d]}\phi(u,v)
        +\TV_{v\in[u,d]}\bigl[\pr_v(r(\phi-\phi_0))\bigr](u,v)
          &\le CD,\\
      \TV_{u\in[0,v]}\phi(u,v)
        +\TV_{u\in[0,v]}\bigl[D_u(r\phi)-\phi_0\pr_u r\bigr](u,v)
          &\le CD,\\
      \TV_{s\in[0,d]}\phi(s,s)
        +\TV_{s\in[0,d]}\bigl[\pr_v(r(\phi-\phi_0))\bigr](s,s)
          &\le CD,
    \end{aligned}
  \end{equation*}
  where the first two inequalities hold for every $u\in[0,d]$ and every $v\in[0,d]$, respectively. The corresponding metric bounds are
  \begin{equation}\label{eq:smooth-metric-variations}
    \begin{aligned}
      \sup_{0\le u\le d}\TV_{v\in[u,d]}\bigl[\log\pr_v r(u,v)\bigr]
        &\le CD^2,\\
      \sup_{0\le v\le d}\TV_{u\in[0,v]}\bigl[\log(-\pr_u r(u,v))\bigr]
        &\le CD^2,\\
      \TV_{s\in[0,d]}\bigl[\log\pr_v r(s,s)\bigr]
        &\le CD^2.
    \end{aligned}
  \end{equation}
  For $J(f,g)=\pr_u f\,\pr_v g-\pr_v f\,\pr_u g$, one also has
  \begin{align}
    \iint_{\mathcal T_d}\bigl(|J(\phi,\overline\alpha)|
                     +|J(\phi,\overline\beta)|\bigr)\dd u\dd v
      &\le CD^2, \label{eq:smooth-area-scalar}\\
    \iint_{\mathcal T_d}\bigl(|J(\pr_v r,\phi)|
                    +|J(\pr_u r,\phi)|\bigr)\dd u\dd v
      &\le CD^3 . \label{eq:smooth-area-metric}
  \end{align}
  The constants depend only on the fixed vertex and coupling bounds.
\end{lemma}

\begin{proof}
  We apply the estimates of An--Tan \cite[Theorem~5.1, Remark~11 and (5.98), (5.104)]{AnTan}.\footnote{Note that An--Tan \cite{AnTan} use nonnegative coupling. For $\mathfrak e<0$, replace $(\mathfrak e,Q,A_u)$ by $(-\mathfrak e,-Q,-A_u)$; this preserves $\mathfrak e Q,\mathfrak e A_u,Q^2$ and the center gauge.} Their initial variation is $D/2$, since $\pr_v(r\phi)=\alpha/2$ on the normalized initial cone. Their quantities $X,Y$ are the two characteristic variations of $\phi$. Choose $\varepsilon_{\rm BV}$ so that the condition in \cite[(5.17)]{AnTan} holds.

  The bounds determining the admissible interval length in \cite[Theorem~5.1 and (5.98)]{AnTan} are uniform for the data considered here. On $u=0$, the scalar average \eqref{eq:averages}, the radial mass equation \eqref{eq:radial-mass}, and the charge bound \eqref{eq:charge-energy} give
  \begin{equation*}
    |\phi|\le|\phi_0|+D,\qquad \mu\le CD^2\qquad(d\le1).
  \end{equation*}
  Under the bootstrap, integration along the two characteristic directions gives
  \begin{equation*}
    |\phi|\le|\phi_0|+2\varepsilon_{\rm BV},\qquad
    \f{Q^2}{r^2}\le C\mathfrak e^2(1+|\phi_0|)^2r^2\mu,\qquad
    r(u,v)\le v/2\le d/2 .
  \end{equation*}
  We may therefore choose $d_{\rm BV}$, depending only on the fixed vertex and coupling bounds, so that both the relative charge hypothesis and the length condition of \cite[(5.98)]{AnTan} hold.

  The scalar quantities in their variation estimates are
  \begin{equation*}
    \pr_v(r(\phi-\phi_0)),\qquad
    D_u(r\phi)-\phi_0\pr_u r.
  \end{equation*}
  These quantities are negatives of one another on the axis, where
  \begin{equation*}
    \phi(t,t)-\phi_0
      =\f{\pr_v(r(\phi-\phi_0))(t,t)}{\pr_v r(t,t)} ,
  \end{equation*}
  so the variation estimate for $\phi(t,t)$ follows from those for the numerator and $\log\pr_v r(t,t)$. Finally, the normalized scalar quantities in \cite[(5.20)]{AnTan} are $\alpha-\phi_0,\beta-\phi_0$. Since derivatives of $\phi_0$ vanish, the four expressions in their area estimates become $J(\phi,\overline\alpha)$, $J(\phi,\overline\beta)$, $J(\pr_v r,\phi)$, and $J(\pr_u r,\phi)$, as in \eqref{eq:smooth-area-scalar}--\eqref{eq:smooth-area-metric}.
\end{proof}

We next establish the following Hardy inequalities.

\begin{lemma}\label{lem:local-Hardy}
  On an AC outgoing row,
  \begin{equation}\label{eq:local-Hardy-L1}
    \int_0^R\f{|\alpha-\phi|}{r}\dd r\le\int_0^R|\alpha'|\dd r,
    \qquad
    \int_0^R\f{|\alpha-\phi|^2}{r}\dd r
          \le\f12\left(\int_0^R|\alpha'|\dd r\right)^2 .
  \end{equation}
  The same inequalities hold for any AC function and its radial mean in place of $\alpha$ and $\phi$.
\end{lemma}

\begin{proof}
  Write $f=|\alpha'|$. The averaging identity \eqref{eq:averages} and Tonelli's theorem give
  \begin{equation*}
    \int_0^R\f{|\alpha-\phi|}{r}\,dr
       \le\int_0^R f(s)s\int_s^R r^{-2}\,dr\,ds
       =\int_0^R(1-s/R)f(s)\,ds .
  \end{equation*}
  Similarly,
  \begin{equation*}
    \int_0^R\f{|\alpha-\phi|^2}{r}\,dr
       \le\int_0^R\int_0^R
         f(s)f(t)\,st\int_{\max(s,t)}^R r^{-3}\,dr\,ds\,dt
       \le\tfrac12\|f\|_1^2 .
  \end{equation*}
\end{proof}

We now use \Cref{lem:smooth-BV,lem:local-Hardy} to construct the smooth developments on a common triangle, as stated in the following proposition.

\begin{proposition}\label{prop:local-smooth-uniform}
  Fix the vertex and coupling bounds of \Cref{prop:local-AC}. For sufficiently small $b_0,\delta$, extend the initial datum constantly to $[0,B]$, $B=2b$. There are smooth normalized data $\alpha_n$ on that interval with the common vertex value $\alpha_n(0,0)=\alpha(0,0)=\phi_0$, $\alpha_n(0,\cdot)\to\alpha(0,\cdot)$ in $W^{1,1}([0,B])$, and initial variation at most $2\delta$. Their developments exist on the common closed triangle $\mathcal T_B$, with $\phi_n(0,0)=\phi_0$ for every $n$, and satisfy
  \begin{align}
    |\phi_n-\phi_0|+|\alpha_n-\phi_n|+|\beta_n-\phi_n|
      +\sup_{u\le B}\TV_{[u,B]}\alpha_n(u,\cdot)
       &\le C\delta, \label{eq:small-local-fields}\\
    |Q_n|&\le C\delta r_n^2,\label{eq:local-charge-small}\\
    \sup_{\mathcal T_B}\mu_n+
       \sup_{u\le B}\int_0^{r_n(u,B)}\mu_n(u,s)\f{\dd s}{s}
      &\le C\delta^2, \label{eq:local-mass-small}\\
    \tfrac12-C\delta^2\le\pr_v r_n\le\tfrac12,\qquad
    \tfrac5{12}e^{-C\delta^2}\le-\pr_u r_n
          &\le(\tfrac12+C\delta^2)e^{C\delta^2},\label{eq:local-geometry-improved}\\
    Q_n^2/r_n^2\le\mu_n/2,\qquad |A_{u,n}|&\le C\delta r_n .
    \label{eq:local-charge-geometry}
  \end{align}
  They also satisfy the variation and area bounds of \Cref{lem:smooth-BV} with $D\le2\delta$.
\end{proposition}

\begin{proof}
  \smallskip\noindent\emph{1. Uniform estimates under the bootstrap.}
  Fix the constants in \Cref{lem:smooth-BV}, and choose
  \begin{equation*}
    2b_0\le d_{\rm BV},\qquad 2\delta\le\varepsilon_{\rm BV}.
  \end{equation*}
  Consider one smooth solution on $\mathcal T_d$, $d\le B$, satisfying the geometric and variation bootstrap assumptions of that lemma. The constants below depend only on the fixed vertex and coupling bounds, not on $d$ or the choice of solution; in particular, they are uniform in $n$ for the smooth approximations constructed in Step 3.\footnote{\color{black} No uniform bound on the initial $C^1$ norms is required.}

  Assume its initial variation is at most $2\delta$. Since
  $\pr_v(r(\phi-\phi_0))(0,0)=0$, the axis variation estimate in \Cref{lem:smooth-BV} gives
  \begin{equation*}
    \sup_{0\le s\le d}
       |\pr_v(r(\phi-\phi_0))(s,s)|\le C\delta.
  \end{equation*}
  The corresponding incoming quantity has the opposite value on the axis:
  \begin{equation*}
    \bigl[D_u(r\phi)-\phi_0\pr_u r\bigr](s,s)
        =-\pr_v(r(\phi-\phi_0))(s,s).
  \end{equation*}
  For $0\le u\le v\le d$, apply the outgoing variation bound from $(u,u)$ to $(u,v)$, and the incoming variation bound from $(v,v)$ to $(u,v)$. This yields
  \begin{equation*}
    \begin{aligned}
      |\pr_v(r(\phi-\phi_0))(u,v)|
       &\le |\pr_v(r(\phi-\phi_0))(u,u)|\\
       &\quad+\TV_{s\in[u,v]}
                    [\pr_v(r(\phi-\phi_0))(u,s)]
        \le C\delta,\\
      |D_u(r\phi)-\phi_0\pr_u r|(u,v)
       &\le |D_u(r\phi)-\phi_0\pr_u r|(v,v)\\
       &\quad+\TV_{s\in[u,v]}
                    [D_u(r\phi)-\phi_0\pr_u r](s,v)
        \le C\delta.
    \end{aligned}
  \end{equation*}
  To bound the denominators $\pr_v r$ and $-\pr_u r$ away from zero, use $\pr_vr\ge5/12$ from the bootstrap and the incoming variation of $\log(-\pr_ur)$:
  \begin{equation*}
    -\pr_u r(u,v)
       \ge(-\pr_u r)(v,v)e^{-C\delta^2}
       =\pr_vr(v,v)e^{-C\delta^2}
       \ge(5/12)e^{-C\delta^2}.
  \end{equation*}
  The identities
  \begin{equation*}
    \alpha-\phi_0
      =\f{\pr_v(r(\phi-\phi_0))}{\pr_vr},
    \qquad
    \beta-\phi_0
      =\f{D_u(r\phi)-\phi_0\pr_ur}{\pr_ur}
  \end{equation*}
  therefore imply $|\alpha-\phi_0|+|\beta-\phi_0|\le C\delta$. By the radial averaging formula \eqref{eq:averages}, at fixed $u$,
  \begin{equation*}
    \phi(u,r)-\phi_0
      =\f1r\int_0^r(\alpha(u,s)-\phi_0)\,ds,
    \qquad |\phi-\phi_0|\le C\delta.
  \end{equation*}
  Finally, the quotient rule on each outgoing cone gives
  \begin{equation*}
    \begin{aligned}
      \TV_{v\in[u,d]}\alpha(u,v)
       &\le C\,\TV_{v\in[u,d]}
                   [\pr_v(r(\phi-\phi_0))(u,v)]\\
       &\quad+C\sup_{v\in[u,d]}
                  |\pr_v(r(\phi-\phi_0))(u,v)|
                  \,\TV_{v\in[u,d]}[\log\pr_vr(u,v)]\\
       &\le C\delta+C\delta^3\le C\delta.
    \end{aligned}
  \end{equation*}
  Combining these bounds with
  $|\alpha-\phi|\le|\alpha-\phi_0|+|\phi-\phi_0|$ and the analogous inequality for $\beta-\phi$ proves \eqref{eq:small-local-fields}.

  The radial charge and mass equations \eqref{eq:radial-Q} and \eqref{eq:radial-mass} give, respectively,
  \begin{equation*}
    |Q(u,r)|\le C\delta r^2,\qquad
    m(u,r)\le C\delta^2(r+r^3).
  \end{equation*}
  With $R=r(u,d)$, Tonelli's theorem and $m=0$ at the axis give
  \begin{equation}\label{eq:radial-mass-tonelli}
    \int_0^R\f{\mu}{r}\dd r
      =2\int_0^R\left(\f1s-\f1R\right)\pr_s m\dd s .
  \end{equation}
  Apply \eqref{eq:radial-mass} and \Cref{lem:local-Hardy}:
  \begin{equation*}
    \int_0^R\f{\mu}{r}\,dr
      \le4\pi\int_0^R\f{|\alpha-\phi|^2}{r}\,dr
           +\int_0^R\f{Q^2}{r^3}\,dr
      \le C\delta^2(1+R^2).
  \end{equation*}
  Here $R=r(u,d)\le d/2\le b_0$, so this and the pointwise mass bound prove \eqref{eq:local-mass-small}. By \eqref{eq:charge-energy},
  \begin{equation*}
    Q^2/r^2\le C\mathfrak e^2(1+|\phi_0|)^2r^2\mu .
  \end{equation*}
  Decrease $b_0$ so that the last coefficient is at most $1/2$. Equation \eqref{eq:mixed} then gives $\pr_u\pr_v r\le0$, hence $\pr_v r\le1/2$. The axis and outgoing variation estimates for $\log\pr_v r$ in \Cref{lem:smooth-BV} give its lower bound $1/2-C\delta^2$. Starting at $-\pr_u r(u,u)=\pr_v r(u,u)$, the radial speed equation \eqref{eq:radial-speed} gives
  \begin{equation*}
    -\pr_u r(u,r)
       =\pr_v r(u,u)
          \exp\left(\int_0^r
                 \f{\mu-Q^2/s^2}{s(1-\mu)}(u,s)\,ds\right).
  \end{equation*}
  The integral is $O(\delta^2)$, which proves the upper speed bound in \eqref{eq:local-geometry-improved}. Integrating \eqref{eq:A} from the center gives $|A_u|\le C\delta r$.

  Choose $\delta$ so that all these bounds strictly improve \eqref{eq:local-bootstrap} and the two scalar variation bounds:
  \begin{equation*}
    \tfrac12-C\delta^2>\tfrac5{12},\qquad
    (\tfrac12+C\delta^2)e^{C\delta^2}<\tfrac23,\qquad
    C\delta^2<\tfrac13,\qquad C\delta<\varepsilon_{\rm BV}.
  \end{equation*}

  \smallskip\noindent\emph{2. A uniform continuation threshold.}
  To exclude termination before the desired endpoint, we use the continuation theorem of An--Tan \cite[Theorem~6.2]{AnTan}.\footnote{\color{black} Their regularity class includes $\pr_u r,\pr_v r,\phi,r\pr_u\phi,r\pr_v\phi,Q/r$ \cite[Definition~2.2]{AnTan}. Equations \eqref{eq:mass-u}--\eqref{eq:mass-v}, \eqref{eq:ordered-in}, and \eqref{eq:AC-potential-formula} also give $\mu,A_u,rD_u\phi\in C^1$, as in \cite[proof of Proposition~8.1]{C1paper}.} A regular $C^1$ solution on all strict triangles before $d_*$, whose outgoing datum is given past $d_*$, continues past that endpoint if
  \begin{equation*}
    \lim_{a\uparrow d_*}\sup_{\mathcal D(a,d_*)}\mu
           <\varepsilon_{\rm AT}.
  \end{equation*}
  We need a threshold independent of the approximating initial derivative norms. With the auxiliary exponents in \cite{AnTan} fixed, the coefficient of the weighted derivative supremum in \cite[(6.162)--(6.169)]{AnTan} is bounded by
  \begin{equation*}
    C\sqrt{\epsilon}+C r(a,d_*)^{1-\iota},\qquad 0<\iota<1,
    \quad\hbox{if }\sup_{\mathcal D(a,d_*)}\mu\le\epsilon .
  \end{equation*}
  By \cite[(6.10)--(6.15), (6.159)]{AnTan}, $C$ depends only on the length, coupling, initial scalar bound and initial lower bound for $1-\mu$. These bounds are uniform for the data under consideration. Choose $\varepsilon_{\rm AT}$ to make $C\sqrt{\varepsilon_{\rm AT}}$ small. For each individual smooth solution one may then choose $a$ sufficiently close to $d_*$ that
  \begin{equation*}
    C r(a,d_*)^{1-\iota}\le C((d_*-a)/2)^{1-\iota}
  \end{equation*}
  is small as well. The derivative norm on this later row enters only the additive estimate in \cite[(6.114), (6.169)]{AnTan}; it need not be uniform in the approximation. Decrease $\delta$ once more so that $C\delta^2<\varepsilon_{\rm AT}$.

  \smallskip\noindent\emph{3. Construction on the common triangle.}
  Now approximate $f=\pr_v\alpha(0,\cdot)$ on $[0,B]$ by smooth $f_n\to f$ in $L^1$, with $\|f_n\|_1\le2\delta$ and $f_n=0$ near $B$, and take
  \begin{equation}\label{eq:local-smooth-data}
    \alpha_n(0,v)=\phi_0+\int_0^v f_n(v')\dd v',\qquad
    \pr_v r_n(0,v)=\tfrac12 .
  \end{equation}
  Solve the outgoing constraints \eqref{eq:radial-mass}, \eqref{eq:radial-Q}, \eqref{eq:radial-speed}, \eqref{eq:incoming-normalized}, and \eqref{eq:AC-potential-formula} for each $n$. The data satisfy a positive initial lower bound on $1-\mu$ and extend smoothly a little beyond $B$.\footnote{\color{black} The size of the extension beyond $B$ may depend on $n$; the common domain required here is $\mathcal T_B$.} The local $C^1$ existence result of An--Chen--He \cite[Proposition~A.1]{C1paper} gives a regular solution on some $\mathcal T_{d_n}$, and continuity at the vertex starts the bootstrap.

  Fix $n$. If $d_*\le B$ is an endpoint of the bootstrap interval, the uniform estimates above give
  \begin{equation*}
    \sup_{\mathcal D(0,d_*)}\mu_n\le C\delta^2<\varepsilon_{\rm AT}.
  \end{equation*}
  Thus An--Tan \cite[Theorem~6.2]{AnTan}, with the uniform threshold verified in Step 2, extends this solution past $d_*$. On its extended compact triangle the functions
  \begin{equation*}
    (u,d)\longmapsto\int_u^d|\pr_v\phi_n(u,v)|\,dv,\qquad
    v\longmapsto\int_0^v|\pr_u\phi_n(u,v)|\,du
  \end{equation*}
  are continuous. Their suprema over the corresponding compact parameter sets therefore vary continuously with the size of the triangle. The strict geometric and variation improvements persist past $d_*$, contradicting an endpoint below $B$. If $d_*=B$, continuation includes the apex of the closed triangle $\mathcal T_B$. This proves existence on the same $\mathcal T_B$ for every $n$, with all stated estimates uniform in $n$.
\end{proof}

\subsection{Stability of the continuous fields}\label{subsec:local-zero-order-stability}

We compare two smooth approximations on the common triangle
$\mathcal T_B$ of \Cref{prop:local-smooth-uniform}.
Using the characteristic equations from \Cref{sec:framework}
and the variation bounds of \Cref{lem:smooth-BV}, we bound the
uniform differences of the fields in terms of the uniform difference
of their initial scalar data.
This comparison in fixed double-null coordinates is closely related to
that of Cicortas--Kehle--Shlapentokh-Rothman--Van de Moortel
\cite{CKSV}, in particular the mass estimates in both
null directions and the reconstruction of the charge and potential
by integration from the axis.

Throughout \Cref{subsec:local-zero-order-stability,subsec:local-renormalized-stability,subsec:local-derivative-stability,subsec:local-existence-completion}, use the notation
\begin{equation*}
 \lambda=\pr_v r,\qquad \nu=\pr_u r,\qquad
 z=\alpha-\phi,\qquad w=\beta-\phi,\qquad
 K=\f{\mu-Q^2/r^2}{r(1-\mu)}.
\end{equation*}
Then $\nu<0<\lambda$, and the definitions \eqref{eq:alpha} give
\begin{equation}\label{eq:stability-scalar-gradient}
 \pr_v\phi=\f{\lambda z}{r},\qquad
 D_u\phi=\f{\nu w}{r}.
\end{equation}

The incoming variation bounds for $\nu(\beta-\phi_0)$ and
$\log(-\nu)$ in \Cref{lem:smooth-BV}, together with the lower bound
for $-\nu$ in \eqref{eq:local-geometry-improved}, give
\begin{equation}\label{eq:stability-beta-BV}
 \sup_v\TV_{[0,v]}\beta(\cdot,v)\le C\delta.
\end{equation}
All suprema in these subsections are over the corresponding labels
in $[0,B]$. Unless otherwise specified, $\|\cdot\|_\infty$ denotes
the supremum norm on $\mathcal T_B$.
We choose $B\le1$ and decrease $B,\delta$ as needed below, depending
only on the fixed vertex and coupling bounds.\footnote{The estimates
do not depend on the initial $C^1$ norms. They may first be proved on
strict closed subtriangles, with constants independent of their endpoints.}

For each smooth solution, the characteristic variations of $\phi$ in
\Cref{lem:smooth-BV}, the bound $|A_u|\le C\delta r$ in
\eqref{eq:local-charge-geometry}, and
\eqref{eq:stability-scalar-gradient} imply
\begin{equation}\label{eq:stability-single-Hardy}
 \sup_u\int_u^B\f{|z|}{v-u}\dd v
       +\sup_v\int_0^v\f{|w|}{v-u}\dd u\le C\delta .
\end{equation}
Indeed, the left side is bounded by the two characteristic variations of
$\phi$ and the incoming integral of $|\mathfrak e A_u\phi|$.
Likewise, \eqref{eq:small-local-fields},
\eqref{eq:stability-beta-BV}, and $D_u\beta=\pr_u\beta+\ii\mathfrak e A_u\beta$ give
\begin{equation}\label{eq:stability-normalized-variations}
 \sup_u\int_u^B|\pr_v\alpha|\dd v
 +\sup_v\int_0^v|D_u\beta|\dd u\le C\delta.
\end{equation}

\subsubsection{Comparison in fixed null coordinates}

Let
\begin{equation*}
 (r_j,\phi_j,m_j,Q_j,A_{u,j}),\qquad j=1,2,
\end{equation*}
be two smooth normalized solutions on $\mathcal T_B$, with initial
scalar data $\alpha_j(0,\cdot)$, satisfying the bounds of
\Cref{prop:local-smooth-uniform} and \Cref{lem:smooth-BV}.
Both solutions use the same double-null coordinates, center gauge,
and coupling $\mathfrak e$. Every derived quantity carries the same
solution label; in particular,
\begin{equation*}
 \lambda_j=\pr_v r_j,\qquad \nu_j=\pr_u r_j,\qquad
 z_j=\alpha_j-\phi_j,\qquad w_j=\beta_j-\phi_j.
\end{equation*}
When comparing the approximations of
\Cref{prop:local-smooth-uniform}, choose any two indices
$n,m$ and relabel their quantities as $f_1=f_n$, $f_2=f_m$.
Thus $j=1,2$ labels the two selected solutions, not the first two terms
of the approximating sequence. Throughout the comparison, set
$\Delta f(u,v)=f_1(u,v)-f_2(u,v)$ at the same point $(u,v)$.
Define the initial differences $d_0,d_1$ and the uniform field
difference $\mathcal D_0$ by
\begin{align}
 d_0&=\|\Delta\alpha(0,\cdot)\|_\infty,\qquad
 d_1=\int_0^B|\pr_v\Delta\alpha(0,v)|\dd v,
 \label{eq:stability-initial-differences}\\
 \mathcal D_0&=\|\Delta\lambda\|_\infty+\|\Delta\nu\|_\infty
        +\|\Delta\alpha\|_\infty+\|\Delta\beta\|_\infty.\notag
\end{align}
By \eqref{eq:local-geometry-improved},
$c(v-u)\le r_j\le C(v-u)$ for $j=1,2$, with constants independent of the
two approximations. For a function $f$
on the triangle, write
\begin{equation*}
 \|f\|_{\rm char}=\sup_u\int_u^B|f(u,v)|\dd v
          +\sup_v\int_0^v|f(u,v)|\dd u.
\end{equation*}
Quotients by $(v-u)$ or $r_j$ are evaluated for $u<v$; integrals with an
axis endpoint are understood as improper integrals.
We first prove the following uniform comparison.

\begin{lemma}[Zero-order stability]\label{lem:stability-zero}
For sufficiently small $\delta$ and $B$, the following estimates hold:
\begin{align}
 \mathcal D_0+\|\Delta\phi\|_\infty+\|\Delta r/(v-u)\|_\infty
    &\le Cd_0,\notag\\
 \|\Delta\mu\|_\infty+\|\Delta\mu/(v-u)\|_{\rm char}&\le C\delta d_0,
     \label{eq:stability-zero}\\
 \|\Delta Q/(v-u)^2\|_\infty+\|\Delta A_u/(v-u)\|_\infty&\le Cd_0,\notag\\
 \|\Delta K\|_{\rm char}&\le C\delta d_0,\qquad
 \|K_j\|_{\rm char}\le C\delta^2.\label{eq:stability-K}
\end{align}
\end{lemma}

\begin{proof}
Since $r_j(u,v)=\int_u^v\lambda_j(u,v')\dd v'$, we have
$|\Delta r|\le (v-u)\mathcal D_0$. Writing \eqref{eq:averages} in the
original null labels and subtracting, we obtain
\begin{align*}
 r_1\Delta\phi(u,v)
 &=\int_u^v\lambda_1\Delta\alpha(u,v')\dd v'\\
 &\quad+\int_u^v\Delta\lambda(u,v')
                 [\alpha_2(u,v')-\phi_2(u,v)]\dd v' .
\end{align*}
Thus $\|\Delta\phi\|_\infty+\|\Delta z\|_\infty+\|\Delta w\|_\infty
\le C\mathcal D_0$. Integrating \eqref{eq:Q-v} from the axis yields
\begin{equation*}
 |\Delta Q|\le C(v-u)^2\mathcal D_0,\qquad
 \left|\Delta\left(\f Q{r^2}\right)\right|\le C\mathcal D_0 .
\end{equation*}

\smallskip\noindent\emph{1. Comparison of the mass in both null directions.}
The mass equations \eqref{eq:mass-u}--\eqref{eq:mass-v} are
\begin{align*}
 \pr_v m_j&=2\pi\lambda_j(1-\mu_j)|z_j|^2
                    +\f{\lambda_jQ_j^2}{2r_j^2},\\
 \pr_u m_j&=2\pi\nu_j(1-\mu_j)|w_j|^2
                    +\f{\nu_jQ_j^2}{2r_j^2}.
\end{align*}
Subtract the two versions of each equation, retaining the linear mass
difference on the left:
\begin{align*}
 \pr_v\Delta m
       +\f{4\pi\lambda_1|z_1|^2}{r_1}\Delta m&=\mathcal R_v,\\
 -\pr_u\Delta m
       +\f{4\pi(-\nu_1)|w_1|^2}{r_1}\Delta m&=\mathcal R_u.
\end{align*}
Using the preceding estimates, $\mu_j\le C\delta^2$ and
\begin{equation*}
 \Delta\mu=\f{2\Delta m}{r_1}
       +2m_2\left(\f1{r_1}-\f1{r_2}\right),
\end{equation*}
the remainders satisfy
\begin{align*}
 |\mathcal R_v|&\le C\mathcal D_0
       (|z_1|+|z_2|+\delta(v-u)^2),\\
 |\mathcal R_u|&\le C\mathcal D_0
       (|w_1|+|w_2|+\delta(v-u)^2).
\end{align*}
Since $\Delta m=0$ at the axis and both coefficients of $\Delta m$
are nonnegative, integration from $v=u$ in the first equation and
from $u=v$ towards decreasing $u$ in the second gives
\begin{equation}\label{eq:stability-mass-difference}
\begin{aligned}
 |\Delta m(u,v)|&\le C\mathcal D_0\int_u^v
       (|z_1(u,v')|+|z_2(u,v')|+\delta(v'-u)^2)\dd v',\\
 |\Delta m(u,v)|&\le C\mathcal D_0\int_u^v
       (|w_1(u',v)|+|w_2(u',v)|+\delta(v-u')^2)\dd u'.
\end{aligned}
\end{equation}
To estimate $\Delta\mu/(v-u)$, integrate the first inequality in
\eqref{eq:stability-mass-difference} against $(v-u)^{-2}\dd v$ and
the second against $(v-u)^{-2}\dd u$.
Tonelli's theorem and \eqref{eq:stability-single-Hardy} give
\begin{align*}
 \int_u^B\f{|\Delta m(u,v)|}{(v-u)^2}\dd v
 &\le C\mathcal D_0\int_u^B
       \f{|z_1(u,v')|+|z_2(u,v')|+\delta(v'-u)^2}{v'-u}\dd v'
 \le C\delta\mathcal D_0,\\
 \int_0^v\f{|\Delta m(u,v)|}{(v-u)^2}\dd u
 &\le C\mathcal D_0\int_0^v
       \f{|w_1(u',v)|+|w_2(u',v)|+\delta(v-u')^2}{v-u'}\dd u'
 \le C\delta\mathcal D_0.
\end{align*}
For a single solution the same integrations, applied to the mass
equations, give
\begin{equation*}
 \sup_u\int_u^B\f{\mu_j(u,v)}{v-u}\dd v
 +\sup_v\int_0^v\f{\mu_j(u,v)}{v-u}\dd u\le C\delta^2.
\end{equation*}
Using also the pointwise consequence of
\eqref{eq:stability-mass-difference}, we obtain
\begin{equation*}
 \|\Delta\mu\|_\infty+\|\Delta\mu/(v-u)\|_{\rm char}
     \le C\delta\mathcal D_0,\qquad
 \|\mu_j/(v-u)\|_{\rm char}\le C\delta^2 .
\end{equation*}
Subtracting the expressions for $K_j$ now gives
\begin{equation*}
 |\Delta K|\le C\left(\f{|\Delta\mu|}{(v-u)}
          +\f{\mu_2}{(v-u)}\mathcal D_0+\delta (v-u)\mathcal D_0\right).
\end{equation*}
In particular, $\|\Delta K\|_{\rm char}\le C\delta\mathcal D_0$ and
$\|K_j\|_{\rm char}\le C\delta^2$. The potential formula
\eqref{eq:AC-potential-formula} also yields
$|\Delta A_u|\le C(v-u)\mathcal D_0$.

\smallskip\noindent\emph{2. Closing the comparison.}
Using $\pr_u\lambda=\nu\lambda K$ and the common initial
normalization gives
\begin{equation*}
 \|\Delta\lambda\|_\infty\le C\delta\mathcal D_0.
\end{equation*}
The equation $\pr_v\nu=\nu\lambda K$, integrated from the axis,
where $\nu=-\lambda$, gives
\begin{equation*}
 \|\Delta\nu\|_\infty\le\|\Delta\lambda\|_\infty+C\delta\mathcal D_0.
\end{equation*}
Subtract \eqref{eq:alpha-transport}, using ordinary derivatives in $u$.
For the term $\nu Kz$ on the right-hand side,
\begin{equation*}
 \int|\Delta(\nu Kz)|\dd u
 \le C\delta\int|\Delta K|\dd u
      +C\mathcal D_0\int|K_2|\dd u\le C\delta^2\mathcal D_0.
\end{equation*}
The remaining terms satisfy
\begin{equation*}
 \int_0^v\left(
 \left|\Delta\!\left(\f{\mathfrak e\nu Q\phi}{r(1-\mu)}\right)\right|
 +|\mathfrak e|\,|\Delta(A_u\alpha)|
 \right)\dd u\le CB^2\mathcal D_0,
\end{equation*}
since $|\Delta(Q/r)|+|\Delta A_u|\le C(v-u)\mathcal D_0$.
Integrating from the initial cone gives
\begin{equation*}
 \|\Delta\alpha\|_\infty\le d_0+C(\delta^2+B^2)\mathcal D_0.
\end{equation*}
Similarly, integrate \eqref{eq:incoming-normalized} from the axis, where
$\beta=\alpha$, to obtain
\begin{equation*}
 \|\Delta\beta\|_\infty\le\|\Delta\alpha\|_\infty
                       +C(\delta^2+B^2)\mathcal D_0.
\end{equation*}
Combining the estimates for $\Delta\lambda,\Delta\nu,\Delta\alpha$
and $\Delta\beta$ gives
\begin{equation*}
 \mathcal D_0\le Cd_0+C(\delta+B^2)\mathcal D_0.
\end{equation*}
Choose $\delta,B$ so that $C(\delta+B^2)\le\tfrac12$. Then
\begin{equation*}
 \tfrac12\mathcal D_0\le Cd_0,
 \qquad\text{hence}\qquad \mathcal D_0\le 2Cd_0.
\end{equation*}
Substituting this bound into the preceding estimates proves
\eqref{eq:stability-zero}--\eqref{eq:stability-K}.
\end{proof}

\subsection{Renormalized derivatives and the curvature identity}
\label{subsec:local-renormalized-stability}

The uniform comparison does not yet control derivatives of the
approximations. We next derive identities whose right-hand sides can
be estimated by the variation and area bounds of \Cref{lem:smooth-BV}.
The additional curvature identity will allow us to estimate differences
of those right-hand sides.

\subsubsection{Transport identities}

For a fixed smooth approximation, suppress its index and set
\begin{equation*}
 P_v=\pr_v(r\phi)=\lambda\alpha,\qquad
 P_u=D_u(r\phi)=\nu\beta,\qquad
 \mathcal C=\f{Q\phi\nu\lambda}{r(1-\mu)}.
\end{equation*}
The subscripts on $P_v,P_u$ indicate their defining null directions.
The following lemma gives the four differentiated identities.

\begin{lemma}\label{lem:local-renormalized}
  For the regular $C^1$ approximations, define
  \begin{align}
    S_v&=\pr_v P_v-\phi\pr_v^2r,\qquad
    S_u=D_uP_u-\phi\pr_u^2r, \label{eq:local-scalar-brackets}\\
    M_v&=\pr_v\log\pr_v r-(\pr_v r)K
                +4\pi\operatorname{Re}\bigl[
                     \pr_v\phi\,\overline{\alpha-\beta}\bigr],
                 \notag\\
    M_u&=\pr_u\log(-\pr_u r)-(\pr_u r)K
                +4\pi\operatorname{Re}\bigl[
                     D_u\phi\,\overline{\beta-\alpha}\bigr].
    \label{eq:local-metric-brackets}
  \end{align}
  At positive radius the metric equations hold in distributions and take the form
  \begin{align}
    \pr_u M_v
    &=4\pi\operatorname{Re}
        \bigl[D_u\phi\,\overline{\pr_v\beta}
                     -\pr_v\phi\,\overline{D_u\beta}\bigr]
        +\f{2Q\pr_v r\,\pr_u Q}{r^3(1-\mu)},
                    \label{eq:metric-renorm-out}\\
    \pr_v M_u
    &=4\pi\operatorname{Re}
        \bigl[\pr_v\phi\,\overline{D_u\alpha}
                     -D_u\phi\,\overline{\pr_v\alpha}\bigr]
        +\f{2Q\pr_u r\,\pr_v Q}{r^3(1-\mu)}.
                    \label{eq:metric-renorm-in}
  \end{align}
  The scalar equations in distributions are
  \begin{align}
    D_u S_v&=\pr_u\pr_v r\,\pr_v\phi
        -\pr_v^2r\,D_u\phi
        -\ii\mathfrak e\pr_v\mathcal C
        -\ii\mathfrak e(\pr_v A_u)P_v,
                    \label{eq:scalar-renorm-out}\\
    \pr_v S_u&=\pr_u\pr_v r\, D_u\phi
        -\pr_u^2r\,\pr_v\phi
        +\ii\mathfrak e D_u\mathcal C
        +\ii\mathfrak e(\pr_v A_u)P_u .
                    \label{eq:scalar-renorm-in}
  \end{align}
\end{lemma}

\begin{proof}
  The mixed radius equation \eqref{eq:mixed} gives
  \begin{equation*}
    \pr_u\!\left[\pr_v\log\pr_v r-(\pr_v r)K\right]
       =(\pr_u r)\pr_v K-(\pr_v r)\pr_u K .
  \end{equation*}
  Substituting the mass equations \eqref{eq:mass-u}--\eqref{eq:mass-v} gives
  \begin{align*}
    &(\pr_u r)\pr_v K-(\pr_v r)\pr_u K\\
    &\quad=4\pi\f{1-Q^2/r^2}{1-\mu}
       \left(\f{\pr_u r}{\pr_v r}|\pr_v\phi|^2
            -\f{\pr_v r}{\pr_u r}|D_u\phi|^2\right)\\
    &\hspace{2cm}
      -\f{2Q}{r^3(1-\mu)}
           \bigl(\pr_u r\,\pr_v Q-\pr_v r\,\pr_u Q\bigr).
  \end{align*}
  For the scalar correction in $M_v$, equations \eqref{eq:wave}, \eqref{eq:alpha-transport} and \eqref{eq:incoming-normalized} give
  \begin{align*}
    &\pr_u\!\left(4\pi\operatorname{Re}
        [\pr_v\phi\,\overline{\alpha-\beta}]\right)\\
    &\quad=-4\pi\f{1-Q^2/r^2}{1-\mu}
       \left(\f{\pr_u r}{\pr_v r}|\pr_v\phi|^2
            -\f{\pr_v r}{\pr_u r}|D_u\phi|^2\right)
       +\f{2Q\pr_u r\,\pr_v Q}{r^3(1-\mu)}\\
    &\qquad\quad+4\pi\operatorname{Re}
       \left[D_u\phi\,\overline{\pr_v\beta}
                     -\pr_v\phi\,\overline{D_u\beta}\right].
  \end{align*}
  Adding the last two identities gives \eqref{eq:metric-renorm-out}. Its scalar term can also be written as
  \begin{equation*}
    D_u\phi\,\overline{\pr_v\beta}
       -\pr_v\phi\,\overline{D_u\beta}
      =J(\phi,\overline\beta)
         +\ii\mathfrak e A_u\,\pr_v(\phi\overline\beta).
  \end{equation*}
  The integral of $\lvert J(\phi,\overline\beta)\rvert$ is bounded by \eqref{eq:smooth-area-scalar}; the additional term $\ii\mathfrak e A_u\pr_v(\phi\overline\beta)$ comes from expanding $D_u=\pr_u+\ii\mathfrak e A_u$. The calculation with $u,v$ interchanged and with the correction $\beta-\alpha$ gives \eqref{eq:metric-renorm-in}.

  For the scalar expressions, the ordered scalar equations \eqref{eq:weighted-wave-out} and \eqref{eq:ordered-in} give
  \begin{equation}\label{eq:local-weighted-scalars}
    D_uP_v=\phi\pr_u\pr_v r-\ii\mathfrak e\mathcal C,\qquad
    \pr_vP_u=\phi\pr_u\pr_v r+\ii\mathfrak e\mathcal C .
  \end{equation}
  The fields $P_v,P_u,\pr_v r,\pr_u r,\phi,A_u$ are $C^1$ on compact positive-radius rectangles. Differentiate the first equation in \eqref{eq:local-weighted-scalars} in $v$ and the second covariantly in $u$ in distributions. The product rule with $C^1$ factors and commutation of the distributional derivatives of $r$ cancel the terms of third order in $r$ against those from $\phi\pr_v^2r$ and $\phi\pr_u^2r$, respectively. The other commutation terms come from $[\pr_v,D_u]f=\ii\mathfrak e(\pr_v A_u)f$, with opposite signs in the two orders.
\end{proof}

The normalization $\lambda(0,v)=1/2$ gives the initial values
of $S_v$ and $M_v$:
\begin{equation}\label{eq:initial-outgoing-brackets}
\begin{aligned}
 S_v(0,v)&=\tfrac12\pr_v\alpha(0,v),\\
 M_v(0,v)&=-\tfrac12 K(0,v)
        +4\pi\operatorname{Re}[\pr_v\phi\,\overline{z-w}](0,v).
\end{aligned}
\end{equation}
For a function $f$ on $\mathcal T_B$, write
$f|_\Gamma(s)=f(s,s)$, $0\le s\le B$. The following lemma supplies the
axis data needed to integrate the equations for $S_u$ and $M_u$.

\begin{lemma}[Classical reflection]\label{lem:stability-reflection}
On the axis,
\begin{align}
 M_v|_\Gamma=M_u|_\Gamma&=\f{\dd}{\dd u}\log\lambda(u,u),\label{eq:stability-reflection-metric}\\
 S_u|_\Gamma&=-S_v|_\Gamma,\qquad
 S_v|_\Gamma=\f{\dd}{\dd u}P_v(u,u)
               -\phi(u,u)\f{\dd}{\dd u}\lambda(u,u).\label{eq:stability-reflection-scalar}
\end{align}
\end{lemma}

\begin{proof}
For each individual classical solution, regularity and the center
conditions imply $z,w=O(v-u)$.\footnote{The constants in
$z,w=O(v-u)$ may depend on the individual classical solution; only the
resulting axis identities will be used uniformly.} Integrating \eqref{eq:Q-v} and
\eqref{eq:mass-v} from the axis gives $Q=O((v-u)^3)$ and $m=O((v-u)^3)$, and
hence $K=O(v-u)$. By \eqref{eq:mixed} and
\eqref{eq:local-weighted-scalars}, the cross derivatives
$\pr_u\lambda,\pr_v\nu,\pr_uP_v,\pr_vP_u$ vanish
on the axis (the center gauge is used for $\pr_uP_v$).
The correction terms in the definitions of $M_v,M_u$ vanish there as
well. The axis relations $\nu=-\lambda$ and $P_u=-P_v$ therefore give
the stated identities by differentiating $\nu(u,u)=-\lambda(u,u)$ and
$P_u(u,u)=-P_v(u,u)$.
\end{proof}

\subsubsection{A complex curvature combination}

To estimate the right-hand sides of
\eqref{eq:metric-renorm-out}--\eqref{eq:scalar-renorm-in}, define
\begin{align}\label{eq:stability-J-definitions}
 \mathcal J_v&=D_u\phi\,\overline{\pr_v\alpha}
                -\pr_v\phi\,\overline{D_u\alpha},\notag\\
 \mathcal J_u&=D_u\phi\,\overline{\pr_v\beta}
                -\pr_v\phi\,\overline{D_u\beta},\\
 \mathcal B_v&=\f{\pr_u\lambda\,\pr_v\phi
                     -\pr_v\lambda\,D_u\phi}{\lambda},\notag\\
 \mathcal B_u&=\f{\pr_u\nu\,\pr_v\phi
                     -\pr_v\nu\,D_u\phi}{\nu}.
 \label{eq:stability-B-definitions}
\end{align}
Thus the first two terms on the right of
\eqref{eq:scalar-renorm-out} and \eqref{eq:scalar-renorm-in} are
$\lambda\mathcal B_v$ and $-\nu\mathcal B_u$, respectively.
The scalar terms on the right of \eqref{eq:metric-renorm-out} and
\eqref{eq:metric-renorm-in} are
$4\pi\operatorname{Re}\mathcal J_u$ and
$-4\pi\operatorname{Re}\mathcal J_v$.

To apply the area estimates
\eqref{eq:smooth-area-scalar}--\eqref{eq:smooth-area-metric}, expand
$D_u=\pr_u+\ii\mathfrak e A_u$ in the definitions above:
\begin{align*}
 \mathcal J_v&=J(\phi,\overline\alpha)
       +\ii\mathfrak e A_u\pr_v(\phi\overline\alpha),\\
 \mathcal J_u&=J(\phi,\overline\beta)
       +\ii\mathfrak e A_u\pr_v(\phi\overline\beta),\\
 \lambda\mathcal B_v&=J(\lambda,\phi)
       -\ii\mathfrak e A_u\phi\pr_v\lambda,\\
 \nu\mathcal B_u&=J(\nu,\phi)
       -\ii\mathfrak e A_u\phi\pr_v\nu.
\end{align*}
The first term in each identity is controlled by those area estimates.
For the terms containing $A_u$, the outgoing variations of
$\phi,\lambda$ are bounded by \Cref{lem:smooth-BV}, and that of
$\alpha$ by \eqref{eq:stability-normalized-variations}.
Equations \eqref{eq:mixed}, \eqref{eq:incoming-normalized}, and
\eqref{eq:stability-K}, together with $|Q|\le C\delta r^2$, also give
\begin{equation*}
 \sup_u\int_u^B|\pr_v\nu|\dd v\le C\delta^2,
 \qquad
 \sup_u\int_u^B|\pr_v\beta|\dd v
       \le C\delta(\delta^2+B^2).
\end{equation*}
Using $|A_u|\le C\delta r$ and the lower bounds for $\lambda,-\nu$
in \eqref{eq:local-geometry-improved}, we therefore obtain
\begin{equation}\label{eq:stability-individual-area}
 \|\mathcal J_v\|_1+\|\mathcal J_u\|_1\le C\delta^2,
 \qquad \|\mathcal B_v\|_1+\|\mathcal B_u\|_1\le C\delta^3,
\end{equation}
where the $L^1$ norms in this section are over $\mathcal T_B$.

To estimate $\Delta\mathcal J_v,\Delta\mathcal J_u,
\Delta\mathcal B_v,\Delta\mathcal B_u$, we introduce
\begin{equation}\label{eq:stability-curvature}
 \mathcal L=rK+4\pi z\overline w .
\end{equation}
The following lemma gives a transport identity and integral estimates
for $\mathcal L$.\footnote{
In the scalar normalization of \cite{CKSV}, its complex curvature
quantity $C$ in (2.96) satisfies
$\mathcal L=(C-Q^2/r^2)/(1-\mu)$. Thus the cancellation underlying the
quantity $\mathcal L$ is already present in that work.}

\begin{lemma}[A curvature transport estimate]\label{lem:stability-curvature}
For the two classical solutions compared in
\Cref{lem:stability-zero},
\begin{equation}\label{eq:stability-curvature-transport}
 \pr_u(\lambda r\mathcal L)=-4\pi r^2\mathcal J_u+\lambda E_u,
\end{equation}
where, writing the electromagnetic terms of
\eqref{eq:alpha-transport} and \eqref{eq:incoming-normalized} as
\begin{equation*}
 G_\alpha=-\ii\mathfrak e\f{\nu Q\phi}{r(1-\mu)},\qquad
 G_\beta=\ii\mathfrak e\f{\lambda Q\phi}{r(1-\mu)},
\end{equation*}
we have
\begin{equation}\label{eq:stability-curvature-error}
 \begin{aligned}
 E_u={}&\f{2\nu Q^2}{r^2(1-\mu)}-\f{2Q\pr_uQ}{r(1-\mu)}\\
 &+4\pi r\left(G_\alpha\overline w+
                 \f{\nu}{\lambda}w\overline{G_\beta}\right).
\end{aligned}
\end{equation}
In particular,
\begin{align}
 \iint_{\mathcal T_B}\f{|\mathcal L_j|}{(v-u)^2}\dd u\dd v
     &\le C\delta^2,\notag\\
 \iint_{\mathcal T_B}\f{|\Delta\mathcal L|}{(v-u)^2}\dd u\dd v
     &\le C\|\Delta\mathcal J_u\|_1+Cd_0.\label{eq:stability-curvature-area}
\end{align}
\end{lemma}

\begin{proof}
The incoming mass equation \eqref{eq:mass-u} gives
\begin{equation*}
 \pr_u\mu=\f{\nu}{r}(1-\mu)(4\pi|w|^2-rK).
\end{equation*}
Differentiating $r^2K=r(\mu-Q^2/r^2)/(1-\mu)$ therefore gives
\begin{equation*}
 \pr_u(r^2K)=\nu\left[4\pi(1+rK)|w|^2-r^2K^2
                 +\f{2Q^2}{r^2(1-\mu)}\right]
                   -\f{2Q\pr_u Q}{r(1-\mu)}.
\end{equation*}
For the product $z\overline w$, the connection terms cancel:
\begin{align*}
 \pr_u(z\overline w)
 &=(D_uz-\ii{\color{black}\mathfrak e} A_uz)\overline w
       +z(\overline{D_uw}+\ii{\color{black}\mathfrak e} A_u\overline w)\\
 &=(D_uz)\overline w+z\overline{D_uw}.
\end{align*}
Using \eqref{eq:alpha-transport} and $\pr_ur=\nu$, we obtain
\begin{align*}
 \pr_u(rz\overline w)
 &=-\nu rKz\overline w-\nu|w|^2
           +rz\overline{D_u\beta}+rG_\alpha\overline w.
\end{align*}
Since $r\mathcal L=r^2K+4\pi rz\overline w$, adding the corresponding
derivatives gives
\begin{align*}
 \pr_u(r\mathcal L)
 &=-\nu rK\mathcal L+4\pi\nu rK|w|^2+4\pi rz\overline{D_u\beta}\\
 &\quad+\f{2\nu Q^2}{r^2(1-\mu)}-\f{2Q\pr_uQ}{r(1-\mu)}
           +4\pi rG_\alpha\overline w .
\end{align*}
To rewrite $rz\overline{D_u\beta}$, use the definition
\eqref{eq:stability-J-definitions},
\begin{equation*}
 \mathcal J_u=D_u\phi\,\overline{\pr_v\beta}
                  -\pr_v\phi\,\overline{D_u\beta}.
\end{equation*}
Since $\pr_v\phi=\lambda z/r$, this definition and
\eqref{eq:incoming-normalized} give
\begin{align*}
 rz\overline{D_u\beta}
 &=\f{r^2}{\lambda}(D_u\phi\,\overline{\pr_v\beta}-\mathcal J_u)\\
 &=-\nu rK|w|^2-\f{r^2}{\lambda}\mathcal J_u
                   +\f{r\nu}{\lambda}w\overline{G_\beta}.
\end{align*}
This cancels the remaining term containing $rK|w|^2$. Finally,
$\pr_u\lambda=\nu\lambda K$ implies
\eqref{eq:stability-curvature-transport}.

By \eqref{eq:Q-u}, \eqref{eq:local-charge-small} and
\Cref{lem:stability-zero},
\begin{equation*}
 |E_{u,j}|\le C\delta^2 (v-u)^2,\qquad |\Delta E_u|\le C\delta d_0 (v-u)^2.
\end{equation*}
For example $\pr_u Q/r=-4\pi\mathfrak e\nu
\operatorname{Im}(\phi\overline w)$, so its size is $O(\delta)$ and its
difference is $O(d_0)$. Also $G_\alpha,G_\beta$ are $O(\delta (v-u))$ with
differences $O(d_0(v-u))$. This verifies the bounds on all the terms in
\eqref{eq:stability-curvature-error}.

Now integrate \eqref{eq:stability-curvature-transport} from the axis,
where $\lambda r\mathcal L=0$, to obtain
\begin{equation*}
 \mathcal L(u,v)=\f1{\lambda(u,v)r(u,v)}\int_u^v
             (4\pi r^2\mathcal J_u-\lambda E_u)(u',v)\dd u'.
\end{equation*}
The radii are comparable to $(v-u)$, and their relative difference is
bounded by $Cd_0$. Subtracting the two integral representations yields
\begin{align*}
 \f{|\Delta\mathcal L(u,v)|}{(v-u)^2}
 &\le\f C{(v-u)^3}\int_u^v(v-u')^2
       (|\Delta\mathcal J_u(u',v)|+d_0|\mathcal J_{u,2}(u',v)|)\dd u'\\
 &\quad+C\delta d_0.
\end{align*}
Integrating over $\mathcal T_B$, applying Tonelli's theorem, and using
\eqref{eq:stability-individual-area} gives the second estimate in
\eqref{eq:stability-curvature-area}. The first estimate follows
from the same argument for one solution.
\end{proof}

\subsubsection{Charged terms in the equations for $M_v,M_u,S_v,S_u$}
\label{subsec:local-bracket-charge}

We next expand $\pr_v\mathcal C$ and $D_u\mathcal C$ on the
right-hand sides of \eqref{eq:scalar-renorm-out}--\eqref{eq:scalar-renorm-in}.
The mass equations \eqref{eq:mass-u}--\eqref{eq:mass-v} imply
\begin{equation}\label{eq:stability-mu-derivatives}
 \pr_v\mu=\f{\lambda}{r}(1-\mu)(4\pi|z|^2-rK),\qquad
 \pr_u\mu=\f{\nu}{r}(1-\mu)(4\pi|w|^2-rK).
\end{equation}
Consequently, by \eqref{eq:mixed},
\begin{equation*}
 \f{\pr_v\nu}{\nu}+\f{\pr_v\mu}{1-\mu}
      =\f{4\pi\lambda}{r}|z|^2,\qquad
 \f{\pr_u\lambda}{\lambda}+\f{\pr_u\mu}{1-\mu}
      =\f{4\pi\nu}{r}|w|^2.
\end{equation*}
Differentiating $\mathcal C=\nu\lambda Q\phi/[r(1-\mu)]$ and using these
identities gives
\begin{align}
 \pr_v\mathcal C&=\mathcal C\,\pr_v\log\lambda+R_v,
       \notag\\
 D_u\mathcal C&=\mathcal C\,\pr_u\log(-\nu)+R_u,
       \label{eq:stability-C-expansion}\\
 R_v&=\f{\nu\lambda}{1-\mu}
       \left[\f{\pr_vQ}{r}\phi
        +\f{\lambda Q}{r^2}(z-\phi+4\pi\phi|z|^2)\right],\notag\\
 R_u&=\f{\nu\lambda}{1-\mu}
       \left[\f{\pr_uQ}{r}\phi
        +\f{\nu Q}{r^2}(w-\phi+4\pi\phi|w|^2)\right].\notag
\end{align}
Substituting the Maxwell equations
\eqref{eq:Q-u}--\eqref{eq:Q-v} for $\pr_uQ/r$ and
$\pr_vQ/r$ expresses $R_u,R_v$ in quantities controlled by
\Cref{lem:stability-zero}. In particular,
\begin{equation}\label{eq:stability-C-errors}
\begin{aligned}
 |\mathcal C_j|&\le C\delta (v-u),& |\Delta\mathcal C|&\le Cd_0(v-u),\\
 |R_{v,j}|+|R_{u,j}|&\le C\delta,& |\Delta R_v|+|\Delta R_u|&\le Cd_0.
\end{aligned}
\end{equation}
For the last term on the right of \eqref{eq:metric-renorm-out}, use
\begin{equation*}
 \f{2Q\lambda\pr_uQ}{r^3(1-\mu)}
   =\f{2\lambda}{1-\mu}\f{Q}{r^2}\f{\pr_u Q}{r} .
\end{equation*}
Since $Q/r^2$ and $\pr_uQ/r$ are $O(\delta)$ with
differences $O(d_0)$, this term is bounded by $C\delta^2$ and its
difference by $C\delta d_0$. The same bounds hold for the last term in
\eqref{eq:metric-renorm-in}. Equations \eqref{eq:A} and
\eqref{eq:stability-zero} also give $|\pr_v A_{u,j}|\le C\delta$ and
$|\Delta(\pr_v A_u)|\le Cd_0$. Since $P_v=\lambda\alpha$ and
$P_u=\nu\beta$, estimates \eqref{eq:small-local-fields},
\eqref{eq:local-geometry-improved}, and \eqref{eq:stability-zero} give
\begin{equation}\label{eq:stability-P-bounds}
\begin{aligned}
 \|P_{v,j}\|_\infty+\|P_{u,j}\|_\infty&\le C,\qquad j=1,2,\\
 \|\Delta P_v\|_\infty+\|\Delta P_u\|_\infty&\le Cd_0.
\end{aligned}
\end{equation}
Consequently,
\begin{equation}\label{eq:stability-connection-products}
 \|\Delta(\mathfrak e(\pr_v A_u)P_v)\|_\infty
 +\|\Delta(\mathfrak e(\pr_v A_u)P_u)\|_\infty
 \le Cd_0.
\end{equation}

\subsubsection{Integral bounds for the renormalized derivatives}

For a function $f$ on $\mathcal T_B$, define
\begin{equation*}
 \mathscr E_v(f)=\int_0^B\sup_{0\le u\le v}|f(u,v)|\dd v,
 \qquad
 \mathscr E_u(f)=\int_0^B\sup_{u\le v\le B}|f(u,v)|\dd u.
\end{equation*}
We will repeatedly use the two product estimates
\begin{equation}\label{eq:stability-envelope-product}
\begin{aligned}
 \iint_{\mathcal T_B}|fg|\dd u\dd v
     &\le \left(\sup_{0\le v\le B}\int_0^v|f(u,v)|\dd u\right)\mathscr E_v(g),\\
 \iint_{\mathcal T_B}|fg|\dd u\dd v
     &\le \left(\sup_{0\le u\le B}\int_u^B|f(u,v)|\dd v\right)\mathscr E_u(g).
\end{aligned}
\end{equation}

We next bound $\mathscr E_v(M_v),\mathscr E_u(M_u),
\mathscr E_v(S_v),\mathscr E_u(S_u)$ for a single smooth solution.

\begin{lemma}[Uniform integral bounds]\label{lem:stability-individual-envelopes}
Let a smooth normalized solution on $\mathcal T_B$ satisfy the bounds
of \Cref{prop:local-smooth-uniform} and
\Cref{lem:smooth-BV}. The quantities defined in
\eqref{eq:local-scalar-brackets} and \eqref{eq:local-metric-brackets}
satisfy
\begin{align}
 \mathscr E_v(M_v)+\mathscr E_u(M_u)&\le C\delta^2,\notag\\
 \mathscr E_v(S_v)+\mathscr E_u(S_u)&\le C\delta.
 \label{eq:stability-individual-envelopes}
\end{align}
The constant $C$ depends only on the fixed vertex and coupling bounds.
\end{lemma}

\begin{proof}
\smallskip\noindent\emph{1. Initial values on $u=0$.}
Using \eqref{eq:initial-outgoing-brackets}, the bound for $K$ in
\eqref{eq:stability-K}, \eqref{eq:small-local-fields}, and the variation
bounds in \Cref{lem:smooth-BV}, we obtain
\begin{equation*}
 \|M_v(0,\cdot)\|_{L^1(0,B)}\le C\delta^2,
 \qquad \|S_v(0,\cdot)\|_{L^1(0,B)}\le C\delta.
\end{equation*}

\smallskip\noindent\emph{2. Integral bounds for the four right-hand sides.}
For \eqref{eq:metric-renorm-out}--\eqref{eq:metric-renorm-in},
\eqref{eq:stability-individual-area} controls
$4\pi\operatorname{Re}\mathcal J_u$ and $-4\pi\operatorname{Re}\mathcal J_v$,
and \Cref{subsec:local-bracket-charge} bounds the two terms
containing $Q\pr_uQ,Q\pr_vQ$. Hence
\begin{equation*}
 \|\pr_uM_v\|_{L^1(\mathcal T_B)}
 +\|\pr_vM_u\|_{L^1(\mathcal T_B)}\le C\delta^2.
\end{equation*}
For \eqref{eq:scalar-renorm-out}--\eqref{eq:scalar-renorm-in},
the bounds \eqref{eq:local-geometry-improved} and
\eqref{eq:stability-individual-area} give
\begin{equation*}
 \|\lambda\mathcal B_v\|_1+\|\nu\mathcal B_u\|_1\le C\delta^3.
\end{equation*}
Equations \eqref{eq:stability-C-expansion}--\eqref{eq:stability-C-errors}
and the metric variation bounds in \Cref{lem:smooth-BV} give
\begin{equation*}
 \iint_{\mathcal T_B}(|\pr_v\mathcal C|+|D_u\mathcal C|)\dd u\dd v
 \le C\delta B^2+C\delta B^2
   \left(\sup_u\TV\log\lambda(u,\cdot)
                +\sup_v\TV\log(-\nu)(\cdot,v)\right)
 \le C\delta.
\end{equation*}
Finally, \eqref{eq:stability-P-bounds} and $|\pr_v A_u|\le C\delta$
bound the $L^1(\mathcal T_B)$ norms of
$\mathfrak e(\pr_v A_u)P_v$ and
$\mathfrak e(\pr_v A_u)P_u$ by $C\delta$.
Substitution in \eqref{eq:scalar-renorm-out}--\eqref{eq:scalar-renorm-in}
therefore yields
\begin{equation*}
 \|D_uS_v\|_{L^1(\mathcal T_B)}
 +\|\pr_vS_u\|_{L^1(\mathcal T_B)}\le C\delta.
\end{equation*}

\smallskip\noindent\emph{3. Integration from $u=0$ and from the axis.}
Integrating \eqref{eq:metric-renorm-out} and
\eqref{eq:scalar-renorm-out} in $u$ from $0$ to $u\le v$, using
the modulus-one integrating factor for $D_uS_v$, gives
\begin{align*}
 \mathscr E_v(M_v)
 &\le \|M_v(0,\cdot)\|_{L^1(0,B)}
       +\|\pr_uM_v\|_{L^1(\mathcal T_B)}\le C\delta^2,\\
 \mathscr E_v(S_v)
 &\le \|S_v(0,\cdot)\|_{L^1(0,B)}
       +\|D_uS_v\|_{L^1(\mathcal T_B)}\le C\delta.
\end{align*}
The axis identities \eqref{eq:stability-reflection-metric}--\eqref{eq:stability-reflection-scalar}
then supply the initial values for integration in $v$:
\begin{equation*}
 \int_0^B|M_u(u,u)|\dd u\le\mathscr E_v(M_v),
 \qquad
 \int_0^B|S_u(u,u)|\dd u\le\mathscr E_v(S_v).
\end{equation*}
Integrating \eqref{eq:metric-renorm-in} and
\eqref{eq:scalar-renorm-in} from $v=u$ consequently gives
\begin{align*}
 \mathscr E_u(M_u)&\le\mathscr E_v(M_v)
                  +\|\pr_vM_u\|_{L^1(\mathcal T_B)}\le C\delta^2,\\
 \mathscr E_u(S_u)&\le\mathscr E_v(S_v)
                  +\|\pr_vS_u\|_{L^1(\mathcal T_B)}\le C\delta.
\end{align*}
Together these four bounds prove \eqref{eq:stability-individual-envelopes}.
\end{proof}

\subsection{Strong characteristic derivative stability}\label{subsec:local-derivative-stability}

We now estimate differences of the characteristic derivatives.
We use the renormalized equations
\eqref{eq:metric-renorm-out}--\eqref{eq:scalar-renorm-in},
the curvature estimate \eqref{eq:stability-curvature-area}, and the
individual bounds \eqref{eq:stability-individual-area} and
\eqref{eq:stability-individual-envelopes}, the latter supplied by
\Cref{lem:stability-individual-envelopes}.
The use of strong stability in fixed double-null coordinates also
appears in Cicortas--Kehle--Shlapentokh-Rothman--Van de Moortel
\cite{CKSV}.

In addition to the uniform difference estimate of
\Cref{lem:stability-zero}, we will control the following norms
in the same double-null coordinates:
\begin{align*}
 \mathfrak D={}&\sup_u\int_u^B|\pr_v\Delta\alpha|\dd v
       +\sup_v\int_0^v|\Delta(D_u\beta)|\dd u\\
   &+\sup_u\int_u^B|\pr_v\Delta\log\lambda|\dd v
       +\sup_v\int_0^v|\pr_u\Delta\log(-\nu)|\dd u,\\
 Y={}&\sup_u\int_u^B|\Delta(\pr_v\phi)|\dd v
       +\sup_v\int_0^v|\Delta(D_u\phi)|\dd u.
\end{align*}
In a covariant difference, each derivative uses its own potential:
\begin{equation*}
 \Delta(D_u f)
 =(\pr_u+\ii\mathfrak e A_{u,1})f_1
  -(\pr_u+\ii\mathfrak e A_{u,2})f_2.
\end{equation*}
The following proposition controls these derivative differences and
the $W^{1,1}$ differences of the axis functions
$s\mapsto\lambda_j(s,s)$ and $s\mapsto P_{v,j}(s,s)$.

\begin{proposition}[Strong stability of the classical approximations]\label{prop:stability-derivative}
Under the hypotheses of \Cref{lem:stability-zero}, for sufficiently small
$\delta$,
\begin{equation}\label{eq:stability-principal}
 \mathfrak D+Y\le C(d_0+d_1).
\end{equation}
Here $d_0,d_1$ are defined in \eqref{eq:stability-initial-differences}.
Moreover, the differences of the center traces of $\lambda$ and $P_v$
satisfy
\begin{equation}\label{eq:stability-center-W11}
 \|\Delta(\lambda|_\Gamma)\|_{W^{1,1}([0,B])}
       +\|\Delta(P_v|_\Gamma)\|_{W^{1,1}([0,B])}
       \le C(d_0+d_1).
\end{equation}
The constant depends only on the fixed vertex and coupling bounds,
not on the initial $C^1$ norms.
\end{proposition}

\begin{proof}
\smallskip\noindent\emph{Step 1. A difference Hardy estimate.}
From the definitions of $z,w$ and \eqref{eq:stability-scalar-gradient},
\begin{equation*}
 \pr_v(rz)=r\pr_v\alpha,\qquad D_u(rw)=rD_u\beta.
\end{equation*}
The outgoing identity gives
\begin{equation*}
 z(u,v)=\f1{r(u,v)}\int_u^v r(u,v')\pr_v\alpha(u,v')\dd v'.
\end{equation*}
Subtracting the two averages and using \Cref{lem:stability-zero}, we have
\begin{align*}
 |\Delta(\pr_v\phi)(u,v)|
 &\le \f C{(v-u)^2}\int_u^v(v'-u)
       (|\pr_v\Delta\alpha|+d_0|\pr_v\alpha_2|)(u,v')\dd v'.
\end{align*}
Integrating in $v$ and interchanging the order of integration proves
\begin{equation*}
 \sup_u\int_u^B|\Delta(\pr_v\phi)|\dd v
       \le C\mathfrak D+Cd_0.
\end{equation*}
For fixed $v$, integrating $D_u(rw)=rD_u\beta$ from the axis
$u=v$ gives
\begin{align*}
 w(u,v)&=-\f1{r(u,v)}\int_u^v E(u,u';v)r(u',v)D_u\beta(u',v)\dd u',\\
 E(u,u';v)&=\exp\left(\ii\mathfrak e\int_u^{u'} A_u(u'',v)\dd u''\right).
\end{align*}
The factors $E_j$ have modulus one, and
$|\Delta E|\le C B^2 d_0$ by \eqref{eq:stability-zero}. Hence the
subtracted identity gives
\begin{align*}
 |\Delta(D_u\phi)(u,v)|
 &\le\f C{(v-u)^2}\int_u^v(v-u')
       (|\Delta(D_u\beta)|+d_0|D_u\beta_2|)(u',v)\dd u'.
\end{align*}
Integration in $u$ yields the corresponding incoming estimate. We obtain
\begin{equation}\label{eq:stability-difference-Hardy}
 Y\le C(\mathfrak D+d_0).
\end{equation}
We also record the direct consequence of
\eqref{eq:stability-scalar-gradient}, \eqref{eq:stability-zero}, and
\eqref{eq:stability-single-Hardy}:
\begin{equation}\label{eq:stability-weighted-ratio-difference}
 \sup_u\int_u^B\f{|\Delta z|}{(v-u)}\dd v
       +\sup_v\int_0^v\f{|\Delta w|}{(v-u)}\dd u
       \le C(Y+\delta d_0).
\end{equation}

\smallskip\noindent\emph{Step 2. Recovery of derivative differences from $M_v,M_u,S_v,S_u$.}
Write
\begin{align*}
 H_S&=\mathscr E_v(\Delta S_v)+\mathscr E_u(\Delta S_u),\qquad
 H_M=\mathscr E_v(\Delta M_v)+\mathscr E_u(\Delta M_u),\\
 \mathsf A&=\|\Delta\mathcal J_v\|_1+\|\Delta\mathcal J_u\|_1,\qquad
 \mathsf B=\|\Delta\mathcal B_v\|_1+\|\Delta\mathcal B_u\|_1.
\end{align*}
Here $\|\cdot\|_1=\|\cdot\|_{L^1(\mathcal T_B)}$, as in
\eqref{eq:stability-individual-area}.
The definitions \eqref{eq:local-metric-brackets} give
\begin{align*}
 \pr_v\log\lambda&=M_v+\lambda K
          -4\pi\operatorname{Re}[\pr_v\phi\,\overline{z-w}],\\
 \pr_u\log(-\nu)&=M_u+\nu K
          -4\pi\operatorname{Re}[D_u\phi\,\overline{w-z}].
\end{align*}
Subtract the two versions of each equation and apply
\eqref{eq:stability-zero}--\eqref{eq:stability-K}. The resulting metric estimate is
\begin{equation}\label{eq:stability-metric-derivative-difference}
 \sup_u\int_u^B|\pr_v\Delta\log\lambda|\dd v
 +\sup_v\int_0^v|\pr_u\Delta\log(-\nu)|\dd u
 \le H_M+C\delta Y+Cd_0.
\end{equation}
Similarly, the definitions \eqref{eq:local-scalar-brackets} yield
\begin{equation}\label{eq:stability-scalar-bracket-recovery}
 \pr_v\alpha=\f{S_v}{\lambda}-z\pr_v\log\lambda,
 \qquad
 D_u\beta=\f{S_u}{\nu}-w\pr_u\log(-\nu).
\end{equation}
The difference of the first terms is bounded in the respective
characteristic norms by $CH_S+Cd_0$, using
\eqref{eq:stability-individual-envelopes}. For the products
$z\pr_v\log\lambda$ and $w\pr_u\log(-\nu)$, use
\eqref{eq:stability-metric-derivative-difference} and the variation bounds
\eqref{eq:smooth-metric-variations}, together with
$|z_j|+|w_j|\le C\delta$ and
$|\Delta z|+|\Delta w|\le Cd_0$ from
\eqref{eq:small-local-fields} and \eqref{eq:stability-zero}. Thus
\begin{equation}\label{eq:stability-scalar-derivative-difference}
 \sup_u\int_u^B|\pr_v\Delta\alpha|\dd v
 +\sup_v\int_0^v|\Delta(D_u\beta)|\dd u
 \le CH_S+C\delta H_M+C\delta^2Y+Cd_0.
\end{equation}
Adding \eqref{eq:stability-metric-derivative-difference} and
\eqref{eq:stability-scalar-derivative-difference}, then using
\eqref{eq:stability-difference-Hardy} to absorb $C\delta Y$
for sufficiently small $\delta$, we obtain
\begin{equation}\label{eq:stability-D-H}
 \mathfrak D+Y\le C(H_S+H_M+d_0).
\end{equation}

\smallskip\noindent\emph{Step 3. Estimates for $\Delta\mathcal J_v$ and $\Delta\mathcal J_u$.}
We use the exact identities
\begin{align}
 \mathcal J_v&=\f{D_u\phi}{\lambda}\overline{S_v}
          +\overline z\,\mathcal B_v
          -\pr_v\phi\,\overline{G_\alpha},\notag\\
 \mathcal J_u&=-\f{\pr_v\phi}{\nu}\overline{S_u}
          +\overline w\,\mathcal B_u
          +D_u\phi\,\overline{G_\beta}.
 \label{eq:stability-scalar-Jacobians}
\end{align}
These follow immediately by substituting
\eqref{eq:stability-scalar-bracket-recovery} and the transport equations
\eqref{eq:alpha-transport}, \eqref{eq:incoming-normalized}
into \eqref{eq:stability-J-definitions}.\footnote{
For example, the terms proportional to $\overline z$ in the first
identity combine as
\begin{equation*}
 \overline z\left(\nu K\pr_v\phi
                  -\pr_v\log\lambda\,D_u\phi\right)
    =\overline z\,\mathcal B_v .
\end{equation*}}
To estimate the difference of the first term of either identity, use
\eqref{eq:stability-envelope-product} and the individual envelope bounds
\eqref{eq:stability-individual-envelopes}. In particular,
\begin{align*}
 \iint |D_{u,1}\phi_1|\,|\Delta S_v|\dd u\dd v
       &\le C\delta\mathscr E_v(\Delta S_v),\\
 \iint |\Delta(D_u\phi)|\,|S_{v,2}|\dd u\dd v
       &\le C\delta Y.
\end{align*}
\Cref{lem:stability-zero} gives
\begin{equation*}
 \|\Delta(\lambda^{-1})\|_\infty+
 \|\Delta(\nu^{-1})\|_\infty\le Cd_0.
\end{equation*}
Using \eqref{eq:stability-envelope-product} and
\eqref{eq:stability-individual-envelopes}, the terms arising from
these coefficient differences satisfy
\begin{align*}
 &\bigl\|\Delta(\lambda^{-1})D_{u,2}\phi_2\,
                   \overline{S_{v,2}}\bigr\|_{L^1(\mathcal T_B)}\\
 &\quad+\bigl\|\Delta(\nu^{-1})\pr_v\phi_2\,
                   \overline{S_{u,2}}\bigr\|_{L^1(\mathcal T_B)}
 \le C\delta^2d_0\le Cd_0.
\end{align*}
For $\overline z\,\mathcal B_v$ and $\overline w\,\mathcal B_u$,
use $\|z_j\|_\infty+\|w_j\|_\infty\le C\delta$ from
\eqref{eq:small-local-fields},
$\|\Delta z\|_\infty+\|\Delta w\|_\infty\le Cd_0$ from
\eqref{eq:stability-zero}, and \eqref{eq:stability-individual-area}.
The product differences satisfy
\begin{equation*}
 \|\Delta(\overline z\,\mathcal B_v)\|_1
 +\|\Delta(\overline w\,\mathcal B_u)\|_1
 \le C\delta\mathsf B+C\delta^3d_0
 \le C\delta\mathsf B+Cd_0.
\end{equation*}
For $\pr_v\phi\,\overline{G_\alpha}$ and
$D_u\phi\,\overline{G_\beta}$, use
$G_{\alpha,j},G_{\beta,j}=O(\delta (v-u))$ and
$\Delta G_\alpha,\Delta G_\beta=O(d_0(v-u))$, together with
\eqref{eq:stability-single-Hardy} and the definition of $Y$. This yields
\begin{equation}\label{eq:stability-A}
 \mathsf A\le C\delta(H_S+Y+\mathsf B)+Cd_0.
\end{equation}

\smallskip\noindent\emph{Step 4. Estimates for $\Delta\mathcal B_v$ and $\Delta\mathcal B_u$.}
Substitute \eqref{eq:local-metric-brackets} into
\eqref{eq:stability-B-definitions}. In terms of the curvature combination
\eqref{eq:stability-curvature}, the result is
\begin{align}
 \mathcal B_v&=-D_u\phi\,M_v+\f{\lambda\nu}{r^2}
       [(z-w)\operatorname{Re}\mathcal L
                   -\ii z\operatorname{Im}\mathcal L],\notag\\
 \mathcal B_u&=\pr_v\phi\,M_u+\f{\lambda\nu}{r^2}
       [(z-w)\operatorname{Re}\mathcal L
                   -\ii w\operatorname{Im}\mathcal L].
 \label{eq:stability-metric-Jacobians}
\end{align}
For clarity, the two scalar expressions obtained before introducing
$\mathcal L$ are
\begin{align*}
 rK(z-w)+4\pi w\operatorname{Re}[z\overline{z-w}],\\
 rK(z-w)-4\pi z\operatorname{Re}[w\overline{w-z}],
\end{align*}
respectively. Replacing $rK$ by $\mathcal L-4\pi z\overline w$ gives
\eqref{eq:stability-metric-Jacobians} by elementary complex algebra.

For the product $D_u\phi\,M_v$, \eqref{eq:stability-envelope-product} gives
\begin{equation*}
 \|\Delta(D_u\phi\,M_v)\|_{L^1(\mathcal T_B)}
 \le C\delta\mathscr E_v(\Delta M_v)+C\delta^2Y.
\end{equation*}
To estimate the second terms in \eqref{eq:stability-metric-Jacobians},
first note that \eqref{eq:small-local-fields},
\eqref{eq:local-geometry-improved}, and \eqref{eq:stability-zero} give,
for $u<v$ and $j=1,2$,
\begin{gather*}
 |z_j|+|w_j|\le C\delta,\qquad |\Delta z|+|\Delta w|\le Cd_0,\\
 \left|\f{\lambda_j\nu_j}{r_j^2}\right|\le\f C{(v-u)^2},
 \qquad
 \left|\Delta\left(\f{\lambda\nu}{r^2}\right)\right|
      \le\f{Cd_0}{(v-u)^2}.
\end{gather*}
Expanding the product differences and applying
\eqref{eq:stability-curvature-area}, we obtain
\begin{align*}
 &\left\|\Delta\!\left(\f{\lambda\nu}{r^2}
       [(z-w)\operatorname{Re}\mathcal L-\ii z\operatorname{Im}\mathcal L]
       \right)\right\|_1\\
 &\quad+\left\|\Delta\!\left(\f{\lambda\nu}{r^2}
       [(z-w)\operatorname{Re}\mathcal L-\ii w\operatorname{Im}\mathcal L]
       \right)\right\|_1\\
 &\le C\delta\iint_{\mathcal T_B}\f{|\Delta\mathcal L|}{(v-u)^2}\dd u\dd v
          +Cd_0\iint_{\mathcal T_B}\f{|\mathcal L_2|}{(v-u)^2}\dd u\dd v\\
 &\le C\delta\mathsf A+Cd_0.
\end{align*}
We conclude that\footnote{The estimate uses
$\mathcal L=rK+4\pi z\overline w$ as a whole; it does not require separate
$L^1$ bounds for $rK/(v-u)^2$ and $z\overline w/(v-u)^2$.}
\begin{equation}\label{eq:stability-B}
 \mathsf B\le C\delta(H_M+Y+\mathsf A)+Cd_0.
\end{equation}

\smallskip\noindent\emph{Step 5. Estimates for $\Delta M_v$ and $\Delta M_u$.}
The values of $M_v$ on $u=0$ are given by
\eqref{eq:initial-outgoing-brackets}. Since
$\lambda_1(0,v)=\lambda_2(0,v)=1/2$, applying
\eqref{eq:local-Hardy-L1} to $\Delta\alpha(0,\cdot)$ gives
\begin{equation*}
 \int_0^B|\Delta(\pr_v\phi)(0,v)|\dd v\le C d_1.
\end{equation*}
Together with \eqref{eq:stability-K}, $|z-w|\le C\delta$, and
$|\Delta(z-w)|\le Cd_0$, this proves
\begin{equation*}
 \int_0^B|\Delta M_v(0,v)|\dd v\le C\delta(d_0+d_1).
\end{equation*}
First subtract the two solutions' equations
\eqref{eq:metric-renorm-out}--\eqref{eq:metric-renorm-in}.
By the definition of $\mathsf A$ and the estimates in
\Cref{subsec:local-bracket-charge},
\begin{align*}
 \|\pr_u\Delta M_v\|_1+\|\pr_v\Delta M_u\|_1
 &\le 4\pi\mathsf A
   +\left\|\Delta\!\left(\f{2Q\lambda\pr_uQ}{r^3(1-\mu)}\right)\right\|_1\\
 &\quad+\left\|\Delta\!\left(\f{2Q\nu\pr_vQ}{r^3(1-\mu)}\right)\right\|_1\\
 &\le 4\pi\mathsf A+C\delta d_0B^2.
\end{align*}
Integrating the equation for $\Delta M_v$ in $u$ from $0$ to $u\le v$
therefore gives
\begin{equation*}
 \mathscr E_v(\Delta M_v)
 \le \|\Delta M_v(0,\cdot)\|_{L^1(0,B)}+\|\pr_u\Delta M_v\|_1
 \le C\delta(d_0+d_1)+4\pi\mathsf A+C\delta d_0B^2.
\end{equation*}
Next, \eqref{eq:stability-reflection-metric} gives
$\Delta M_u(u,u)=\Delta M_v(u,u)$.
Integrating the equation for $\Delta M_u$ in $v$ from $u$ to $v\le B$
yields
\begin{align*}
 \mathscr E_u(\Delta M_u)
 &\le\int_0^B|\Delta M_v(u,u)|\dd u+\|\pr_v\Delta M_u\|_1\\
 &\le\mathscr E_v(\Delta M_v)+4\pi\mathsf A+C\delta d_0B^2.
\end{align*}
Adding these bounds and using $B,\delta\le1$, we obtain
\begin{equation}\label{eq:stability-HM}
 H_M\le C(d_0+d_1+\mathsf A).
\end{equation}

\smallskip\noindent\emph{Step 6. Estimates for $\Delta S_v$ and $\Delta S_u$.}
Equations \eqref{eq:initial-outgoing-brackets} and
\eqref{eq:stability-reflection-scalar} give the initial values on
$u=0$ and $v=u$, respectively:
\begin{equation*}
 \Delta S_v(0,v)=\tfrac12\pr_v\Delta\alpha(0,v),
 \qquad
 \Delta S_u(u,u)=-\Delta S_v(u,u).
\end{equation*}
Using \eqref{eq:stability-B-definitions}, subtract
\eqref{eq:scalar-renorm-out}--\eqref{eq:scalar-renorm-in} for the two
solutions. With $D_{u,1}=\pr_u+\ii\mathfrak e A_{u,1}$, this gives
\begin{align*}
 D_{u,1}\Delta S_v
 &=\Delta(\lambda\mathcal B_v)-\ii\mathfrak e\Delta(\pr_v\mathcal C)
   -\ii\Delta\bigl(\mathfrak e(\pr_v A_u)P_v\bigr)
   -\ii\mathfrak e\Delta A_u\,S_{v,2},\\
 \pr_v\Delta S_u
 &=-\Delta(\nu\mathcal B_u)+\ii\mathfrak e\Delta(D_u\mathcal C)
   +\ii\Delta\bigl(\mathfrak e(\pr_v A_u)P_u\bigr).
\end{align*}
We estimate each term on the right. The bounds
\eqref{eq:stability-zero} and \eqref{eq:stability-individual-area} give
\begin{equation*}
 \|\Delta(\lambda\mathcal B_v)\|_1+
 \|\Delta(\nu\mathcal B_u)\|_1\le C\mathsf B+Cd_0.
\end{equation*}

To estimate $\Delta(\pr_v\mathcal C)$ and $\Delta(D_u\mathcal C)$,
first use \eqref{eq:stability-C-errors} and the variation bounds
\eqref{eq:smooth-metric-variations} for the second solution:
\begin{align*}
 &\|\Delta\mathcal C\,\pr_v\log\lambda_2\|_1
  +\|\Delta\mathcal C\,\pr_u\log(-\nu_2)\|_1\\
 &\quad\le Cd_0\iint_{\mathcal T_B}(v-u)
       \bigl(|\pr_v\log\lambda_2|
             +|\pr_u\log(-\nu_2)|\bigr)\dd u\dd v
 \le C\delta^2B^2d_0.
\end{align*}
Subtracting the two versions of \eqref{eq:stability-C-expansion}
and using \eqref{eq:stability-C-errors} for $\mathcal C_1$ and
$\Delta R_v,\Delta R_u$ therefore gives
\begin{align*}
 &\iint_{\mathcal T_B}(|\Delta(\pr_v\mathcal C)|+|\Delta(D_u\mathcal C)|)
               \dd u\dd v\\
 &\quad\le Cd_0+C\delta\iint_{\mathcal T_B} (v-u)
           (|\pr_v\Delta\log\lambda|
              +|\pr_u\Delta\log(-\nu)|)\dd u\dd v\\
 &\quad\le Cd_0+C\delta B^2\mathfrak D .
\end{align*}
Integrating
\eqref{eq:stability-connection-products} over $\mathcal T_B$ gives
\begin{equation*}
 \|\Delta(\mathfrak e(\pr_v A_u)P_v)\|_1+
 \|\Delta(\mathfrak e(\pr_v A_u)P_u)\|_1\le Cd_0.
\end{equation*}

Finally, \eqref{eq:stability-zero} and
\eqref{eq:stability-individual-envelopes} imply
\begin{equation*}
 \|\mathfrak e\Delta A_u\,S_{v,2}\|_1
 \le CB^2d_0\mathscr E_v(S_{v,2})\le Cd_0.
\end{equation*}
The two difference equations therefore satisfy
\begin{equation*}
 \|D_{u,1}\Delta S_v\|_1+\|\pr_v\Delta S_u\|_1
 \le C(\mathsf B+d_0)+C\delta B^2\mathfrak D.
\end{equation*}

For fixed $v$, integrate the equation for $\Delta S_v$ in $u$ from
$0$ to $u\le v$. Since its integrating factor has modulus one,
\begin{equation*}
 \mathscr E_v(\Delta S_v)
 \le \int_0^B|\Delta S_v(0,v)|\dd v+\|D_{u,1}\Delta S_v\|_1
 =\tfrac12d_1+\|D_{u,1}\Delta S_v\|_1.
\end{equation*}
For fixed $u$, integrate the equation for $\Delta S_u$ in $v$ from
$u$ to $v\le B$. The axis identity
$\Delta S_u(u,u)=-\Delta S_v(u,u)$ gives
\begin{align*}
 \mathscr E_u(\Delta S_u)
 &\le\int_0^B|\Delta S_v(u,u)|\dd u+\|\pr_v\Delta S_u\|_1\\
 &\le\mathscr E_v(\Delta S_v)+\|\pr_v\Delta S_u\|_1.
\end{align*}
Adding these bounds yields
\begin{equation}\label{eq:stability-HS}
 H_S\le C(d_0+d_1+\mathsf B)+C\delta B^2\mathfrak D .
\end{equation}

\smallskip\noindent\emph{Step 7. Closing the estimates and controlling the axis derivatives.}
Set $H=H_S+H_M$. Equations \eqref{eq:stability-A},
\eqref{eq:stability-B}, \eqref{eq:stability-HM},
\eqref{eq:stability-HS}, and \eqref{eq:stability-D-H} give
\begin{align*}
 \mathsf A&\le C\delta(H+Y+\mathsf B)+C(d_0+d_1),\\
 \mathsf B&\le C\delta(H+Y+\mathsf A)+C(d_0+d_1),\\
 H&\le C(d_0+d_1+\mathsf A+\mathsf B)+C\delta B^2\mathfrak D,\\
 \mathfrak D+Y&\le C(H+d_0+d_1).
\end{align*}
Adding the first two and using the fourth gives, after absorption,
\begin{equation*}
 \mathsf A+\mathsf B\le C\delta H+C(d_0+d_1).
\end{equation*}
Substituting this into the third inequality and using the fourth once
more yields
\begin{equation*}
 H\le C(d_0+d_1)+C\delta H+C\delta B^2(H+d_0+d_1).
\end{equation*}
Choosing $\delta$ sufficiently small gives the stronger estimate
\begin{equation}\label{eq:stability-all}
 \mathfrak D+Y+H_S+H_M+\mathsf A+\mathsf B\le C(d_0+d_1).
\end{equation}
This proves \eqref{eq:stability-principal}.

It remains to estimate the derivatives along the axis. By
\eqref{eq:stability-reflection-metric},
\begin{equation*}
 \f{\dd}{\dd u}\Delta\lambda(u,u)
 =\lambda_1(u,u)\Delta M_v(u,u)
   +\Delta\lambda(u,u)M_{v,2}(u,u).
\end{equation*}
Using \eqref{eq:local-geometry-improved}, \eqref{eq:stability-zero},
the axis variation bound \eqref{eq:smooth-metric-variations}, and
\eqref{eq:stability-all}, we obtain
\begin{align*}
 \int_0^B\left|\f{\dd}{\dd u}\Delta\lambda(u,u)\right|\dd u
 &\le C\mathscr E_v(\Delta M_v)
       +Cd_0\TV_{u\in[0,B]}[\log\lambda_2(u,u)]\\
 &\le CH_M+C\delta^2d_0\le C(d_0+d_1).
\end{align*}

Next, subtract the two identities
$\f{\dd}{\dd u}P_{v,j}(u,u)
=S_{v,j}(u,u)+\phi_j(u,u)\f{\dd}{\dd u}\lambda_j(u,u)$
from \eqref{eq:stability-reflection-scalar}:
\begin{align*}
 \f{\dd}{\dd u}\Delta P_v(u,u)
 &=\Delta S_v(u,u)
   +\phi_1(u,u)\f{\dd}{\dd u}\Delta\lambda(u,u)\\
 &\quad+\Delta\phi(u,u)\f{\dd}{\dd u}\lambda_2(u,u).
\end{align*}
By \eqref{eq:small-local-fields}, \eqref{eq:stability-zero}, and
\eqref{eq:smooth-metric-variations}, the preceding estimate gives
\begin{align*}
 \int_0^B\left|\f{\dd}{\dd u}\Delta P_v(u,u)\right|\dd u
 &\le H_S+C\int_0^B\left|\f{\dd}{\dd u}\Delta\lambda(u,u)\right|\dd u
       +Cd_0\TV_{u\in[0,B]}[\lambda_2(u,u)]\\
 &\le C(d_0+d_1).
\end{align*}
Finally, \eqref{eq:stability-zero} and \eqref{eq:stability-P-bounds} give
\begin{equation*}
 \int_0^B\bigl(|\Delta\lambda(u,u)|+|\Delta P_v(u,u)|\bigr)\dd u
 \le CBd_0.
\end{equation*}
Together, these three bounds prove \eqref{eq:stability-center-W11}.
\end{proof}

\subsection{Construction of the AC development}
\label{subsec:local-existence-completion}

We now apply the two stability estimates to the approximations supplied
by \Cref{prop:local-smooth-uniform}. We first obtain absolute continuity of the limiting fields on each
closed null segment and on the axis, then pass the integral equations
and the prescribed data to the limit.

\begin{proof}[Existence in \Cref{prop:local-AC}]
Let $\alpha_n(0,\cdot)\to\alpha(0,\cdot)$ in $W^{1,1}([0,B])$ be the
smooth normalized data of \Cref{prop:local-smooth-uniform}. The Sobolev
embedding in one dimension gives uniform convergence of the data.
For each pair of indices $n,m$, apply \Cref{lem:stability-zero}
and \Cref{prop:stability-derivative} with
$f_1=f_n$ and $f_2=f_m$. Thus $\Delta f=f_n-f_m$, and the initial
differences for this pair satisfy
\begin{equation*}
 d_0=\|\alpha_n(0,\cdot)-\alpha_m(0,\cdot)\|_\infty\longrightarrow0,
 \qquad
 d_1=\int_0^B|\pr_v\alpha_n(0,v)-\pr_v\alpha_m(0,v)|\dd v
       \longrightarrow0
\end{equation*}
as $n,m\to\infty$.

\smallskip\noindent\emph{1. The functions $\pr_v r,\pr_u r,\alpha,\beta$ and their axis values.}
By \Cref{lem:stability-zero}, the sequences
\begin{equation*}
 r_n,\quad\lambda_n,\quad\nu_n,\quad\alpha_n,\quad\beta_n,\quad
 \phi_n,\quad\mu_n,\quad Q_n,\quad A_{u,n}
\end{equation*}
are uniformly Cauchy on the closed triangle. Denote their limits by the
same symbols without the index $n$, and set $P_v=\lambda\alpha$,
$P_u=\nu\beta$. Here $\mu_n=2m_n/r_n$ is assigned its continuous value
$0$ on the axis. In addition,
$\Delta Q/(v-u)^2$ and $\Delta A_u/(v-u)$ tend uniformly to zero at positive
radius. The limit is continuous on $\mathcal T_B$ and satisfies
the geometric bounds \eqref{eq:local-mass-small}--\eqref{eq:local-charge-geometry}
and the center relations of \Cref{def:AC}.

The principal estimate \eqref{eq:stability-principal}, the uniform
field comparison, and the individual characteristic variation estimates
show that
\begin{align*}
 \sup_u\int_u^B
       (|\pr_v\Delta\lambda|+|\pr_v\Delta\alpha|)\dd v
     &\longrightarrow0,\\
 \sup_v\int_0^v
       (|\pr_u\Delta\nu|+|\pr_u\Delta\beta|)\dd u
     &\longrightarrow0.
\end{align*}
For $\lambda$ and $\nu$, these conclusions follow by writing
$\pr_v\lambda=\lambda\pr_v\log\lambda$ and
$\pr_u\nu=\nu\pr_u\log(-\nu)$. For $\beta$, use
\begin{equation*}
 \pr_u\Delta\beta=\Delta(D_u\beta)-\ii\mathfrak e\Delta(A_u\beta).
\end{equation*}
The last product converges uniformly. For the other characteristic
directions, \eqref{eq:mixed}, \eqref{eq:alpha-transport} and
\eqref{eq:incoming-normalized}, together with
\eqref{eq:stability-zero}--\eqref{eq:stability-K}, give
\begin{align*}
 \sup_v\int_0^v
       (|\pr_u\Delta\lambda|+|\pr_u\Delta\alpha|)\dd u
    &\le C(\delta+B^2)d_0,\\
 \sup_u\int_u^B
       (|\pr_v\Delta\nu|+|\pr_v\Delta\beta|)\dd v
    &\le C(\delta+B^2)d_0 .
\end{align*}
Consequently, for each $f=\lambda,\nu,\alpha,\beta$, the smooth
restrictions converge uniformly and their derivatives converge in
$L^1$ on every segment
\begin{equation*}
 \{u\}\times[u,B]\quad(0\le u<B),\qquad
 [0,v]\times\{v\}\quad(0<v\le B).
\end{equation*}
Passing to the limit in the fundamental theorem of calculus shows that
these restrictions of $f$ are absolutely continuous, with derivative
equal to the corresponding $L^1$ limit. The estimates are uniform in
the fixed label, so their characteristic variation bounds also pass to
the limit. Uniform convergence of $\pr_v r_n=\lambda_n$ and
$\pr_u r_n=\nu_n$ gives $r\in C^1$, with
$\pr_v r=\lambda$ and $\pr_u r=\nu$.

By \eqref{eq:stability-center-W11}, the functions
$s\mapsto\lambda_n(s,s)$ and $s\mapsto P_{v,n}(s,s)$ are Cauchy in
$W^{1,1}([0,B])$. Their limits are the axis values of $\lambda$ and
$P_v=\lambda\alpha$, respectively. Hence
\begin{equation*}
 \lambda|_\Gamma,\quad P_v|_\Gamma\in W^{1,1}([0,B]).
\end{equation*}
Since $\lambda$ is bounded away from zero,
$\phi|_\Gamma=P_v|_\Gamma/\lambda|_\Gamma$ is also absolutely continuous.
The relations $\nu|_\Gamma=-\lambda|_\Gamma$ and
$P_u|_\Gamma=-P_v|_\Gamma$ give absolute continuity of the other two
axis functions.

\smallskip\noindent\emph{2. The scalar field, mass ratio and charge.}
By the bound for $Y$ in \eqref{eq:stability-principal},
\begin{equation*}
 \sup_u\int_u^B|\pr_v\phi_n-\pr_v\phi_m|\dd v
 +\sup_v\int_0^v|\pr_u\phi_n-\pr_u\phi_m|\dd u
 \longrightarrow0.
\end{equation*}
For the second term, use
$\pr_u\phi_j=D_{u,j}\phi_j-\ii\mathfrak e A_{u,j}\phi_j$
and uniform convergence of $A_{u,j}\phi_j$.
The same argument as in Step~1 proves absolute continuity of
$\phi(u,\cdot)$ on $[u,B]$ and of $\phi(\cdot,v)$ on $[0,v]$.

For the mass ratio, use \eqref{eq:stability-mu-derivatives}, in the form
\begin{equation*}
 \pr_v\mu=4\pi(1-\mu)\f{\lambda}{r}|z|^2
                         -(1-\mu)\lambda K,\qquad
 \pr_u\mu=4\pi(1-\mu)\f{\nu}{r}|w|^2
                         -(1-\mu)\nu K.
\end{equation*}
The differences of the terms containing $K$ are bounded in the
appropriate characteristic norms by \eqref{eq:stability-K}. For the
first term, for instance, we have
\begin{equation*}
 \left|\Delta\left((1-\mu)\f{\lambda}{r}|z|^2\right)\right|
 \le C\delta\f{|\Delta z|}{(v-u)}+Cd_0\f{|z_2|^2}{(v-u)}.
\end{equation*}
The two terms have vanishing integrals by
\eqref{eq:stability-weighted-ratio-difference} and
\eqref{eq:stability-single-Hardy}. For the term
$(1-\mu)\nu|w|^2/r$ in the equation for $\pr_u\mu$, apply the
same argument with $(\nu,w)$ in place of $(\lambda,z)$, integrating
in $u$ over $[0,v]$ at fixed $v$. Hence $\mu_n$ converges in characteristic $W^{1,1}$,
including the center. The product $m=r\mu/2$ has the same regularity.

The Maxwell equations give strong characteristic convergence of the
derivatives of $Q_n$. Moreover, by \eqref{eq:Q-u}--\eqref{eq:Q-v},
\begin{align*}
 \pr_v(Q/r)&=4\pi\mathfrak e\lambda
                \operatorname{Im}(\phi\overline z)-\lambda Q/r^2,\\
 \pr_u(Q/r)&=-4\pi\mathfrak e\nu
                \operatorname{Im}(\phi\overline w)-\nu Q/r^2.
\end{align*}
The derivatives $\pr_v(Q_n/r_n)$ and $\pr_u(Q_n/r_n)$
are uniformly bounded. Moreover, \eqref{eq:stability-zero} gives
\begin{equation*}
 \left\|\pr_v\!\left(\f{Q_n}{r_n}\right)
       -\pr_v\!\left(\f{Q_m}{r_m}\right)\right\|_\infty
 +\left\|\pr_u\!\left(\f{Q_n}{r_n}\right)
       -\pr_u\!\left(\f{Q_m}{r_m}\right)\right\|_\infty
 \le Cd_0.
\end{equation*}
Since $Q_n/r_n$ tends
uniformly to its limit, with zero axis value, this gives characteristic
AC and uniform variation of $Q/r$.

\smallskip\noindent\emph{3. The incoming derivative of the potential.}
We give the argument for the potential separately, since its incoming
absolute continuity is not an immediate consequence of the outgoing
constraint. For a smooth solution, let
\begin{equation*}
 G(u,v)=\f{2Q\nu\lambda}{r^2(1-\mu)}(u,v).
\end{equation*}
Equation \eqref{eq:Q-v} and $z=O(r)$ for each smooth solution
give $Q=O(r^3)$, so $G(u,u)=0$. Differentiating
\eqref{eq:AC-potential-formula}, including its lower endpoint, gives
\begin{equation}\label{eq:stability-Au-incoming}
 \pr_u A_u(u,v)=\int_u^v\pr_u G(u,v')\dd v',
\end{equation}
where
\begin{align}\label{eq:stability-G-derivative}
 \pr_uG={}&\f{2\nu\lambda\pr_uQ}{r^2(1-\mu)}
       +\f{2\lambda Q\pr_u\nu}{r^2(1-\mu)}
       +\f{2\nu Q\pr_u\lambda}{r^2(1-\mu)}\notag\\
       &+\f{2\nu\lambda Q\pr_u\mu}{r^2(1-\mu)^2}
       -\f{4\nu^2\lambda Q}{r^3(1-\mu)}.
\end{align}
We estimate the difference of each term in
\eqref{eq:stability-G-derivative}.
The three middle terms are products of uniformly convergent bounded
coefficients, including $Q/r^2$, with geometric derivatives already
shown to converge in characteristic $L^1$. They thus converge strongly
in spacetime $L^1$. The first term is controlled using the incoming
Maxwell equation in the form
\begin{equation*}
 \f{\pr_u Q}{r^2}=-4\pi\mathfrak e\f{\nu}{r}
                     \operatorname{Im}(\phi\overline w).
\end{equation*}
By \eqref{eq:stability-weighted-ratio-difference} and
\eqref{eq:stability-single-Hardy},
\begin{equation*}
 \sup_{0<v\le B}\int_0^v
 \left|\Delta\!\left(\f{\pr_u Q}{r^2}\right)(u,v)\right|\dd u
 \le C(Y+d_0).
\end{equation*}

For the last term, integrate the incoming Maxwell equation from the
axis $u=v$, keeping the same label $v$ in both solutions. This gives
\begin{equation*}
 |\Delta Q(u,v)|\le C\int_u^v(v-u')(|\Delta w|+d_0|w_2|)(u',v)\dd u'.
\end{equation*}
By Tonelli's theorem,
\begin{align*}
 \int_0^v\f{|\Delta Q(u,v)|}{(v-u)^3}\dd u
 &\le C\int_0^v\f{(|\Delta w|+d_0|w_2|)(u',v)}{v-u'}\dd u'\\
 &\le C(Y+d_0).
\end{align*}
For each individual solution, the same integration of \eqref{eq:Q-u}
and Tonelli's theorem, followed by \eqref{eq:stability-single-Hardy}, give
\begin{equation*}
 \sup_{0<v\le B}\int_0^v\f{|Q_j(u,v)|}{(v-u)^3}\dd u
 \le C\sup_{0<v\le B}\int_0^v\f{|w_j(u,v)|}{v-u}\dd u
 \le C\delta,\qquad j=1,2.
\end{equation*}
By \eqref{eq:local-geometry-improved} and \eqref{eq:stability-zero},
the difference of the last term in \eqref{eq:stability-G-derivative}
satisfies
\begin{equation*}
 \left|\Delta\!\left(\f{4\nu^2\lambda Q}{r^3(1-\mu)}\right)\right|
 \le C\f{|\Delta Q|}{(v-u)^3}
       +Cd_0\f{|Q_2|}{(v-u)^3}.
\end{equation*}
Integrating in $u$ and then $v$, using the preceding bounds for
$\Delta Q$ and $Q_2$, yields
\begin{equation*}
 \iint_{\mathcal T_B}
 \left|\Delta\!\left(\f{4\nu^2\lambda Q}{r^3(1-\mu)}\right)\right|
 \dd u\dd v
 \le CB(Y+d_0)+CB\delta d_0
 \le CB(d_0+d_1),
\end{equation*}
where the last inequality uses \eqref{eq:stability-principal}.
Combining this with the estimates for the first four terms in
\eqref{eq:stability-G-derivative}, we obtain
\begin{equation*}
 \iint_{\mathcal T_B}|\Delta(\pr_uG)|\dd u\dd v
       \le C B(d_0+d_1).
\end{equation*}
Using \eqref{eq:stability-Au-incoming}, we therefore obtain
\begin{equation*}
 \sup_v\int_0^v|\pr_u\Delta A_u(u,v)|\dd u
 \le \iint_{\mathcal T_B}|\Delta(\pr_uG)|\dd u\dd v
 \longrightarrow0.
\end{equation*}
The identity $\pr_vA_{u,n}=G_n$ and \eqref{eq:stability-zero}
give uniform convergence of $\pr_vA_{u,n}$. Together with uniform convergence of $A_{u,n}$, these estimates prove
that $A_u(\cdot,v)$ is absolutely continuous on $[0,v]$ for every
$0<v\le B$, and $A_u(u,\cdot)$ is absolutely continuous on $[u,B]$
for every $0\le u<B$.

\smallskip\noindent\emph{4. Verification of the regular characteristic AC class.}
It remains to verify the regularity of $r\pr_v\phi$, $r\pr_u\phi$, and $\Omega$. We use
  \begin{equation*}
    r\pr_v\phi=P_v-\phi\pr_v r,\qquad
    r\pr_u\phi=P_u-\phi\pr_u r-\ii\mathfrak e rA_u\phi,\qquad
    \Omega^2=\f{-4\pr_u r\,\pr_v r}{1-\mu}.
  \end{equation*}
  The preceding steps show that the factors on the right are bounded and absolutely continuous on each segment $\{u\}\times[u,b]$ and $[0,v]\times\{v\}$, with uniform bounds on the integrals of their derivatives. Differentiating the products in the first two identities therefore gives the same properties for $r\pr_v\phi$ and $r\pr_u\phi$. The bounds \eqref{eq:local-mass-small}--\eqref{eq:local-geometry-improved}, inherited by the limit, give positive lower bounds for $1-\mu$, $-\pr_u r$, and $\pr_v r$. Thus the quotient defining $\Omega^2$ is also absolutely continuous on these segments, and $\Omega$ has a positive lower bound. The chain rule for the square root gives
  \begin{equation*}
    \pr_u\Omega=\f{\pr_u(\Omega^2)}{2\Omega},
    \qquad
    \pr_v\Omega=\f{\pr_v(\Omega^2)}{2\Omega}
    \quad\text{almost everywhere on the respective segments}.
  \end{equation*}
  Consequently, $\Omega$ satisfies the same absolute continuity and uniform derivative-integral bounds.

The identities for $r\pr_v\phi$ and $r\pr_u\phi$
agree with the limiting derivatives by the strong convergence in Step~2.
The integral forms of \eqref{eq:mixed}--\eqref{eq:A} pass to the
limit on positive-radius segments by uniform convergence of
$r,\lambda,\nu,\alpha,\beta,\phi,m,Q,A_u$ and the established strong
convergence of their characteristic derivatives. The identities
extend to axis endpoints: the potentially singular terms are $K$ and
$z/r,w/r$ times bounded factors, whose characteristic integrals converge
strongly by \eqref{eq:stability-K}, \eqref{eq:stability-principal} and
\eqref{eq:stability-weighted-ratio-difference}. In particular, \eqref{eq:weighted-wave-out} becomes
\begin{equation*}
 D_u(r\pr_v\phi)=-\lambda D_u\phi-\ii\mathfrak e\mathcal C.
\end{equation*}
All the regular center relations follow by uniform convergence:
\begin{equation*}
 r=m=Q=A_u=0,\qquad \nu=-\lambda,\qquad \Omega=2\lambda,
 \qquad r\pr_u\phi=r\pr_v\phi=Q/r=0.
\end{equation*}
The scalar average \eqref{eq:averages} passes to the limit on every
outgoing cone. The initial values are the prescribed ones by uniform
convergence of the approximating data and the radial constraints.
Restricting to $\mathcal T_b$ proves the existence assertion.
\end{proof}

\begin{remark}
The estimates in \Cref{prop:stability-derivative} also give quantitative
continuous dependence for the solutions constructed by smooth
approximation: apply the estimates to a pair of approximating sequences
and pass to their strong limits. The broad uniqueness assertion in
\Cref{prop:local-AC} involves arbitrary regular AC
competitors, rather than just solutions constructed in this way. It is
proved in \Cref{subsec:AC-uniqueness}.
\end{remark}

\subsection{Uniqueness near and away from the center}
\label{subsec:AC-uniqueness}

Uniqueness must hold for arbitrary regular AC solutions, not only for the small-variation solution constructed above. On a compact common triangle their variations have a finite bound $L$, which need not be small. Continuity at a regular vertex nevertheless makes $\alpha-\phi$ and the radial oscillation of $\phi$ small on a shorter triangle. This smallness allows us to absorb the difference terms carrying the factor $L$. We then extend local uniqueness through the common development.

\begin{proof}[Uniqueness in \Cref{prop:local-AC}]
  \smallskip\noindent
  \emph{1. Common comparison coordinates.}
  We compare the solutions at equal area radius so that \eqref{eq:radial-mass} and \eqref{eq:radial-speed} express the metric differences in terms of the scalar difference. Normalizing the outer radial speed in each solution will give a common outer radius for this comparison. Translate the common regular vertex to $u=0$, and fix bounds
  \begin{equation*}
    \sup_{\text{outgoing cones}}\TV\alpha_j\le L,\qquad
    \sup(|\alpha_j|+|\phi_j|)\le M,\qquad L,M\ge1,\quad j=1,2,
  \end{equation*}
  on a fixed compact common triangle. We retain these bounds $L,M$ when restricting to smaller triangles. Since $\alpha_j,\phi_j$ are continuous and $\alpha_j(s,s)=\phi_j(s,s)$ on the axis, for every $\epsilon>0$ we can shorten the triangle about the common vertex so that
  \begin{equation}\label{eq:uniqueness-small-oscillation}
    |\alpha_j-\phi_j|+|\phi_j(u,r)-\phi_j(u,0)|\le\epsilon
    \qquad (j=1,2),
  \end{equation}
  throughout the smaller triangle. Thus $\epsilon L$ can be made small without assuming that $L$ itself is small. Choose the same outer incoming label $v_B$ in both solutions. For the local comparison, replace the original outgoing label by
  \begin{equation*}
    \widetilde u=\widetilde u_j(u_{\rm orig})
      :=2\bigl[r_j(0,v_B)-r_j(u_{\rm orig},v_B)\bigr],
      \qquad j=1,2.
  \end{equation*}
  These are two coordinate changes, one for each solution. Since the initial data agree, the initial boundary radius is common. In the new charts both domains are
  \begin{equation*}
    0\le\widetilde u<2r_B(0),\qquad
    0\le r\le r_B(\widetilde u)=r_B(0)-\widetilde u/2,
  \end{equation*}
  and $-\pr_{\widetilde u}r_j|_B=1/2$. Pull all fields back to these charts, retaining their subscripts $j$. A temporal gauge change with phase one on the initial cone makes $A_{\widetilde u,j}|_B=0$; it preserves \eqref{eq:uniqueness-small-oscillation}. {\color{black}Up to the factor of $2$ normalizing $-\pr_{\widetilde u}r_j|_B=1/2$, this is the boundary-radius clock and outer gauge of \Cref{subsec:radius-clock} and \Cref{lem:outer-gauge-bounds}.}

  In these Bondi charts, $\pr_{\widetilde u}r_j$ always means the radius derivative with incoming null label fixed, whereas $\left.\pr_{\widetilde u}\right|_r$ holds area radius fixed. Integrating \eqref{eq:radial-speed} and \eqref{eq:A} from the outer side gives
  \begin{align}
    -\pr_{\widetilde u} r_j(\widetilde u,r)
      &=\tfrac12\exp\left[-\int_r^{r_B(\widetilde u)}
                \f{\mu_j-Q_j^2/s^2}{s(1-\mu_j)}\dd s\right],
          \label{eq:uniqueness-speed}\\
    A_{\widetilde u,j}(\widetilde u,r)&=2\int_r^{r_B(\widetilde u)}
            \f{Q_j(-\pr_{\widetilde u} r_j)}{s^2(1-\mu_j)}\dd s.
          \label{eq:uniqueness-potential}
  \end{align}
  Here the integrands are evaluated at $(\widetilde u,s)$, and $r_B$ without an argument denotes $r_B(\widetilde u)$ on the outgoing cone with label $\widetilde u$. From \eqref{eq:radial-Q}, \eqref{eq:radial-mass}, and \eqref{eq:local-Hardy-L1},
  \begin{align*}
    |Q_j|&\le C|\mathfrak e|M\epsilon r^2,\qquad
    \mu_j\le C\epsilon^2,\\
    \int_0^{r_B}\f{|\alpha_j-\phi_j|}{r}\dd r&\le L,\qquad
    \int_0^{r_B}\f{\mu_j}{r}\dd r
         \le C\epsilon L+C\mathfrak e^2M^2\epsilon^2r_B(0)^2 .
  \end{align*}
  The integral in \eqref{eq:uniqueness-speed} is therefore small when $\epsilon L$ and $r_B(0)$ are sufficiently small. The incoming speeds in the comparison coordinates then have uniform positive lower bounds and finite upper bounds.

  \smallskip\noindent
  \emph{2. Scalar, charge and mass differences on one outgoing cone.}
  At fixed $\widetilde u$, compare fields at the same area radius and write $\Delta f=f_1-f_2$. Set
  \begin{equation*}
    P(r)=\int_0^r\Delta\alpha(s)\dd s,\qquad
    N(r)=\int_0^r|\Delta\alpha(s)|\dd s.
  \end{equation*}
  Then $\Delta\phi=P/r$, with $|P(r)|\le N(r)$. The identity
  $\operatorname{Im}(\phi\overline{\alpha-\phi})
      =\operatorname{Im}(\phi\overline\alpha)$
  in the radial charge equation \eqref{eq:radial-Q} gives
  \begin{equation*}
    |\Delta Q(r)|\le C|\mathfrak e|M
           \int_0^r s(|\Delta\alpha|+|\Delta\phi|)\dd s
          \le C|\mathfrak e|MrN(r).
  \end{equation*}
  We claim the mass estimate
  \begin{equation}\label{eq:uniqueness-mass}
    |\Delta m(r)|\le C\epsilon N(r).
  \end{equation}
  To prove it, use $z_j=\alpha_j-\phi_j$, with the same meaning of $z$ as in {\color{black} \Crefrange{subsec:local-zero-order-stability}{subsec:local-existence-completion}}. Subtracting \eqref{eq:radial-mass} for the two solutions gives
  \begin{equation*}
    \pr_r\Delta m+\f{4\pi|z_1|^2}{r}\Delta m
        =2\pi(1-\mu_2)(|z_1|^2-|z_2|^2)
                         +\f{Q_1^2-Q_2^2}{2r^2}.
  \end{equation*}
  The integral solution uses $k(s;r)=\exp[-4\pi\int_s^r|z_1(t)|^2\,\dd t/t]$. Put $w(s;r)=k(s;r)(1-\mu_2(s))$. The preceding integral bounds give $\int_0^r|\pr_s\log k(s;r)|\dd s\le C\epsilon L$. The identity $\pr_s\mu_2=2(\pr_s m_2)/s-\mu_2/s$ and \eqref{eq:radial-mass} similarly bound $\TV_{[0,r]}\mu_2$ by the integrals of $|z_2|^2/s,Q_2^2/s^3,\mu_2/s$. Applying the product rule to $w$, we therefore obtain
  \begin{equation*}
    0\le w\le1,\qquad
    \TV_{[0,r]}w\le C\bigl(\epsilon L+
                              \mathfrak e^2M^2\epsilon^2r_B(0)^2\bigr).
  \end{equation*}
  To write the integral solution, use $\Delta m(0)=0$ and the identities
  \begin{equation*}
    |z_1|^2-|z_2|^2
       =\operatorname{Re}[(z_1+z_2)\overline{\Delta z}],\qquad
    \Delta\phi=P/s,\qquad
    (z_1+z_2)/s=\pr_s(\phi_1+\phi_2).
  \end{equation*}
  Multiplication by the integrating factor and integration from $0$ to $r$ then give
  \begin{equation*}
    \begin{aligned}
    \Delta m(r)
      ={}&2\pi\operatorname{Re}\int_0^r w(z_1+z_2)
                             \overline{\Delta\alpha}\dd s\\
       &-2\pi\operatorname{Re}\int_0^r w\pr_s(\phi_1+\phi_2)
                             \overline P\dd s
        +\int_0^r k(s;r)\f{Q_1(s)^2-Q_2(s)^2}{2s^2}\dd s .
    \end{aligned}
  \end{equation*}
  The first term is bounded by $C\epsilon N(r)$. For the second, let
  \begin{equation*}
    \psi(s)=\phi_1(\widetilde u,s)+\phi_2(\widetilde u,s)-\phi_1(\widetilde u,0)-\phi_2(\widetilde u,0).
  \end{equation*}
  Thus $|\psi|\le2\epsilon$, and integration by parts gives
  \begin{equation*}
    \int_0^r w\psi'\overline P\dd s
       =[w\psi\overline P]_0^r
          -\int_0^r w'\psi\overline P\dd s
          -\int_0^r w\psi\,\overline{\Delta\alpha}\dd s .
  \end{equation*}
  Since $P(0)=0$, $|P|\le N(r)$, and $w$ has the displayed variation bound, each term is $O(\epsilon N(r))$. For the remaining integral, use $0<k\le1$, $|Q_j(s)|\le C|\mathfrak e|M\epsilon s^2$, and the bound for $\Delta Q$ above to obtain
  \begin{equation*}
    \left|\int_0^r k(s;r)\f{Q_1(s)^2-Q_2(s)^2}{2s^2}\dd s\right|
       \le C\mathfrak e^2M^2\epsilon\int_0^r sN(s)\dd s
       \le C\mathfrak e^2M^2\epsilon r_B(0)^2N(r).
  \end{equation*}
  These three estimates prove \eqref{eq:uniqueness-mass}.

  \smallskip\noindent
  \emph{3. Metric and potential differences.}
  To compare the scalar transport equations, we also need bounds for the differences of their speeds and coefficients. These follow from the mass and charge differences obtained in Step 2. Write $n_j=-\pr_{\widetilde u}r_j$ for the positive incoming speed in the comparison coordinates, with the incoming null label held fixed. The subscript $j$ on $K$ denotes evaluation on the $j$-th solution; its definition {\color{black}from \Cref{subsec:local-zero-order-stability}} is unchanged. The mass and charge difference estimates imply
  \begin{equation*}
    |K_1(s)-K_2(s)|\le C\epsilon N(s)/s^2 .
  \end{equation*}
  Integrating in \eqref{eq:uniqueness-speed} and using $r\int_r^{r_B} s^{-2}\dd s\le1$ gives $r|\Delta n|\le C\epsilon N(r_B)$. In \eqref{eq:uniqueness-potential} the three differences from $Q,n,1/(1-\mu)$ are bounded by using $|\Delta Q(s)|\le C|\mathfrak e|MsN(s)$, the bound for $\Delta n$, and $|\Delta\mu(s)|\le C\epsilon N(s)/s$. Fubini's theorem gives
  \begin{equation}\label{eq:uniqueness-A-difference}
    \int_0^{r_B} r|\Delta A_{\widetilde u}|\dd r
         \le C|\mathfrak e|M r_B(0)^2 N(r_B).
  \end{equation}

  \smallskip\noindent
  \emph{4. A weighted $L^1$ inequality.}
  We now substitute the radial difference estimates into the difference of the scalar transport equations. This closes an inequality for $\Delta\alpha$, without introducing a separate energy for the metric or potential. The scalar transport equation \eqref{eq:alpha-transport}, written in the comparison coordinates, is
  \begin{equation}\label{eq:uniqueness-alpha-transport}
    \left(\left.\pr_{\widetilde u}\right|_r-n_j\pr_r\right)\alpha_j
       =n_j K_j z_j
          +\f{\ii\mathfrak e n_jQ_j\phi_j}{r(1-\mu_j)}
          -\ii\mathfrak e A_{\widetilde u,j}\alpha_j,
          \qquad j=1,2.
  \end{equation}
  Define
  \begin{equation*}
    E(\widetilde u)=\int_0^{r_B(\widetilde u)}r|\Delta\alpha(\widetilde u,r)|\dd r.
  \end{equation*}
  Subtract \eqref{eq:uniqueness-alpha-transport} for $j=1,2$ and apply the AC chain rule to $|\Delta\alpha|$. On $\{\Delta\alpha\ne0\}$, taking the real part against $\overline{\Delta\alpha}/|\Delta\alpha|$ eliminates the phase term $-\ii\mathfrak e A_{\widetilde u,1}\Delta\alpha$. On the zero set, the AC chain rule gives
  \begin{equation*}
    \left(\left.\pr_{\widetilde u}\right|_r-n_1\pr_r\right)
       |\Delta\alpha|=0
       \quad\text{almost everywhere on }\{\Delta\alpha=0\}.
  \end{equation*}
  Multiplication by $r$ and integration give no outer boundary contribution, because
  \begin{equation*}
    r_B'(\widetilde u)+n_1(\widetilde u,r_B(\widetilde u))=-\tfrac12+\tfrac12=0.
  \end{equation*}
  The transport term also gives
  \begin{equation*}
    \pr_r(rn_1)
      =\f{n_1(1-Q_1^2/r^2)}{1-\mu_1}\ge c>0.
  \end{equation*}
  The integral obtained by integrating $-rn_1\pr_r|\Delta\alpha|$ by parts therefore satisfies
  \begin{equation*}
    \int_0^{r_B}\pr_r(rn_1)|\Delta\alpha|\dd r
       \ge c\int_0^{r_B}|\Delta\alpha|\dd r
       =cN(r_B).
  \end{equation*}
  In subtracting \eqref{eq:uniqueness-alpha-transport}, the identity
  \begin{equation*}
    n_1\pr_r\alpha_1-n_2\pr_r\alpha_2
       =n_1\pr_r\Delta\alpha+(\Delta n)\pr_r\alpha_2
  \end{equation*}
  leaves $(\Delta n)\pr_r\alpha_2$ on the right-hand side of the equation for $\Delta\alpha$. Using the bound for $r|\Delta n|$ from Step 3 and $\TV\alpha_2\le L$, we obtain
  \begin{equation*}
    \begin{aligned}
      \left|\int_0^{r_B}r\operatorname{Re}\left[
          \f{\overline{\Delta\alpha}}{|\Delta\alpha|}
              (\Delta n)\pr_r\alpha_2\right]\dd r\right|
        &\le\int_0^{r_B}r|\Delta n|\,|\pr_r\alpha_2|\dd r\\
        &\le\sup_{0<r\le r_B}(r|\Delta n|)
                    \int_0^{r_B}|\pr_r\alpha_2|\dd r
         \le C\epsilon L N(r_B).
    \end{aligned}
  \end{equation*}
  The quotient $\overline{\Delta\alpha}/|\Delta\alpha|$ is set to zero on $\{\Delta\alpha=0\}$.
  For the difference of the terms $nKz$ in the scalar transport equations, use
  \begin{equation*}
    \Delta(nKz)
       =(\Delta n)K_1z_1+n_2(\Delta K)z_1+n_2K_2\Delta z,
    \qquad \Delta z=\Delta\alpha-\Delta\phi.
  \end{equation*}
  Combining the bounds from Steps 1--3 with the radial mass equation \eqref{eq:radial-mass} and $|z_j|\le L$ for the estimate of $r|K_j|$, we obtain
  \begin{equation*}
    \begin{gathered}
      \int_0^{r_B}\f{|z_j|}{r}\dd r\le L,\\
      \int_0^{r_B}|K_j|\dd r
        +\sup_{0<r\le r_B}r|K_j|
        \le C\bigl(\epsilon L+\mathfrak e^2M^2\epsilon^2r_B(0)^2\bigr),\\
      r|\Delta n|\le C\epsilon N(r_B),\qquad
      |\Delta K|\le C\epsilon N(r)/r^2,\qquad
      r|\Delta\phi|\le N(r).
    \end{gathered}
  \end{equation*}
  Substituting these inequalities into the three-term expansion of $\Delta(nKz)$ gives
  \begin{equation*}
    \int_0^{r_B}r|\Delta(nKz)|\dd r
       \le C\bigl(\epsilon L+\mathfrak e^2M^2r_B(0)^2\bigr)N(r_B).
  \end{equation*}
  For the difference of the terms $\mathfrak e nQ\phi/[r(1-\mu)]$, multiplication by the weight $r$ cancels the denominator $r$. Applying the bounds for $\Delta Q,\Delta\phi,\Delta n,\Delta\mu$ to this difference and \eqref{eq:uniqueness-A-difference} to the potential term gives
  \begin{align*}
    &\int_0^{r_B}r
       \left|\Delta\!\left(\f{\mathfrak e nQ\phi}{r(1-\mu)}\right)\right|
          \dd r
       +|\mathfrak e|\int_0^{r_B}r|\Delta A_{\widetilde u}|\,|\alpha_2|\dd r\\
    &\hspace{2cm}\le C\mathfrak e^2M^2r_B(0)^2N(r_B).
  \end{align*}
  Combining the estimates yields
  \begin{equation}\label{eq:AC-uniqueness-energy}
    E'(\widetilde u)+cN(r_B(\widetilde u))
        \le C\bigl(\epsilon L+\mathfrak e^2 M^2 r_B(0)^2\bigr)N(r_B(\widetilde u)).
  \end{equation}
  To justify the calculation at the center, first integrate over $\rho\le r\le r_B(\widetilde u)$, with $\rho>0$. Integration by parts of $-rn_1\pr_r|\Delta\alpha|$ gives the lower-endpoint term
  \begin{equation*}
    \rho n_1(\widetilde u,\rho)|\Delta\alpha(\widetilde u,\rho)|
      \le C\rho\|\Delta\alpha\|_\infty
      \longrightarrow0\qquad(\rho\downarrow0).
  \end{equation*}
  This convergence is uniform on compact $\widetilde u$-intervals with $r_B(\widetilde u)>0$. The preceding integral bounds therefore allow $\rho\downarrow0$ in the integrated inequality.

  With $L,M$ and the geometric bounds in Steps 1--3 fixed, the constants $c,C$ in \eqref{eq:AC-uniqueness-energy} are independent of further shortening the triangle. First choose $\epsilon>0$ small enough, and then choose $v_B$ close enough to the vertex, that \eqref{eq:uniqueness-small-oscillation} holds and
  \begin{equation}\label{eq:uniqueness-parameter-choice}
    C\epsilon L\le\f c4,\qquad
    C\mathfrak e^2M^2r_B(0)^2\le\f c4.
  \end{equation}
  The entire right-hand side of \eqref{eq:AC-uniqueness-energy} is then at most $(c/2)N(r_B(\widetilde u))$. Moving it to the left and integrating from $0$ to $\widetilde u$, with $E(0)=0$, gives
  \begin{equation*}
    E(\widetilde u)+\f c2\int_0^{\widetilde u} N(\widetilde u',r_B(\widetilde u'))\dd \widetilde u'\le0.
  \end{equation*}
  Both terms are nonnegative; hence $\alpha_1=\alpha_2$.
  
  \smallskip\noindent
  \emph{5. Return to the original labels and extend uniqueness.}
  Equality of $\alpha$ identifies $\phi,Q,m$ through \eqref{eq:averages}, \eqref{eq:radial-Q}, and \eqref{eq:radial-mass}, and then identifies the speeds and potentials through \eqref{eq:uniqueness-speed}--\eqref{eq:uniqueness-potential}. So far, we have established this equality only in the comparison coordinates and gauge. Retain the original incoming label $v$, and write $r_j(\widetilde u,v)$ for the radius in these labels. For each fixed $v$, the equality $n_1=n_2=:n$ gives
  \begin{equation*}
    \pr_{\widetilde u}r_j(\widetilde u,v)
       =-n(\widetilde u,r_j(\widetilde u,v)),\qquad
    r_1(0,v)=r_2(0,v),\qquad j=1,2.
  \end{equation*}
  Since $n$ is locally Lipschitz in $r>0$, uniqueness for this initial-value problem implies
  \begin{equation*}
    r_1(\widetilde u,v)=r_2(\widetilde u,v)
  \end{equation*}
  as long as the radii are positive; continuity extends the equality to their common zero. The axis condition $u_{\rm orig}=v$ gives
  \begin{equation*}
    r_j(\widetilde u_j(v),v)=0,\qquad j=1,2.
  \end{equation*}
  Since $\pr_{\widetilde u}r_j=-n<0$, the common function $r_1(\cdot,v)=r_2(\cdot,v)$ has only one zero. Hence
  \begin{equation*}
    \widetilde u_1(v)=\widetilde u_2(v),\qquad 0\le v\le v_B.
  \end{equation*}
  Thus the maps $u_{\rm orig}\mapsto\widetilde u_j(u_{\rm orig})$ defined in Step 1 are the same for the two solutions.

  The center gauge is then fixed by $A_u=0$ on the axis and the common initial phase. Applying the chain rule in the original coordinates gives equality of
  \begin{equation*}
    \pr_u r,\qquad \pr_v r,\qquad
    r\pr_u\phi,\qquad r\pr_v\phi
  \end{equation*}
  for the two solutions. Equation~\eqref{eq:definitions} then gives equality of $\Omega$. The common coordinate change satisfies
  \begin{equation*}
    \f{d\widetilde u}{du}=-2\pr_u r(u,v_B)\in\mathrm{AC}([0,v_B]),
    \qquad 0<c\le\f{d\widetilde u}{du}\le C.
  \end{equation*}
  Hence $u\mapsto\widetilde u$ and its inverse are Lipschitz, and the factors $d\widetilde u/du$ and $du/d\widetilde u$ in the chain rule are absolutely continuous. Composition with these maps and multiplication by these factors therefore preserve absolute continuity in $u$ for fixed $v$. Since $v$ is unchanged and the factors depend only on $u$, absolute continuity in $v$ for fixed $u$ is also preserved.

  Now work in the original labels on a fixed common triangle $\mathcal T_d$, with $d$ strictly below both endpoints of existence. Let
  \begin{equation*}
    T=\sup\{t\le d:\text{the two solutions agree on }\mathcal T_t\}.
  \end{equation*}
  The local comparison gives $T>0$, and continuity gives agreement on $\mathcal T_T$. Suppose $T<d$, and fix $T<V<d$. For every $0<U<T$, the rectangle
  \begin{equation*}
    [0,U]\times[T,V]
  \end{equation*}
  stays away from the axis because $v-u\ge T-U>0$. Its data on $\{0\}\times[T,V]$ agree by the prescribed initial data, and its data on $[0,U]\times\{T\}$ agree because this segment lies in $\mathcal T_T$. The uniqueness assertion of \Cref{lem:positive-radius} therefore gives equality of the two solutions throughout this rectangle. Since this holds for every $U<T$, the solutions agree on $[0,T)\times[T,V]$. Continuity as $u\uparrow T$, at each fixed $v\in[T,V]$, gives equality also on
  \begin{equation*}
    [0,T]\times[T,V].
  \end{equation*}
  In particular, the outgoing segment $\{T\}\times[T,V]$ supplies common initial data for a comparison starting at $(T,T)$.

  Retain the bounds $L,M$ from $\mathcal T_d$, and first choose $\epsilon>0$ so that $C\epsilon L\le c/4$, as in \eqref{eq:uniqueness-parameter-choice}. Continuity and $\alpha_j(T,T)=\phi_j(T,T)$ allow us to choose $0<\eta<V-T$ such that, for $j=1,2$,
  \begin{equation*}
    \sup_{T\le u\le v\le T+\eta}
       \bigl(|\alpha_j(u,v)-\phi_j(u,v)|
             +|\phi_j(u,v)-\phi_j(u,u)|\bigr)\le\epsilon.
  \end{equation*}
  The common initial outer radius $r_1(T,T+\eta)=r_2(T,T+\eta)$ tends to zero as $\eta\downarrow0$. Decrease $\eta$, if necessary, so that
  \begin{equation*}
    C\mathfrak e^2M^2r_1(T,T+\eta)^2\le\f c4.
  \end{equation*}
  These are precisely the smallness conditions used in Steps 1--4. Applying that comparison with initial outgoing label $T$ and outer incoming label $T+\eta$, and returning to the original coordinates as above, proves equality on $\{T\le u\le v\le T+\eta\}$. Together with the equality already proved on the other two regions, this gives equality on
  \begin{equation*}
    \mathcal T_T\ \cup\ \bigl([0,T]\times[T,T+\eta]\bigr)
       \ \cup\ \{T\le u\le v\le T+\eta\}
       =\mathcal T_{T+\eta}.
  \end{equation*}
  This contradicts the definition of $T$. Hence $T=d$.
\end{proof}


\begin{thebibliography}{99}

  \bibitem{C1paper}
    Xinliang An, Haoyang Chen, and Taoran He, \emph{An extension principle for Einstein--Maxwell--charged scalar field system with finite Doppler exponent}, \href{https://arxiv.org/abs/2610.20469v1}{arXiv:2610.20469v1} (2026).

  \bibitem{ACS}
    Xinliang An, Haoyang Chen, and Jaydeep Singh, \emph{A scale-critical $\mu<3/8$ extension principle for spherically symmetric Einstein--scalar field system}, \href{https://arxiv.org/abs/2610.20468v1}{arXiv:2610.20468v1} (2026).

  \bibitem{AnTan}
    Xinliang An and Hong Kiat Tan, \emph{A proof of weak cosmic censorship conjecture for the spherically symmetric Einstein--Maxwell--charged scalar field system}, \href{https://arxiv.org/abs/2402.16250v1}{arXiv:2402.16250v1} (2024).


  \bibitem{Chr86b}
   Demetrios Christodoulou, \emph{Global existence of generalized solutions of the spherically symmetric Einstein-scalar equations in the large}, Communications in Mathematical Physics \textbf{106} (1986), no.~4, 587--621.

  \bibitem{Chr86a}
   Demetrios Christodoulou, \emph{The problem of a self-gravitating scalar field}, Communications in Mathematical Physics \textbf{105} (1986), no.~3, 337--361.

  \bibitem{Chr87}
  Demetrios Christodoulou, \emph{The structure and uniqueness of generalized solutions of the spherically symmetric Einstein-scalar equations}, Communications in Mathematical Physics \textbf{109} (1987), no.~4, 591--611.

  \bibitem{Chr91}
    Demetrios Christodoulou, \emph{The formation of black holes and singularities in spherically symmetric gravitational collapse}, Communications on Pure and Applied Mathematics \textbf{44} (1991), no.~3, 339--373.

  \bibitem{Chr93}
  Demetrios Christodoulou, \emph{Bounded variation solutions of the spherically symmetric Einstein-scalar field equations}, Communications on Pure and Applied Mathematics \textbf{46} (1993), no.~8, 1131--1220.

  \bibitem{Chr94}
    Demetrios Christodoulou, \emph{Examples of naked singularity formation in the gravitational collapse of a scalar field}, Annals of Mathematics \textbf{140} (1994), no.~3, 607--653.

  \bibitem{Chr99}
    Demetrios Christodoulou, \emph{The instability of naked singularities in the gravitational collapse of a scalar field}, Annals of Mathematics \textbf{149} (1999), no.~1, 183--217.

  \bibitem{Cicortas2026}
    Serban Cicortas, \emph{Weak cosmic censorship for the circularly symmetric Einstein--scalar field system in $2+1$ dimensions}, preprint, arXiv:2605.19143.

\bibitem{CKSV}
S. Cicortas, C. Kehle, Y. Shlapentokh-Rothman, M. Van de Moortel,
\textit{Extension criterion for the spherically-symmetric Einstein--Maxwell-charged-scalar-field equations with absolutely continuous initial data},
\href{https://serbancicortas.github.io/files/general_extension_principle.pdf}{\nolinkurl{https://serbancicortas.github.io/files/general_extension_principle.pdf}} (30 Oct 2026)

  \bibitem{KenigMerle}
  Carlos~E. Kenig and Frank Merle, \emph{Global well-posedness, scattering and blow-up for the energy-critical focusing non-linear wave equation}, Acta Mathematica \textbf{201} (2008), 147--212.

  \bibitem{KNSS}
  Gabriel Koch, Nikolai Nadirashvili, Gregory~A. Seregin, and Vladimir \v{S}ver\'ak, \emph{Liouville theorems for the Navier--Stokes equations and applications}, Acta Mathematica \textbf{203} (2009), 83--105.

\bibitem{kommemi} J. Kommemi, \textit{The global structure of spherically symmetric charged scalar field spacetimes}, Commun. Math. Phys. 323 (2013), no. 1, 35--106.

  \bibitem{LiInterior}
    Junbin Li, \emph{Interior instability of naked singularities of a scalar field}, preprint, arXiv:2508.07655.

  \bibitem{LiuLi}
   Jue Liu and Junbin Li, \emph{A robust proof of the instability of naked singularities of a scalar field in spherical symmetry}, Communications in Mathematical Physics \textbf{363} (2018), 561--578.

\end{thebibliography}
\end{document}